\documentclass[a4paper,11pt]{article}
\pdfoutput=1 

\usepackage{jheppub} 

\usepackage[T1]{fontenc} 

\usepackage{amsmath,amsfonts,amsbsy,amssymb,array,accents,dsfont}
\usepackage{enumerate,latexsym,graphicx}
\usepackage{xcolor,tikz}
    \usetikzlibrary{decorations.markings, positioning, shadows}
\usepackage{tcolorbox}
\usepackage{mathtools}
\usepackage{braket}
\usepackage{subfigure}
\usepackage{stmaryrd}
\usepackage{cleveref} 

\def\cA{\mathcal {A}} \def\cB{\mathcal {B}} \def\cC{\mathcal {C}}
\def\cD{\mathcal {D}}  
\def\cG{\mathcal {G}}  
  
 \def\cN{\mathcal {N}} \def\cO{\mathcal {O}}
\def\cP{\mathcal {P}}  
\def\cS{\mathcal {S}}  
  \def\cX{\mathcal {X}}
\def\cY{\mathcal {Y}}

\def\xx{{\bf x}}
\def\xx{{\bf  x}}

\newcommand{\beq}{\begin{equation}}
\newcommand{\eeq}{\end{equation}}
\newcommand{\bea}{\begin{eqnarray}}
\newcommand{\eea}{\end{eqnarray}}

\newcommand{\der}{\partial}

\newcommand{\nn}{\nonumber}

\newcommand{\N}{{\cal{N}}}

\newcommand{\Bw}{\boldsymbol{\w}}
\newcommand{\wmax}{\w_{\rm max}}

\newcommand{\m}{{\mathsf m}}

\usepackage{braket}
\usepackage{tikz}
\usetikzlibrary{matrix,calc,positioning,decorations.markings,decorations.pathmorphing,decorations.pathreplacing}
\usetikzlibrary{arrows,cd}
\usepackage{bbding}
\usetikzlibrary{positioning}
\tikzset{>=stealth}

\newcommand{\Id}{1\!\!1}

\newcommand{\RR}{\mathbb{R}}

\newcommand{\R}{\ensuremath{\mathbb{R}}}

\newcommand{\xb}{\bar{x}}

\newcommand{\w}{\omega}

\usepackage{color}

\usepackage[normalem]{ulem}  

\definecolor{darkred}{rgb}{0.6,0,0}
\definecolor{darkblue}{rgb}{0,0,0.6}

\newcommand\p{\partial}

\newcommand{\be}{\begin{equation}}
\newcommand{\ee}{\end{equation}}

\usepackage[bbgreekl]{mathbbol}
\usepackage{amsfonts}
\DeclareSymbolFontAlphabet{\mathbb}{AMSb} 
\DeclareSymbolFontAlphabet{\mathbbl}{bbold} 

\newcommand{\G}{\Gamma} 

\usepackage{booktabs}
\usepackage{amsthm}
\usepackage{pgfplots}
\pgfplotsset{compat=1.16}
\usetikzlibrary{arrows.meta}

\theoremstyle{plain}

\definecolor{pencilblue}{HTML}{2A78D6}
\definecolor{pencilorange}{HTML}{EB6834}
\definecolor{pencilgreen}{HTML}{3A9A5B}
\definecolor{pencilgray}{HTML}{B5B4AE}
\definecolor{pencilink}{HTML}{52514E}

\newenvironment{example}{\par\smallskip\noindent\textbf{Example.}\enspace\ignorespaces}{\ifhmode\unskip\nobreak\hfill\penalty50\hskip1em\null\nobreak\hfill$\diamond$\parfillskip=0pt\fi\par\smallskip}

\newcommand{\Jt}{\tilde{J}}
\newcommand{\Tt}{\tilde{T}}

\newcommand{\Bx}{\boldsymbol{x}}
\newcommand{\By}{\boldsymbol{y}}
\newcommand{\Bz}{\boldsymbol{z}}
\newcommand{\Bxi}{\boldsymbol{\xi}}
\newcommand{\jt}{\tilde\jmath}

\theoremstyle{remark}

\definecolor{padecolor}{HTML}{1B7F6B}
\newcommand{\padenote}[1]{{\color{padecolor}#1}}

\newif\ifpadenotes \padenotesfalse
\ifpadenotes\else\renewcommand{\padenote}[1]{}\fi

\title{\boldmath Strings in AdS$_3$ beyond the tensionless point}

\author[a]{Sergio Iguri,}
\author[b,c]{Nicolas Kovensky,}
\author[a,d]{Juli\'an H.~Toro}

\affiliation[a]{Instituto de Astronom\'ia y F\'isica del Espacio (IAFE), CONICET - Universidad de Buenos Aires, Facultad de Ciencias Exactas y Naturales, Ciudad Universitaria, 1428 Buenos Aires, Argentina}
\affiliation[b]{Instituto de F\'isica de La Plata - CONICET, Diagonal 113 e/ 63 y 64, 1900 La Plata, Argentina}
\affiliation[c]{Departamento de F\'isica, Facultad de Ciencias Exactas y Naturales, Universidad de Buenos Aires, Ciudad Universitaria, 1428 Buenos Aires, Argentina}
\affiliation[d]{Instituto de Investigaciones Matem\'aticas Luis A.~Santal\'o (IMAS), CONICET - Universidad de Buenos Aires, Facultad de Ciencias Exactas y Naturales, Ciudad Universitaria, 1428 Buenos Aires, Argentina}

\emailAdd{siguri@iafe.uba.ar}
\emailAdd{nicolas.kovensky@iflp.unlp.edu.ar}
\emailAdd{jtoro@dm.uba.ar}

\abstract{
We compute all genus-zero correlators of spectrally flowed primaries and descendants in the SL(2,$\mathbb{R}$) WZW model, for any number of insertions and any spectral flow charges, in terms of the unflowed ones. We solve the local Ward identities in flowed sectors by using a pencil of rational maps,  which plays the role of the covering map but, unlike it,  exists for generic insertion points. In the boundary coordinate defined by the pencil, the corresponding deflowed current sees every flowed operator as an unflowed primary, so that the Ward identities and the Knizhnik-Zamolodchikov equations reduce to the unflowed ones.  The normalization is derived from identities between different pencils and from a flip identity for unflowed correlators, a consequence of the parafermionic decomposition. As unflowed correlators follow from those of the $H_3^+$ model, whose $n$-point functions are given by Liouville theory, this effectively solves the worldsheet theory for bosonic strings in AdS$_3$ with pure NS-NS flux. This paper is a companion to and extension of \cite{Toro:letter}.}

\newcommand{\of}[1]{\left(#1\right)}
\newcommand{\off}[1]{\left[#1\right]}

\newcommand{\vev}[1]{\left\langle #1\right\rangle}
\newcommand{\vevdots}[1]{\langle #1\,\cdots\rangle} 
\newcommand{\Res}{\mathop{\mathrm{Res}}}

\begin{document}
\maketitle
\flushbottom

\section{Introduction and summary of results}
\label{sec: intro}

\subsection{Motivation}
\label{sec: intro motivation}

Three-dimensional anti-de Sitter space has a special place in holography. Its asymptotic symmetries form two copies of the Virasoro algebra \cite{Brown:1986nw}, a result that predates the AdS/CFT correspondence \cite{Maldacena:1997re}. With the corresponding central charge, the Cardy formula reproduces the entropy of the BTZ black hole \cite{Banados:1992wn,Strominger:1997eq}. AdS$_3$ also arises in the near-horizon limit of the D1-D5 system \cite{Maldacena:1997re}, whose bound states gave the first microscopic counting of black hole entropy \cite{Strominger:1996sh}. The corresponding $S$-dual background, supported by pure Neveu-Schwarz (NS) flux, is singled out by the fact that (the AdS$_3$ part of) the worldsheet theory is captured by the SL(2,$\RR$) WZW model at level $k$, believed to be an exactly solvable conformal field theory (CFT) \cite{Giveon:1998ns,Kutasov:1999xu,Maldacena:2000hw}. This allows for this incarnation of the AdS/CFT correspondence to be studied beyond the supergravity approximation, i.e.~at finite AdS radius in string units. For the superstring, $L_{\rm AdS}^2=(k-2)\,\alpha'$, where $\alpha'$ is the square of the string length, and $k=3$ corresponds to the so-called tensionless regime \cite{Gaberdiel:2018rqv,Giribet:2018ada}.

The spectrum of this model was fully understood in \cite{Maldacena:2000hw}, where the authors resolved the unitarity issue by incorporating the so-called spectrally flowed states. Besides the discrete and continuous representations of SL(2,$\RR$), one must take into account images under spectral flow, which describe winding strings, either short ones, confined to the interior of AdS$_3$, or long ones, which can reach the boundary at finite energy  \cite{Maldacena:2000hw,Maldacena:2000kv}. Near the boundary, long strings are described by a deformed symmetric orbifold whose seed theory involves a Liouville-type field \cite{Seiberg:1999xz,Balthazar:2021xeh,Eberhardt:2021vsx,Knighton:2024pqh} and, in the language of this dual CFT, 
twisted sectors are identified with the flowed sectors of the worldsheet model  \cite{Argurio:2000tb,Eberhardt:2018ouy,Hikida:2023jyc,Knighton:2024qxd}.

The study of correlation functions involving spectrally flowed operators was initiated soon after in \cite{Maldacena:2001km}. While those involving only unflowed vertex  operators follow from the Euclidean $H_3^+$ model \cite{Teschner:1997ft,Teschner:1999ug} by analytic continuation, and can be written in terms of Liouville correlators \cite{Ribault:2005wp,Hikida:2007tq}, this is far from clear for flowed correlators.  Vertex operators with non-zero spectral flow charge $\w$ are Virasoro primaries, but not affine primaries, which leads to rather complicated Ward identities and  Knizhnik-Zamolodchikov (KZ) equations for their correlation functions. Apart from special cases (see, for instance, \cite{Maldacena:2001km,Ribault:2005ms,Giribet:2007wp,Iguri:2007af,Cagnacci:2013ufa}), even their generic three-point functions proved elusive for nearly two decades.

Interest in this problem was revived by new developments in the context of the tensionless string, where the AdS radius is of the order of the string length, and short strings drop out of the spectrum. At this point, which corresponds to a single unit of NS-NS flux, the dual CFT is the (undeformed) symmetric orbifold CFT  \cite{Gaberdiel:2018rqv,Eberhardt:2018ouy,Eberhardt:2019ywk}. There, worldsheet correlators vanish unless there is a covering map from the worldsheet to the boundary with the appropriate ramification \cite{Eberhardt:2019ywk,Eberhardt:2020bgq,Dei:2020zui,Dei:2023ivl,Eberhardt:2025sbi}, i.e.~one of the maps that compute correlators of the boundary theory \cite{Lunin:2000yv,Dei:2019iym}.

Away from the tensionless point, the deformed symmetric orbifold proposed in \cite{Eberhardt:2021vsx} has been tested in conformal perturbation theory. At each order in the marginal deformation, the correlators of the dual CFT are computed by covering maps with additional simple branch points at the positions of the deforming operators \cite{Eberhardt:2021vsx}. These contributions are matched on the worldsheet by the residues of the correlators at certain poles in the spins. The residues are again supported on covering maps \cite{Eberhardt:2021vsx,Dei:2022pkr}, and they have been computed for any number of insertions, both from a free-field description of the worldsheet theory near the boundary of AdS$_3$ \cite{Hikida:2023jyc,Knighton:2023mhq,Knighton:2024qxd} and from the KZ equations of the exact theory \cite{Iguri:2026lxp}. The full correlators, however, do not localize, and the near-boundary description does not capture them. They are needed to test the duality beyond perturbation theory, as well as to derive the spacetime OPE from factorization \cite{Iguri:2024yhb}, and computing them requires a different tool.

The main difficulty comes from the local Ward identities \cite{Eberhardt:2019ywk}. At the insertion of a flowed operator of charge $\w$, the symmetry currents have poles of order $\w+1$. The coefficients of the subleading singular terms are not fixed by the representation theory. These unknown coefficients complicate the usual contour integral manipulations. Progress came with the $y$-basis introduced in \cite{Dei:2021xgh}, where an explicit formula for the exact three-point functions was conjectured. This was later proven in \cite{Bufalini:2022toj}. Beyond three points, eliminating the unknown modes leaves a system of first-order differential equations \cite{Eberhardt:2019ywk,Dei:2021yom}, whose general solution was not known. For $n=4$, Dei and Eberhardt conjectured a closed formula in terms of the unflowed four-point function and of certain polynomials $X_I$ in the $y_i$ \cite{Dei:2021yom}, which was further studied in \cite{Dei:2022pkr,Iguri:2024yhb,Barone:2025vww}. The formula passed extensive numerical tests, but matching its residues with the symmetric orbifold required identities between covering maps that were only verified numerically \cite{Dei:2022pkr}. For four or more insertions, however, the local Ward identities had not been solved. A recent solution to this problem was proposed in \cite{Toro:letter}, to which the present work serves as a companion paper. 

\subsection{From covering maps to pencils}
\label{sec: intro pencil}

At the level of the flowed operator $V_{j_i}^{\w_i}(x_i,y_i,z_i)$ in the $y$-basis, spectral flow by $\w_i$ shifts the modes of the currents, which is the origin of the pole of order $\w_i+1$ of $J^+(z)$ mentioned above. Semiclassically, the flowed operator describes a string that winds $\w_i$ times around the boundary point $x_i$. Near $z_i$, the boundary position of the string then behaves as $x_i+y_i\,(z-z_i)^{\w_i}$. This suggests using  $y$ as a new boundary coordinate defined by $x = x_i+y\,(z-z_i)^{\w_i}$, which depends on the worldsheet point and does not wind around $x_i$. In terms of $y$ the flowed operator behaves as an unflowed primary inserted at $y=y_i$. A covering map $\Gamma(z)$ from the worldsheet sphere to the boundary implements such a coordinate change for all insertions at once. It behaves as $\Gamma(z)\simeq x_i+a_i\,(z-z_i)^{\w_i}$ near each insertion, up to higher-order terms, and has no other critical points, with the local coefficients $a_i$ in place of the $y_i$. 

The problem is that covering maps are rigid objects. For instance, when $n=3$ they exist only if the total spectral flow charge is odd. For $n\geq4$ they only exist on a locus of codimension $n-3$ in the space of insertion points, and there they fix the $a_i$. In contrast, generic correlators are supported everywhere and depend on arbitrary $y_i$. It is thus natural to ask what replaces the covering map away from this locus. In this paper we answer this question and, with it, solve the local Ward identities for any number of insertions and any spectral flow charges.

The idea is as follows. Writing $\Gamma = p/q$, the conditions at the insertion points are linear in the coefficients of the polynomials $p$ and $q$. 
By the Riemann-Hurwitz formula, the absence of other critical points fixes the degree of a covering map to $1+\frac12\sum_i(\w_i-1)$. At this degree we have $\Omega \equiv \sum_i\w_i$ conditions for the $\Omega-n+4$ coefficients of $p$ and $q$, which are only defined up to an overall rescaling, so that for $n\geq4$ solutions only exist on the locus of codimension $n-3$ mentioned above.
We drop the requirement that there are no other critical points. When the total charge $\Omega$ is even, the linear system is square at degree $\frac12\Omega-1$, and for $\Omega\geq2\w_{\max}$, with $\w_{\max} = \max_i\w_i$, its determinant $\tau_{\Bw}$ is generically non-zero. Where $\tau_{\Bw}\neq0$, the solutions one degree higher form a one-parameter family of rational maps $\Gamma_s(z)$, a so-called pencil. The price to pay is the appearance of $n-2$ additional critical points, which move with $s$ and carry no operator.  This  pencil exists for generic insertion points, and it collapses to a single map where $\tau_{\Bw}=0$, which for $n=4$ is precisely the covering-map locus.

The pencil also provides the change of coordinates we were after. At each worldsheet point, $x = \Gamma_s(z)$ relates the boundary coordinate $x$ to the parameter $s$ of the pencil. Writing the current in the coordinate $s$, we can define a deflowed current
\beq
\Jt(s;z) = \frac{J\big(\Gamma_s(z);z\big) + k\,\partial_z\Gamma_s(z)}{\partial_s\Gamma_s(z)} \, ,
\label{intro deflowed}
\eeq
where $J(x;z) = J^-(z) - 2x\,J^3(z) + x^2J^+(z)$. The additional critical points are zeros of $\partial_z\Gamma_s$ but not of $\partial_s\Gamma_s$, so that they are not singularities of $\Jt$. The deflowed current sees every flowed operator as an unflowed primary of the same spin, the $i$-th one sitting at the member $s=\xi_i$ of the pencil, whose local coefficient at $z_i$ is $y_i$. Roughly speaking, the pencil does for generic correlators what the covering map does where it exists, and the variables $y_i$ select its members through their local coefficients. A similar construction holds for the odd-parity correlators and for the edge cases as well. 

\subsection{Summary of results}
\label{sec: intro results}

We now summarize our results, which hold at genus zero, for any number $n$ of insertions and any spectral flow charges. In Section~\ref{sec: setup} we review the SL(2,$\RR$) WZW model, spectral flow in the $y$-basis and the local Ward identities, and recall what is known about flowed correlators. A pedagogical introduction to most of this material can be found in \cite{Kovensky:2026usc}. The linear system, its determinant and the pencil are introduced in Section~\ref{sec: pencil}, and the deflowed current and stress tensor in Section~\ref{sec: deflowed}.

In Section~\ref{sec: ward} we use the deflowed current to solve the local Ward identities and to reduce the KZ equations to the unflowed ones for even total charge, away from the edge cases. This determines the correlators up to a function of the $\xi_i$ and the $z_i$ that obeys the unflowed versions of these equations. Once this function is fixed, we find that for even $\Omega\geq2\w_{\max}$,
\beq
\boxed{\;\vev{\prod_{i=1}^nV^{\w_i}_{j_i}(x_i,y_i,z_i)} = \Bigg|\cP_{\Bw}^{-k}\prod_{i=1}^n\of{\frac{d\xi_i}{dy_i}}^{j_i}\Bigg|^2\vev{\prod_{i=1}^nV_{j_i}(\xi_i,z_i)}\;} \, .
\label{intro result}
\eeq
In other words, up to an overall factor that depends only on the pencil, flowed correlators are written in terms of the unflowed correlators with the same spins, and with the operators inserted at the boundary points $\xi_i$.  The Jacobians carry each operator from the coordinate $s$ back to its own variable $y_i$. The prefactor $\cP_{\Bw}$ is $\tau_{\Bw}$ dressed by a monomial in the worldsheet points. The final form of Eq.~\eqref{intro result}, including its normalization, is derived in Section~\ref{sec: normalization}.

Along the way, the polynomials $X_I$ of \cite{Dei:2021xgh,Dei:2021yom} acquire a geometric meaning. They are determinants of the same linear system with additional rows. In particular, $X_{i\ell}$ is proportional to the distance $\xi_i-\xi_\ell$ between two members of the pencil. Written in terms of them, our results reproduce the three-point functions of \cite{Dei:2021xgh,Bufalini:2022toj} and the four-point formula of \cite{Dei:2021yom}, thus proving their conjecture.

For the odd case, we follow a slightly different route from \cite{Toro:letter}. The main difference with respect to the even-parity correlators is that when $\Omega$ is odd the linear system is never square. In order to define a pencil, one must impose an additional condition. In \cite{Toro:letter} we singled out a given vertex operator and fixed the value of the corresponding local coefficient.  For three-point functions \cite{Dei:2021xgh,Bufalini:2022toj}, and in the four-point conjecture of \cite{Dei:2021yom}, this is the operator whose spin appears reflected, $j\to\frac k2-j$. Since the correlator itself does not single out any particular operator, here we follow a more symmetric path. This is done in Section \ref{sec: odd}. 
Roughly speaking, we consider a worldsheet point $z_0$ where nothing is inserted, and assign to it one unit of spectral flow and a boundary point $x_0$. The total charge then becomes effectively even, and a proper pencil can thus be defined.  Its deflowed current sees the empty point as an unflowed primary of spin $\frac k2$ whose null descendant vanishes. This follows from the fact that the worldsheet identity can be expressed as a singly flowed operator by means of the series identifications \cite{Maldacena:2000hw,Iguri:2022eat,Bufalini:2022toj}. The odd problem thus becomes an even one with an additional insertion of the identity. Moving the empty point towards one of the operators fuses this flowed version of the  identity with it, and the spin reflection then  follows from the fusion rules of $V_{\frac k2}$ \cite{Fateev,Maldacena:2001km}. Since the empty point is arbitrary, the result does not depend on which operator is reflected. After the dust settles, we find that for odd $\Omega\geq2\w_{\max}-1$,
\beq
\boxed{\;\vev{\prod_{i=1}^nV^{\w_i}_{j_i}(x_i,y_i,z_i)} = \cN(j_r)\,\Bigg|\cP_r^{-k}\prod_{i=1}^n\of{\frac{d\xi_i}{d\tilde y_i}}^{\jt_i}\Bigg|^2\vev{\prod_{i=1}^nV_{\jt_i}(\xi_i,z_i)}\;} \, ,
\label{intro odd}
\eeq
for any choice of $1\leq r\leq n$. Here $\jt_r = \frac k2-j_r$, while $\jt_i = j_i$ and $\tilde y_i = y_i$ for $i\neq r$. Moreover, the pencil and its rescaled determinant $\cP_r$ are those of the system with the additional condition $\Gamma_s(z)\simeq x_r+y_r(z-z_r)^{\w_r}$ for all $s$. Since $y_r$ is now fixed, its role is played by a coordinate $\tilde y_r$ on the pencil, read off from the next order at $z_r$, which vanishes at the member $\xi_r$ where the reflected operator sits. Finally, $\cN(j_r)$ is the same normalization constant as in \cite{Dei:2021xgh,Dei:2021yom,Bufalini:2022toj}.

A second point of departure from \cite{Toro:letter} is the derivation of the normalization in Section~\ref{sec: normalization}. Instead of writing every flowed correlator as an unflowed one with additional insertions of the spectral flow operator \cite{Maldacena:2001km,Iguri:2022eat}, and following the pencil along the relevant limits, we give a recursive argument with three main  ingredients: exact relations between pencils, the series identifications mentioned above, and flip identities between unflowed correlators. The latter are derived from the parafermionic decomposition of the SL(2,$\R$) model \cite{Maldacena:2000hw}. This extends to any $n$ the method used for three-point functions in \cite{Bufalini:2022toj}.

Section~\ref{sec: edge} is devoted to the edge cases where $\Omega = 2\w_{\max}-d$ with $2\leq d\leq n-2$, in which spectral flow conservation is violated by $d$ units. As discussed in \cite{Toro:letter}, the pencil formalism also adapts to these correlators. However, the final expression involves an unflowed correlator with several operators inserted at the same boundary point, which must be defined through a suitable limit. By adapting the formalism of \cite{Ribault:2005wp,Ribault:2005ms}, we express these correlators in the $y$-basis in terms of Liouville correlators with one degenerate field fewer for each unit of violation. For $n=4$ and $d=2$, our results reproduce those of \cite{Dei:2021yom,Dei:2022pkr}.

Finally, in Section~\ref{sec: descendants} we go beyond the correlators of flowed primaries. Inserting deflowed currents in a flowed correlator amounts to inserting unflowed currents, with boundary points $s$, in the unflowed correlator. Since the physical current $J(x;z)$ is the deflowed current written back in the boundary coordinate $x = \Gamma_s(z)$, its modes at the insertion points reduce to Taylor expansions of the members of the pencil, and the correlator of any flowed descendant becomes a differential operator acting on the unflowed correlator. This includes the unknown modes of the local Ward identities.

Altogether, Eqs.~\eqref{intro result} and \eqref{intro odd}, combined with the results of Section~\ref{sec: edge}, give all genus-zero correlators of spectrally flowed primaries in terms of unflowed ones, and Section~\ref{sec: descendants} extends them to descendants.

Away from the edge cases, the flowed correlator is thus an unflowed correlator evaluated at the points that the $y_i$ select on a pencil of rational maps, times Jacobians and a power of a determinant of the insertion points. Spectral flow survives only through the change of variables from the $y_i$ to these points, through this determinant and, for odd total charge, through the reflection of one spin. The residues that enter the perturbative tests of the duality should then follow from these formulas, once they are transformed to the $x$-basis, while the full correlators provide the worldsheet side of a test beyond perturbation theory. We leave these questions for a follow-up paper \cite{Iguri:2026partII}.

Several other questions, such as the non-perturbative definition of the holographic CFT,  remain open, and we discuss them in Section~\ref{sec: outlook}. Appendix~\ref{app: tau} collects some key properties of the determinants, while Appendix~\ref{app: motion} deals with the identities that govern the motion of the pencils.

\medskip

\textbf{\textit{Note added.}} A closely related analysis appears in \cite{McStay:2026unf}, the companion paper announced in \cite{McStay:2026hlr}. The two approaches are nicely complementary. In Appendix~\ref{app: pade} we briefly explain how our results relate to the construction of \cite{McStay:2026hlr}. We are grateful to the authors of \cite{McStay:2026hlr,McStay:2026unf} for several useful exchanges and for coordinating the release of both papers.

\section{Spectral flow in the SL(2,$\R$) WZW model: preliminaries}
\label{sec: setup}

In this section, we introduce the basic definitions, set conventions \cite{Dei:2021xgh,Dei:2021yom}, and describe the main issues in computing correlation functions involving spectrally flowed vertex operators.  A pedagogical introduction to most of this material appears in \cite{Kovensky:2026usc}. 

\subsection{The SL(2,\texorpdfstring{$\RR$}{R}) WZW model and its primaries}
\label{sec: unflowed}

Bosonic strings in AdS$_3$ supported by NS-NS flux are described by the SL(2,$\RR$) WZW model at level $k$ \cite{Giveon:1998ns,Maldacena:2000hw}, together with an internal compact CFT which will play no role in what follows. Its Euclidean counterpart is the $H_3^+$ model, whose correlators were given in \cite{Teschner:1997ft,Teschner:1999ug}. Worldsheet correlators involving only unflowed operators were obtained from them by analytic continuation \cite{Maldacena:2001km}. The relevant zero-mode representations are the discrete series $\cD^\pm_j$, with $\frac12<j<\frac{k-1}{2}$, and the continuous series $\cC_j$, with $j\in\frac12+i\RR$.

The symmetry currents of the model satisfy
\beq
\begin{gathered}
J^3(z')J^3(z) \sim -\frac{k/2}{(z'-z)^2} \, , \qquad J^3(z')J^\pm(z) \sim \pm\frac{ J^\pm(z)}{z'-z} \, , \\
J^+(z')J^-(z) \sim \frac{k}{(z'-z)^2} - \frac{2J^3(z)}{z'-z} \, .
\end{gathered}
\label{JJ OPE}
\eeq
It will be convenient to translate them to the boundary point $x$,
\beq
J(x;z) \equiv J^-(x,z) = J^-(z) - 2x\,J^3(z) + x^2J^+(z) \, , \qquad J^3(x,z) = J^3(z) - x\,J^+(z) \, ,
\label{J(x)}
\eeq
which leads to
\beq
J(x;z)\,J(x';z') \sim \frac{k\,(x-x')^2}{(z-z')^2} + \frac{2\,(x-x')\,J(x,x';z')}{z-z'} \, ,
\label{J(x) OPE}
\eeq
with $J(x,x';z) = J^- - (x+x')J^3 + xx'J^+$. Unflowed vertex operators $V_j(x,z)$ are affine primaries, defined by 
\beq
J(x;z)\,V_{j_i}(x_i,z_i) \sim \frac{\cD_{x_i}(x)\,V_{j_i}(x_i,z_i)}{z-z_i} \, , \qquad \cD_{x_i}(x) = (x-x_i)^2\,\partial_{x_i} - 2j_i\,(x-x_i) \, .
\label{unflowed OPE}
\eeq
Defining $\cD_{x_i}(x) = \cD_{x_i}^- - 2x\,\cD_{x_i}^3 + x^2\cD_{x_i}^+$, we see that the zero-modes $J_0^a$ act as  
\beq
\cD_{x_i}^+ = \partial_{x_i} \, , \qquad \cD^3_{x_i} = x_i\,\partial_{x_i} + j_i \, , \qquad \cD_{x_i}^- = x_i^2\partial_{x_i} + 2j_ix_i \, .
\label{D components}
\eeq

Inserting a current in a given correlator of primaries gives a meromorphic function of $z$ with the simple poles \eqref{unflowed OPE} which decays as $z^{-2}$ at infinity, so that 
\beq
\vev{J(x;z)\prod_{\ell=1}^nV_{j_\ell}(x_\ell,z_\ell)} = \sum_{i=1}^n\frac{\cD_{x_i}(x)}{z-z_i}\vev{\prod_{\ell=1}^nV_{j_\ell}(x_\ell,z_\ell)} \, .
\label{unflowed current insertion}
\eeq
The sum of the residues must vanish, giving the global Ward identities
\beq
\sum_{i=1}^n\cD_{x_i}(x)\vev{\prod_{\ell=1}^nV_{j_\ell}(x_\ell,z_\ell)} = 0 \, .
\label{global Ward}
\eeq
Here and in what follows we write the Ward identities, the KZ equations and the current insertions for the holomorphic dependence
only. The antiholomorphic ones take the same form, so that full correlators carry their holomorphic factors in the form $|\cdots|^2$, where the modulus squared also conjugates the exponents, e.g.~$|z^{h}|^2 = z^{h}\bar z^{\bar h}$. For instance,
the general solution of Eq.~\eqref{global Ward} and its antiholomorphic counterpart is $\big|\prod_{i<\ell}x_{i\ell}^{\,n_{i
\ell}}\big|^2$, with $\sum_{\ell\neq i}n_{i\ell} = -2j_i$, times a function of the cross-ratios.
The dependence on the worldsheet points is governed by the KZ equations \cite{Knizhnik:1984nr}, with the worldsheet weight
\beq
\Delta(j) = -\frac{j(j-1)}{k-2} \, .
\label{Delta j}
\eeq
The energy-momentum tensor is defined by means of the Sugawara construction, 
\beq
T(z) = \frac{1}{2(k-2)}\left[(J^+J^-)(z) + (J^-J^+)(z) - 2(J^3J^3)(z)\right] \, ,
\label{Sugawara}
\eeq
with $(AB)$ the normal-ordered product.
The $L_{-1}$, which acts as $\partial_z$, can also be expressed as 
\begin{equation}
    L_{-1} = \frac{1}{k-2} \sum_{m = 0}^{\infty} \left( J^+_{-1-m}J^-_{m} + J^-_{-1-m}J^+_{m}-2J^3_{-1-m}J^3_{m} \right)\,.
    \label{L-1 mode KZ}
\end{equation}
Only the $m=0$ term contributes when acting on affine primaries, leading to  
\beq
\partial_{z_i}\vev{\prod_{\ell=1}^nV_{j_\ell}(x_\ell,z_\ell)} = \Res_{z=z_i}\vev{T(z) \prod_{\ell=1}^nV_{j_\ell}(x_\ell,z_\ell)} = 
\frac{1}{k-2}\sum_{\ell\neq i}\frac{\Omega_{i\ell}}{z_i-z_\ell}\vev{\prod_{\ell=1}^nV_{j_\ell}(x_\ell,z_\ell)}\, ,
\label{KZ unflowed}
\eeq
where
\beq
\Omega_{i\ell} = \cD^+_i\cD^-_\ell + \cD^-_i\cD^+_\ell - 2\,\cD^3_i\cD^3_\ell \, .
\label{def Omega}
\eeq

The normalization of the primaries is fixed by their two-point function \cite{Teschner:1997ft,Maldacena:2001km}, which reads
\begin{align}
\begin{aligned}
\vev{V_{j_1}(x_1,z_1)\,V_{j_2}(x_2,z_2)} = {}& |z_{12}|^{-4\Delta(j_1)}\Big[\delta(j_1-j_2)\,B(j_1)\,|x_{12}|^{-4j_1} \\
& + \delta(j_1+j_2-1)\,\delta^{(2)}(x_{12})\Big] \, ,
\label{two-point unflowed full}
\end{aligned}
\end{align}
with
\beq
B(j) = \frac{k-2}{\pi}\,\frac{\nu^{1-2j}}{\gamma\of{\frac{2j-1}{k-2}}} \, , \qquad \gamma(x) = \frac{\Gamma(x)}{\Gamma(1-\xb)} \, ,
\label{B j}
\eeq
and $\nu$ a free parameter \cite{Maldacena:2001km,Dei:2021xgh}. For continuous spins this showcases the reflection symmetry under $j \to 1-j$  \cite{Dei:2021xgh}. For discrete representations we may write 
\beq
\vev{V_j(x_1,z_1)\,V_j(x_2,z_2)} = B(j)\,|x_{12}|^{-4j}|z_{12}|^{-4\Delta(j)} \, ,
\label{two-point unflowed}
\eeq
up to an appropriate normalization. 
Three-point functions are fixed up to a constant,
\beq
\vev{\prod_{i=1}^3V_{j_i}(x_i,z_i)} = C(j_1,j_2,j_3)\Bigg|\frac{\;x_{12}^{j_3-j_1-j_2}\,x_{13}^{j_2-j_1-j_3}\,x_{23}^{j_1-j_2-j_3}}{z_{12}^{\Delta_1+\Delta_2-\Delta_3}\,z_{13}^{\Delta_1+\Delta_3-\Delta_2}\,z_{23}^{\Delta_2+\Delta_3-\Delta_1}}\Bigg|^2 \, ,
\label{three-point unflowed}
\eeq
with $\Delta_i = \Delta(j_i)$. The structure constants $C(j_1,j_2,j_3)$ can be found in  \cite{Teschner:1997ft,Maldacena:2001km}. Four-point functions can be written in terms of conformal blocks \cite{Teschner:1999ug,Maldacena:2001km} or of Liouville correlators \cite{Ribault:2005wp}; our results do not depend on their explicit form.

\subsection{Spectral flow and the \texorpdfstring{$y$}{y}-basis}
\label{sec: flowed operators}

The spectrum also contains the images of these representations under the spectral flow automorphism \cite{Maldacena:2000hw},
\beq
\Jt^\pm_m = J^\pm_{m\pm\w} \, , \qquad \Jt^3_m = J^3_m - \frac{k\w}{2}\,\delta_{m,0} \, ,
\label{spectral flow modes}
\eeq
the spectral flow charge $\w$ being a non-negative integer. The representations $\hat\cD^{\pm,\w}_j$ and $\hat\cC^{\w}_j$ describe short and long strings winding $\w$ times around the boundary, and correspond to twisted sectors of cycle length $\w$ in the dual CFT \cite{Eberhardt:2021vsx}. Flowed states are annihilated by the positive modes $\Jt^a_m$, so that $J^+_m$ annihilates them only for $m>\w$. This renders the OPEs of currents and flowed operators as well as the corresponding Ward identities for correlators highly non-trivial. Three-point functions with one unit of spectral flow were studied originally in \cite{Maldacena:2001km} using fusion with the degenerate field $V_{\frac k2}$ \cite{Fateev}, i.e.~the spectral flow operator. 
More generally, it was also found that $n$-point functions can only be non-zero when the following selection rules 
\begin{equation}
\label{selection rules}
      \Omega \geq 2(\wmax+1)-n   \, ,
\end{equation}
are satisfied, with $\Omega = \sum_{i=1}^n\w_i$ and $\wmax=\max_i \w_i$ the total and maximum spectral flow charges, respectively. 

Much of the recent progress relies on working in the so-called $y$-basis, introduced originally in \cite{Dei:2021xgh}. The relevant operators, denoted as $V^{\w}_j(x,y,z)$, are obtained by acting with $e^{xJ^+_0 + yJ^+_{\w}}$ on the flowed image of $\ket{j}$, with  $\w\geq0$, and then translating in $z$, so that $y$ is to $\Jt^+_0$ what $x$ is to $J^+_0$. They can be defined equivalently in terms of the OPEs 
\begin{subequations}
\label{flowed OPEs}
\begin{align}
J^+(z)\,V^{\w_i}_{j_i}(x_i,y_i,z_i) &\sim \frac{\partial_{y_i}V^{\w_i}_{j_i}(x_i,y_i,z_i)}{(z-z_i)^{\w_i+1}} + \sum_{m=0}^{\w_i-1}\frac{J^+_mV^{\w_i}_{j_i}(x_i,y_i,z_i)}{(z-z_i)^{m+1}} + \cdots \, , \label{flowed OPE plus}\\
J^3(x_i,z)\,V^{\w_i}_{j_i}(x_i,y_i,z_i) &\sim \frac{\big(y_i\,\partial_{y_i} + j_i + \frac{k\w_i}{2}\big)V^{\w_i}_{j_i}(x_i,y_i,z_i)}{z-z_i} + \cdots \, , \label{flowed OPE 3}\\
J^-(x_i,z)\,V^{\w_i}_{j_i}(x_i,y_i,z_i) &\sim (z-z_i)^{\w_i-1}\big(y_i^2\partial_{y_i} + 2j_iy_i\big)V^{\w_i}_{j_i}(x_i,y_i,z_i) + \cdots \, , \label{flowed OPE minus}
\end{align}
\end{subequations}
where the ellipses denote regular terms in the first two lines and terms of order $(z-z_i)^{\w_i}$ in the last one. Note that $J^+_0$ still acts as $\partial_{x_i}$. The modes $J^+_mV^{\w_i}_{j_i}$ with $1\leq m\leq\w_i-1$ have no simple expression in terms of primaries or their derivatives, and we call them the unknown modes. These expressions remain valid for $\w = 0$ since in this case  $y$ simply shifts the boundary point, i.e.
\beq
V^0_j(x,y,z) = V_j(x+y,z) \, .
\label{unflowed y}
\eeq

In the unflowed sector, $x$ is the conjugate variable of $m$, the eigenvalue of $J_0^3$. Similarly, in flowed sectors $y$ is interpreted as the conjugate variable of $h$, the spacetime weight. The precise relation is given by the Mellin-type transform 
\beq
V^{\w}_{j,h}(x,z) = \int d^2y\,y^{\frac{k\w}{2}+j-h-1}\,\bar y^{\frac{k\w}{2}+j-\bar h-1}\,V^{\w}_j(x,y,z) \, .
\label{y basis}
\eeq
The $V^{\w}_{j,h}(x,z)$ are states of definite $h$, and also definite worldsheet weight 
\begin{equation}
    \Delta(j,h,w) = -\frac{j(j-1)}{k-2} - \w h + \frac k4\w^2 \, .
    \label{def flowed worldsheet weight}
\end{equation}
Going back to the $y$-basis, this translates into 
\beq
L_0 = -\frac{j(j-1)}{k-2} - \w (y\partial_y+j) - \frac k4\w^2  \, .
\label{L0 y basis}
\eeq
In the normalization of \cite{Dei:2021xgh,Dei:2021yom}, the two-point functions read 
\begin{equation}
    \begin{aligned}
\left\langle V^{\w_1}_{j_1}(0,y_1,0) \,  V^{\w_2}_{j_2}(\infty,y_2,\infty) \right\rangle =\delta_{\w_1,\w_2}\,  B(j_1) \delta(j_1-j_2) \left|1- y_1 y_2 \right|^{-4j_1}\\
+\delta_{\w_1,\w_2} \, \delta(j_1+j_2-1) |y_1|^{-2j_1}|y_2|^{-2j_2} \delta^{(2)} \left(1- y_1 y_2 \right)\ .
\label{two-point flowed}        
    \end{aligned}
\end{equation}
where, for $\w\geq1$,
\beq
V^{\w}_j(\infty,y,\infty) = \lim_{x,z\to\infty}\Big|x^{2j+k\w}\,z^{2\Delta(j)-2\w j-\frac k2\w^2}\Big|^2\,V^{\w}_j\big(x,(-1)^{\w+1}x^2z^{-2\w}y,z\big) \, .
\label{operator at infinity}
\eeq

The $y$-basis also makes the series identification explicit. One has $\hat\cD^{\pm,\w}_j \simeq \hat\cD^{\mp,\w\pm1}_{\frac k2-j}$  \cite{Maldacena:2000hw}, which leads to \cite{Bufalini:2022toj}
\beq
V^{\w}_j(x,0,z) = \cN(j)\,\lim_{y\to\infty}|y|^{2(k-2j)}\,V^{\w+1}_{\frac k2-j}(x,y,z) \, , \qquad \cN(j)^2 = \frac{B(j)}{B\of{\frac k2-j}} \, .
\label{series id}
\eeq
We fix the branch $\cN(j) = \nu^{\frac k2-2j}/\gamma\of{\frac{2j-1}{k-2}}$, as in \cite{Dei:2021yom}, so that $\cN(\frac k2) = \cN(0)^{-1}$. Two particular cases will be important. For $\w = 0$ and $j = \frac k2$ one gets 
\beq
V^1_0(x,y,z) = V^1_0(x,z) = \cN(0)\,V_{\frac k2}(x,z) \, ,
\label{series identification}
\eeq
i.e.~$V^1_0$, which does not depend on $y$, is the degenerate primary of spin $\frac k2$ up to a constant, while for $\w = 0$ and $j = 0$ one obtains a flowed version of the worldsheet identity operator, namely 
\beq
\Id = \cN(0)\,\lim_{y\to\infty}|y|^{2k}\,V^1_{\frac k2}(x,y,z) \, ,
\label{flowed identity}
\eeq
where the RHS is independent of $x$ and $z$. More generally, we refer to the $V^{\w}_0$ as spectrally flowed identities, which should not be confused with Eq.~\eqref{flowed identity}. As will be discussed later on,  flowed operators can be constructed from the unflowed ones using these spectrally flowed identities, see \cite{Iguri:2022eat}. 

\subsection{The local Ward identities}
\label{sec: local Ward}

Let us consider the $y$-basis $n$-point function
\beq
\vev{\prod_{i=1}^nV^{\w_i}_{j_i}(x_i,y_i,z_i)} \, , \qquad \Omega \equiv \sum_{i=1}^n\w_i \, , \qquad J \equiv \sum_{i=1}^nj_i \, ,
\label{npt def}
\eeq
which we abbreviate as $\vev{\cdots}$ in many equations below to avoid cluttering the notation. All the insertion points are finite unless stated otherwise. We now review the constraints imposed by the currents, i.e.~the so-called local Ward identities, first written in \cite{Eberhardt:2019ywk}. As in the unflowed case, the correlation function defined by an additional insertion of $J^+(z)$ is meromorphic, decays as $z^{-2}$, and by Eq.~\eqref{flowed OPE plus} has poles of order $\w_i+1$ at the $z_i$, with coefficients
\beq
F_i^{(m)} \equiv \vev{\big(J^+_mV^{\w_i}_{j_i}(x_i,y_i,z_i)\big)\prod_{\ell\neq i}V^{\w_\ell}_{j_\ell}(x_\ell,y_\ell,z_\ell)} \, , \qquad m = 0,\dots,\w_i \, .
\label{def Fim}
\eeq
Two of them are derivatives of the correlator,
\beq
F_i^{(0)} = \partial_{x_i}\vev{\cdots} \, , \qquad F_i^{(\w_i)} = \partial_{y_i}\vev{\cdots} \, ,
\label{known Fim}
\eeq
while the $\w_i-1$ functions with $1\leq m\leq\w_i-1$ contain the unknown modes. We have
\beq
\vev{J^+(z)\prod_{\ell=1}^nV^{\w_\ell}_{j_\ell}(x_\ell,y_\ell,z_\ell)} = \sum_{i=1}^n\sum_{m=0}^{\w_i}\frac{F_i^{(m)}}{(z-z_i)^{m+1}} \, .
\label{G plus poles}
\eeq
For the other currents we write $J^3(z)$ and $J^-(z)$ in terms of the currents translated to $x_i$, see Eq.~\eqref{J(x)}. By Eqs.~\eqref{flowed OPE 3} and \eqref{flowed OPE minus}, $J^-(x_i,z)$ is regular at $z_i$ for $\w_i\geq1$, and $J^3(x_i,z)$ has a simple pole, whose residue is given by the differential operator 
\beq
\mathfrak{h}_i \equiv y_i\,\partial_{y_i} + j_i + \frac{k\w_i}{2} \, ,
\label{def hi}
\eeq
acting on the correlator.  Combining the three components into $J(x;z)$ gives 
\begin{align}
G(x;z) &\equiv \vev{J(x;z)\prod_{\ell=1}^nV^{\w_\ell}_{j_\ell}(x_\ell,y_\ell,z_\ell)} \nn\\
&= \sum_{i=1}^n\off{(x-x_i)^2\sum_{m=0}^{\w_i}\frac{F_i^{(m)}}{(z-z_i)^{m+1}} - \frac{2\,(x-x_i)(y_i\,\partial_{y_i} + j_i + \frac{k\w_i}{2})\vev{\cdots}}{z-z_i}} \, .
\label{G def}
\end{align}
The terms with $m\geq1$ decay faster than the others, so that the coefficient of $1/z$ must vanish by itself. Together with Eq.~\eqref{known Fim}, this leads to the global Ward identities in the $y$-basis,  
\beq
\sum_{i=1}^n\Big[(x-x_i)^2\,\partial_{x_i} - 2\,(x-x_i)\Big(y_i\,\partial_{y_i} + j_i + \frac{k\w_i}{2}\Big)\Big]\vev{\prod_{\ell=1}^nV^{\w_\ell}_{j_\ell}(x_\ell,y_\ell,z_\ell)} = 0 \, ,
\label{global Ward flowed}
\eeq
which holds for any $x$. Here we have assumed $\w_i\geq1$. For an unflowed operator $J^-(x_i,z)$ also has a simple pole, and the corresponding bracket becomes $\cD_{x_i+y_i}(x)$. The remaining information in Eqs.~\eqref{flowed OPEs} is that $J^-(x_i,z) = J(x_i;z)$ must vanish at $z_i$ to order $\w_i-1$, with a known coefficient. In other words, one must have 
\begin{align} 
G(x_i;z)
= (z-z_i)^{\w_i-1}\big(y_i^2\partial_{y_i} + 2j_iy_i\big)\vev{\cdots} + \cO\big[(z-z_i)^{\w_i}\big] \, .
\label{local Ward z}
\end{align}
Evaluating Eq.~\eqref{G def} at $x = x_i$ (such that the term corresponding to the $i$-th operator drops out) and expanding the left-hand side around $z_i$ with
\beq
\frac{1}{(z-z_\ell)^{m+1}} = \sum_{p\geq0}(-1)^p\binom{m+p}{p}\frac{(z-z_i)^p}{z_{i\ell}^{\,m+p+1}} \, ,
\eeq
and comparing the coefficients of $(z-z_i)^p$ for $p = 0,\dots,\w_i-1$, we obtain the local Ward identities,
\beq
\;\begin{aligned}
& (-1)^p\sum_{\ell\neq i}\off{x_{i\ell}^2\sum_{m=0}^{\w_\ell}\binom{m+p}{p}\frac{F_\ell^{(m)}}{z_{i\ell}^{\,m+p+1}} - \frac{2\,x_{i\ell}(y_\ell\,\partial_{y_\ell} + j_\ell + \frac{k\w_\ell}{2})\vev{\cdots}}{z_{i\ell}^{\,p+1}}} \\
& \qquad = \delta_{p,\w_i-1}\,\big(y_i^2\partial_{y_i} + 2j_iy_i\big)\vev{\cdots}
\end{aligned}\; \, ,
\label{local Ward}
\eeq
for $i = 1,\dots,n$ and $p = 0,\dots,\w_i-1$. Here $i$ labels the operator at which the condition is imposed and $p$ the order of the Taylor coefficient at $z_i$.

There are thus $\Omega$ equations and $\Omega - n$ unknown modes, which enter linearly. For generic insertion points the latter can be eliminated, leaving $n$ linear first-order differential equations for the original correlator, besides Eq.~\eqref{global Ward flowed}. Correlators with unit charges $\Bw = (1,\dots,1)$ are special in the sense that there are no unknown modes, and Eq.~\eqref{local Ward} reads 
\beq
\sum_{\ell\neq i}\off{\frac{x_{i\ell}^2}{z_{i\ell}}\,\partial_{x_\ell} + \frac{x_{i\ell}^2}{z_{i\ell}^2}\,\partial_{y_\ell} - \frac{2\,x_{i\ell}}{z_{i\ell}}\Big(y_\ell\,\partial_{y_\ell} + j_\ell + \frac k2\Big)}\vev{\cdots} = \big(y_i^2\partial_{y_i} + 2j_iy_i\big)\vev{\cdots} \, .
\label{local Ward unit}
\eeq
For $n = 4$, and after fixing three points, one recovers the equations of \cite{Dei:2021yom}. In the edge cases of Section~\ref{sec: edge} the system for the unknowns is degenerate, and for $n=4$ and $d=2$ the correlator satisfies one additional equation \cite{Dei:2021yom}.

In practice, solving the system \eqref{local Ward} in full generality has proven highly
non-trivial, and for $n$-point functions solutions have only been found on the
locus where covering maps exist \cite{Eberhardt:2019ywk}. The main reason is as
follows. Given a function $\Gamma(z)$ satisfying 
\begin{equation}
\Gamma(z\sim z_i) \sim x_i + a_i (z-z_i)^{\w_i}  + \cdots \,, \qquad  i=1,\dots,n \,,
\label{Gamma conditions at zi}
\end{equation}
the current  
\begin{equation}
    J^-(\Gamma(z),z) = J^-(z)-2\Gamma(z) J^3(z)
    +\Gamma^2(z) J^+(z) \,
    \label{JGamma}
\end{equation}
vanishes at each $z_i$ to order $\w_i-1$, with a coefficient that does not involve the unknown modes, as in Eq.~\eqref{local Ward z}. Away from the $z_i$, however, its insertion has double poles at the poles of $\Gamma$. When $\Gamma$ is a covering map, i.e.~when its only critical points are the $z_i$, these can be controlled by comparing with $\partial_z\Gamma$, which has the same zeros and poles. However, for generic configurations a function $\Gamma(z)$ with no critical points other than the $z_i$ does not exist. We shall describe how the concept of this \textit{deflowed} current can be generalized in such cases.

\subsection{State of the art}
\label{sec: known}

The first solutions, found in \cite{Eberhardt:2019ywk}, are valid only on the locus defined by  
\begin{equation}
\label{j condition intro with m}
    \sum_i j_i = 1 + \frac{k-2}{2}\,(n-\m-2) \, ,
\end{equation}
with $\m=0$. When this so-called $j$-constraint holds, 
the SL(2,$\R$) correlators may be written  as sums of $\delta$-functions supported on configurations for which an appropriate covering map exists, i.e.~when there is a meromorphic function $\Gamma(z)$ from the worldsheet to the AdS$_3$ boundary satisfying $\Gamma(z_i) = x_i$ with ramifications of order $\w_i$ at each of the insertion points. The solution takes the form 
\begin{align}
\Bigl\langle \prod_{i=1}^n V_{j_ih_i}^{\w_i}(x_i,z_i) \Bigr\rangle =\sum_{\Gamma} \prod_{i=1}^n \big|a_i^{-h_i}\big|^2 \prod_{i=4}^n\delta^{(2)}(x_i-\Gamma(z_i)) \, |W_\Gamma(z_1,\cdots,z_n)|^2 \,,
\label{eq:localisation solution intro}
\end{align}
and solves the Ward identities for any function $W_\Gamma$. The KZ conditions then fix \cite{Iguri:2026lxp}
\begin{equation}
\label{Final WGamma m=0}
\boxed{
W_\Gamma(z_1,\dots, z_n) = \frac{J_{\off{z_i \to \Gamma_i}}}{z_{12} z_{23} z_{13}} \, C_\Gamma^{\frac{k}{2}} \prod_{a=1}^N c_a^{-\frac{k}{2}} \prod_{i=1}^n a_i^{\frac{k}{4}(\w_i-1)}  \prod_{i<\ell} z_{i\ell}^{-\frac{2j_ij_\ell}{k-2}+j_i+j_\ell-\frac{k}{2}+1} \, ,
}
\end{equation}
where $C_\Gamma$, $c_a$, $a_i$ and $\G_i=\G(z_i)$ are covering map data and 
$J_{\off{z_i \to \Gamma_i}}$ is the Jacobian of the change of variables $z_i \to \Gamma_i$. The extension to cases with $\m$ a non-negative integer can be derived similarly.  
These results were derived originally by means of free-field techniques in \cite{Hikida:2023jyc,Knighton:2023mhq,Knighton:2024qxd}, where string correlators satisfying the $j$-constraint were shown to match perturbative predictions derived from the holographic CFT of \cite{Eberhardt:2021vsx}. 

Let us be more precise. For generic values of $k$, string correlators are meromorphic functions in spin space. They have simple poles\footnote{These are not the only poles of SL(2,$\R$) correlators. Computing the residues for the full two-dimensional lattice of poles \cite{Eberhardt:2021vsx,Knighton:2024qxd,Iguri:2026lxp} remains an open problem.} at the locations defined by \eqref{j condition intro with m}, and Eqs.~\eqref{eq:localisation solution intro} and \eqref{Final WGamma m=0} should be understood as defining the corresponding residues. This is similar to what happens in Liouville theory \cite{Zamolodchikov:1995aa}. Much less is known about the exact correlation functions beyond the $n=3$ case, which was solved in \cite{Dei:2021xgh,Bufalini:2022toj}. Flowed three-point functions take a different form  depending on the parity of the total spectral flow charge $\Omega$. One gets 
\begin{align}
      &\left\langle V^{\w_1}_{j_1}(0, y_1, 0) \,  V^{\w_2}_{j_2}(1, y_2, 1) \, V^{\w_3}_{j_3}(\infty, y_3, \infty) \right\rangle  
    \label{3pt-final}
    \\[1ex]
      & \hspace{2cm} = \left\{
\begin{array}{cc}
     \N(j_3) C\of{ j_1,j_2,\frac{k}{2}-j_3} \Big| X_{123}^{\frac{k}{2}-J} \prod_{i=1}^3 X_i^{J-\frac{k}{2}-2j_i}\Big|^2 \,, & 
     \qquad {\rm for} \,\, \Omega \,\,  {\rm odd}\\[1ex]
     C(j_1,j_2,j_3) \Big| X_{\emptyset}^{J-k} \prod_{i<\ell}^3 X_{i\ell}^{J-2j_i-2j_\ell}\Big|^2 \,, & 
     \qquad {\rm for} \,\, \Omega \,\,  {\rm even}
\end{array}
      \right. \nn
\end{align}
where $J=j_1+j_2+j_3$. 
Here, for any subset $I \subset \{ 1,2,3 \}$, the $X_I$ are polynomials linear in all variables $y_i$ with $i \in I$, whose precise definition can be found in \cite{Dei:2021xgh,Bufalini:2022toj}. Note that the normalization constants are symmetric in both cases since
\cite{Dei:2021xgh}
\begin{equation}
    {\cal{N}}(j_1) C\left(\frac{k}{2}-j_1,j_2,j_3 \right) = 
    {\cal{N}}(j_2) C\left(j_1,\frac{k}{2}-j_2,j_3 \right) = 
    {\cal{N}}(j_3) C\left(j_1,j_2,\frac{k}{2}-j_3 \right) \,.
    \label{B123}
\end{equation}
It will be useful to think of these structure constants as unflowed three point functions evaluated at $(x_1,x_2,x_3)=(z_1,z_2,z_3)=(0,1,\infty)$. These results were shown to lead to superstring amplitudes in AdS$_3\times S^3\times T^4$ which match the chiral ring of the dual superconformal field theory in \cite{Iguri:2022pbp,Iguri:2023khc}. 

Analogous expressions were conjectured in \cite{Dei:2021yom} regarding four-point functions. The authors argued that the correlator 
\begin{equation}
    \left\langle V^{\w_1}_{j_1}(0, y_1, 0) \,  V^{\w_2}_{j_2}(1, y_2, 1) \, V^{\w_3}_{j_3}(\infty, y_3, \infty)
    \, V^{\w_4}_{j_4}(x_4, y_4, z_4)\right\rangle 
\end{equation}
could be written in terms of its unflowed counterpart as 
\begin{align}
\begin{aligned}
 &\Big|X_\emptyset^{J-k}X_{12}^{-j_1-j_2+j_3-j_4} X_{13}^{-j_1+j_2-j_3+j_4} X_{23}^{j_1-j_2-j_3+j_4}X_{34}^{-2j_4}\Big|^2 \\
&\hspace{2cm}\times\left\langle V_{j_1}(0,0) V_{j_2}(1,1) V_{j_3}(\infty,\infty) V_{j_4}\left(\frac{X_{23}X_{14}}{X_{12}X_{34}},z\right) \right \rangle \,,
\end{aligned}
\end{align}
in the even cases, and as 
\begin{align}
    \begin{aligned}
        &\Big|X_{123}^{\frac{k}{2}-J} X_{1}^{-j_1+j_2+j_3+j_4-\frac{k}{2}} X_{2}^{j_1-j_2+j_3+j_4-\frac{k}{2}} X_3^{j_1+j_2-j_3+j_4-\frac{k}{2}} X_{4}^{-2 j_4}\Big|^2 \\
&\hspace{2cm}\times\left\langle V_{j_1}^{0}(0,0) V_{j_2}^{0}(1,1) V_{\frac{k}{2}-j_3}^{0}(\infty,\infty) V_{j_4}^{0}\left(\frac{X_{2}X_{134}}{X_{123}X_{4}},z\right) \right \rangle\, ,
    \end{aligned}
\end{align}
in the odd cases, with $J = j_1+j_2+j_3+j_4$. Here the $X_I$ are still polynomials linear  in the corresponding $y_i$, although the coefficients now depend on $x_4$ and $z_4$. Additional evidence in favor of this conjecture was obtained in \cite{Dei:2022pkr} and \cite{Iguri:2024yhb,Barone:2025vww}. However, the  origin of the so-called generalized differences $X_I$, has remained somewhat obscure. For instance, although the $X_{ij}$ are \textit{not} proportional to $y_i-y_j$, and are such that $X_{ij}\ne X_{i\ell}+X_{\ell j}$, they satisfy properties such as 
\begin{equation}
   1-\frac{X_{23} X_{14}}{X_{12}X_{34}}=\frac{X_{13}X_{24}}{X_{12}X_{34}}\, ,
\end{equation}
which holds as a result of highly non-trivial identities between different covering map data. 
Another interesting property is that the factor $X_\emptyset$ is a polynomial in $x_4$ and $z_4$ which vanishes precisely where covering maps exist. It was used to study the analytic structure of the correlators \cite{Dei:2022pkr}, leading to the pole structure discussed above. One of the goals of \cite{Toro:letter} and of this paper is to clarify the geometric origin of these quantities.

\subsection{Example: revisiting the two-point function}
\label{sec: problem}

Let us start with the two-point function of $V^{\w}_j(x_1,y_1,z_1)$ and $V^{\w}_j(x_2,y_2,z_2)$, with $\w\geq1$. The global Ward identities and Eq.~\eqref{L0 y basis} fix
\beq
\vev{V^{\w}_j(x_1,y_1,z_1)\,V^{\w}_j(x_2,y_2,z_2)} = \Big|x_{12}^{-2j-k\w}\,z_{12}^{\frac k2\w^2+2\w j-2\Delta(j)}\Big|^2\,f(u,\bar u) \,  \, , 
\label{two-point ansatz}
\eeq
with $u = (-1)^{\w+1}\,z_{12}^{2\w}\,y_1y_2/x_{12}^2$. For $n=2$, the local Ward identities should determine $f$ up to a constant. They involve the unknown modes $J^+_mV^{\w}_{j}$, $1\leq m\leq\w-1$, which one can eliminate with the help of a covering map as in \cite{Bufalini:2022toj}. We take
\beq
\Gamma(z) = \frac{x_1\,(z-z_2)^{\w}+x_2\,(z-z_1)^{\w}}{(z-z_2)^{\w}+(z-z_1)^{\w}} 
\, , \qquad
\partial\Gamma(z) = \frac{\w\,x_{21}\,z_{12}\,(z-z_1)^{\w-1}(z-z_2)^{\w-1}}{\big[(z-z_2)^{\w}+(z-z_1)^{\w}\big]^2} \, .
\label{two-point covering}
\eeq
The function $\Gamma(z)$ has degree $\w$ and behaves as in Eq.~\eqref{Gamma conditions at zi} near $z_i$, with
\beq
a_1 = \frac{x_{21}}{z_{12}^{\w}} \, , \qquad a_2 = \frac{x_{12}}{z_{21}^{\w}} \, ,
\eeq
so that $u = y_1y_2/(a_1a_2)$. It also has $N = \w$ simple poles, at the zeros of the denominator, and it tends to a constant as $z\to\infty$. Consider the current $J^-(\Gamma(z),z)$ defined in \eqref{JGamma}, and let $G(z)$ denote its insertion in the correlator $F$ on the LHS of Eq.~\eqref{two-point ansatz}. Near $z_i$ we can write $J^-(\Gamma(z),z) = J^-(x_i,z)-2\big(\Gamma(z)-x_i\big)J^3(x_i,z)+\big(\Gamma(z)-x_i\big)^2J^+(z)$, such that Eqs.~\eqref{flowed OPEs} give 
\beq
\oint_{z_i}\frac{dz}{(z-z_i)^{\w}}\,G(z) = \Big[\big(y_i-a_i\big)^2\partial_{y_i}+2j\big(y_i-a_i\big)-k\w\,a_i\Big]F \, .
\label{two-point local}
\eeq
On the other hand, $G(z)$ is a rational function with zeros of order $\w-1$ at the $z_i$, double poles at the poles of $\Gamma$, and $\cO(z^{-2})$ behaviour at infinity. The same holds for $\partial_z\Gamma(z)$, therefore their ratio must be a constant, $G(z) = \alpha\,\partial_z\Gamma(z)$. To compute $\alpha$, note that near each pole $\lambda_a$ of $\Gamma$, $a = 1,\dots,N$, we have $\Gamma(z)\simeq c_a/(z-\lambda_a)$ and $\partial\Gamma(z)\simeq-c_a/(z-\lambda_a)^2$. No operator sits at $\lambda_a$, so the double pole of $G(z)$ comes only from $\Gamma^2J^+$, and $G = \alpha\,\partial\Gamma$ gives $\alpha = -c_a\vev{J^+(\lambda_a)\,V_1V_2}$. This is also the residue at $\lambda_a$ of the insertion $K(z)$ of $J^3(z)-\Gamma(z)J^+(z)$, whose residue at $z_i$ is $\big[(y_i-a_i)\partial_{y_i}+j+\frac k2\w\big]F$. Since $K(z) = \cO(z^{-2})$ at infinity, its residues add up to zero, and
\beq
\alpha = -\frac1N\sum_{i=1}^2\Big[\big(y_i-a_i\big)\partial_{y_i}+j+\frac k2\w\Big]F \, .
\eeq
Equating Eq.~\eqref{two-point local} with the coefficient of $(z-z_i)^{\w-1}$ of $\alpha \partial_z\G$, one finds that 
\beq
\Big[\big(y_i-a_i\big)^2\partial_{y_i}+2j\big(y_i-a_i\big)+a_i\sum_{l=1}^2\Big(\big(y_l-a_l\big)\partial_{y_l}+j\Big)\Big]F = 0 \, , \qquad i = 1,2 \, .
\label{two-point PDE}
\eeq
In terms of the ansatz in Eq.~\eqref{two-point ansatz}, both equations are equivalent to the condition $(u-1)\,\partial_uf+2j\,f = 0$. Together with its antiholomorphic counterpart, this
gives $f(u,\bar u) = A\,|1-u|^{-4j}$. This shows that 
\beq
\vev{V^{\w}_j(x_1,y_1,z_1)\,V^{\w}_j(x_2,y_2,z_2)} = A\Bigg|x_{12}^{-2j-k\w}\,z_{12}^{\frac k2\w^2+2\w j-2\Delta(j)}\off{1-(-1)^{\w+1}\,\frac{z_{12}^{2\w}\,y_1y_2}{x_{12}^2}}^{-2j} \Bigg|^2 \, ,
\label{two-point example}
\eeq
and sending the operators to $(0,0)$ and $(\infty,\infty)$ with Eq.~\eqref{operator at infinity} gives Eq.~\eqref{two-point flowed} upon identifying the normalization constant with the unflowed two-point function, i.e. $A = B(j)$ up to a sign.

There is a second way of obtaining and interpreting this result, which is the one we will generalize. Let us think of $y$ as an off-shell version of the local coefficient $a$ of a covering map. The intuition comes from the point-splitting construction of flowed operators \cite{Iguri:2022eat,Toro:letter},
\beq
V^{\w}_j(x,y,z) = \lim_{\epsilon\to0}|\epsilon|^{2j\w}\,V_j\big(x+y\,\epsilon^{\w},z+\epsilon\big)\,V^{\w}_0(x,z) \, ,
\eeq
which places an unflowed primary at the boundary point $x+y\,(z'-z)^{\w}$, for $z'$ close to $z$, while a covering map behaves as $x+a\,(z'-z)^{\w}$. For a given map $a$ is fixed, in contrast with $y$, which is a free variable. An important point is that for $n=2$ there is actually a one-parameter family of covering maps, namely 
\beq
\Gamma_s(z) = \frac{x_1+s\,x_2\,v(z)}{1+s\,v(z)} \, , \qquad v(z) = \of{\frac{z-z_1}{z-z_2}}^{\w} \, ,
\label{two-point family}
\eeq
of which Eq.~\eqref{two-point covering} is the member $s = 1$. Its local coefficients are
\beq
a_1(s) = \frac{s\,x_{21}}{z_{12}^{\w}} \, , \qquad a_2(s) = \frac{x_{12}}{s\,z_{21}^{\w}} \, ,
\eeq
with $a_1(s)a_2(s)$ independent of $s$. The derivation above goes through for all such maps, hence Eq.~\eqref{two-point PDE} holds with $a_i = a_i(s)$ for all $s$. We can thus let the $y_i$ choose the member. If $s=\xi_1$ is the member with $a_1(\xi_1) = y_1$, the first term of Eq.~\eqref{two-point PDE} with $i = 1$ vanishes, as does one of the $l = 1$ terms of the sum. We are thus left with 
\begin{equation}
    \off{\big(y_2-a_2(\xi_1)\big)\partial_{y_2}+2j}F = 0\,, 
\end{equation}
since $a_2(\xi_1) = a_1a_2/y_1$, this is solved by Eq.~\eqref{two-point example} without imposing any additional condition on $y_2$. The same holds with the roles of the two operators exchanged. More explicitly, let $V_i$ sit at the member $\xi_i$ with $a_i(\xi_i) = y_i$, namely 
\begin{equation}
    \xi_1 = \frac{z_{12}^{\w}y_1}{x_{21}} \, , \qquad \xi_2 = \frac{x_{12}}{z_{21}^{\w}y_2} \,.
\end{equation}
Then the factor $1-u$ is proportional to the difference $\xi_1-\xi_2$. Eq.~\eqref{two-point example} can then be written as 
\beq
\vev{V^{\w}_j(x_1,y_1,z_1)\,V^{\w}_j(x_2,y_2,z_2)} = \Bigg|\cP_{\boldsymbol{\omega}}^{-k}\prod_{i=1}^2\of{\frac{d\xi_i}{dy_i}}^{j}\Bigg|^2\vev{V_j(\xi_1,z_1)\,V_j(\xi_2,z_2)} \, , 
\eeq
with $\cP_{\boldsymbol{\omega}} = z_{12}^{-\frac 12\w^2}\,x_{12}^{\w}$. Hence, we can interpret the flowed two-point function as an unflowed one with operators located at boundary points $\xi_i$, which label the two members of the family of maps \eqref{two-point family} selected by the values of the corresponding $y_i$.

This example is special in one respect. The members of the family \eqref{two-point family} are covering maps, namely Möbius maps composed with $v(z)$, fully ramified at $z_1$ and $z_2$. This only happens for $n = 2$. By the Riemann-Hurwitz formula, two-point covering maps exist for all $x_1$ and $x_2$ and form a one-parameter family. Three-point covering maps exist only for odd $\Omega$, and they are isolated, which is why \cite{Dei:2021xgh,Bufalini:2022toj} could use a single map. For $n\geq4$ they exist only on a locus of codimension $n-3$ in the space of cross-ratios. Nevertheless, we shall see shortly that the above family admits a useful generalization to all $n$-point functions. Its members $\Gamma_s(z)$ are not full-fledged covering maps, but near each $z_i$ they do behave as $\Gamma_s(z)\simeq x_i+a_i(s)\,(z-z_i)^{\w_i}$, which is all we need. 

\section{The pencil}
\label{sec: pencil}

In this section we construct, for generic insertion points, a one-parameter family of maps from the worldsheet sphere to the boundary sphere, with the ramification of the operators at their insertion points. The construction only uses linear algebra. For now, we assume that $\Omega$ is even and satisfies $\Omega\geq2\w_{\max}$. Odd parity correlators as well as the edge cases are discussed later on. 

\subsection{The linear system of constraints}
\label{sec: linear system}

The dual CFT of string theory on AdS$_3$ at generic values of $k$ is believed to be closely related to a symmetric orbifold CFT. For $k>3$, a long string close to the boundary is described by a Liouville field \cite{Seiberg:1999xz}, and a deformed symmetric orbifold of this theory was proposed to describe the long strings \cite{Eberhardt:2021vsx}, see also \cite{Hikida:2023jyc,Knighton:2024pqh}. Indeed, covering maps such as those discussed around Eq.~\eqref{Gamma conditions at zi} are routinely used in the computation of symmetric orbifold correlators \cite{Lunin:2000yv,Lunin:2001pw}. In the tensionless limit, that is, at $k=3$, the deformation is turned off and the duality is exact
\cite{Eberhardt:2018ouy,Eberhardt:2019ywk,Eberhardt:2025sbi}. In this setting correlation functions vanish outside of the covering map locus, and the string worldsheet is identified as the covering space $\Sigma$ associated with a given boundary observable. 

Given a set of boundary twist field insertions $\sigma_{\w_i}(x_i)$, one looks for a surface $\Sigma$ and a holomorphic map $\Gamma$ from $\Sigma$ to the sphere such that, close to certain points $z_i$, Eq.~\eqref{Gamma conditions at zi} holds, and there are no other critical points. The seed theory is single-valued on $\Sigma$. A map of degree $D$ from a surface of genus $g$ to the sphere has $2D+2g-2$ critical points, counted with multiplicity, so that the Riemann--Hurwitz formula reads
\beq
2D + 2g - 2 = \sum_{i=1}^n(\w_i-1) = \Omega - n \, .
\label{Riemann Hurwitz covering}
\eeq
For a large number of copies the leading contributions come from genus-zero  \cite{Lunin:2000yv,Pakman:2009zz}, which we consider from now on. Assuming $\Omega\equiv n$ mod $2$, the degree of a genus-zero covering map $\Gamma$ is thus
\beq
d_\Gamma = \frac12(\Omega-n) + 1 \, .
\label{covering degree}
\eeq
A rational map of degree $d_\Gamma$ has $2d_\Gamma+1$ parameters. The ramification conditions remove $2d_\Gamma-2$ of them, and the remaining three are the Möbius transformations of $\Sigma$. For fixed $x_i$ there are thus finitely many covering maps, counted by Hurwitz numbers \cite{Pakman:2009ab,cavalieri_miles_2016}. The $n-3$ cross-ratios of the $z_i$ are then interpreted as functions of those of the $x_i$. 

For generic values of $k>3$, covering maps still play an important role, but the correlation functions localize  on them only when the spins satisfy certain relations such as the $j$-constraint in Eq.~\eqref{j condition intro with m}. However, as discussed above, exact correlators are generically non-zero even when an appropriate covering map cannot be constructed. We thus need to look for more general rational functions from the worldsheet to the AdS$_3$ boundary that satisfy the conditions \eqref{Gamma conditions at zi} and  exist for generic $\Bx$ and $\Bz$, i.e.~outside of the covering map locus defined by a given set of boundary and worldsheet insertion points (plus the corresponding spectral flow charges). These functions should reduce to covering maps when the latter exist. As we shall now see, the price to pay is the appearance of additional critical points.


Let us start by reformulating the problem in terms of linear algebra. Conditions of the form Eq.~\eqref{Gamma conditions at zi} are not linear in the positions of the critical points. Nevertheless, from the point of view of the SL(2,$\R$) model it makes sense to think of $\Bx$ and $\Bz$ as fixed data. Upon writing $\Gamma(z) = p(z)/q(z)$, the system of constraints defined by \eqref{Gamma conditions at zi} is linear in the coefficients of the polynomials $p(z)$ and $q(z)$. More precisely, $p$ and $q$ must have degree at most $D$, and one must impose 
\beq
[p-x_iq]_m(z_i) = 0 \, , \qquad m = 0,\dots,\w_i-1 \, , \qquad i = 1,\dots,n \, ,
\label{linear system}
\eeq
where $[f]_m(z_0)$ is the $m$-th Taylor coefficient of $f$ at $z_0$. This is thus a linear system with $2D+2$ unknowns and exactly $\Omega$ conditions. 
Since $(p,q)$ and $(\lambda p,\lambda q)$ define the same map, the solutions should be counted up to an overall factor. There are $2D+1$ parameters, as in the counting below Eq.~\eqref{covering degree}, and a space of solutions of dimension $\ell$ gives an $(\ell-1)$-parameter family of maps\footnote{At $D = d_\Gamma$ there are $2d_\Gamma+2-\Omega = 4-n$ more unknowns than conditions, i.e.~$3-n$ free parameters for the maps. This agrees with the previous count, where the three Möbius parameters of $\Sigma$ are now used to fix the $n$ points $z_i$.}. 
We should stress that Eq.~\eqref{linear system} only requires $\Gamma - x_i$ to vanish \textit{at least} up to order $\w_i$, and does not prevent additional critical points. If $p$ and $q$ have no common factor and $\Gamma$ has degree $D$, the ramifications at the $z_i$ account for $\Omega-n$ of its $2D-2$ critical points, hence there are, in general, 
\beq
2D - 2 - (\Omega - n) = 2(D - d_\Gamma)
\label{extra critical points}
\eeq
additional ones.

At $D = d_\Gamma$ there are thus $4-n$ more unknowns than conditions. For $n = 2$ and $\w_1 = \w_2 = \w$, the solution space  for the pairs $(p,q)$ 
has dimension $\ell=2$, resulting in the set of covering maps parametrized by $s$ discussed in the previous section, see Eq.~\eqref{two-point family}. One can simply take $e_1=(p_1,q_1)=\big(x_2(z-z_1)^{\w},(z-z_1)^{\w}\big)$ and $e_2=(p_2,q_2)=\big(x_1(z-z_2)^{\w},(z-z_2)^{\w}\big)$ as a basis, and a general solution has $p=s p_1 + p_2$ and $q=s q_1+q_2$, i.e.
\beq
\Gamma_s(z) = \frac{s p_1 + p_2}{s q_1+q_2} = \frac{x_1(z-z_2)^{\w} +s \, x_2(z-z_1)^{\w}}{(z-z_2)^{\w} + s\,(z-z_1)^{\w}} \, .
\label{two point covering}
\eeq
For $n = 3$ and $\Omega$ odd there is a unique covering map \cite{Lunin:2001pw} since there are no free parameters left. For $n = 4$ there is no solution for generic insertion points. The system is square and has non-trivial solutions only where its determinant vanishes. For $n\geq4$ the covering maps exist on a locus of codimension $n-3$.

There are, however, many non-trivial solutions if one allows for a higher degree $D$. The goal is to extend the two-point computation presented above to all $n$-point functions. It is thus convenient to choose the degree of our maps in terms of $\Omega$ alone, independently of $n$. We will do so in a way that leads to a one-parameter family of solutions in all cases. 

In this section we focus on even values of $\Omega$, such that taking 
\beq
D = N \equiv \frac12\,\Omega - 1 \, ,
\label{def N}
\eeq
makes our linear system \eqref{linear system} square.
We denote its determinant by $\tau_{\Bw}(\Bx,\Bz)$, with the rows ordered by insertion point and then by order, and the columns of $p$ before those of $q$. This is a polynomial in the $x_i$ and $z_i$, which is non-trivial if and only if 
\beq
\Omega\geq2\w_{\max} \, ,
\label{scope}
\eeq
see Appendix \ref{app: tau}. Below the bound, either the correlator vanishes or we are in the edge cases of Section~\ref{sec: edge}. In Appendix~\ref{app: tau zeros} we show that $\tau_{\Bw}$ never vanishes for $n = 3$, in agreement with the absence of three-point covering maps with even $\Omega$, and that for $n = 4$ the solution of degree $N$ on $\tau_{\Bw}=0$ is a covering map, so that $\tau_{\Bw} = 0$ is the curve on which covering maps exist \cite{Lunin:2000yv,Pakman:2009zz,Eberhardt:2019ywk}. 
For example, for $\Bw = (1,1,1,1)$ one obtains  
\beq
\tau_{(1,1,1,1)} = x_{13}\,x_{24}\,z_{12}\,z_{34} - x_{12}\,x_{34}\,z_{13}\,z_{24} \, ,
\label{tau 1111}
\eeq
which vanishes when the cross-ratio of the $x_i$ equals that of the $z_i$. Setting $\Bx = (0,1,\infty,x_4)$ and $\Bz = (0,1,\infty,z_4)$, this becomes $\tau_{(1,1,1,1)} = z_4 - x_4$.
The $\tau_{\Bw}(\Bx,\Bz)=0$ locus, where the system admits a non-trivial solution of degree $N$, will be discussed later on for more general values of $n$. 

It will be useful to introduce a rescaled version of this determinant, namely 
\beq
\cP_{\Bw}(\Bx,\Bz) = \prod_{i<\ell}z_{i\ell}^{-\frac12\w_i\w_\ell}\;\tau_{\Bw}(\Bx,\Bz) \, .
\label{def cP}
\eeq
Both $\tau_{\Bw}(\Bx,\Bz)$ and $\cP_{\Bw}(\Bx,\Bz)$ transform covariantly under Möbius transformations of the boundary and of the worldsheet. On the one hand, under a Möbius transformation of the boundary, $x_i\to x_i' = (ax_i+b)/(cx_i+d)$ and $\Gamma\to(a\Gamma+b)/(c\Gamma+d)$, with $ad-bc=1$. The unknowns then undergo the linear change $(p,q)\to(p',q') = (ap+bq,\,cp+dq)$, and $p'-x_i'q' = (p-x_iq)/(cx_i+d)$. Each of the $\w_i$ rows at $z_i$ is thus rescaled by $(cx_i+d)^{-1}$, giving 
\beq
\tau_{\Bw}(\Bx',\Bz) = \prod_{i=1}^n(cx_i+d)^{-\w_i}\;\tau_{\Bw}(\Bx,\Bz) \, .
\label{tau covariance x}
\eeq
The prefactor in Eq.~\eqref{def cP} does not depend on $\Bx$, hence $\cP_{\Bw}$ transforms in the same way. On the other hand, a worldsheet Möbius transformation $z_i\to z_i' = (az_i+b)/(cz_i+d)$, with $ad-bc=1$, acts on the unknowns as $p(z)\to(cz+d)^Np(z')$, and on the rows of \eqref{linear system} at each $z_i$ by a triangular matrix with diagonal entries $(cz_i+d)^{N-2m}$, $m = 0,\dots,\w_i-1$. Hence
\beq
\tau_{\Bw}(\Bx,\Bz') = \prod_{i=1}^n(cz_i+d)^{-\w_i(N+1-\w_i)}\;\tau_{\Bw}(\Bx,\Bz) \, .
\eeq
Together with $z_{i\ell}' = z_{i\ell}/\big[(cz_i+d)(cz_\ell+d)\big]$ in the prefactor of Eq.~\eqref{def cP}, this gives
\beq
\cP_{\Bw}(\Bx,\Bz') = \prod_{i=1}^n(cz_i+d)^{\frac12\w_i^2}\;\cP_{\Bw}(\Bx,\Bz) \, ,
\label{tau covariance z}
\eeq
up to a phase, which will be irrelevant. In other words, $\cP_{\Bw}$ behaves as a product of primary fields, with weight $-\frac12\w_i$ at each $x_i$ and $\frac14\w_i^2$ at each $z_i$. 

We shall see that $|\cP_{\Bw}|^{-2k}$ will appear as a multiplicative factor in flowed correlation functions, accounting for the shifts $\frac{k\w_i}{2}$ and $-\frac k4\w_i^2$ appearing in Eqs.~\eqref{flowed OPE 3} and \eqref{L0 y basis}, respectively. Moreover, up to a constant, $\cP_{\Bw}$ is precisely the function $X_\emptyset$ of \cite{Dei:2021xgh,Dei:2021yom}.
Note that if the $n$-th operator sits at $x_n = z_n = \infty$, its condition $1/\Gamma = a_n\,z^{-\w_n} + \cO(z^{-\w_n-1})$ is implemented by taking $\deg q\leq D-\w_n$, while Eq.~\eqref{linear system} only involves the finite points, see Appendix~\ref{app: infinity} for more details.

\subsection{One degree higher}
\label{sec: one degree higher}

\begin{figure}[t]
\centering
\pgfmathdeclarefunction{pencilbase}{1}{\pgfmathparse{1.6+0.55*sin(deg(1.05*#1+0.3))+0.12*#1}}
\pgfmathdeclarefunction{pencildev}{1}{\pgfmathparse{(#1-1.3)/sqrt(1+(#1-1.3)^2)*(#1-2.8)^2/(1+(#1-2.8)^2)*(#1-4.3)/sqrt(1+(#1-4.3)^2)*(#1-5.5)^2/(1+(#1-5.5)^2)}}
\pgfplotsset{pencilaxis/.style={width=7.6cm,height=5.2cm,xmin=0.3,xmax=6.3,ymin=0.7,ymax=3.3,axis lines=left,
  xlabel={$z$},xtick=\empty,ytick=\empty,label style={font=\small},samples=160,domain=0.45:6.15,
  axis line style={pencilink,-{Stealth[length=4pt]}},clip mode=individual,
  every axis x label/.style={at={(current axis.right of origin)},anchor=north east},
  every axis y label/.style={at={(current axis.above origin)},anchor=north east}}}
\begin{tikzpicture}
\begin{axis}[pencilaxis,ylabel={$\Gamma_s(z)$},title={\small (a)}]
\addplot[pencilblue!35,thick] {pencilbase(x)-2.6*pencildev(x)};
\addplot[pencilblue!55,thick] {pencilbase(x)-1.3*pencildev(x)};
\addplot[pencilblue!75,thick] {pencilbase(x)};
\addplot[pencilblue,thick] {pencilbase(x)+1.3*pencildev(x)};
\addplot[pencilblue!65!black,thick] {pencilbase(x)+2.6*pencildev(x)};
\foreach \zz/\lab in {1.3/1,2.8/2,4.3/3,5.5/4}{
  \pgfmathsetmacro{\xx}{pencilbase(\zz)}
  \edef\tmp{\noexpand\draw[pencilink!60,densely dotted] (axis cs:\zz,0.98) -- (axis cs:\zz,\xx);
    \noexpand\addplot[only marks,mark=*,mark size=2.2pt,pencilorange] coordinates {(\zz,\xx)};
    \noexpand\node[pencilorange,font=\noexpand\scriptsize,anchor=north,inner sep=1pt] at (axis cs:\zz,0.98) {$(x_\lab,z_\lab)$};}
  \tmp}
\end{axis}
\end{tikzpicture}\hfill
\begin{tikzpicture}
\begin{axis}[pencilaxis,title={\small (b)}]
\addplot[pencilink,dashed] {pencilbase(x)};
\addplot[pencilblue!35,thick] {pencilbase(x)-0.6*pencildev(x)};
\addplot[pencilblue!55,thick] {pencilbase(x)-0.3*pencildev(x)};
\addplot[pencilblue!75,thick] {pencilbase(x)+0.3*pencildev(x)};
\addplot[pencilblue,thick] {pencilbase(x)+0.6*pencildev(x)};
\addplot[pencilblue!65!black,thick] {pencilbase(x)+0.9*pencildev(x)};
\foreach \zz in {1.3,2.8,4.3,5.5}{
  \pgfmathsetmacro{\xx}{pencilbase(\zz)}
  \edef\tmp{\noexpand\addplot[only marks,mark=*,mark size=2.2pt,pencilorange] coordinates {(\zz,\xx)};}
  \tmp}
\end{axis}
\end{tikzpicture}
\caption{Schematic picture of a pencil, restricted to real $z$ and real members. (a) All the members go through the points $(x_i,z_i)$, where they agree to order $\w_i$ (here $\w_2 = \w_4 = 2$), and they do not meet anywhere else. (b) Close to the locus where covering maps exist, all the members approach the covering map, represented by the dashed curve.}
\label{fig: pencil members}
\end{figure}
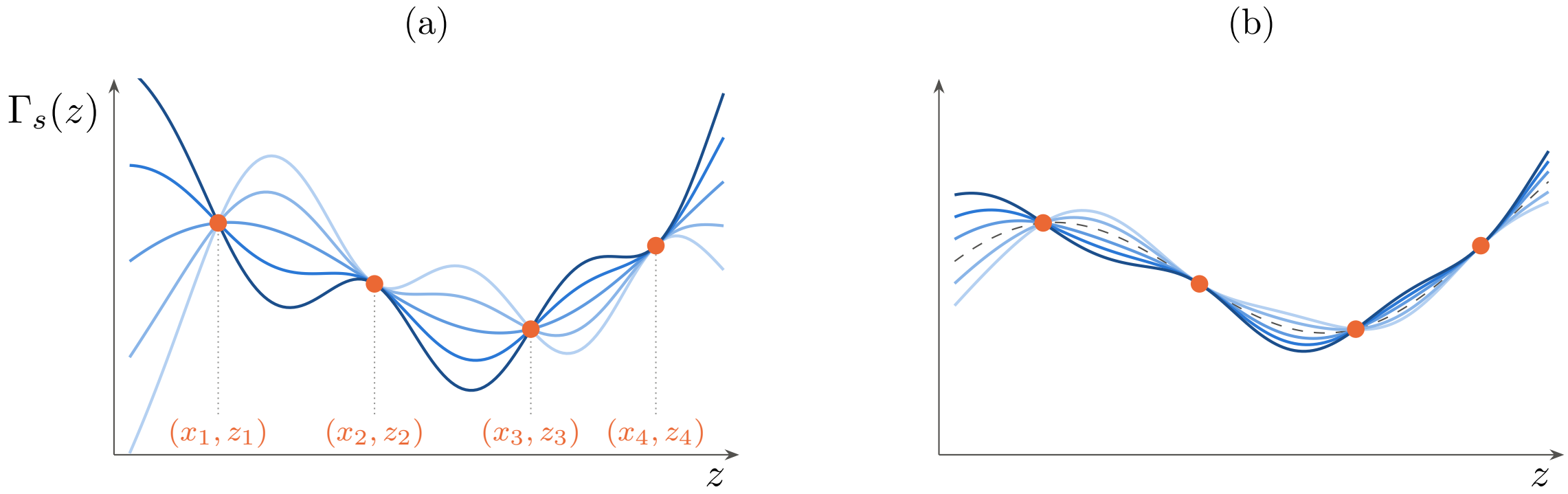

For generic insertion points $\tau_{\Bw}\neq0$, and there is no solution of degree $N$. At degree $D = N+1$ there are two more unknowns, and the matrix of the system has maximal rank, since removing the two new columns gives the square matrix of degree $N$. The solutions thus span a plane, with basis $e_1 = (p_1,q_1)$ and $e_2 = (p_2,q_2)$, which gives a one-parameter family of maps of degree $N+1$,
\beq
\Gamma_s(z) = \frac{p_s(z)}{q_s(z)} \, , \qquad p_s = s\,p_1 + p_2 \, , \qquad q_s = s\,q_1 + q_2 \, .
\label{pencil}
\eeq
The graphs of these maps, i.e.~the curves $p_s(z) - x\,q_s(z) = 0$ in the product of the worldsheet and boundary spheres, depend linearly on $s$. In algebraic geometry, such a one-dimensional linear family of curves is called a \textit{pencil}. All members of our pencil go through its base points, i.e.~the points $(x_i,z_i)$, as sketched in Figure~\ref{fig: pencil members}. A change of basis acts on $s$ by a Möbius transformation, and all the statements below are covariant under such transformations. 

For $n>2$, the members $\Gamma_s(z)$ are \textit{not} covering maps. Eq.~\eqref{extra critical points} with $D = N+1$ shows that each member has $2(N+1-d_\Gamma) = n-2$ critical points besides the insertion points. Close to $z_i$,
\beq
\Gamma_s(z) = x_i + a_i(s)\,(z-z_i)^{\w_i} + \dots \, ,
\label{local coefficient pencil intro}
\eeq
where the local coefficient $a_i(s)$ depends on $s$. This is in contrast with the remaining $n-2$ critical points, which move along the pencil as $s$ varies.

\begin{example}
For $\Bw = (1,1,1,1)$, with $\Bx = (0,1,\infty,x_4)$ and $\Bz = (0,1,\infty,z_4)$, the members have degree two. We write $p = a\,z + b\,z^2$ and $q = c + d\,z$, impose the conditions $p(1) = q(1)$ and $p(z_4) = x_4\,q(z_4)$, and take the solutions with $q = 1$ and $q = z$ as a basis, giving $q_s(z) = z+s$ and
\beq
\begin{gathered}
\Gamma_s(z) = \frac{z\,(A + B\,z)}{z_4(z_4-1)\,(z+s)} \, , \qquad
\partial_z\Gamma_s(z) = \frac{B\,z^2 + 2B\,s\,z + A\,s}{z_4(z_4-1)\,(z+s)^2} \, , \\
A = (z_4^2-x_4)\,s + z_4(z_4-x_4) \, , \qquad B = (x_4-z_4)\,s + z_4(x_4-1) \, .
\end{gathered}
\label{pencil 1111}
\eeq
The $n-2=2$ additional critical points are the zeros of $B\,z^2 + 2Bs\,z + As$, namely $z_\pm(s) = -s \pm \sqrt{s^2 - As/B}$. Since $Bs - A = (x_4 - z_4)\,(s+1)\,(s+z_4)$, on the covering-map locus $x_4 = z_4$ we have $A = Bs$, and all the members collapse to $\Gamma(z) = z$.
\end{example}

The members of the pencil also appear in the holographic proposal of \cite{Eberhardt:2021vsx}. There, the contribution of order $\m$ in conformal perturbation theory involves covering maps with ramification $\w_i$ at the $z_i$ and $\m$ additional simple branch points, associated with insertions of the deforming operator. By the Riemann-Hurwitz formula their degree is $\frac12(\Omega-n+\m)+1$, which requires $\m\equiv\Omega-n$ mod $2$. Moreover, a simple parameter count shows that a generic configuration $\Bz$ can only be reached if $\m\geq n-3$. For even $\Omega$ the value $\m=n-3$ has the wrong parity, so the lowest order is $\m = n-2$, where the degree is $N+1$. The corresponding covering maps are precisely the generic members of our pencil. We should stress that this is a statement about the covering maps only. The pencil formula derived below holds for generic spins and involves no integral over the positions of the deforming operators.

\subsection{The area form and the collapse}
\label{sec: area form}

Two members differ by
\beq
\Gamma_s(z) - \Gamma_t(z) = \frac{p_s(z)\,q_t(z) - p_t(z)\,q_s(z)}{q_s(z)\,q_t(z)} =  \frac{(s-t)}{q_s(z)\,q_t(z)} [p_1(z)\,q_2(z) - p_2(z)\,q_1(z)]\, ,
\eeq
and the numerator is the determinant of the vectors $(p_s(z),q_s(z))$ and $(p_t(z),q_t(z))$, i.e.~the area of the parallelogram they span. It is invariant under the SL(2,$\mathbb{C}$) action on $(p,q)$, which, as discussed above, is the Möbius action on the boundary. The polynomial $p_1q_2 - p_2q_1$ has degree at most $2N+2 = \Omega$, and near each $z_i$ it equals $(p_1-x_iq_1)\,q_2 - (p_2-x_iq_2)\,q_1$. Since both brackets vanish at least to order $\w_i$ we have 
\beq
p_1(z)\,q_2(z) - p_2(z)\,q_1(z) = C\prod_{i=1}^n(z-z_i)^{\w_i} \equiv R(z) \, .
\label{area form}
\eeq
for some non-zero constant $C$. We call Eq.~\eqref{area form} the area form, with
\beq
\Gamma_s(z) - \Gamma_t(z) = \frac{(s-t)\,R(z)}{q_s(z)\,q_t(z)} \, , \qquad
\partial_s \Gamma_s(z) = \frac{R(z)}{q_s(z)^2} \, .
\label{difference members}
\eeq
It follows that two distinct members meet only at the insertion points, where they agree to order $\w_i$. 

\begin{example}
For the pencil \eqref{pencil 1111}, with $\Bw=(1,1,1,1)$, $q_1 = 1$ and $q_2 = z$, and 
\beq
R(z) = C\,z\,(z-1)\,(z-z_4) \, , \qquad C = \frac{x_4-z_4}{z_4(z_4-1)} \, .
\eeq
The constant $C$ is thus proportional to $\tau_{(1,1,1,1)} = z_4-x_4$, which is non-zero by assumption.
\end{example}

Let us discuss what happens if our configuration is such that $\tau_{\Bw} = 0$. Let $(p,q)$ be the corresponding solution of degree $N$. Multiplying both polynomials by $z-c$ clearly gives solutions of degree $N+1$ that define the same map for any constant $c$. Every other solution $(p',q')$ of degree $N+1$ also does since $p'q - pq'$ has at least $\Omega$ zeros by the argument above, while its degree is at most $2N+1<\Omega$. We conclude that the whole pencil collapses to a single map of degree at most $N$. For $n = 4$ it is precisely the covering map, which all the members approach close to the covering-map locus, as in Figure~\ref{fig: pencil members}, while for $n\geq5$ it is generically a map with $n-4$ additional critical points,  which can only exist on a hypersurface in $\Bz$. Away from this hypersurface, the pencil is the closest one can get to a covering map by raising the degree by one unit. Table~\ref{tab: covering vs pencil} summarizes the comparison.
\begin{table}[t]
\centering
\small
\begin{tabular}{>{\raggedright}p{2.6cm}>{\raggedright}p{5.4cm}>{\raggedright\arraybackslash}p{5.6cm}}
\toprule
& covering map & pencil \\
\midrule
degree & $\frac12(\Omega - n) + 1$ & $N+1 = \frac12\Omega$ \\
exists & only for $\Omega\equiv n$ mod $2$, on a locus of codimension $n-3$ & for $\tau_{\Bw}\neq0$; collapses to a single map for $\tau_{\Bw} = 0$ \\
how many & finitely many at each point of the locus & a one-parameter family $\Gamma_s$ \\
ramification & only at the $z_i$, with indices $\w_i$ & at the $z_i$, plus $n-2$ simple critical points that move with $s$ \\
\bottomrule
\end{tabular}
\caption{Covering maps and the pencil, for even $\Omega$.}
\label{tab: covering vs pencil}
\end{table}

\subsection{Local coefficients along the pencil}
\label{sec: local coefficients}
\label{sec: selecting a member}

We will repeatedly use the following observation. A linear condition $\cB$  on the pairs $(p,q)$ may be written as $\cB(e_s) = s\,\cB(e_1) + \cB(e_2)=0$, which is linear in the parameter $s$. Hence it either holds on the whole pencil or selects exactly one member,
\beq
s = -\frac{\cB(e_2)}{\cB(e_1)} \, ,
\label{selected member}
\eeq
with $s = \infty$ when $\cB(e_1) = 0$. For instance, exactly one member satisfies $[p-x_0 q](z_0)=0$, i.e.~it maps $z_0$ to a given $x_0$, unless all of them do, which happens when $z_0$ is one of the original insertion points, in which case $R(z_0) = 0$.

The important case involves the local coefficients near the location of the different vertex operators $V_{j_i}^{\w_i}(x_i,y_i,z_i)$. 
Away from the covering-map locus every member of the pencil has a coefficient of $(z-z_i)^{\w_i}$ at $z_i$, and we now show that each value of $y_i$ is reached by exactly one member, so that $y_i$ selects one member of the pencil for each operator. We write 
\beq
\Gamma_s(z) = x_i + (z-z_i)^{\w_i}A_i(s;z) \, , \qquad a_i(s) = A_i(s;z_i) = \frac{[p_s-x_iq_s]_{\w_i}(z_i)}{q_s(z_i)} \, .
\label{def A}
\eeq
This implies that the $a_i(s)$ are Möbius transformations of $s$. Indeed, expanding Eq.~\eqref{area form} around $z_i$, where $p_a - x_iq_a$ ($a=1,2$) vanishes to order $\w_i$, gives for the relevant determinant
\beq
[p_1-x_iq_1]_{\w_i}(z_i)\,q_2(z_i) - [p_2-x_iq_2]_{\w_i}(z_i)\,q_1(z_i) = C\,\pi_i \neq 0 \, , \qquad \pi_i \equiv \prod_{\ell\neq i}z_{i\ell}^{\,\w_\ell} \, .
\label{pq identity}
\eeq
More generally, the same expansion for any two members gives
\beq
a_i(s) - a_i(s') = \frac{C\,\pi_i\,(s-s')}{q_s(z_i)\,q_{s'}(z_i)} \, .
\label{difference local coefficient}
\eeq
Hence $a_i$ is one-to-one from the pencil to the $y_i$-sphere. Note that, in particular, $q_1(z_i)$ and $q_2(z_i)$ cannot both vanish, so that exactly one member has $q_s(z_i) = 0$. There $a_i$ has a simple pole, hence this member is the one mapped to $y_i = \infty$. For all other members, the derivative of Eq.~\eqref{def A} with respect to $s$ gives
\beq
a_i'(s) = \frac{C\,\pi_i}{q_s(z_i)^2} \neq 0 \, .
\label{derivative local coefficient}
\eeq
By Eqs.~\eqref{difference local coefficient} and \eqref{derivative local coefficient}, we also have 
\beq
\big(a_i(s_1) - a_i(s_2)\big)^2 = a_i'(s_1)\,a_i'(s_2)\,(s_1-s_2)^2 \, ,
\label{Mobius identity}
\eeq
which holds for any Möbius transformation.
We thus have $a_i=0$ for exactly one member, while all members with $a_i(s)$ finite and different from zero have ramifications of order $\w_i$ at $z_i$.
Every possible value of $y_i$ thus selects exactly one member $\Gamma_{s=\xi_i}$, where $\xi_i$ is defined by 
\beq
a_i(\xi_i) = y_i \, , \qquad \Gamma_{\xi_i}(z) = x_i + y_i\,(z-z_i)^{\w_i} + \cO\big[(z-z_i)^{\w_i+1}\big] \, .
\label{def xi}
\eeq
If $\w_i=0$, the selected member satisfies $\Gamma_{\xi_i}(z_i) = x_i + y_i$, in agreement with Eq.~\eqref{unflowed y}. 

As will become clear in Section~\ref{sec: ward}, the $\xi_i$ are useful coordinates. The Jacobian for the transformation $y_i \to \xi_i$ is
\beq
\frac{d\xi_i}{dy_i} = \frac{1}{a_i'(\xi_i)} = \frac{q_{\xi_i}(z_i)^2}{C\,\pi_i} \, .
\label{jacobian}
\eeq
Equivalently, $\xi_i$ is the member selected by the linear condition
\beq
\cB_i(p,q) = [p-x_iq]_{\w_i}(z_i) - y_i\,q(z_i) \, .
\label{border row}
\eeq
We call $\cB_i$ the border row of $z_i$, since it can be added as a row to the matrix of our linear system. By Eq.~\eqref{difference local coefficient} at $s'=\xi_i$,
\beq
\cB_i(e_s) = \eta_i\,(s-\xi_i) \, ,  \qquad \eta_i^2 = C\,\pi_i\of{\frac{d\xi_i}{dy_i}}^{-1} \, .
\label{border row on pencil}
\eeq
If the $n$-th operator sits at infinity, $a_n(s)$ is defined by $1/\Gamma_s = a_n(s)\,z^{-\w_n} + \dots$, and Eq.~\eqref{pq identity} holds with $\pi_n = -1$, provided $q_s(z_n)$ is replaced by the coefficient of $z^{N+1}$ in $p_s$.

Note that two values of $y_i$ are singled out, namely $y_i=0$ and $y_i=\infty$. We call the corresponding members $\xi_i(0)$ and $\xi_i(\infty)$. Roughly speaking, in these limits the corresponding vertex operator appears to have one unit of spectral flow more and one unit less, respectively. At $\xi_i(\infty)$ we have $q_s(z_i) = 0$, and for $\w_i\geq1$ also $p_s(z_i) = 0$. After dividing by $z-z_i$, the conditions away from $z_i$ still hold and those at $z_i$ lose one order, so that
\beq
(p_s,q_s)\big|_{s = \xi_i(\infty)} = (z-z_i)\,\varepsilon \, ,
\label{q zero member}
\eeq
with $\varepsilon$ the solution of degree $N$ of the system with charges $\Bw-e_i$. It is unique up to normalization, since a second one would give a second member with $q_s(z_i)=0$. On the other hand, the member $\xi_i(0)$ has ramification at least $\w_i+1$ at $z_i$, and exactly $\w_i+1$ for generic insertion points, since one more unit is one more condition. 

These special members are where the series identification shows up. By Eq.~\eqref{series id}, $V^{\w_i}_{j_i}$ at $y_i = 0$ is proportional to an operator of charge $\w_i+1$ at $y\to\infty$, while at $y_i\to\infty$ it is proportional to an operator of charge $\w_i-1$ at $y = 0$. Correspondingly, the maps at $\xi_i(0)$ and $\xi_i(\infty)$ are the unique maps with charges $\Bw+e_i$ and $\Bw-e_i$, i.e.~the solutions $\varepsilon$ of the odd systems with these charges. As in the derivation of three-point functions in \cite{Bufalini:2022toj}, this will be important when discussing odd $\Omega$ in Section~\ref{sec: odd} and the normalization in Section~\ref{sec: odd normalization}.

\begin{example}
For the pencil \eqref{pencil 1111}, with $\Bw=(1,1,1,1)$, $\Bx = (0,1,\infty,x_4)$ and $\Bz = (0,1,\infty,z_4)$, we have $\pi_1 = z_4$, $\pi_2 = 1-z_4$, $\pi_3 = -1$ and $\pi_4 = z_4(z_4-1)$, and the local coefficients are
\begin{align}
a_1(s) &= \frac{(z_4^2-x_4)\,s + z_4(z_4-x_4)}{z_4(z_4-1)\,s} \, , & a_2(s) &= \frac{(x_4-2z_4+z_4^2)\,s + z_4(x_4-1)}{z_4(z_4-1)\,(s+1)} \, , \nn \\
a_3(s) &= \frac{z_4(z_4-1)}{(x_4-z_4)\,s + z_4(x_4-1)} \, , & a_4(s) &= \frac{(2x_4z_4-x_4-z_4^2)\,s + z_4^2(x_4-1)}{z_4(z_4-1)\,(s+z_4)} \, .
\label{local coefficients 1111}
\end{align}
For instance, with $q_s(0) = s$ and $C = (x_4-z_4)/\big(z_4(z_4-1)\big)$, Eq.~\eqref{derivative local coefficient} gives $a_1'(s) = (x_4-z_4)/\big((z_4-1)\,s^2\big)$, as follows directly from $a_1$. Inverting the conditions $a_i(\xi_i) = y_i$ gives
\begin{align}
\xi_1 &= -\frac{z_4(x_4-z_4)}{x_4-z_4^2-z_4(1-z_4)\,y_1} \, , & \xi_2 &= -\frac{z_4\off{x_4-1+(1-z_4)\,y_2}}{x_4-2z_4+z_4^2+z_4(1-z_4)\,y_2} \, , \nn \\
\xi_3 &= -\frac{z_4\off{1-z_4+(x_4-1)\,y_3}}{(x_4-z_4)\,y_3} \, , & \xi_4 &= -\frac{z_4^2\off{x_4-1+(1-z_4)\,y_4}}{2x_4z_4-x_4-z_4^2+z_4(1-z_4)\,y_4} \, .
\label{xi 1111}
\end{align}
The members at $y_i = \infty$ are the poles of the $a_i$, namely $\xi_1(\infty) = 0$, $\xi_2(\infty) = -1$, $\xi_4(\infty) = -z_4$ and, for the operator at infinity, $\xi_3(\infty) = z_4(1-x_4)/(x_4-z_4)$, where the coefficient of $z^2$ in $p_s$ vanishes. Their maps are
\begin{equation}
\begin{aligned}
\Gamma_{\xi_1(\infty)}(z) &= \frac{z_4-x_4+(x_4-1)\,z}{z_4-1} \, , & \Gamma_{\xi_2(\infty)}(z) &= \frac{x_4}{z_4}\,z \, ,  \\
\Gamma_{\xi_3(\infty)}(z) &= \frac{x_4(z_4-1)\,z}{(z_4-x_4)\,z + z_4(x_4-1)} \, , & \Gamma_{\xi_4(\infty)}(z) &= z \, .
\end{aligned}
\label{q zero members 1111}
\end{equation}
Each of them is the Möbius map sending the three $z_\ell$ with $\ell\neq i$ to the corresponding $x_\ell$, i.e.~the covering map with charges $\Bw-e_i$, as stated in Eq.~\eqref{q zero member}. The members at $y_i = 0$ are the zeros of the $a_i$. For $x_4 = 3$ and $z_4 = 2$, for instance, $a_1(s) = (s-2)/(2s)$, so that $\xi_1(0) = 2$, whose map $\Gamma_2(z) = 3z^2/(z+2)$ has ramification exactly two at $z=0$. It is the solution of the odd system with charges $\Bw + e_1 = (2,1,1,1)$, with one additional critical point at $z=-4$.
\end{example}

For special values of the insertion points the members we have singled out can degenerate. None of the formulas below is affected, since they only involve $a_i(s)$ and the linear forms $q_s(z_i)$.
\subsection{Motion of the pencil and determinant identities}
\label{sec: motion}

The most relevant ingredients of the pencil for the SL(2,$\R$) correlators are the coordinates $\xi_\ell$ and the (rescaled) determinants $\cP_{\Bw}$. We now describe their dependence on the worldsheet and boundary insertion points. Here and in what follows, derivatives with respect to $z_i$ and $x_i$ are taken at fixed $y_\ell$. A short version of this discussion was already presented in \cite{Toro:letter}, so most of the technical details are relegated to Appendix~\ref{app: motion}.

Moving an insertion point changes every member of the pencil. As we now show,  this change can be traded, at each $z$, for a motion along the pencil itself. 
The logic is as follows. 
Each pair $(x,z)$ located away from the insertion points selects a particular member of the pencil since the condition $\Gamma_s(z) = x$, i.e.~$p_s(z) - x\,q_s(z) = 0$, is linear. By Eq.~\eqref{selected member} it selects the member 
\beq
s(x,z) = -\frac{p_2(z) - x\,q_2(z)}{p_1(z) - x\,q_1(z)} \, .
\label{s of zx}
\eeq
When the point moves, differentiating $\Gamma_{s(x,z)}(z) = x$ gives $\partial_s\Gamma_s\,\delta s + \partial_z\Gamma_s\,\delta z = \delta x$, with $s = s(x,z)$. Solving for $\delta s$ gives 
\beq
\delta s = \chi(s;z)\,\delta x - K(s;z)\,\delta z \, ,
\label{ds}
\eeq
with
\beq
\chi(s;z) = \frac{1}{\partial_s\Gamma_s(z)} = \frac{q_s(z)^2}{R(z)} \, , \qquad
K(s;z) = \frac{\partial_z\Gamma_s(z)}{\partial_s\Gamma_s(z)} = \frac{q_s(z)\der_z p_s(z) - p_s(z)\der_z q_s(z)}{R(z)} \, .
\label{chi K def}
\eeq
Here $\chi$ and $K$ are quadratic polynomials in $s$, which we may write as
\beq
\chi(s;z) = \chi^- - 2s\,\chi^3 + s^2\chi^+ \, , \qquad K(s;z) = K^- - 2s\,K^3 + s^2K^+ \, ,
\label{chi K components}
\eeq
in analogy with the components of the currents. 

The points $\xi_\ell$, however, are defined by the members close to the base points, where $s(x,z)$ is not defined. Eq.~\eqref{def A} shows that the member through $(x,z)$ is fixed by
\beq
A_i\big(s(x,z);z\big) = \frac{x-x_i}{(z-z_i)^{\w_i}} \, .
\label{direction}
\eeq
Now, let $(x,z)$ approach $(x_i,z_i)$ along the curve $x = x_i + y_i\,(z-z_i)^{\w_i}$. The right-hand side is then fixed to $y_i$, while $A_i(s;z)\to a_i(s)$, so that $s(x,z)$ tends to the member with $a_i(s) = y_i$, which by Eq.~\eqref{def xi} is $\xi_i$. This gives a simple picture of $y_i$: it labels the ways of approaching the base point $(x_i,z_i)$, and $a_i(s)$ puts them in one-to-one correspondence with the members of the pencil.

Moreover, we have 
\beq
\chi(s;z) = \frac{1}{(z-z_i)^{\w_i}\,\partial_sA_i(s;z)} \, , \qquad
K(s;z) = \frac{\w_i\,A_i(s;z)}{(z-z_i)\,\partial_sA_i(s;z)} + \frac{\partial_zA_i(s;z)}{\partial_sA_i(s;z)} \, .
\label{chi K near zi}
\eeq
Since $\partial_sA_i(s;z_i) = a_i'(s)\neq0$ by Eq.~\eqref{derivative local coefficient}, we find that  $\chi$ has a pole of order $\w_i$ at $z_i$, with leading coefficient $1/a_i'(s)$, while $K$ only has a simple pole, with residue $\w_i\,a_i(s)/a_i'(s)$. 
Together with their behaviour at large $z$, this fixes $\chi$ and $K$ in terms of data at the insertion points. In Eq.~\eqref{chi K def}, $R$ has degree $2N+2$, while the numerator of $K$ has degree at most $2N$, since the leading terms of $p_s'q_s$ and $p_sq_s'$ cancel. Hence $K$ decays as $z^{-2}$, and, having only simple poles, it is the sum of its polar parts,
\beq
K(s;z) = \sum_{i=1}^n K^{\rm sing}_i(s;z) \, , \qquad K^{\rm sing}_i(s;z) = \frac{\w_i\,a_i(s)}{a_i'(s)\,(z-z_i)} \, , \qquad \sum_{i=1}^n\frac{\w_i\,a_i(s)}{a_i'(s)} = 0 \, ,
\label{K explicit}
\eeq
where the last equation states the absence of a $1/z$ term. For $\chi$, instead, numerator and denominator have the same degree $2N+2$, so that $\chi$ is bounded at infinity. It is thus the sum of its principal parts and of its value there,
\beq
\chi(s;z) = \sum_{i=1}^n\chi^{\rm sing}_i(s;z) + \chi(s;\infty) \, , \qquad \chi^{\rm sing}_i(s;z) = \Res_{z'=z_i}\frac{\chi(s;z')}{z-z'} \, .
\label{chi explicit}
\eeq

We now consider  moving $v = x_i$ or $v = z_i$, keeping the other insertion points fixed. We work in a basis of the pencil that depends smoothly on the insertion points, so that the label $s$ refers to a definite member both before and after the move. Fix a point $z$ away from all the $z_\ell$. Under $v \to v + \delta v$, each member is replaced, at fixed $s$, by $\Gamma'_s = \Gamma_s + \partial_v\Gamma_s\,\delta v$. Since $z \neq z_\ell$, the point $\big(\Gamma'_s(z),z\big)$ is not one of the base points $(x_\ell,z_\ell)$ of the original pencil, so it lies on a unique member $\Gamma_{s'}$ of the latter. In terms of the function $s(x,z)$ of Eq.~\eqref{s of zx}, which refers to the original pencil, we have 
\beq
s' = s\big(z, \Gamma'_s(z)\big) = s\big(z, \Gamma_s(z) + \partial_v\Gamma_s(z)\,\delta v\big) \, .
\eeq
This compares the members through two points at the same $z$, so that $\delta z=0$, separated by $\delta x = \partial_v\Gamma_s(z)\,\delta v$, hence Eq.~\eqref{ds}  gives, to first order in $\delta v$,
\beq
s' = s + \chi(s;z)\,\partial_v\Gamma_s(z)\,\delta v \, , \qquad \text{i.e.} \qquad \Gamma'_s(z) = \Gamma_{s + \chi\,\partial_v\Gamma_s\,\delta v}(z) \, .
\eeq
Hence, at each such $z$, moving the insertion point amounts to the relabelling $s \to s'$ of the original pencil, with velocity
\beq
K_v(s;z) = \frac{\partial_v\Gamma_s(z)}{\partial_s\Gamma_s(z)} = \frac{q_s(z)\,\partial_vp_s(z) - p_s(z)\,\partial_vq_s(z)}{R(z)} \, .
\label{pencil velocity}
\eeq
At $z = z_\ell$, all members pass through the base point and the argument above does not apply; these are the only places where $K_v$ can have poles.

Like $\chi$, the function $K_v$ is quadratic in $s$ with poles at the zeros of $R$, and is therefore fixed by its principal parts at the $z_\ell$, up to a quadratic polynomial in $s$ constant in $z$.
The principal parts follow from Eq.~\eqref{def A}, as in Eq.~\eqref{chi K near zi}. At $z_\ell\neq z_i$, $v$ only enters through $A_\ell$, so that $K_v = \partial_vA_\ell/\partial_sA_\ell$ is regular, with value $\partial_va_\ell/a_\ell'$ at $z_\ell$, while, at $z_i$, $v$ also enters explicitly, giving 
\beq
\partial_{x_i}\Gamma_s = 1 + (z-z_i)^{\w_i}\,\partial_{x_i}A_i \, , \qquad
\partial_{z_i}\Gamma_s = -\partial_z\Gamma_s + (z-z_i)^{\w_i}\big(\partial_{z_i}A_i + \partial_zA_i\big) \, .
\eeq
We see that, close to $z_i$, moving $x_i$ shifts the value of all the members at fixed $z$, while moving $z_i$ translates them in $z$. Dividing by $\partial_s\Gamma_s$, we find that $K_{x_i}-\chi$ and $K_{z_i}+K$ are regular at $z_i$, with values $\partial_{x_i}a_i/a_i'$ and $\partial_{z_i}a_i/a_i'$ there, respectively. It follows that  $K_{x_i} - \chi^{\rm sing}_i$ and $K_{z_i} + K^{\rm sing}_i$ have no poles and are bounded, implying that they must be independent of $z$. We can thus write,
\beq
K_{x_i}(s;z) = \chi^{\rm sing}_i(s;z) - \varphi_i(s) \, , \qquad K_{z_i}(s;z) = -K^{\rm sing}_i(s;z) + \psi_i(s) \, .
\label{velocity sing}
\eeq
Here $\varphi_i$ and $\psi_i$ depend quadratically on $s$; their precise form will not be needed.

It remains to translate the motion of the pencil into that of the $\xi_\ell$. Differentiating $a_\ell(\xi_\ell) = y_\ell$ at fixed $y_\ell$ gives $\partial_v\xi_\ell = -\partial_va_\ell(\xi_\ell)/a_\ell'(\xi_\ell)$. By the previous paragraph, this is minus the value at $z_\ell$ of $K_v(\xi_\ell;z)$, after removing $\chi$ or $-K$ for $\ell = i$. In other words, the label $\xi_\ell$ must change so as to compensate the relabelling of the pencil at $z_\ell$, keeping the local coefficient equal to $y_\ell$. 

Now, for $\ell\neq i$, $\chi^{\rm sing}_i(s;z_\ell) = -\Res_{z=z_i}\chi(s;z)/(z-z_\ell)$, while for $\ell = i$ the regular part $\chi-\chi^{\rm sing}_i$ takes the value $\Res_{z=z_i}\chi(s;z)/(z-z_i)$ at $z_i$, and similarly for $K$. With Eq.~\eqref{velocity sing}, both cases  combine into
\begin{subequations}
\label{motion}
\begin{align}
\partial_{x_i}\xi_\ell &= \Res_{z=z_i}\frac{\chi(\xi_\ell;z)}{z-z_\ell} + \varphi_i(\xi_\ell) \, , \label{motion x}\\
\partial_{z_i}\xi_\ell &= -\Res_{z=z_i}\frac{K(\xi_\ell;z)}{z-z_\ell} - \psi_i(\xi_\ell) \, , \label{motion z}
\end{align}
\end{subequations}
for all $i,\ell = 1,\dots,n$. This result will be crucial when studying the Ward identities and KZ equations for flowed correlators in terms of our new coordinates $\xi_\ell$.

A similar discussion can be carried out for the determinants. By Jacobi's formula, $\partial_v\log\tau_{\Bw}$ only involves the rows of the system \eqref{linear system} at $z_i$, so that, as for the motion of the pencil, the derivatives of $\cP_{\Bw}$ are determined by the behaviour of the pencil close to the moving point. The difference is that $\tau_{\Bw}$ knows nothing about how the pencil is parametrized, so the result must be expressed through functions of $z$ alone that do not depend on the choice of basis. Moving $x_i$ only involves the denominators $q_s$ of the members, and the natural candidate is their Wronskian, normalized like $\chi$ and $K$,
\beq
W(z) = \frac{q_1q_2' - q_1'q_2}{R} \, .
\label{W def}
\eeq
Moving $z_i$, on the other hand, acts as a derivative in $z$, which, along the pencil, is described by $K$. Since $K$ depends on $s$, we use the invariant combination of its components \eqref{chi K components},
\beq
\det K = K^+K^- - (K^3)^2 \, .
\label{det K def}
\eeq

In Appendix~\ref{app: motion} we show that $W$ and $\det K$ are independent of the choice of basis. There we also recall how the following identities, derived in \cite{Toro:letter}, follow from Jacobi's formula:
\begin{subequations}
\label{tau identities}
\begin{align}
\Res_{z=z_i}W(z) &= \partial_{x_i}\log\cP_{\Bw} \, , \label{tau x}\\
\Res_{z=z_i}\det K(z) &= -\partial_{z_i}\log\cP_{\Bw} \, , \label{tau z}
\end{align}
\end{subequations}
for $i = 1,\dots,n$, and extend them, together with Eq.~\eqref{motion}, to the pencils of the odd and edge cases. 

These identities can be understood as follows. On the left-hand side, $W$ decays as $z^{-2}$, since its numerator has degree at most $2N$. Its residues therefore add up to zero, which by Eq.~\eqref{tau x} is the statement that $\cP_{\Bw}$ is invariant under a common translation of the $x_i$. For $\det K$, the singular behaviour at $z_i$ follows from Eq.~\eqref{K explicit}, $K \simeq \w_i\,a_i(s)/\big(a_i'(s)\,(z-z_i)\big)$. Since $\det K$ does not depend on how the members are labelled, we may compute it with the label $\sigma = a_i(s)$, which is related to $s$ by a M\"obius transformation. In this label the velocity is $a_i'\,K \simeq \w_i\,\sigma/(z-z_i)$, i.e.\ $K^\pm \simeq 0$ and $K^3 \simeq -\w_i/\big(2(z-z_i)\big)$, so that $\det K \simeq -\w_i^2/\big(4(z-z_i)^2\big)$. Hence $\det K$ has a double pole at each $z_i$ with universal coefficient $-\frac14\w_i^2$, and Eq.~\eqref{tau z} supplies the corresponding residue. Moreover, $\det K$ decays as $z^{-4}$, since $K$ decays as $z^{-2}$. A meromorphic function with these properties takes the form 
\beq
\det K(z) = \sum_{i=1}^n\left[-\frac{\w_i^2}{4\,(z-z_i)^2} - \frac{\partial_{z_i}\log\cP_{\Bw}}{z-z_i}\right] \, ,
\label{det K poles}
\eeq
which looks exactly like the conformal Ward identity for primaries of weights $h_i = -\frac14\w_i^2$, with $\cP_{\Bw}^{-1}$ playing the role of the correlator. The decay as $z^{-4}$ amounts to the three global Ward identities, i.e.\ to the covariance \eqref{tau covariance z} of $\cP_{\Bw}$. 

\begin{example}
Consider the pencil \eqref{pencil 1111}, where $\Bw = (1,1,1,1)$, $\Bx = (0,1,\infty,x_4)$, $\Bz = (0,1,\infty,z_4)$, and $C = (x_4-z_4)/\big(z_4(z_4-1)\big)$. Setting $x = y_1z$ in Eq.~\eqref{s of zx} and sending $z\to0$ gives back $\xi_1$ of Eq.~\eqref{xi 1111}, as in Eq.~\eqref{direction}. Since $q_1 = 1$ and $q_2 = z$, Eqs.~\eqref{chi K def} and \eqref{W def} give
\beq
\chi(s;z) = \frac{(s+z)^2}{C\,z\,(z-1)\,(z-z_4)} \, , \qquad W(z) = \frac{1}{C\,z\,(z-1)\,(z-z_4)} \, .
\label{chi W 1111}
\eeq
The function $K$ is less compact, but its residues at $0$, $1$ and $z_4$ are the ratios $a_i/a_i'$ of the local coefficients \eqref{local coefficients 1111}, as in Eq.~\eqref{K explicit}. Since the third operator sits at infinity, $K$ decays as $z^{-1}$ rather than $z^{-2}$, and its residue at infinity is $a_3/a_3'$, so that the sum rule of Eq.~\eqref{K explicit} still holds once this operator is included.

Let us now move $x_4$. In this basis $q_s$ does not depend on $x_4$, and Eq.~\eqref{pencil velocity} gives
\beq
K_{x_4}(s;z) = \frac{(s+z)\,(s+z_4)}{(x_4-z_4)\,(z-z_4)} = \frac{(s+z_4)^2}{(x_4-z_4)\,(z-z_4)} + \frac{s+z_4}{x_4-z_4} \, .
\eeq
It is regular at $z = 0$ and $z = 1$, where it takes the values $\partial_{x_4}a_\ell/a_\ell'$ for $\ell = 1,2$, and its only pole is at $z_4$. In the language of Eq.~\eqref{velocity sing}, the first term is $\chi^{\rm sing}_4$ and the second one is $-\varphi_4$. For $\ell = 1$, Eq.~\eqref{motion x} then predicts
\beq
\partial_{x_4}\xi_1 = \frac{(\xi_1+z_4)^2}{z_4\,(x_4-z_4)} - \frac{\xi_1+z_4}{x_4-z_4} \, ,
\eeq
in agreement with the derivative of Eq.~\eqref{xi 1111} at fixed $y_1$. For the operator at infinity the residue in Eq.~\eqref{motion x} vanishes, and $\partial_{x_4}\xi_3 = \varphi_4(\xi_3) = -(\xi_3+z_4)/(x_4-z_4)$, which also agrees with Eq.~\eqref{xi 1111}. Keeping the first two points free, $\cP_{(1,1,1,1)}\propto(z_{12}z_{14}z_{24})^{-1/2}\,(x_{12}z_{24}-x_{24}z_{12})$, which in our frame gives $\log\cP_{(1,1,1,1)} = -\frac12\log z_4 - \frac12\log(z_4-1) + \log(z_4-x_4)$ up to a constant. The residues of $W$ at $0$, $1$ and $z_4$ are $(z_4-1)/(x_4-z_4)$, $-z_4/(x_4-z_4)$ and $1/(x_4-z_4)$. They add up to zero, and they are the derivatives of $\log\cP_{(1,1,1,1)}$ with respect to $x_1$, $x_2$ and $x_4$, as stated by Eq.~\eqref{tau x}. Similarly, Eq.~\eqref{det K def} gives
\beq
\det K(z) = \sum_{i=1,2,4}\left[-\frac{1}{4\,(z-z_i)^2} - \frac{\partial_{z_i}\log\cP_{(1,1,1,1)}}{z-z_i}\right] \, ,
\eeq
with the universal double poles $-\frac14\w_i^2 = -\frac14$, and residues given by Eq.~\eqref{tau z}. At $z_4$, for instance,
\beq
\Res_{z=z_4}\det K = \frac{1}{2z_4} + \frac{1}{2(z_4-1)} + \frac{1}{x_4-z_4} \, ,
\eeq
where the first two terms come from the monomial in Eq.~\eqref{def cP} and the last one from $\tau_{(1,1,1,1)}$. This is Eq.~\eqref{det K poles}, with the sum running over the finite points. Because of the operator at infinity, $\det K$ does not decay as $z^{-4}$ but as $\det K\simeq-1/(4z^2)$. This is the behaviour of the Ward identity with a primary of weight $-\frac14\w_3^2 = -\frac14$ at infinity.

Moving $z_4$ works in the same way. In this basis, the conditions at $z = 0$ and $z = 1$ do not depend on $(x_4,z_4)$, and $q_s$ is fixed, so that $\partial_{x_4}p_s$ and $\partial_{z_4}p_s$ are both proportional to $z\,(z-1)$. Their ratio can be read off at $z = z_4$, where $\partial_{x_4}\Gamma_s = 1$ and $\partial_{z_4}\Gamma_s = -\Gamma_s'(z_4) = -a_4(s)$, as in Eq.~\eqref{velocity sing} with $\w_4 = 1$. Hence
\beq
K_{z_4}(s;z) = -a_4(s)\,K_{x_4}(s;z) = -\frac{(s+z_4)^2\,a_4(s)}{(x_4-z_4)\,(z-z_4)} - \frac{(s+z_4)\,a_4(s)}{x_4-z_4} \, .
\eeq
The first term is $-K^{\rm sing}_4$, and the second one is $\psi_4$, i.e.\ $\psi_4(s) = -(s+z_4)\,a_4(s)/(x_4-z_4)$. For $\ell = 1$ and $\ell = 3$, Eq.~\eqref{motion z} then gives
\beq
\partial_{z_4}\xi_1 = -a_4(\xi_1)\,\partial_{x_4}\xi_1 \, , \qquad \partial_{z_4}\xi_3 = \frac{(\xi_3+z_4)\,a_4(\xi_3)}{x_4-z_4} \, .
\eeq
For $\ell = 4$, the residue in Eq.~\eqref{motion z} picks up the value at $z_4$ of $K - K^{\rm sing}_4$, i.e.\ of the polar parts at the other finite points, and with $a_4(\xi_4) = y_4$,
\beq
\partial_{z_4}\xi_4 = -\frac{a_1(\xi_4)}{z_4\,a_1'(\xi_4)} - \frac{a_2(\xi_4)}{(z_4-1)\,a_2'(\xi_4)} + \frac{(\xi_4+z_4)\,y_4}{x_4-z_4} \, .
\eeq
All three agree with the derivatives of Eq.~\eqref{xi 1111} at fixed $y_\ell$.

\end{example}

\section{The deflowed current}
\label{sec: deflowed}

We now construct a current with respect to which all flowed vertex operators in a given even-parity correlator behave as unflowed primaries. We call this the deflowed current, and denote it as $\Jt$. For a single operator, this is just the spectrally flowed current of \cite{Maldacena:2000hw}, see  Eq.~\eqref{spectral flow modes}. This can be done simultaneously for all operators by using the pencil introduced in the previous section.

\subsection{The deflowed current of a single operator}
\label{sec: one operator}

At the level of fields, the automorphism \eqref{spectral flow modes} written around $(x_i,z_i)$ reads
\beq
\Jt^+_i(z) = (z-z_i)^{\w_i}\,J^+(z) \, , \qquad \Jt^3_i(z) = J^3(x_i,z) - \frac{k\w_i}{2\,(z-z_i)} \, , \qquad \Jt^-_i(z) = \frac{J^-(x_i,z)}{(z-z_i)^{\w_i}} \, .
\label{single deflowed components}
\eeq
The modes $\Jt^a_m$ with $m>0$ annihilate $V_{j_i}^{\w_i}(x_i,y_i,z_i)$, and the zero modes act as
\beq
\Jt^+_0 = \partial_{y_i} \, , \qquad \Jt^3_0 = y_i\,\partial_{y_i} + j_i \, , \qquad \Jt^-_0 = y_i^2\partial_{y_i} + 2j_iy_i \, .
\label{deflowed zero modes}
\eeq
With respect to $\Jt_i$, the flowed operator behaves as an \textit{unflowed} primary of spin $j_i$ located at $y_i$ (this is the effective boundary location). At the level of the OPEs \eqref{flowed OPEs}, the zero of order $\w_i-1$ of $J^-(x_i,z)$ and the pole of order $\w_i+1$ of $J^+$ become simple poles, the shift of $J^3_0$ is absorbed, and the unknown modes, as well as $J^+_0V^{\w_i}_{j_i} = \partial_{x_i}V^{\w_i}_{j_i}$, enter only in the regular part of the OPE with $\Jt^+_i(z)$. In terms of $\Jt_i(y;z) = \Jt^-_i - 2y\,\Jt^3_i + y^2\,\Jt^+_i$ we get
\beq
\Jt_i(y;z)\,V^{\w_i}_{j_i}(x_i,y_i,z_i) \sim \frac{\cD_{y_i}(y)V_{j_i}^{\w_i}(x_i,y_i,z_i)}{z-z_i} \, , \qquad \cD_{y_i}(y) = (y-y_i)^2\,\partial_{y_i} - 2j_i\,(y-y_i) \, ,
\label{single deflowed OPE}
\eeq
which should be compared with Eq.~\eqref{unflowed OPE}.
Eq.~\eqref{single deflowed components} has an interesting geometric interpretation. Consider the family of maps
\beq
\Gamma_y(z) = x_i + y\,(z-z_i)^{\w_i} \, ,
\label{single map}
\eeq
parametrized by a single complex parameter $y$, so that
\beq
\partial_y\Gamma_y(z) = (z-z_i)^{\w_i} \, , \qquad \partial_z\Gamma_y(z) = \w_i\,y\,(z-z_i)^{\w_i-1} \, .
\label{single map 2}
\eeq
These are the simplest maps with $\Gamma_y(z_i) = x_i$ and ramification $\w_i$ at $z_i$, with local coefficient $y$. Expanding $J(x;z)$ around $x = x_i$ with Eq.~\eqref{J(x)}, setting $x-x_i = y(z-z_i)^{\w_i}$ and dividing by $\partial_y\Gamma_y$, we find
\beq
\Jt_i(y;z) = \frac{J\big(\Gamma_y(z);z\big) + k\,\partial_z\Gamma_y(z)}{\partial_y\Gamma_y(z)} \, .
\label{single deflowed}
\eeq
Read backwards, $x = \Gamma_y(z)$ is a change of boundary coordinates from $x$ to $y$, which depends on the worldsheet point. When $z$ goes around $z_i$, $x$ winds $\w_i$ times around $x_i$, while $y$ does not wind at all. 
As expected from the fact that spectral flow is an automorphism, the deflowed current satisfies
\beq
\Jt_i(y;z)\,\Jt_i(y';z') \sim \frac{k\,(y-y')^2}{(z-z')^2} + \frac{2\,(y-y')\,\Jt_i(y,y';z')}{z-z'} \, ,
\label{deflowed OPE JJ}
\eeq
which is Eq.~\eqref{J(x) OPE} with $x$ replaced by $y$. The same OPE holds if $\Gamma_y$ in
Eq.~\eqref{single deflowed} is replaced by any family of maps that is Möbius in $y$.

\subsection{The deflowed current of the pencil}
\label{sec: pencil current}

We now look for a single family of coordinate changes that does what $\Gamma_y$ does in  Eq.~\eqref{single deflowed} simultaneously at all the insertion points of a given even-parity flowed correlator. We take $\Gamma_s(z)$ to be Möbius in the new coordinate $s$ for each $z$, so that the resulting deflowed current will be quadratic in $s$. We also need $\Gamma_s(z)$ to satisfy the conditions \eqref{linear system}, so that near each $z_i$ it behaves as in Eq.~\eqref{single map} up  to higher order terms. The minimal such family is the pencil constructed in Section~\ref{sec: one degree higher}. We thus define the deflowed current and its different components as 
\beq
\Jt(s;z) = \frac{J\big(\Gamma_s(z);z\big) + k\,\partial_z\Gamma_s(z)}{\partial_s\Gamma_s(z)} = \Jt^-(z) - 2s\,\Jt^3(z) + s^2\Jt^+(z) \, ,
\label{deflowed current}
\eeq
such that the $\Jt(s;z)\Jt(s';z')$ OPE is analogous to Eq.~\eqref{deflowed OPE JJ} with $y$ replaced by $s$ (and $y'$ replaced by $s'$). Since $\partial_s\Gamma_s = R/q_s^2$,
\beq
\Jt(s;z) = \frac{q_s^2\,J^- - 2\,p_sq_s\,J^3 + p_s^2\,J^+ + k\,(q_s \der_z p_s - p_s\der_z q_s)}{R} \, ,
\label{deflowed current explicit}
\eeq
which is only singular at the insertion points. 
It is important to stress that, even though $\Gamma_s(z)$ is \textit{not} a covering map due to the presence of additional critical points, the latter do not show up as singularities in $\Jt(s;z)$. This is because they are zeros of $\der_z \Gamma_s$, but not of $\der_s \Gamma_s$. Moreover, at the poles of $\Gamma_s$, the double poles of the numerator and of $\partial_s\Gamma_s$ cancel, as they should, since $x = \infty$ is a regular point of the boundary. Near $z_i$, writing $\Gamma_s = x_i + (z-z_i)^{\w_i}A_i(s;z)$ in Eq.~\eqref{deflowed current}, one finds the exact relation
\beq
\Jt(s;z) = \frac{\Jt_i\big(A_i(s;z);z\big)}{\partial_sA_i(s;z)} + k\,\frac{\partial_zA_i(s;z)}{\partial_sA_i(s;z)} \, .
\label{composition}
\eeq
This shows that near each insertion point, the pencil performs the spectral flow of the
corresponding operator, followed by the change of coordinates $y \to s$ defined by
$y = A_i(s;z)$, which is regular and invertible at $z_i$ (where $A_i(s;z_i)=a_i(s)$) whenever $q_s(z_i)\neq0$, see Eqs.~\eqref{def A} and \eqref{derivative local coefficient}.

Since $\Jt_i(y;z)$ only has a simple pole at $z_i$, with residue given by
Eq.~\eqref{single deflowed OPE}, and the second term in Eq.~\eqref{composition} is regular there,
we obtain the OPE
\begin{align}
\Jt(s;z)\,V_{j_i}^{\w_i}(x_i,y_i,z_i) &\sim
\frac{\cD_{y_i}\big(a_i(s)\big)\,V_{j_i}^{\w_i}(x_i,y_i,z_i)}{a_i'(s)\,(z-z_i)} \nn\\
&= \frac{\big(a_i(s)-y_i\big)^2\,\partial_{y_i} - 2j_i\,\big(a_i(s)-y_i\big)}{a_i'(s)\,(z-z_i)}\,
V_{j_i}^{\w_i}(x_i,y_i,z_i) \, ,
\label{deflowed OPE}
\end{align}
with the unknown modes, as well as $J_0^+V^{\w_i}_{j_i} = \partial_{x_i}V^{\w_i}_{j_i}$, entering only the regular part.
At $s=\xi_i(\infty)$, where $q_s(z_i)=0$, Eq.~\eqref{deflowed OPE} holds as a limit. Indeed, by
Eq.~\eqref{derivative local coefficient}, its right-hand side only involves $q_s(z_i)$ and
\beq
\big(a_i(s)-y_i\big)\,q_s(z_i) = [p_s-x_iq_s]_{\w_i}(z_i) - y_i\,q_s(z_i) \, ,
\eeq
i.e.\ the border row \eqref{border row} evaluated on the member $s$. Unlike $a_i(s)$, this is linear
in $s$, and thus finite on the whole pencil. The left-hand side is polynomial in $s$ by
Eq.~\eqref{deflowed current explicit}, so Eq.~\eqref{deflowed OPE}, and the absence of higher-order
poles, hold for all $s$. Hence, with respect to $\Jt$, all the flowed operators behave as unflowed
primaries at the same time, the $i$-th one sitting at $y_i$ in the coordinate $a_i(s)$. 
This will be crucial for solving the local Ward identities of flowed correlation functions in the following section. 

\subsection{The deflowed stress tensor}
\label{sec: deflowed T}

Given that $\Jt$ satisfies the same affine SL(2,$\R$) algebra as $J$, Eq.~\eqref{deflowed OPE JJ},
it has its own Sugawara tensor, defined as in Eq.~\eqref{Sugawara}, which we call the deflowed
stress tensor,
\beq
\Tt (z) = \frac{1}{2(k-2)}\left[(\Jt^+\Jt^-)(z) + (\Jt^-\Jt^+)(z) - 2(\Jt^3\Jt^3)(z)\right] \, .
\label{Sugawara tilde}
\eeq
By Eqs.~\eqref{composition} and \eqref{single deflowed OPE}, the modes of $\Jt^a(z)$ around $z_i$
with positive index annihilate the corresponding vertex operator. Moreover, 
$\Jt_0(s) = \Jt^-_0 - 2s\,\Jt^3_0 + s^2\Jt^+_0$ acts as $\cD_{y_i}\big(a_i(s)\big)/a_i'(s)$, with $\cD_{y_i}^a$ the usual differential operators  acting on an unflowed primary of spin $j_i$ located at $y_i$, and $a_i(s)$ a  Möbius transformation, which leaves the Casimir unchanged. It follows that each $V_{j_i}^{\w_i}(x_i,y_i,z_i)$ is a Virasoro primary of weight $\Delta(j_i)$ with respect to $\Tt$. 
Note, however, that $\tilde{L}_{-1}$ does \textit{not} act as the derivative with respect to $z_i$; the relation between the two follows from the
relation between $\Tt(z)$ and $T(z)$, which we now derive.

For this, consider Eqs.~\eqref{deflowed current explicit} and \eqref{chi K def}, which give 
\beq
\Jt(s;z) = \frac{q_s^2\,J^- - 2\,p_sq_s\,J^3 + p_s^2\,J^+}{R} + k\,K(s;z) \, .
\eeq
The components $\Jt^a$ are thus linear combinations of the $J^b$, with coefficients that are
rational functions of $z$, shifted by the c-numbers $kK^a$. The first term is a quadratic form in
$(p_s,q_s)$, which are obtained from $(s,1)$ by a linear transformation of determinant $R$,
Eq.~\eqref{area form}, so that, as for the zero modes above, its components, taken at the same
point, have the same Casimir as $J$. If the coefficients did not depend on
$z$ and the shift were absent, the Sugawara construction would thus give $\Tt = T$. The shift gives terms linear in the currents and c-numbers. So does the $z$-dependence of the
coefficients, since additional contributions to the normal-ordered product $(\Jt^{a}\Jt^{b})$   will be proportional to the singular terms in the $J^aJ^b$ OPE, which are at most linear in the currents, see Eq.~\eqref{JJ OPE}.  As a consequence,  we may write
\beq
T = \Tt - \big(B^+\Jt^- + B^-\Jt^+ - 2B^3\Jt^3\big) + c \, ,
\label{T vs Tt ansatz}
\eeq
for some functions $B^a(z)$ and $c(z)$. 

To derive them, consider first the OPEs of $T(z)$ and $\Tt(z)$ with $\Jt(s;w)$. On the one hand, since the $J^a$ are primaries of
weight one with respect to $T$, the double pole of $T(z)\Jt(s;w)$ gives 
$\Jt(s;w) - kK(s;w)$. Similarly, the $\Jt^a$ are  primaries of weight one with respect to $\Tt$, hence the 
double pole of $\Tt(z)\Jt(s;w)$ is $\Jt(s;w)$. It follows that 
\beq
\big(T-\Tt\big)(z)\,\Jt(s;w) = -\frac{k\,K(s;w)}{(z-w)^2} + \cO[(z-w)^{-1}] \, .
\eeq
On the other hand, by Eq.~\eqref{JJ OPE}, the double pole of $-\big(B^+\Jt^- + B^-\Jt^+ - 2B^3\Jt^3\big)(z)\,\Jt(s;w)$
is $-k\,B(s;w)$, where $B(s) = B^- - 2s\,B^3 + s^2B^+$, which means that $B(s;z) = K(s;z)$.
Consider next the OPE $T(z)T(w)$, whose double pole must be $2T(w)$. Inserting
Eq.~\eqref{T vs Tt ansatz} with $B = K$, the product $\Tt(z)\Tt(w)$ contributes $2\Tt(w)$, the two
cross terms contribute $-2\big(K^+\Jt^- + K^-\Jt^+ - 2K^3\Jt^3\big)(w)$. The term quadratic in the currents can be derived from \eqref{JJ OPE} with $J^a \to \Jt^a$, giving $2k \det K$, where $\det K$ was defined in \eqref{det K def}. Comparing with $2T(w)$ gives
$c = k\det K$, i.e.
\beq
T = \Tt - \big(K^+\Jt^- + K^-\Jt^+ - 2K^3\Jt^3\big) + k\,\det K \, .
\label{T vs Tt}
\eeq

An analogous argument applies to the single-operator case, using $\Gamma_y$ instead of $\Gamma_s$, see \eqref{single map}. With $K = \partial_z\Gamma_y/\partial_y\Gamma_y = \w_iy/(z-z_i)$, we obtain $K^3 = -\w_i/\big(2(z-z_i)\big)$ and $K^\pm = 0$,  hence Eq.~\eqref{T vs Tt} reads
\beq
T(z) = \tilde T(z) - \frac{\w_i\,\Jt^3(z)}{z-z_i} - \frac{k\,\w_i^2}{4\,(z-z_i)^2} \, .
\label{eq:4.20}
\eeq
In terms of modes, this gives $L_m = \tilde L_m - \w_i\,\Jt^3_m - \frac k4\,\w_i^2\,\delta_{m,0}$, which is how the Virasoro generators transform under spectral flow \cite{Maldacena:2000hw}. With $\tilde L_0 = \Delta(j_i)$ and $\Jt^3_0 = y_i\partial_{y_i} + j_i$, this reproduces Eq.~\eqref{L0 y basis}.
For the full pencil, the same structure appears close to each insertion point: $K$ has a simple pole at
$z_i$, Eq.~\eqref{K explicit}, while $\det K$ has the double pole $-\frac14\w_i^2$, as for a single
operator, see Eqs.~\eqref{det K poles}. Moreover, acting on $V_{j_i}^{\w_i}(x_i,y_i,z_i)$, Eq.~\eqref{T vs Tt} gives
\beq
\partial_{z_i}V_{j_i}^{\w_i} = \tilde L_{-1}V_{j_i}^{\w_i}
- \Res_{z=z_i}\big(K^+\Jt^- + K^-\Jt^+ - 2K^3\Jt^3\big)(z)\,V_{j_i}^{\w_i}
- k\,\partial_{z_i}\log\cP_{\Bw}\;V_{j_i}^{\w_i} \, ,
\label{dz from Tt}
\eeq
where we have used Eq.~\eqref{tau z}. This generalizes the relation $\partial_{z_i} = \tilde L_{-1} - \w_i\,\Jt^3_{-1}$, valid for a single
operator. Inside a correlator, every term on the right-hand side of
Eq.~\eqref{dz from Tt} is under control. This will be important for studying the KZ equations in  flowed sectors.

\section{Solving the Ward identities and the KZ equations}
\label{sec: ward}

In this section we solve the local Ward identities for flowed correlators. We follow the same strategy as in the unflowed case, see Section~\ref{sec: unflowed}, using the deflowed current \eqref{deflowed current}. The simple poles of $\vevdots{\Jt(s;z)}$ fix the dependence on the $y_i$. Additionally, we show that the residues of $J^+$, written in terms of the $\Jt(s;z)$, also fix the dependence on the $x_i$, while the KZ equations fix the dependence on the $z_i$. Throughout this section we assume that $\Omega$ is even, Eq.~\eqref{scope} holds, and the insertion points vary in a connected region where $\tau_{\Bw}\neq0$.


\subsection{The dependence on the \texorpdfstring{$y$}{y}-variables}
\label{sec: y dependence}
\label{sec: covariance}

Let the $n$-point function \eqref{npt def} satisfy the local Ward identities of
Section~\ref{sec: local Ward}, and consider the insertion of the deflowed current,
\beq
\vevdots{\Jt(s;z)} \equiv \vev{\Jt(s;z)\prod_{\ell=1}^nV^{\w_\ell}_{j_\ell}(x_\ell,y_\ell,z_\ell)}
= \frac{G\big(\Gamma_s(z);z\big) + k\,\partial_z\Gamma_s(z)\,\vev{\cdots}}{\partial_s\Gamma_s(z)} \, ,
\label{deflowed insertion}
\eeq
with $G$ as in Eq.~\eqref{G def}. Here and in what follows, $\vevdots{}$ denotes the correlation function \eqref{npt def}, while $\vevdots{A}$ denotes the same correlator with an additional insertion of the operator
$A$. By Eq.~\eqref{deflowed current explicit}, this is a quadratic
polynomial in $s$ and a rational function of $z$, which can only be singular at the insertion points
and at infinity. At each finite $z_i$, the OPE \eqref{deflowed OPE} gives a simple pole with residue
\beq
\Res_{z=z_i}\vevdots{\Jt(s;z)} = \frac{\cD_{y_i}\big(a_i(s)\big)\vev{\cdots}}{a_i'(s)} \, .
\label{deflowed residues}
\eeq
For finite insertion points, the coefficients $q_s^2/R$, $p_sq_s/R$ and $p_s^2/R$ of the
currents inside $\Jt$ are bounded at large $z$, since $R$ has degree $2N+2$, while the insertions of the $J^a$
decay as $z^{-2}$, as $G$ does, and $p_s'q_s-p_sq_s'$ has degree at most $2N$. Hence
$\vevdots{\Jt(s;z)}$ decays as $z^{-2}$. If instead the $n$-th operator sits at infinity, with
$a_n(s)$ defined as in Section~\ref{sec: local coefficients}, a similar analysis gives
\beq
\vevdots{\Jt(s;z)} = -\frac{\cD_{y_n}\big(a_n(s)\big)\vev{\cdots}}{a_n'(s)}\,\frac1z + \cO(z^{-2}) \, .
\label{deflowed infinity}
\eeq
In both cases $\vevdots{\Jt(s;z)}$ vanishes at infinity, and it is thus the sum of its polar parts,
\beq
\vevdots{\Jt(s;z)} = \sum_{z_i\neq\infty}
\frac{\cD_{y_i}\big(a_i(s)\big)\vev{\cdots}}{a_i'(s)\,(z-z_i)} \, .
\label{deflowed insertion poles}
\eeq
Its coefficient of $1/z$ at large $z$ must vanish for finite insertion points, and it is given by
Eq.~\eqref{deflowed infinity} otherwise. In both cases,
\beq
\sum_{i=1}^n \frac{\cD_{y_i}\big(a_i(s)\big)\vev{\cdots}}{a_i'(s)} = 0 \qquad \text{for all } s \, ,
\label{global Ward y}
\eeq
which is the counterpart of the global Ward identities \eqref{global Ward} for flowed operators,
written in the coordinates $a_i(s)$.

We now write all the residues in the coordinate $s$ of the pencil, rather than in the coordinates
$a_i(s)$ of the individual operators. Let $a$ be a Möbius transformation, $y = a(\xi)$, and
consider $\cD_y(a(s))/a'(s)$ acting
on $(d\xi/dy)^jg(\xi)$, with $d\xi/dy = 1/a'(\xi)$ and $\partial_y = \partial_\xi/a'(\xi)$. The
derivative of Eq.~\eqref{Mobius identity} with respect to $s_2 = \xi$, divided by $-2a'(s)a'(\xi)$,
gives
\beq
\frac{a(s) - a(\xi)}{a'(s)} = (s-\xi) - \frac12\,\frac{a''(\xi)}{a'(\xi)}\,(s-\xi)^2 \, .
\label{Mobius linear}
\eeq
Recall that $\cD_y(\sigma) = (\sigma-y)^2\,\partial_y - 2j\,(\sigma-y)$, which we evaluate at
$\sigma = a(s)$ and $y = a(\xi)$. Its two terms act on $(d\xi/dy)^j g = a'(\xi)^{-j}g(\xi)$ as
follows. In the derivative term, Eq.~\eqref{Mobius identity} with $s_1 = s$ and $s_2 = \xi$ gives
\begin{align}
\frac{\big(a(s)-y\big)^2}{a'(s)}\,\partial_y\Big[a'(\xi)^{-j}g(\xi)\Big]
= (s-\xi)^2\,a'(\xi)^{-j}\Big(\partial_\xi g - j\,\frac{a''(\xi)}{a'(\xi)}\,g\Big) \, .
\label{covariance derivative}
\end{align}
In the term proportional to the spin, Eq.~\eqref{Mobius linear} leads to
\beq
-2j\,\frac{a(s)-y}{a'(s)}\,a'(\xi)^{-j}g(\xi)
= -2j\,\Big((s-\xi) - \frac12\,\frac{a''(\xi)}{a'(\xi)}\,(s-\xi)^2\Big)\,a'(\xi)^{-j}g(\xi) \, .
\label{covariance spin}
\eeq
The terms proportional to $a''(\xi)$ thus cancel, and we get
\beq
\frac{\cD_y\big(a(s)\big)}{a'(s)}\off{\of{\frac{d\xi}{dy}}^{j}g\big(\xi(y)\big)}
= \of{\frac{d\xi}{dy}}^{j}\cD_\xi(s)\,g(\xi) \, , \qquad
\cD_\xi(s) = (s-\xi)^2\,\partial_\xi - 2j\,(s-\xi) \, .
\label{covariance}
\eeq
This is the Möbius covariance of the unflowed Ward operator. A primary of spin $j$ at $y$ becomes,
after the change of coordinates, a primary of the same spin at $\xi$, dressed by the Jacobian.

Let us go back to our correlation function. At fixed $\Bx$ and $\Bz$ the map $\By\mapsto\Bxi$ is invertible, since
each $\xi_i$ only depends on $y_i$, hence we may write
\beq
\vev{\prod_{i=1}^nV^{\w_i}_{j_i}(x_i,y_i,z_i)}
= \Bigg|\cP_{\Bw}(\Bx,\Bz)^{-k}\prod_{i=1}^n\of{\frac{d\xi_i}{dy_i}}^{j_i}\Bigg|^2\Phi(\Bxi;\Bx,\Bz) \, ,
\label{F in xi}
\eeq
for some function $\Phi$, which, for the moment, may also depend on $\Bx$. The factor $\cP_{\Bw}^{-k}$, included here for later convenience, does not
depend on the $y_i$. The function $\Phi$ also depends on the $\bar\xi_i$, on which the antiholomorphic Ward identities and KZ
equations act as the holomorphic ones act on the $\xi_i$, and we leave this dependence implicit. Inserting this into the RHS of Eq.~\eqref{deflowed insertion poles} and using Eq.~\eqref{covariance} then gives,
for finite insertion points,
\beq
\vevdots{\Jt(s;z)} = \Bigg|\cP_{\Bw}^{-k}\prod_{\ell=1}^n\of{\frac{d\xi_\ell}{dy_\ell}}^{j_\ell}\Bigg|^2
\sum_{i=1}^n\frac{\cD_{\xi_i}(s)\,\Phi}{z-z_i} \, .
\label{deflowed insertion solved}
\eeq
This is analogous to Eq.~\eqref{unflowed current insertion} with $n$ unflowed primaries located at the boundary points $\xi_i$, and
with the coordinate $s$ of the pencil in the role of the boundary point of the current. Eq.~\eqref{global Ward y} then shows that we must have
\beq
\sum_{i=1}^n\cD_{\xi_i}(s)\,\Phi = 0 \qquad \text{for all } s \, .
\label{global Ward xi}
\eeq
In other words, $\Phi$ must obey the global Ward identities of unflowed primaries with spins $j_i$ placed at the
$\xi_i$. This holds also when the $n$-th operator sits at infinity, since $\xi_n$ is a generic point
of the pencil. Hence, the solutions take the form
\beq
\Phi(\Bxi;\Bx,\Bz) = \Big|\prod_{i<\ell}\xi_{i\ell}^{\,n_{i\ell}}\Big|^2 f(\Bxi;\Bx,\Bz) \, , \qquad \xi_{i\ell} = \xi_i - \xi_\ell \, ,
\label{Phi structure}
\eeq
with $\sum_{\ell\neq i}n_{i\ell} = -2j_i$, and $f$ a function of
the cross-ratios of the $\xi_i$, and of $\Bx$ and $\Bz$. The dependence of $\Phi$ on the differences $\xi_i - \xi_\ell$ is thus analogous to the dependence of the unflowed correlator on the $x_i - x_\ell$.

%
\subsection{The dependence on the $x$-variables}
\label{sec: x dependence}

The $x_i$ enter Eq.~\eqref{global Ward xi} only as parameters. We already know that $\Res_{z=z_i}G^+ = \partial_{x_i}\vev{\cdots}$, where $G^+(z) = \vevdots{J^+(z)}$ is the coefficient of $x^2$ in Eq.~\eqref{G def}. This is the statement that $J^+_0$ translates the boundary point, which is somewhat hidden in the deflowed frame. In order to fix the $x_i$-dependence of the correlator, we first need to express the components of $J$ in terms of those of $\Jt$. Inverting Eq.~\eqref{deflowed current} gives
\beq
J\big(\Gamma_s(z);z\big) = \partial_s\Gamma_s(z)\,\Jt(s;z) - k\,\partial_z\Gamma_s(z) \, .
\label{G from deflowed}
\eeq
Let us write $x=\Gamma_s(z)$. At fixed $z$ the member that maps $z$ to $x$ is that with $s=s(x,z)$ as in Eq.~\eqref{s of zx}. Using \eqref{area form}, we have
\beq
q_s = \frac{(p_1-x q_1)\,q_2 - (p_2-x q_2)\,q_1}{p_1-x\,q_1} = \frac{R}{p_1-x\,q_1} \, ,
\label{q of sigma}
\eeq
where all the functions are evaluated at $z$.  In the inhomogeneous term of Eq.~\eqref{G from deflowed}, the derivative is taken at fixed $s$. Since $p_s = x\,q_s$ for this member, $\partial_z\Gamma_s = (p_s' - x\,q_s')/q_s$, and Eqs.~\eqref{s of zx} and \eqref{q of sigma} give
\beq
\partial_z\Gamma_s = \frac{(p_1-x q_1)(p_2'-x q_2') - (p_1'-x q_1')(p_2-x q_2)}{R} \, .
\label{inhomogeneous sigma}
\eeq
Since $\partial_s\Gamma_s = (p_1-x q_1)^2/R$, we find
\beq
\begin{split}
R\,J(x;z) ={}& (p_1-x q_1)^2\,\Jt^- + 2\,(p_1-x q_1)(p_2-x q_2)\,\Jt^3 + (p_2-x q_2)^2\,\Jt^+ \\
&- k\,\big[(p_1-x q_1)(p_2'-x q_2') - (p_1'-x q_1')(p_2-x q_2)\big] \, .
\end{split}
\label{J of sigma}
\eeq
Comparing the different powers of $x$ on both sides then gives 
\begin{subequations}
\label{J components}
\begin{align}
R\,J^+ &= q_1^2\,\Jt^- + 2\,q_1q_2\,\Jt^3 + q_2^2\,\Jt^+ - k\,(q_1q_2'-q_1'q_2) \, , \label{J components plus}\\
R\,J^{\mathmakebox[\widthof{$\scriptstyle+$}][l]{3}} &= p_1q_1\,\Jt^- + (p_1q_2+p_2q_1)\,\Jt^3 + p_2q_2\,\Jt^+ \nn\\
&\quad - \frac k2\,\big(p_1q_2'-p_1'q_2+q_1p_2'-q_1'p_2\big) \, , \label{J components 3}\\
R\,J^- &= p_1^2\,\Jt^- + 2\,p_1p_2\,\Jt^3 + p_2^2\,\Jt^+ - k\,(p_1p_2'-p_1'p_2) \, . \label{J components minus}
\end{align}
\end{subequations}
In terms of the components $\chi^+ = q_1^2/R$, $\chi^3 = -q_1q_2/R$ and $\chi^- = q_2^2/R$ of $\chi = q_s^2/R$, and of the function $W$ introduced in Sec.~\ref{sec: motion}, Eq.~\eqref{J components plus} is the operator identity
\beq
J^+ = \chi^+\Jt^- + \chi^-\Jt^+ - 2\chi^3\Jt^3 - k\,W \, .
\label{J plus chi}
\eeq
Consequently, we can use the results of the previous section to study the effect of inserting $J^+(z)$ in a given even-parity correlator. Writing 
\begin{equation}
    \chi^+\cD^-_\xi + \chi^-\cD^+_\xi - 2\chi^3\cD^3_\xi = \chi(\xi;z)\,\partial_\xi + j\,\partial_\xi\chi(\xi;z) \,, 
\end{equation}
and using Eq.~\eqref{deflowed insertion solved} leads to 
\beq
G^+(z) = \Bigg|\cP_{\Bw}^{-k}\prod_{\ell'=1}^n\of{\frac{d\xi_{\ell'}}{dy_{\ell'}}}^{j_{\ell'}}\Bigg|^2\sum_{\ell=1}^n\frac{\big(\chi_\ell\,\partial_{\xi_\ell} + j_\ell\,\partial_{\xi_\ell}\chi_\ell\big)\Phi}{z-z_\ell} - k\,W(z)\vev{\cdots} \, ,
\label{G plus}
\eeq
where
\beq
\chi_\ell \equiv \chi(\xi_\ell;z) = \frac{q_{\xi_\ell}(z)^2}{R(z)} \, , \qquad \partial_{\xi_\ell}\chi_\ell \equiv \partial_s\chi(s;z)\big|_{s=\xi_\ell} \, .
\label{chi l}
\eeq
Since $\chi(s;z)$ has a pole of order $\w_i$ at $z_i$ for all $s$, Eq.~\eqref{chi K near zi}, the residue of Eq.~\eqref{G plus} at $z_i$ receives contributions from all the terms. Inserting  Eq.~\eqref{tau x}, it reads
\beq
\Res_{z=z_i}G^+ =\Bigg|\cP_{\Bw}^{-k}\prod_{\ell'=1}^n\of{\frac{d\xi_{\ell'}}{dy_{\ell'}}}^{j_{\ell'}}\Bigg|^2\sum_{\ell=1}^n\Res_{z=z_i}\frac{\big(\chi_\ell\,\partial_{\xi_\ell} + j_\ell\,\partial_{\xi_\ell}\chi_\ell\big)\Phi}{z-z_\ell} - k\,\vev{\cdots}\,\partial_{x_i}\log\cP_{\Bw} \, .
\label{Res G plus}
\eeq

On the other hand, for the correlator written as in Eq.~\eqref{F in xi}, the derivative with respect to $x_i$ (taken at fixed $\By$ and $\Bz$) acts on the points $\xi_\ell$, on the Jacobians, and on $\cP_{\Bw}$. For the latter, we can use \eqref{tau x}, while for the Jacobians, Eq.~\eqref{motion x} and its derivative with respect to $y_\ell$ imply  
\begin{equation}
    \partial_{x_i}\log  \frac{d\xi_\ell}{dy_\ell} = \Res_{z=z_i} \frac{\partial_{\xi_\ell}\chi(\xi_\ell;z)}{z-z_\ell} + \varphi_i'(\xi_\ell) \,. 
\end{equation}
We thus obtain 
\beq
\begin{split}
\partial_{x_i}\vev{\cdots} ={}&\Bigg|\cP_{\Bw}^{-k}\prod_{\ell'=1}^n\of{\frac{d\xi_{\ell'}}{dy_{\ell'}}}^{j_{\ell'}}\Bigg|^2\bigg[\sum_{\ell=1}^n\Res_{z=z_i}\frac{\big(\chi_\ell\,\partial_{\xi_\ell} + j_\ell\,\partial_{\xi_\ell}\chi_\ell\big)\Phi}{z-z_\ell} \\
&+ \sum_{\ell=1}^n\big(\varphi_i(\xi_\ell)\,\partial_{\xi_\ell} + j_\ell\,\varphi_i'(\xi_\ell)\big)\Phi + \partial_{x_i}\Phi\bigg] - k\,\vev{\cdots}\,\partial_{x_i}\log\cP_{\Bw} \, ,
\end{split}
\eeq
with the derivative $\der_{x_i}\Phi$ taken at fixed $\Bxi$ and $\Bz$. Importantly, the second sum on the RHS vanishes due to Eq.~\eqref{global Ward xi} since $\varphi_i$ is quadratic. Comparing these two results, we conclude that 
\beq
\Res_{z=z_i}G^+ = \partial_{x_i}\vev{\cdots} \quad \Leftrightarrow \quad \partial_{x_i}\Phi = 0 \, ,
\eeq
at fixed $\Bxi$. The prefactor $\cP_{\Bw}^{-k}$ in \eqref{F in xi} thus contains the only explicit dependence on the boundary points $x_i$, which, for the rest, only enter implicitly through the $\xi_i$. 

\subsection{The dependence on the $z$-variables}
\label{sec: KZ}


Since $L_{-1}$ acts as $\partial_z$, the KZ equation for the $i$-th operator reads
\beq
\partial_{z_i}\vev{\cdots} = \Res_{z=z_i}\vevdots{T(z)} \, ,
\label{KZ flowed}
\eeq
where the derivative is taken at fixed $\Bx$ and $\By$. We now  evaluate the RHS using Eq.~\eqref{T vs Tt}. Let $\cD^a_\ell$ be the first-order  differential operators \eqref{D components} with $x = \xi_\ell$ and $j = j_\ell$, and let $\Omega_{i\ell}$ be the second-order differential operator built from them as in Eq.~\eqref{def Omega}, which should not be confused with the total charge $\Omega$.
As a function of $z'$, the insertion of $\Jt(s;z)\,\Jt(s';z')$ has the poles
\eqref{deflowed OPE JJ} at $z' = z$, simple poles at the $z_\ell$ with the residues \eqref{deflowed residues}, and decays as $z'^{-2}$ at large $z'$. Following the logic of Sec.~\ref{sec: unflowed} and using \eqref{covariance}, we therefore have 
\beq
\Res_{z=z_i}\vevdots{\tilde T(z)} = \Bigg|\cP_{\Bw}^{-k}\prod_{\ell'=1}^n\of{\frac{d\xi_{\ell'}}{dy_{\ell'}}}^{j_{\ell'}}\Bigg|^2\frac{1}{k-2}\sum_{\ell\neq i}\frac{\Omega_{i\ell}}{z_i-z_\ell}\,\Phi \, ,
\label{Tt residue}
\eeq
i.e.~the unflowed KZ operator with variables $\Bxi$ acting on $\Phi$. The term of Eq.~\eqref{T vs Tt} linear in $\Jt$ has the structure of Eq.~\eqref{J plus chi}, with $\chi$ replaced by $K$ and without the inhomogeneous term, hence 
Eq.~\eqref{deflowed insertion solved} gives
\begin{multline}
\vevdots{\big(K^+\Jt^- + K^-\Jt^+ - 2K^3\Jt^3\big)(z)} \\
= \Bigg|\cP_{\Bw}^{-k}\prod_{\ell'=1}^n\of{\frac{d\xi_{\ell'}}{dy_{\ell'}}}^{j_{\ell'}}\Bigg|^2\sum_{\ell=1}^n\frac{\big(K_\ell\,\partial_{\xi_\ell} + j_\ell\,\partial_{\xi_\ell}K_\ell\big)\Phi}{z-z_\ell} \, ,
\label{Q insertion}
\end{multline}
with $K_\ell \equiv K(\xi_\ell;z)$ and $\partial_{\xi_\ell}K_\ell \equiv \partial_sK(s;z)|_{s=\xi_\ell}$. The last term of Eq.~\eqref{T vs Tt} is a c-number, and its residue is given by Eq.~\eqref{tau z}. Collecting the three contributions, we get
\beq
\begin{split}
\Res_{z=z_i}\vevdots{T(z)} ={}& \Bigg|\cP_{\Bw}^{-k}\prod_{\ell'=1}^n\of{\frac{d\xi_{\ell'}}{dy_{\ell'}}}^{j_{\ell'}}\Bigg|^2\bigg[\frac{1}{k-2}\sum_{\ell\neq i}\frac{\Omega_{i\ell}}{z_i-z_\ell} - \sum_{\ell=1}^n\Res_{z=z_i}\frac{K_\ell\,\partial_{\xi_\ell} + j_\ell\,\partial_{\xi_\ell}K_\ell}{z-z_\ell}\bigg]\Phi \\
&- k\,\vev{\cdots}\,\partial_{z_i}\log\cP_{\Bw} \, .
\end{split}
\label{Res T}
\eeq

On the other hand, by Section~\ref{sec: x dependence} the correlator takes the form \eqref{F in xi} with $\Phi = \Phi(\Bxi,\Bz)$. Its derivative with respect to $z_i$ (taken at fixed $\Bx$ and $\By$) acts on $\cP_{\Bw}$, on the Jacobians, on the points $\xi_\ell$, and on the explicit $\Bz$-dependence of $\Phi$. For the Jacobians, Eq.~\eqref{motion z} and its derivative with respect to $y_\ell$ imply
\beq
\partial_{z_i}\log\frac{d\xi_\ell}{dy_\ell} = -\Res_{z=z_i}\frac{\partial_{\xi_\ell}K(\xi_\ell;z)}{z-z_\ell} - \psi_i'(\xi_\ell) \, .
\eeq
We thus obtain
\beq
\begin{split}
\partial_{z_i}\vev{\cdots} ={}& \Bigg|\cP_{\Bw}^{-k}\prod_{\ell'=1}^n\of{\frac{d\xi_{\ell'}}{dy_{\ell'}}}^{j_{\ell'}}\Bigg|^2\bigg[-\sum_{\ell=1}^n\Res_{z=z_i}\frac{\big(K_\ell\,\partial_{\xi_\ell} + j_\ell\,\partial_{\xi_\ell}K_\ell\big)\Phi}{z-z_\ell} \\
&- \sum_{\ell=1}^n\big(\psi_i(\xi_\ell)\,\partial_{\xi_\ell} + j_\ell\,\psi_i'(\xi_\ell)\big)\Phi + \partial_{z_i}\Phi\bigg] - k\,\vev{\cdots}\,\partial_{z_i}\log\cP_{\Bw} \, ,
\end{split}
\label{dz correlator}
\eeq
with $\partial_{z_i}\Phi$ taken at fixed $\Bxi$ and at fixed $z_\ell$ for all $\ell\neq i$. Once again, the second sum vanishes due to Eq.~\eqref{global Ward xi}, since $\psi_i$ is quadratic and $\Phi$ satisfies the global Ward identities in $\Bxi$. The first sum and the last term coincide with the corresponding terms of Eq.~\eqref{Res T}. The term of Eq.~\eqref{T vs Tt} linear in $\Jt$ thus accounts for the motion of the $\xi_\ell$ and of the Jacobians with $z_i$, while $k\det K$ accounts for the derivative of $\cP_{\Bw}^{-k}$. Comparing Eqs.~\eqref{Res T} and \eqref{dz correlator}, we conclude that the correlator satisfies Eq.~\eqref{KZ flowed} if and only if
\beq
\boxed{\;(k-2)\,\partial_{z_i}\Phi = \sum_{\ell\neq i}\frac{\Omega_{i\ell}}{z_i-z_\ell}\,\Phi\;} \, ,
\label{KZ unflowed xi}
\eeq
at fixed $\Bxi$. In other words, $\Phi$ must obey the KZ equations of unflowed primaries with spins $j_\ell$, placed at $\xi_\ell$ on the boundary and at $z_\ell$ on the worldsheet. The global Ward identities on the worldsheet are also reproduced. Under a Möbius transformation of the worldsheet, the Jacobians and the rescaling of $y_\ell$ produce the terms $-\w_\ell j_\ell-\w_\ell y_\ell\partial_{y_\ell}$ of Eq.~\eqref{L0 y basis}, while $\cP_{\Bw}^{-k}$ produces $-\frac k4\w_\ell^2$ by Eq.~\eqref{tau covariance z}. 

\subsection{Summary}
\label{sec: main result}

We have shown that the local Ward identities and the KZ equations imply that the correlator takes the form \eqref{F in xi}, with $\Phi$ independent of $\Bx$ at fixed $\Bxi$ and satisfying Eqs.~\eqref{global Ward xi} and \eqref{KZ unflowed xi}. The converse also holds, since each step is an equivalence. Near $z_i$, Eqs.~\eqref{composition} and \eqref{single deflowed components} translate the simple pole \eqref{deflowed residues} of the deflowed current into the singular behaviour \eqref{flowed OPEs}. In particular, the simple pole of $\Jt_i^+ = (z-z_i)^{\w_i}J^+$ gives the pole of order $\w_i+1$ of $J^+$, with coefficient $\partial_{y_i}\vev{\cdots}$, while its regular part gives the poles of lower order. The unknown modes are thus the first $\w_i-1$ Taylor coefficients at $z_i$ of the regular part of $\vevdots{\Jt_i^+}$. They are fixed by $\Phi$ and hide no further constraints.  Finally, Sections~\ref{sec: x dependence} and \ref{sec: KZ} show that the conditions on the $\Bx$- and $\Bz$-dependence are equivalent to $\partial_{x_i}\Phi = 0$ and to Eq.~\eqref{KZ unflowed xi}, respectively. We conclude that, for even $\Omega\geq2\w_{\max}$ and in a region where $\tau_{\Bw}\neq0$, the correlator satisfies the local Ward identities and the KZ equations if and only if
\beq
\boxed{\;\vev{\prod_{i=1}^nV^{\w_i}_{j_i}(x_i,y_i,z_i)} = \Big|\cP_{\Bw}(\Bx,\Bz)^{-k}\prod_{i=1}^n\of{\frac{d\xi_i}{dy_i}}^{j_i}\Big|^2\Phi(\Bxi,\Bz)\;} \, ,
\label{general solution}
\eeq
where $\xi_i = \xi_i(y_i)$ is the member of the pencil with local coefficient $a_i(\xi_i)=y_i$ at $z_i$, and $\Phi$ satisfies the global Ward identities \eqref{global Ward xi} and the KZ equations \eqref{KZ unflowed xi}.

These are precisely the equations satisfied by the correlator of $n$ unflowed primaries of spins $j_i$, inserted at the worldsheet points $z_i$ and at the boundary points $\xi_i$. Eq.~\eqref{general solution} thus reduces the flowed problem to an unflowed one, and each of its factors has a simple origin. The function $\Phi$ is the unflowed solution, written in the coordinate $s$ of the pencil, which is common to all the operators. As will be shown below, once the normalization is included it can be unambiguously identified as the unflowed correlator.  Since $a_i$ is a Möbius transformation, so is the map $y_i\mapsto\xi_i$, and $(d\xi_i/dy_i)^{j_i}$ is the factor by which a primary of spin $j_i$ transforms under it, Eq.~\eqref{covariance}. The Jacobians thus carry each operator from the common coordinate $s$ back to its own local coefficient $y_i$. In this sense, a flowed primary differs from an unflowed one only in the coordinate in which its boundary position is described, related to $s$ by a Möbius transformation that depends on $\Bx$ and $\Bz$. The prefactor $\cP_{\Bw}^{-k}$ depends neither on the $y_i$ nor on the spins. It absorbs the inhomogeneous terms $-kW$ and $k\det K$ of Eqs.~\eqref{J plus chi} and \eqref{T vs Tt}, i.e.~the c-number terms that spectral flow adds to the currents and to the stress tensor. It is singular where $\tau_{\Bw}$ vanishes, which is why we restricted to $\tau_{\Bw}\neq0$.

Eq.~\eqref{general solution} is invariant under changes of basis of the pencil, which move all the $\xi_i$ by a common Möbius transformation. A Möbius transformation of the boundary composes the members with it, so that in a suitable basis the $\xi_i$ do not move while $y_i$ is rescaled, and together with Eq.~\eqref{tau covariance x} this reproduces Eq.~\eqref{global Ward flowed}. Finally, if the $n$-th operator sits at infinity,  the final result can be obtained as a limit of Eq.~\eqref{general solution} with the operator at infinity defined by Eq.~\eqref{operator at infinity}. This is shown in Appendix~\ref{app: infinity}.

\begin{example}
Let us apply Eq.~\eqref{general solution} to the pencil \eqref{pencil 1111}, with $\Bw = (1,1,1,1)$, $\Bx = (0,1,\infty,x_4)$ and $\Bz = (0,1,\infty,z_4)$. The operators select the members $\xi_i$ of Eq.~\eqref{xi 1111}. Since $q_s(z) = z+s$, Eq.~\eqref{jacobian} with $C = (x_4-z_4)/\big(z_4(z_4-1)\big)$ gives the Jacobians
\beq
\frac{d\xi_1}{dy_1} = \frac{(z_4-1)\,\xi_1^2}{x_4-z_4} \, , \qquad \frac{d\xi_2}{dy_2} = -\frac{z_4\,(1+\xi_2)^2}{x_4-z_4} \, , \qquad \frac{d\xi_4}{dy_4} = \frac{(z_4+\xi_4)^2}{x_4-z_4} \, ,
\label{jacobians 1111}
\eeq
while for the operator at infinity $a_3$ in Eq.~\eqref{local coefficients 1111} gives $d\xi_3/dy_3 = -z_4(z_4-1)/\big((x_4-z_4)\,y_3^2\big)$. By Eq.~\eqref{def cP} with $\tau_{(1,1,1,1)} = z_4-x_4$, the prefactor is $\cP_{(1,1,1,1)} = (z_4-x_4)/\sqrt{z_4(z_4-1)}$ up to a phase, and Eq.~\eqref{general solution} reads
\begin{align}
& \vev{V^1_{j_1}(0,y_1,0)\,V^1_{j_2}(1,y_2,1)\,V^1_{j_3}(\infty,y_3,\infty)\,V^1_{j_4}(x_4,y_4,z_4)} \nn\\
& \qquad = \Bigg|\of{\frac{z_4(z_4-1)}{(z_4-x_4)^2}}^{\frac k2}\prod_{i=1}^4\of{\frac{d\xi_i}{dy_i}}^{j_i}\Bigg|^2\Phi(\xi_1,\xi_2,\xi_3,\xi_4;z_4) \, .
\label{general solution 1111}
\end{align}
By Eq.~\eqref{Phi structure}, the global Ward identities fix $\Phi$ up to a function of the cross-ratio
\beq
\xi = \frac{\xi_{41}\,\xi_{23}}{\xi_{21}\,\xi_{43}} \, ,
\label{cross ratio 1111}
\eeq
i.e.~the position of the fourth point once the first three are sent to $0$, $1$ and $\infty$. Eq.~\eqref{KZ unflowed xi} is then the unflowed KZ equation in $(\xi,z_4)$. Hence the flowed four-point function is the unflowed one at boundary cross-ratio $\xi$ and worldsheet cross-ratio $z_4$, dressed by the Jacobians \eqref{jacobians 1111} and by the prefactor. Its normalization is fixed in Section~\ref{sec: normalization}.

The $y_i$ only enter through the $\xi_i$ and the Jacobians, and they combine into polynomials. For instance, with $\xi_i' = d\xi_i/dy_i$,
\beq
\cP_{(1,1,1,1)}^2\,\frac{\xi_{14}^2}{\xi_1'\,\xi_4'} = \frac{\big[x_4(x_4-2z_4+z_4^2) + (1-x_4)\,z_4^2\,y_1 + (1-z_4)\,z_4^2\,y_4 + (z_4-1)\,z_4^2\,y_1y_4\big]^2}{(z_4-1)^2\,z_4^3} \, ,
\eeq
which is the square of the function $X_{14}$ of \cite{Dei:2021yom}. In the same way,  $\cP_{(1,1,1,1)}\,\xi_{i\ell}/\sqrt{\xi_i'\,\xi_\ell'}$ and $\cP_{(1,1,1,1)}$ give their $X_{i\ell}$ and $X_\emptyset$ up to phases, and $\xi$ is their cross-ratio, so that Eq.~\eqref{general solution 1111} is Eq.~(3.16) of \cite{Dei:2021yom}, see Section~\ref{sec: XI}.
\end{example}
\section{Odd parity}
\label{sec: odd}

In this section we extend the construction of Section~\ref{sec: pencil} to odd values of $\Omega$. We assume that $\Omega\geq2\w_{\max}-1$. The so-called edge cases are left for Sec.~\ref{sec: edge}.

For $n = 3$, odd parity is the case in which covering maps exist for generic insertion points \cite{Lunin:2001pw}, and the corresponding three-point functions were obtained in \cite{Dei:2021xgh,Bufalini:2022toj}. In such cases the flowed correlator is written in terms of an unflowed one, where the spin of one of the operators is \textit{flipped} as in $j \to \frac k2-j$, see Eq.~\eqref{3pt-final}. The same feature appears in the four-point conjecture of \cite{Dei:2021yom}, and more recently in \cite{Toro:letter}, where the $n$-point functions with odd $\Omega$ were obtained by fixing the local coefficient of a chosen operator, which carries the reflected spin. However, the correlator itself does not single out any particular operator. As we shall now see, this can be derived from a more symmetric analysis.

Let us explain the underlying idea. For odd $\Omega$ the linear system \eqref{linear system} is never square, and at its lowest degree it has a single solution, up to normalization. We may always add a point $z_0$ where nothing is inserted, and assign to it a unit of spectral flow with boundary point $x_0$. The total charge is then even, and the corresponding pencil is that of Section~\ref{sec: pencil} for the charges $(\Bw,1)$. Its deflowed current and stress tensor see the empty point as an unflowed primary of spin $\frac k2$ whose null descendant vanishes, i.e.~as the identity, see Eq.~\eqref{flowed identity}, and the results of Section~\ref{sec: ward} then apply. Finally, moving the empty point towards a given operator fuses the identity with it, which produces the aforementioned flip in its spin. Since the empty point is arbitrary, the result does not depend on which operator is reflected.

\subsection{The linear system for odd $\Omega$}
\label{sec: odd system}

Let us start by counting, as in Section~\ref{sec: linear system}. For odd $\Omega$ the system \eqref{linear system} cannot be square. At degree
\beq
N_1 = \frac12(\Omega-1)
\eeq
it has $\Omega$ conditions and $\Omega+1$ unknowns. For generic insertion points its rows are independent, as we show in Section~\ref{sec: norm steps}, and the solutions are the multiples of a single pair $\varepsilon = (p_\varepsilon,q_\varepsilon)$. We fix its normalization as follows. Adding a linear condition $\cB$ as the last row of the system gives a square matrix, and expanding its determinant along this row gives
\beq
\det\begin{pmatrix}\text{Eq.~\eqref{linear system}}\\ \cB\end{pmatrix} = \cB(\varepsilon) \, ,
\label{odd cofactor}
\eeq
where the coefficients of $\varepsilon$ are the cofactors of the last row, which do not depend on $\cB$. Taking $\cB$ to be any of the original rows leads to a vanishing determinant, i.e.~$\varepsilon$ solves the system. Moreover, since the $\Omega$ rows were independent, at least one of the cofactors is nonzero, so that $\varepsilon\neq0$. This normalization will allow us to write the determinants of the pencils relevant for the odd cases in terms of $\varepsilon$. 

A natural choice for the extra linear condition $\cB$ is adding a unit of charge at an additional point $z_0$, with boundary point $x_0$, i.e.~the condition $p(z_0) - x_0\,q(z_0)=0$. Eq.~\eqref{linear system} for the charges $(\Bw,1)$ is then square at the same degree $N_1$, and Eq.~\eqref{odd cofactor} gives the corresponding determinant, namely 
\beq
\tau_{(\Bw,1)}(x_0,z_0) = p_\varepsilon(z_0) - x_0\,q_\varepsilon(z_0) \, .
\label{odd cofactor point}
\eeq
In other words, the system with the additional unit of charge degenerates precisely when the map $\Gamma_\varepsilon = p_\varepsilon/q_\varepsilon$ sends $z_0$ to $x_0$. Similarly, one could use $\cB$ as the border row \eqref{border row} of an operator, say $V_{j_r}^{\w_r}$, thus fixing its local coefficient as the corresponding $y_r$-variable. In this case  Eq.~\eqref{odd cofactor} gives 
\begin{equation}
    \tau_r = \cB_r(\varepsilon) = [p_\varepsilon-x_rq_\varepsilon]_{\w_r}(z_r) - y_r\,q_\varepsilon(z_r) \,,  
    \label{def tau_r}
\end{equation}
where $\tau_r$ is the determinant of the system \eqref{linear system} at degree $N_1$ with $\cB_r$ added. The two choices are of course related. Let $z_0\to z_r$ along $x_0 = x_r + y_r\,(z_0-z_r)^{\w_r}$. Expanding $p - x_rq$ around $z_r$, the row $p(z_0) = x_0\,q(z_0)$ becomes a combination of the rows of the system at $z_r$, which drop out of the determinant, and of $(z_0-z_r)^{\w_r}$ times $\cB_r$, plus higher orders. This leads to 
\beq
\tau_{(\Bw,1)}(x_0,z_0) = (z_0-z_r)^{\w_r}\tau_r + \cO[(z_0-z_r)^{\w_r+1}] 
\, .
\label{odd cofactor limit}
\eeq
We show below that this can be understood as the limit in which a flowed version of the worldsheet identity operator fuses with $V^{\w_r}_{j_r}$. Note that $\tau_r$ vanishes precisely when $y_r$ is the local coefficient of $\Gamma_\varepsilon$ at $z_r$.

When $p_\varepsilon$ and $q_\varepsilon$ are coprime, Eq.~\eqref{extra critical points} with $D = N_1$ shows that the map $\Gamma_\varepsilon$ has $n-3$ critical points besides the insertion points. For $n = 3$ and $\Omega\geq2\w_{\max}+1$ it is thus the covering map of \cite{Lunin:2001pw,Bufalini:2022toj}.
\footnote{At the lower end of the range, $\Omega = 2\w_{\max}-1$, i.e.~$\w_n
= 1 + \sum_{i<n}\w_i$, the pair $\varepsilon$ is proportional to $e_c$ of Eq.~\eqref{def ec}, whose map is the constant $x_n$. This is the case $d = 1$ of Section~\ref{sec: edge maps}. The construction below still applies.}
In contrast with the even case, where a solution of degree $N$ requires $\tau_{\Bw} = 0$, for $n\geq4$ this map exists for generic insertion points. However, it has $n-3$ additional critical points and fixed local coefficients, so that it cannot accommodate generic values of the $y_i$.

\subsection{The pencil of an empty point}
\label{sec: odd space}
\label{sec: odd planes}

Let us now raise the degree by one unit, as in Section~\ref{sec: one degree higher}, keeping the additional point. The solutions of degree $N_1+1$ of Eq.~\eqref{linear system} with $p(z_0) = x_0\,q(z_0)$ form the pencil of the charges $(\Bw,1)$, whose determinant is $\hat\tau = \tau_{(\Bw,1)}(x_0,z_0)$.
We take $(x_0,z_0)$ away from the graph of $\Gamma_\varepsilon$, so that $\hat\tau\neq0$. Multiplying $\varepsilon$ by $z-z_0$ does not lower the order of vanishing of $p-x_iq$ at the $z_i$, and gives a pair that vanishes at $z_0$. We can thus use the basis
\beq
e_s = s\,e_1 + e_2 \, , \qquad e_1 = (z-z_0)\,\varepsilon \, ,
\label{odd plane basis}
\eeq
with $e_2$ any other member\footnote{As in the even case, nothing below depends on this choice of basis. Taking this $e_1$ is practical because this is where the deflowed current will see an additional operator, see Section~\ref{sec: odd current}.}. The member $s = \infty$ has the map $\Gamma_\varepsilon$ for any $(x_0,z_0)$. Roughly speaking, it is the member that does not see the additional unit of charge. The area form is $R = (z-z_0)\,(p_\varepsilon q_2 - p_2q_\varepsilon)$, where the second factor vanishes to order $\w_i$ at each $z_i$ and has degree $\Omega$, so that
\beq
R=  C(z-z_0)\prod_{i=1}^n(z-z_i)^{\w_i} \, ,
\label{odd W area}
\eeq
with $C\neq0$ by the arguments in Section~\ref{sec: area form}. Since $\varepsilon$ does not depend on $(x_0,z_0)$, we can always  rescale $e_2$ so that $C$ does not depend on $(x_0,z_0)$ either.

At $z_0$ all members have a unit of ramification, $\Gamma_s(z) = x_0 + a_0(s)\,(z-z_0) + \cO[(z-z_0)^2]$, with $a_0(s) = (p_s-x_0q_s)'(z_0)/q_s(z_0)$. Since all members have  $q_s(z_0) = q_2(z_0)$, the local coefficient $a_0(s)$ is linear in $s$. It only diverges at the vertical member $s = \infty$. By Eq.~\eqref{odd cofactor point}, the coefficient of $s$ in the numerator $(p_s-x_0q_s)'(z_0)$ is $\hat\tau$, so that the slope is $\hat\tau/q_2(z_0)$, while Eq.~\eqref{jacobian} at $z_0$ gives $C\pi_0/q_2(z_0)^2$. Eliminating $q_2(z_0)$, we get
\beq
a_0(s) = a_0(0) + a_0'\,s \, , \qquad a_0' = \frac{\hat\tau^2}{C\,\pi_0} \, , \qquad \pi_0 = \prod_{i=1}^n(z_0 - z_i)^{\w_i} \, .
\label{odd a0}
\eeq

On the other hand, each operator again selects one member of the pencil, through its local coefficient \eqref{def A}. Since $p_\varepsilon - x_iq_\varepsilon$ vanishes to order $\w_i$ at $z_i$, multiplying $\varepsilon$ by $z-z_0$ simply leads to an additional factor $z_i-z_0$ to the coefficient of $(z-z_i)^{\w_i}$ and the value of $q_\varepsilon$ at $z_i$. In the basis \eqref{odd plane basis}, the condition $a_i(\xi_i) = y_i$ is  linear in $\xi_i$, and gives
\beq
\xi_i = -\frac{[p_2-x_iq_2]_{\w_i}(z_i) - y_i\,q_2(z_i)}{(z_i-z_0)\,\tau_i} \, , \qquad \tau_i = q_\varepsilon(z_i)\,\big(y_i^\varepsilon - y_i\big) \, ,
\label{odd slopes}
\eeq
where $y_i^\varepsilon$ is the local coefficient of $\Gamma_\varepsilon$ at $z_i$, and $\tau_i$ defined as in Eq.~\eqref{def tau_r} but for the operator $V^{\w_i}_{j_i}$. For $e_1$ and $e_2$, Eq.~\eqref{pq identity} reads $[p_\varepsilon-x_iq_\varepsilon]_{\w_i}(z_i)\,q_2(z_i) - [p_2-x_iq_2]_{\w_i}(z_i)\,q_\varepsilon(z_i) = C\pi_i$, with $\pi_i = \prod_{\ell\neq i}z_{i\ell}^{\w_\ell}$ since the factors $(z_i-z_0)$ on both sides cancel. This leads to the  Jacobians
\beq
\frac{d\xi_i}{dy_i} = \frac{\gamma_i'}{z_i-z_0} \, , \qquad \gamma_i' \equiv \frac{C\,\pi_i}{\tau_i^2} \, ,
\label{mark jacobian}
\eeq
where $\gamma_i'$ does not depend on $(x_0,z_0)$. 

\begin{figure}[t]
\centering
\begin{tikzpicture}
\begin{axis}[width=11cm,height=6.6cm,xmin=-1.75,xmax=1.85,ymin=-0.25,ymax=1.8,axis lines=left,
  xlabel={$z$},ylabel={$g$},tick label style={font=\scriptsize},label style={font=\small},samples=2,
  domain=-1.75:1.85,axis line style={pencilink},every tick/.style={pencilink},
  xtick={-1,-0.45,0,1},xticklabels={$z_3$,$z_0$,$z_1$,$z_2$},ytick=\empty]
\addplot[pencilblue,thick] {1.35 - 1.88889*(x+0.45)};
\addplot[pencilblue,thick] {1.35 - 0.37931*(x+0.45)};
\addplot[pencilblue,thick] {1.35 + 1.36364*(x+0.45)};
\draw[pencilblue,thick,dotted] (axis cs:-0.45,-0.25) -- (axis cs:-0.45,1.8);
\addplot[pencilorange,thick] {0.5 + 0.3*x};
\addplot[pencilorange,thick] {0.5 - 0.1*x};
\draw[pencilorange,thick,dotted] (axis cs:0,-0.25) -- (axis cs:0,1.8);
\addplot[pencilgray,dashed] {0.7 + 0.1*x};
\addplot[only marks,mark=*,mark size=2.6pt,pencilblue] coordinates {(-0.45,1.35)};
\addplot[only marks,mark=*,mark size=2.4pt,pencilgreen] coordinates {(0,0.5) (1,0.8) (-1,0.6)};
\node[pencilblue,font=\scriptsize,anchor=west] at (axis cs:-0.40,1.39) {$P$};
\node[pencilgreen,font=\scriptsize,anchor=north east] at (axis cs:-0.03,0.45) {$P_1$};
\node[pencilgreen,font=\scriptsize,anchor=north] at (axis cs:1.0,0.73) {$P_2$};
\node[pencilgreen,font=\scriptsize,anchor=north west] at (axis cs:-0.97,0.55) {$P_3$};
\node[pencilblue,font=\scriptsize,anchor=west] at (axis cs:-0.43,-0.12) {$V_{\frac k2}$};
\node[pencilorange,font=\scriptsize,anchor=west] at (axis cs:0.03,1.68) {$V_{\frac k2-j_1}$};
\end{axis}
\end{tikzpicture}
\caption{Schematic picture of odd parity with $n = 3$ in terms of the marks, restricted to real values. The solutions of degree $\frac12(\Omega+1)$ are the lines of the plane $(z,g)$, and each operator selects the lines through its mark $P_i$ (green). The lines through an arbitrary point $P$ (blue) form the pencil of the empty point $z_0$, which sees the identity at the vertical line as a primary of spin $\frac k2$, see Section~\ref{sec: odd current}. The lines through $P_1$ (orange) form the pencil of $V^{\w_1}_{j_1}(x_1,y_1,z_1)$, which sees this operator at the vertical line with spin $\frac k2-j_1$, see Section~\ref{sec: odd fusion}. The dashed line through $P_2$ and $P_3$ misses $P_1$, so that no map has the three local coefficients.}
\label{fig: odd lines}
\end{figure}
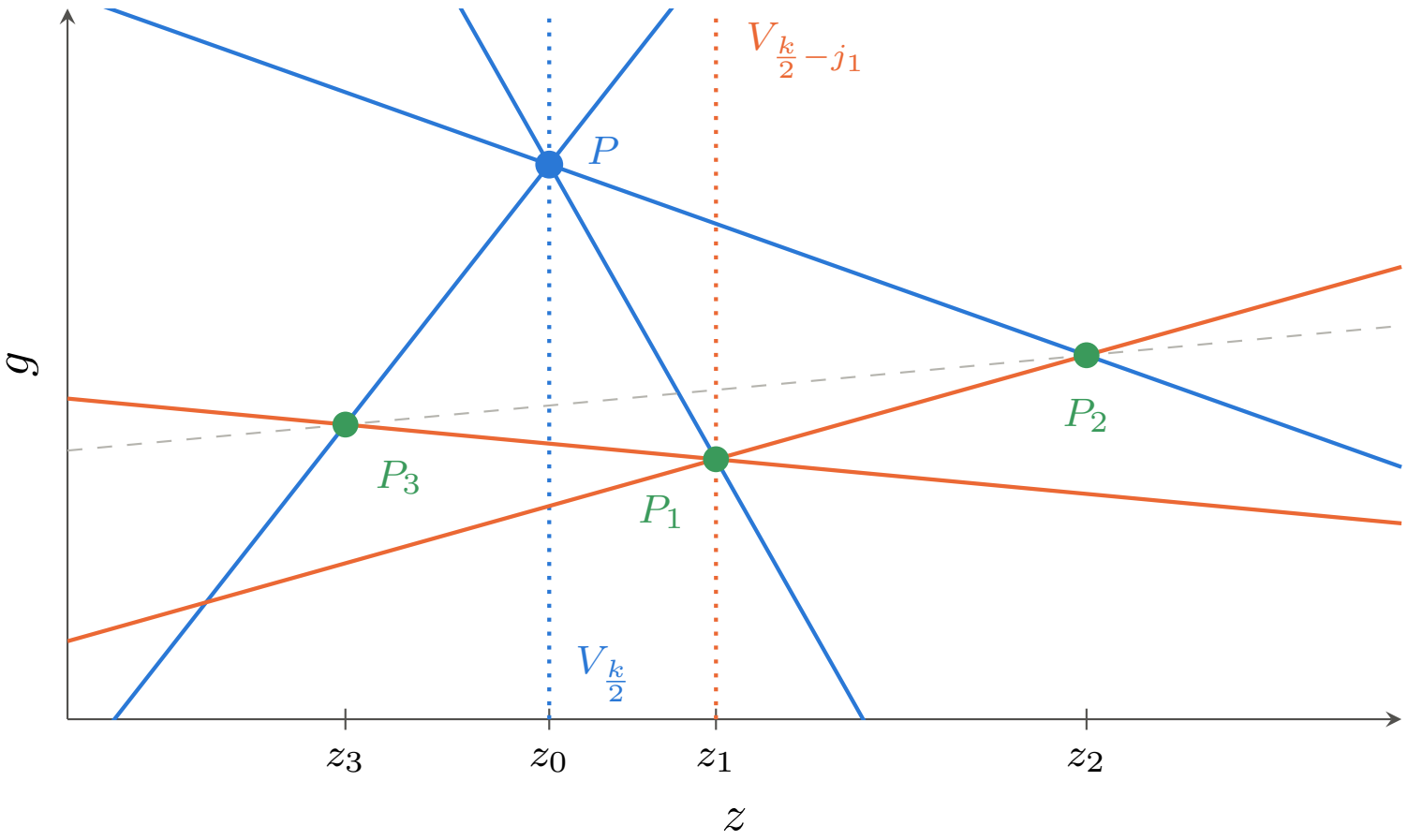

This has a simple geometric interpretation, which we will only use as a source of intuition. Without the condition at $z_0$, the solutions of degree $N_1+1$ of the linear system Eq.~\eqref{linear system} form a three-dimensional space, spanned by $\varepsilon$, $z\,\varepsilon$ and one more solution $\hat e = (\hat{p},\hat{q})$, normalized as in Eq.~\eqref{odd W area}. We can represent a generic solution $c\,\hat e + (a+bz)\,\varepsilon$ as the line $c\,g = a+bz$ in an auxiliary plane with coordinates $(z,g)$. Its local coefficient at $z_i$ is $y_i$ if and only if
\beq
a + b\,z_i = c\,\gamma_i \, , \qquad \gamma_i = -\frac{\hat q(z_i)\,\big(\hat y_i - y_i\big)}{\tau_i} \, ,
\label{def mark}
\eeq
with $\hat y_i$ the local coefficient of $\hat e$ at $z_i$, i.e.~if and only if the line passes through the point $P_i = (z_i,\gamma_i)$, which we call the \textit{mark} of $V^{\w_i}_{j_i}(x_i,y_i,z_i)$. Going back to our pencil and writing $e_2 = \hat e + g_0\,\varepsilon$, the member $e_s$ is thus identified as a line of the form $g = g_0 + s\,(z-z_0)$. The pencil of the point is thus the set of lines through $P = (z_0,g_0)$, labeled by their slope, and each operator selects the one through its mark, with $\xi_i = (\gamma_i-g_0)/(z_i-z_0)$, see Figure~\ref{fig: odd lines}. Eq.~\eqref{odd slopes} then implies that the mark is a Möbius function of $y_i$, with $d\gamma_i/dy_i = \gamma_i'$ by Eq.~\eqref{mark jacobian}. In particular, a map with all the local coefficients $y_i$ exists if and only if the $n$ marks lie on a single line, a condition of codimension $n-2$.

\begin{example}
Let us go back to the frame of Eq.~\eqref{pencil 1111}, with $\Bx = (0,1,\infty,x_4)$ and $\Bz = (0,1,\infty,z_4)$, and add one unit of spectral flow at $z_1$, i.e.~$\Bw = (2,1,1,1)$. Hence $\Omega = 5$ and $N_1 = 2$. We already know the solution of degree two, since it is the member $\xi_1(0)$ of the pencil \eqref{pencil 1111}. Normalized as in Eq.~\eqref{odd cofactor}, it reads
\beq
p_\varepsilon(z) = x_4(z_4-1)\,z^2 \, , \qquad q_\varepsilon(z) = z_4(x_4-z_4) + (z_4^2-x_4)\,z \, ,
\label{eps 2111}
\eeq
and its map has a single additional critical point, at $z = 2z_4(x_4-z_4)/(x_4-z_4^2)$. The determinants \eqref{def tau_r} are linear in the $y_i$,
\begin{align}
\tau_1 &= x_4(z_4-1) - z_4(x_4-z_4)\,y_1 \, , & \tau_2 &= 2x_4z_4 - x_4 - z_4^2 - x_4(z_4-1)\,y_2 \, , \nn\\
\tau_3 &= z_4^2 - x_4 - x_4(z_4-1)\,y_3 \, , & \tau_4 &= x_4(x_4-2z_4+z_4^2) - z_4^2(z_4-1)\,y_4 \, ,
\label{tau 2111}
\end{align}
and each of them vanishes when $y_i$ is the local coefficient of $\Gamma_\varepsilon$ at $z_i$, while Eq.~\eqref{odd cofactor point} gives
\beq
\hat\tau = x_4(z_4-1)\,z_0^2 - x_0\big[z_4(x_4-z_4) + (z_4^2-x_4)\,z_0\big] \, .
\eeq

Besides $e_1 = (z-z_0)\,\varepsilon$, the pencil of the point needs one more member. A convenient solution of degree three is $\hat e = z\,(z-z_4)\,(z,1)$, whose map is the identity, since the factor $z\,(z-z_4)$ provides the missing orders at $z_1 = 0$ and at $z_4$. We take $e_2 = \hat e + g_0\,\varepsilon$, where the condition $p(z_0) = x_0\,q(z_0)$ fixes
\beq
g_0 = \frac{z_0\,(z_0-z_4)\,(x_0-z_0)}{\hat\tau} \, .
\label{g0 2111}
\eeq
This basis is normalized as in Eq.~\eqref{odd W area}, with $C = z_4(x_4-z_4)$, since $p_\varepsilon\hat q - \hat p\,q_\varepsilon = C\,z^2(z-1)(z-z_4)$, and Eq.~\eqref{odd a0} gives $a_0' = \hat\tau^2/(C\pi_0)$, with $\pi_0 = z_0^2(z_0-1)(z_0-z_4)$.

Each operator selects one member. Since the border rows \eqref{border row} are linear, the condition $\cB_i(e_s) = 0$ reads $\cB_i(\hat e) + \big(g_0 + (z_i-z_0)\,s\big)\,\tau_i = 0$ at the finite points, while at infinity the factor $z_i-z_0$ is replaced by one and $g_0$ drops out. This gives
\begin{align}
\xi_1 &= \frac{g_0 - z_4/\tau_1}{z_0} \, , & \xi_2 &= \frac{(z_4-1)(1-y_2)/\tau_2 - g_0}{1-z_0} \, , \nn\\
\xi_3 &= \frac{y_3-1}{\tau_3} \, , & \xi_4 &= \frac{z_4(x_4-z_4)/\tau_4 - g_0}{z_4-z_0} \, ,
\label{xi point 2111}
\end{align}
as in Eq.~\eqref{odd slopes}. Each $\xi_i$ diverges when $\tau_i = 0$, and the operator then selects the vertical member $e_1$, whose map is $\Gamma_\varepsilon$. By Eq.~\eqref{mark jacobian}, the Jacobians are
\beq
\frac{d\xi_i}{dy_i} = \frac{\gamma_i'}{z_i-z_0} \quad (i = 1,2,4) \, , \qquad \frac{d\xi_3}{dy_3} = \gamma_3' \, , \qquad \gamma_i' = \frac{C\,\pi_i}{\tau_i^2} \, ,
\eeq
with $\pi_1 = z_4$, $\pi_2 = 1-z_4$, $\pi_3 = -1$ and $\pi_4 = z_4^2(z_4-1)$.

The numerators of Eq.~\eqref{xi point 2111} are given by the marks \eqref{def mark}. For the above $\hat e$, $\gamma_i = -\cB_i(\hat e)/\tau_i$ gives
\beq
\gamma_1 = \frac{z_4}{\tau_1} \, , \qquad \gamma_2 = \frac{(z_4-1)(1-y_2)}{\tau_2} \, , \qquad \gamma_3 = \frac{y_3-1}{\tau_3} \, , \qquad \gamma_4 = \frac{z_4(x_4-z_4)}{\tau_4} \, ,
\label{marks 2111}
\eeq
so that
\beq
\xi_i = \frac{\gamma_i-g_0}{z_i-z_0} \quad (i = 1,2,4) \, , \qquad \xi_3 = \gamma_3 \, .
\label{xi marks 2111}
\eeq
The marks do not depend on $(x_0,z_0)$, since neither $\hat e$ nor the $\tau_i$ do, and $d\gamma_i/dy_i = \gamma_i'$. The empty point thus only enters Eq.~\eqref{xi marks 2111} through $z_0$ and $g_0$. Geometrically, $\xi_i$ is the slope of the line joining $P = (z_0,g_0)$ to the mark $P_i = (z_i,\gamma_i)$, see Figure~\ref{fig: odd lines}, and moving the empty point only moves $P$. The marks also tell us when a map of degree three with $\Gamma(z) = x_i + y_i\,(z-z_i)^{\w_i} + \cdots$ at all four insertion points exists. By Eq.~\eqref{def mark}, such a map is a line through $P_1$, $P_2$ and $P_4$ whose slope is $\gamma_3$, so that it exists if and only if
\beq
\gamma_2-\gamma_1 = \gamma_3 \, , \qquad \gamma_4-\gamma_1 = z_4\,\gamma_3 \, ,
\label{collinear 2111}
\eeq
namely $n-2 = 2$ conditions, which do not involve the empty point. We come back to this example in Section~\ref{sec: odd identity}.
\end{example}
\subsection{The deflowed current and stress tensor at the empty point}
\label{sec: odd current}

Near the insertion points the deflowed current  of our pencil, defined as in Eq.~\eqref{deflowed current}, behaves as in Section~\ref{sec: pencil current}. The new feature is the point $z_0$, where the members have a unit of ramification but no operator is inserted. There Eq.~\eqref{composition} holds with $\w = 1$, and the current of the map $\Gamma_y = x_0 + y(z-z_0)$ reads\footnote{The subscript $0$ refers to the point $z_0$, not to a mode. Modes carry a second index, as in $\Jt^+_{0,-1}$ below.}
\beq
\Jt^+_0(z) = (z-z_0)\,J^+(z) \, , \qquad \Jt^3_0(z) = J^3(x_0,z) - \frac{k}{2\,(z-z_0)} \, , \qquad \Jt^-_0(z) = \frac{J^-(x_0,z)}{z-z_0} \, , 
\label{Jt 0}
\eeq
to be compared with Eq.~\eqref{single deflowed components}. However, the currents are regular at $z_0$, hence $\Jt^+_0$ vanishes there, $\Jt^3_0$ has residue $-\frac k2$, and the residue $G(x_0;z_0)$ of $\Jt^-_0$ is \textit{not} fixed by the local Ward identities. By Eqs.~\eqref{composition} and \eqref{odd a0},
\beq
\Res_{z=z_0}\vevdots{\Jt(s;z)} = k\,s\vev{\cdots} + u_0 \, , \qquad u_0 = \frac{k\,a_0(0)\vev{\cdots} + G(x_0;z_0)}{a_0'} \, .
\label{odd residue z0}
\eeq
Note that on the RHS of Eq.~\eqref{odd residue z0} there is no term proportional to $s^2$. By Eq.~\eqref{covariance}, a primary of spin $j$ at any finite member $\xi$ contributes $\cD_\xi(s) = (s-\xi)^2\,\partial_\xi - 2j\,(s-\xi)$, which is quadratic in $s$ and vanishes at $s = \xi$. This tells us that the deflowed current behaves at $(x_0,z_0)$ as if a primary operator selecting the member with $s = \infty$ was inserted there. In the coordinate $t = -1/s$, where the vertical member sits at $t = 0$, Eq.~\eqref{covariance} with $a(t) = -1/t$ maps a residue $A_1\,s^2 + A_2\,s + A_3$ to $t^2\big(A_1\,t^{-2} - A_2\,t^{-1} + A_3\big) = A_1 - A_2\,t + A_3\,t^2$, which vanishes at $t = 0$ if and only if $A_1 = 0$. For Eq.~\eqref{odd residue z0} we have $A_1 = 0$, $A_2 = k\vev{\cdots}$ and $A_3 = u_0$, giving 
\beq
t^2\,\Res_{z=z_0}\vevdots{\Jt(-1/t;z)} = t^2\,u_0 - k\,t\vev{\cdots} \, .
\label{primary at infinity}
\eeq
For a primary of spin $j$ at $t = 0$, Eq.~\eqref{covariance} leads to $\cD_0(t)\vev{\cdots} = t^2\,\partial_\xi\vev{\cdots} - 2j\,t\vev{\cdots}$ instead, where $\partial_\xi$ is the derivative with respect to its position, evaluated at $\xi = 0$. The terms linear in $t$ agree for $j = \frac k2$, and the terms in $t^2$ agree with $u_0$ in place of $\partial_\xi\vev{\cdots}$. We conclude that the deflowed current sees the empty point as if there was an additional insertion of an unflowed primary of spin $\frac k2$ located at $s=\infty$. Note, however, that $u_0$ is not a derivative of the correlator. It contains the residue $G(x_0;z_0)$ of $\Jt^-_0$, which the local Ward identities leave undetermined, and it will be fixed by the global Ward identities below.

The regularity of the currents at $z_0$ has a further consequence. In the basis \eqref{odd plane basis}, $p_s = s\,(z-z_0)\,p_\varepsilon + p_2$ and $q_s = s\,(z-z_0)\,q_\varepsilon + q_2$, and by Eq.~\eqref{odd W area} the coefficient of $s^2$ in Eq.~\eqref{deflowed current explicit} is
\beq
\Jt^+(z) = \frac{z-z_0}{C\prod_i(z-z_i)^{\w_i}}\Big[q_\varepsilon^2\,J^- - 2\,p_\varepsilon q_\varepsilon\,J^3 + p_\varepsilon^2\,J^+ + k\,\big(p_\varepsilon'q_\varepsilon - p_\varepsilon q_\varepsilon'\big)\Big] \, .
\label{odd Jt plus}
\eeq
The bracket is regular at $z_0$, hence $\vevdots{\Jt^+(z)}$ vanishes at $z_0$. In terms of the modes of Eq.~\eqref{Jt 0}, this is the statement $\Jt^+_{0,-1}\Id = J^+_0\Id = 0$, where we used the worldsheet identity operator since the point $(x_0,z_0)$ is empty. This statement can also be understood as follows. For a primary of spin $j$ at $s = \infty$, Eq.~\eqref{JJ OPE} gives
\beq
\Jt^-_1\,\Jt^+_{-1}|j\rangle = (k-2j)\,|j\rangle \, ,
\eeq
so that $\Jt^+_{-1}|j\rangle$ is a null vector, which can consistently be set to zero, precisely for $j = \frac k2$. Indeed, we have found that the empty point is seen as an insertion of the operator $V_{\frac{k}{2}}$, which has a null descendant, as used originally in \cite{Fateev,Maldacena:2001km}. It is important to stress that nothing was actually inserted at $z_0$. The condition $\Gamma(z_0) = x_0$ assigns a unit of spectral flow to the empty point, and in this sector the identity is a primary of spin $\frac k2$, by the series identification \eqref{series id} with $\w = j = 0$, which gives Eq.~\eqref{flowed identity}. We now show that a similar conclusion holds for the deflowed stress tensor.

Consider the operator $\Tt(z)$, i.e.~the Sugawara tensor of $\Jt(s;z)$, which is related to $T(z)$ by Eq.~\eqref{T vs Tt}. Since the pencil of the point is the pencil of the charges $(\Bw,1)$, Eq.~\eqref{K explicit} also applies at $z_0$, with $\w_0 = 1$. In our basis \eqref{odd plane basis}, $K$ has a simple pole there with residue $a_0(s)/a_0' = s + a_0(0)/a_0'$, so that $K^+$ is regular, $K^3$ has residue $-\frac12$, and $\det K$ has a double pole with coefficient $-\frac14$. In Eq.~\eqref{T vs Tt}, $T$ is regular at $z_0$, since nothing is inserted there, and so is $K^-\Jt^+$, by Eq.~\eqref{odd Jt plus}. Using Eq.~\eqref{odd residue z0} for the residue of $\Jt^3$, we get
\beq
\vevdots{\Tt(z)} = -\frac{k}{4\,(z-z_0)^2}\vev{\cdots} + \cO[(z-z_0)^{-1}] \, .
\label{odd Tt z0}
\eeq
This is the correct double pole for a primary of weight $\Delta\of{\frac k2} = -\frac k4$.
Accordingly, by Eq.~\eqref{L0 y basis} with $\w = 1$ and $j = \frac k2$, $V^1_{\frac k2}(x,y,z)$ has $L_0 = \Delta\of{\frac k2} - \big(y\partial_y + \frac k2\big) - \frac k4$. In the limit \eqref{flowed identity}, where $V^1_{\frac k2}(x,y,z)\sim |y|^{-2k}$, $y\partial_y$ acts as $-k$, and we get $L_0 = 0$, as we should.

\subsection{Ward identities and KZ equations for odd $\Omega$}
\label{sec: odd identity}

We can now solve the local Ward identities and the KZ equations as in Section~\ref{sec: ward}, with $\hat\cP$, i.e.~Eq.~\eqref{def cP} with $\hat\tau = \tau_{(\Bw,1)}$, in the role of $\cP_{\Bw}$. At fixed $\Bx$, $\Bz$ and $(x_0,z_0)$ each $\xi_i$ only depends on $y_i$, hence we may write
\beq
\vev{\prod_{i=1}^nV^{\w_i}_{j_i}(x_i,y_i,z_i)} = \cN(0)\,\Bigg|\hat\cP^{-k}\,(a_0')^{\frac k2}\prod_{i=1}^n\of{\frac{d\xi_i}{dy_i}}^{j_i}\Bigg|^2\hat\Phi(\Bxi;\Bx,\Bz) \, ,
\label{odd F plane}
\eeq
for some function $\hat\Phi$, which, for the moment, may also depend on $\Bx$ and $(x_0,z_0)$. The constant $\cN(0)$ of Eq.~\eqref{flowed identity} and the factor $(a_0')^{\frac k2}$, which does not depend on the $y_i$, are included for later convenience. 

As in Eq.~\eqref{deflowed insertion solved}, and by Eq.~\eqref{odd residue z0} at $z_0$, the insertion of the deflowed current constructed in the previous section reads
\begin{align}
\vevdots{\Jt(s;z)} = \cN(0)\,\Bigg|\hat\cP^{-k}\,(a_0')^{\frac k2}\prod_{i=1}^n\of{\frac{d\xi_i}{dy_i}}^{j_i}\Bigg|^2 \bigg[\sum_{i=1}^n\frac{\cD_{\xi_i}(s)\,\hat\Phi}{z-z_i} + \frac{k\,s\,\hat\Phi + \hat u}{z-z_0}\bigg] \, ,
\label{odd insertion plane}
\end{align}
where $\hat u$ is $u_0$ divided by the prefactor. As in Eq.~\eqref{global Ward y}, the coefficient of $1/z$ at large $z$ must vanish, so that
\beq
\sum_{i=1}^n\cD_{\xi_i}(s)\,\hat\Phi + k\,s\,\hat\Phi + \hat u = 0 \qquad \text{for all } s \, .
\label{odd Ward plane}
\eeq
The coefficient of $s^0$ thus fixes 
\beq
\hat u = -\sum_{i=1}^n\big(\xi_i^2\,\partial_{\xi_i} + 2j_i\,\xi_i\big)\hat\Phi \, .
\label{odd uP}
\eeq
Together with Eq.~\eqref{odd residue z0}, this fixes $G(x_0;z_0)$. The coefficients of $s^2$ and $s$ are the global Ward identities of an unflowed $(n+1)$-point function involving a primary of spin $\frac k2$ at $s = \infty$, namely translations and dilatations. 
Since the coefficient of $s^0$ is used to fix $\hat u$, $\hat\Phi$ is subject to one global Ward identity less than in Section~\ref{sec: ward}. There is, however, an additional null-vector constraint. Eq.~\eqref{odd Jt plus} states that $\vevdots{\Jt^+(z)}$, the coefficient of $s^2$ in $\vevdots{\Jt(s;z)}$, vanishes at $z_0$. Since $\cD_{\xi_i}(s) = s^2\,\partial_{\xi_i} + \cO(s)$ and the empty point does not contribute to this coefficient, we find that $\hat{\Phi}$ must satisfy 
\beq
\sum_{i=1}^n\frac{\partial_{\xi_i}\hat\Phi}{z_0 - z_i} = 0 \, .
\label{null plane}
\eeq

The dependence on the boundary points follows as in Section~\ref{sec: x dependence}, and we only describe what is new. On the one hand, by Eqs.~\eqref{J plus chi} and \eqref{odd insertion plane}, Eq.~\eqref{G plus} acquires the contribution of the empty point,
\begin{align}
G^+(z) = {}& \cN(0)\,\Bigg|\hat\cP^{-k}\,(a_0')^{\frac k2}\prod_{\ell'=1}^n\of{\frac{d\xi_{\ell'}}{dy_{\ell'}}}^{j_{\ell'}}\Bigg|^2\bigg[\sum_{\ell=1}^n\frac{\big(\chi_\ell\,\partial_{\xi_\ell} + j_\ell\,\partial_{\xi_\ell}\chi_\ell\big)\hat\Phi}{z-z_\ell} \nn\\
& + \frac{\chi^+(z)\,\hat u + k\,\chi^3(z)\,\hat\Phi}{z-z_0}\bigg] - k\,W(z)\vev{\cdots} \, .
\label{odd G plus z0}
\end{align}
At $z_0$, where nothing is inserted, $G^+$ must be regular, which is equivalent to Eq.~\eqref{null plane} \footnote{At $z_0$, the $\chi_\ell$ of Eq.~\eqref{chi l} share the residue $q_2(z_0)^2/(C\pi_0)$, since $q_s(z_0) = q_2(z_0)$, and $\chi^+(z_0) = 0$. The term $k\chi^3\hat\Phi/(z-z_0)$ cancels against $-kW\vev{\cdots}$, whose residue is $-k\chi^3(z_0)\vev{\cdots}$.}. At $z_i$, the residue of Eq.~\eqref{odd G plus z0} is given by Eq.~\eqref{Res G plus}, with the prefactor of Eq.~\eqref{odd F plane}, plus the contribution from the term with $z-z_0$ in the denominator, where Eq.~\eqref{tau x} still holds for $\hat\cP$, since the pencil of the point is that of the charges $(\Bw,1)$. On the other hand, the derivative of Eq.~\eqref{odd F plane} with respect to $x_i$ (taken at fixed $\By$, $\Bz$ and $(x_0,z_0)$) acts as in Section~\ref{sec: x dependence}, and in addition on $(a_0')^{\frac k2}$. The important difference is that the sum with $\varphi_i$ no longer vanishes. Indeed, $\varphi_i$ is quadratic, and the coefficients of $s^2$, $s$ and $s^0$ in Eq.~\eqref{odd Ward plane} give
\beq
\sum_{\ell=1}^n\big(\varphi_i(\xi_\ell)\,\partial_{\xi_\ell} + j_\ell\,\varphi_i'(\xi_\ell)\big)\hat\Phi = \frac k2\,\varphi_i'(0)\,\hat\Phi - \frac12\,\varphi_i''(0)\,\hat u \, ,
\label{odd motion term}
\eeq
i.e.~minus the action of $\varphi_i$ on the empty point. In order to evaluate it, we need the coefficients of $s$ and $s^2$ in $\varphi_i$, which follow from the motion of the empty point itself. Since Eq.~\eqref{motion x} only involves the pencil, it also holds at $\ell = 0$ for any member $\xi_0$, with the derivative taken at fixed $a_0(\xi_0)$. By Eq.~\eqref{odd a0}, its left-hand side, $-\partial_{x_i}a_0(0)/a_0' - \xi_0\,\partial_{x_i}\log a_0'$, is linear in $\xi_0$, leading to 
\beq
\varphi_i(s) = \varphi_i(0) + \of{2\Res_{z=z_i}\frac{\chi^3(z)}{z-z_0} - \partial_{x_i}\log a_0'}s - \of{\Res_{z=z_i}\frac{\chi^+(z)}{z-z_0}}s^2 \, .
\label{odd phi}
\eeq
Inserting this in Eq.~\eqref{odd motion term}, we obtain
\beq
\sum_{\ell=1}^n\big(\varphi_i(\xi_\ell)\,\partial_{\xi_\ell} + j_\ell\,\varphi_i'(\xi_\ell)\big)\hat\Phi = \Res_{z=z_i}\frac{\chi^+(z)\,\hat u + k\,\chi^3(z)\,\hat\Phi}{z-z_0} - \frac k2\,\partial_{x_i}\log a_0'\;\hat\Phi \, .
\eeq
The first term coincides with the residue at $z_i$ of the term with $z-z_0$ in the denominator in Eq.~\eqref{odd G plus z0}, and the second one cancels the derivative of $(a_0')^{\frac k2}$. In particular, the unknown $\hat u$ drops out. Comparing these two results, we conclude that, as in the even case,
\beq
\Res_{z=z_i}G^+ = \partial_{x_i}\vev{\cdots} \quad \Leftrightarrow \quad \partial_{x_i}\hat\Phi = 0 \, ,
\eeq
at fixed $\Bxi$ and $(x_0,z_0)$. An analogous computation applies to the derivative with respect to $x_0$. In this case both sides vanish by Eq.~\eqref{null plane}. Since the correlator does not depend on $x_0$, this means that $\hat\Phi$ does not depend on $x_0$ at fixed $\Bxi$.

The dependence on the worldsheet insertion points follows from Eq.~\eqref{KZ flowed}, evaluated with Eq.~\eqref{T vs Tt} as in Section~\ref{sec: KZ}. By Eqs.~\eqref{odd residue z0} and \eqref{primary at infinity}, the empty point enters the insertion of two deflowed currents as a primary of spin $\frac k2$ at $s = \infty$, with $\cD^-_0\hat\Phi = \hat u$. The residue \eqref{Tt residue} of $\Tt$ at $z_i$ thus acquires a term from the empty point,
\beq
\Res_{z=z_i}\vevdots{\Tt(z)} = \cN(0)\,\Bigg|\hat\cP^{-k}\,(a_0')^{\frac k2}\prod_{\ell'=1}^n\of{\frac{d\xi_{\ell'}}{dy_{\ell'}}}^{j_{\ell'}}\Bigg|^2\frac{1}{k-2}\bigg[\sum_{\ell\neq i}\frac{\Omega_{i\ell}}{z_i-z_\ell} + \frac{\Omega_{i0}}{z_i-z_0}\bigg]\hat\Phi \, ,
\label{odd Tt residue}
\eeq
with $\Omega_{i0}$ built as in Eq.~\eqref{def Omega}, while $\cD^+_0\hat\Phi = 0$, $\cD^3_0\hat\Phi = -\frac k2\,\hat\Phi$ and $\cD^-_0\hat\Phi = \hat u$. By Eq.~\eqref{odd Ward plane}, $\cD^a_0\hat\Phi = -\sum_{\ell=1}^n\cD^a_\ell\hat\Phi$, so that $\Omega_{i0}\hat\Phi = -\sum_{\ell=1}^n\Omega_{i\ell}\hat\Phi$, where $\Omega_{ii} = -2j_i(j_i-1)$ is the Casimir. In particular, $\hat u$ drops out. Similarly, the term of Eq.~\eqref{T vs Tt} linear in $\Jt$ reads
\begin{align}
&\vevdots{\big(K^+\Jt^- + K^-\Jt^+ - 2K^3\Jt^3\big)(z)} = {} \cN(0)\,\Bigg|\hat\cP^{-k}\,(a_0')^{\frac k2}\prod_{\ell'=1}^n\of{\frac{d\xi_{\ell'}}{dy_{\ell'}}}^{j_{\ell'}}\Bigg|^2 \nn\\
& \hspace{2cm} \times \bigg[\sum_{\ell=1}^n\frac{\big(K_\ell\,\partial_{\xi_\ell} + j_\ell\,\partial_{\xi_\ell}K_\ell\big)\hat\Phi}{z-z_\ell}+ \frac{K^+(z)\,\hat u + k\,K^3(z)\,\hat\Phi}{z-z_0}\bigg] \, ,
\label{odd Q insertion}
\end{align}
while the residue of $\det K$ is given by Eq.~\eqref{tau z} with $\cP_{\Bw}$ replaced by $\hat\cP$. On the other hand, the derivative of Eq.~\eqref{odd F plane} with respect to $z_i$ is given by Eq.~\eqref{dz correlator}, with the prefactor of Eq.~\eqref{odd F plane}, plus the derivative of $(a_0')^{\frac k2}$, but this time the sum with $\psi_i$ does not vanish. Eq.~\eqref{motion z} at $\ell = 0$ gives Eq.~\eqref{odd phi} for $\psi_i$, with $K$ in place of $\chi$ and $-\partial_{z_i}$ in place of $\partial_{x_i}$, leading to 
\beq
\frac k2\,\psi_i'(0)\,\hat\Phi - \frac12\,\psi_i''(0)\,\hat u = \Res_{z=z_i}\frac{K^+(z)\,\hat u + k\,K^3(z)\,\hat\Phi}{z-z_0} + \frac k2\,\partial_{z_i}\log a_0'\;\hat\Phi \, .
\eeq
The first term coincides with the contribution of the empty point to the term linear in $\Jt$, and the second one cancels the derivative of $(a_0')^{\frac k2}$. Comparing the two results, we conclude that the correlator satisfies Eq.~\eqref{KZ flowed} at $z_i$ if and only if
\beq
(k-2)\,\partial_{z_i}\hat\Phi = \sum_{\ell=0,\ell\neq i}^n\frac{\Omega_{i\ell}\,\hat\Phi}{z_i - z_\ell} = \sum_{\ell\neq i}\frac{\Omega_{i\ell}\,\hat\Phi}{z_i - z_\ell} - \frac{1}{z_i-z_0}\sum_{\ell=1}^n\Omega_{i\ell}\,\hat\Phi \, ,
\label{KZ plane}
\eeq
at fixed $\Bxi$ and $(x_0,z_0)$, with the $\Omega_{i\ell}$ of Eq.~\eqref{def Omega} in the variables $\xi_\ell$. At $z_0$, where $T$ is regular and the correlator does not depend on $z_0$, both sides of Eq.~\eqref{KZ flowed} vanish, and one obtains
\beq
(k-2)\,\partial_{z_0}\hat\Phi = -\sum_{i=1}^n\frac{1}{z_0-z_i}\sum_{\ell=1}^n\Omega_{i\ell}\,\hat\Phi \, .
\label{KZ plane z0}
\eeq

We have shown that the local Ward identities and the KZ equations imply that the correlator takes the form \eqref{odd F plane}, with $\hat\Phi$ independent of $\Bx$ and $x_0$ at fixed $\Bxi$, and satisfying Eqs.~\eqref{odd Ward plane}, \eqref{null plane}, \eqref{KZ plane} and \eqref{KZ plane z0}. As in the even case, the converse also holds because each step is an equivalence. We conclude that, for odd $\Omega\geq2\w_{\max}-1$ and any point $(x_0,z_0)$ such that $\hat\tau\neq0$, the correlator satisfies the local Ward identities and the KZ equations if and only if
\beq
\boxed{\;\vev{\prod_{i=1}^nV^{\w_i}_{j_i}(x_i,y_i,z_i)} = \cN(0)\,\Bigg|\hat\cP^{-k}\,(a_0')^{\frac k2}\prod_{i=1}^n\of{\frac{d\xi_i}{dy_i}}^{j_i}\Bigg|^2\hat\Phi(\Bxi;\Bz,z_0)\;} \, ,
\label{odd plane solution}
\eeq
where $\hat\Phi$ satisfies Eqs.~\eqref{odd Ward plane}, \eqref{null plane}, \eqref{KZ plane} and \eqref{KZ plane z0}. These are the global Ward identities and the KZ equations of $n$ unflowed primaries of spins $j_i$, placed at $\xi_i$ on the boundary and at $z_i$ on the worldsheet, plus a primary of spin $\frac k2$, placed at $s = \infty$ and $z_0$, whose null descendant vanishes. As in the even case, the pencil of the point reduces the odd problem to an unflowed one. Importantly, the correlator does not depend on $(x_0,z_0)$, and neither does the prefactor. Indeed, by Eqs.~\eqref{def cP} and \eqref{odd a0}, $\hat\tau$ cancels in $\hat\cP^2/a_0'$, while the factors $z_{i0}$ cancel against $\pi_0$ up to $(-1)^{\Omega} = -1$, so that
\beq
\frac{\hat\cP^2}{a_0'} = -\,C\prod_{i<\ell}z_{i\ell}^{-\w_i\w_\ell} \, .
\label{odd prefactor hat}
\eeq
The dependence on the point $(x_0,z_0)$ is thus confined to the $\xi_i$, their Jacobians and $\hat\Phi$. 

Although we will not need it below, it is instructive to see that in terms of the marks of Section~\ref{sec: odd space} this dependence drops out completely. With $\gamma_i = g_0 + (z_i-z_0)\,\xi_i$ and Eq.~\eqref{mark jacobian}, Eq.~\eqref{odd plane solution} becomes
\beq
\vev{\prod_{i=1}^nV^{\w_i}_{j_i}(x_i,y_i,z_i)} = \cN(0)\,\Bigg|(-C)^{-\frac k2}\prod_{i<\ell}z_{i\ell}^{\frac k2\w_i\w_\ell}\prod_{i=1}^n\of{\frac{d\gamma_i}{dy_i}}^{j_i}\Bigg|^2\Phi(\boldsymbol\gamma,\Bz) \, ,
\label{odd symmetric solution}
\eeq
where $\Phi(\boldsymbol\gamma,\Bz) = \prod_i|z_i-z_0|^{-2j_i}\,\hat\Phi$, written in terms of the $\gamma_i$, must be independent of $z_0$. Since $\partial_{\xi_i} = (z_i-z_0)\,\partial_{\gamma_i}$, the translations and dilatations in Eq.~\eqref{odd Ward plane}, together with Eq.~\eqref{null plane}, become
\beq
\sum_{i=1}^n\partial_{\gamma_i}\Phi = 0 \, , \qquad \sum_{i=1}^nz_i\,\partial_{\gamma_i}\Phi = 0 \, , \qquad \sum_{i=1}^n\big(\gamma_i\,\partial_{\gamma_i} + j_i\big)\Phi = \frac k2\,\Phi \, .
\label{global Ward odd}
\eeq
In particular, the first two conditions state that $\Phi$ is invariant under $\gamma_i\to\gamma_i + a + b\,z_i$, for any $a$ and $b$. In Eq.~\eqref{KZ plane} the derivative at fixed $\Bxi$ also acts on $\gamma_i$, and by Eqs.~\eqref{global Ward odd} the resulting term cancels the last sum, so that the KZ equations take the unflowed form at fixed $\boldsymbol\gamma$, with the marks in the role of the boundary points. Note, however, that $\Phi$ is \textit{not} an unflowed correlator, since it satisfies Eqs.~\eqref{global Ward odd} instead of Eq.~\eqref{global Ward}.  For $n = 3$ the solution of these equations is of the form
\beq
\Phi = c\,\Big|\big(\gamma_1z_{23} + \gamma_2z_{31} + \gamma_3z_{12}\big)^{\frac k2 - J}\,z_{12}^{\Delta'_3-\Delta_1-\Delta_2}\,z_
{13}^{\Delta'_2-\Delta_1-\Delta_3}\,z_{23}^{\Delta'_1-\Delta_2-\Delta_3}\Big|^2 \, ,
\label{odd three point marks}
\eeq
with $\Delta'_\ell = \Delta\of{\frac k2 - j_\ell} = \Delta_\ell + j_\ell - \frac k4$. The first factor on the RHS vanishes precisely when the three marks are collinear, i.e.~where a map with the three local coefficients exists.

\begin{example}
Let us complete the example with $\Bw = (2,1,1,1)$ of Section~\ref{sec: odd space}. The vertical member $e_1$ is where the deflowed current sees the identity, with spin $\frac k2$. Up to a phase, Eq.~\eqref{odd prefactor hat} gives $\hat\cP^2/a_0' = (x_4-z_4)/\big(z_4(1-z_4)\big)$, which does not depend on $(x_0,z_0)$, and Eq.~\eqref{odd plane solution} reads
\begin{align}
& \vev{V^2_{j_1}(0,y_1,0)\,V^1_{j_2}(1,y_2,1)\,V^1_{j_3}(\infty,y_3,\infty)\,V^1_{j_4}(x_4,y_4,z_4)} \nn\\
& \qquad = \cN(0)\Bigg|\of{\frac{z_4(1-z_4)}{x_4-z_4}}^{\frac k2}\of{\frac{\gamma_1'}{-z_0}}^{j_1}\of{\frac{\gamma_2'}{1-z_0}}^{j_2}(\gamma_3')^{j_3}\of{\frac{\gamma_4'}{z_4-z_0}}^{j_4}\Bigg|^2\hat\Phi(\Bxi;z_4,z_0) \, ,
\label{odd plane 2111}
\end{align}
with the $\xi_i$ of Eq.~\eqref{xi point 2111}. By Eq.~\eqref{odd Ward plane}, $\hat\Phi$ is invariant under translations of the $\xi_i$ and scales with degree $\frac k2-J$, $J = j_1+j_2+j_3+j_4$, while Eq.~\eqref{null plane} reads $\partial_{\xi_1}\hat\Phi/z_0 + \partial_{\xi_2}\hat\Phi/(z_0-1) + \partial_{\xi_4}\hat\Phi/(z_0-z_4) = 0$, the operator at infinity dropping out. Hence $\hat\Phi$ depends on the $\xi_i$ through
\beq
\eta = z_0\,\xi_1 + (1-z_0)\,\xi_2 - \xi_3 \, , \qquad \eta' = z_0\,\xi_1 + (z_4-z_0)\,\xi_4 - z_4\,\xi_3 \, ,
\label{eta 2111}
\eeq
namely $\hat\Phi = |\eta|^{k-2J}f(\eta'/\eta;z_4,z_0)$, with $f$ fixed by Eqs.~\eqref{KZ plane} and \eqref{KZ plane z0}.

By Eq.~\eqref{xi marks 2111}, the variables \eqref{eta 2111} are $\eta = \gamma_2-\gamma_1-\gamma_3$ and $\eta' = \gamma_4-\gamma_1-z_4\,\gamma_3$. They do not depend on $(x_0,z_0)$, in agreement with Eq.~\eqref{odd symmetric solution}, and they vanish precisely when Eq.~\eqref{collinear 2111} holds, i.e.~where a map with the four local coefficients exists.
\end{example}

\subsection{Consistency with the identity insertion}
\label{sec: odd consistency}

We have found that the pencil of the point sees the empty point as an unflowed primary of spin $\frac k2$ at its vertical member, namely with $\xi_0 = \infty$. Let us now show that this is consistent with inserting the identity in the form \eqref{flowed identity}, which gives
\beq
\vev{\prod_{i=1}^nV^{\w_i}_{j_i}(x_i,y_i,z_i)} = \cN(0)\,\lim_{y_0\to\infty}|y_0|^{2k}\,\vev{\prod_{i=1}^nV^{\w_i}_{j_i}(x_i,y_i,z_i)\;V^1_{\frac k2}(x_0,y_0,z_0)} \, .
\label{odd identity insertion}
\eeq
The total charge on the right-hand side is $\Omega+1$, which is even and in the range \eqref{scope}, and its pencil is the pencil of the point we have been using. By Eq.~\eqref{general solution}, we already know that 
\begin{align}
\vev{\prod_{i=1}^nV^{\w_i}_{j_i}(x_i,y_i,z_i)\;V^1_{\frac k2}(x_0,y_0,z_0)} = = {}& \Bigg|\hat\cP^{-k}\prod_{i=1}^n\of{\frac{d\xi_i}{dy_i}}^{j_i}\of{\frac{d\xi_0}{dy_0}}^{\frac k2}\Bigg|^2\hat\Phi(\Bxi,\xi_0;\Bz,z_0) \, ,
\label{odd even hat}
\end{align}
where $\xi_0$ is the member with $a_0(\xi_0) = y_0$, and $\hat\Phi$ satisfies the global Ward identities and the KZ equations of $n+1$ unflowed primaries of spins $j_i$ and $\frac k2$.  Eq.~\eqref{odd a0} then implies that the limit $y_0\to\infty$ corresponds to $\xi_0 \to \infty$. Since $d\xi_0/dy_0 = 1/a_0'$ and $y_0^{\,k} = (a_0')^k\,\xi_0^{\,k}\,\big(1+\cO(\xi_0^{-1})\big)$, we have $(a_0')^{\frac k2} = (dy_0/d\xi_0)^{\frac k2}$, hence Eq.~\eqref{odd identity insertion} takes the form \eqref{odd plane solution}, with
\beq
\hat\Phi(\Bxi;\Bz,z_0) = \lim_{\xi_0\to\infty}|\xi_0|^{2k}\,\hat\Phi(\Bxi,\xi_0;\Bz,z_0) \, .
\label{odd Phi limit}
\eeq
This explains the factors $\cN(0)$ and $(a_0')^{\frac k2}$ of Eq.~\eqref{odd F plane}, the latter being the Jacobian of the local coefficient $y_0$ of the identity. Moreover, in this limit the global Ward identities and the KZ equations of the $n+1$ primaries become Eqs.~\eqref{odd Ward plane}, \eqref{KZ plane} and \eqref{KZ plane z0}.

Conversely, every solution of these equations arises in this way, since, by Möbius covariance, a solution of the global Ward identities is determined by its limit with one operator at infinity. Eq.~\eqref{null plane}, however, is an additional condition. By Eq.~\eqref{odd plane solution}, the limit \eqref{odd identity insertion} satisfies the local Ward identities and the KZ equations of the odd correlator if and only if Eq.~\eqref{null plane} holds, i.e.~if and only if the operator obtained in the limit is annihilated by $J^+_0$, as the identity is, see Eq.~\eqref{odd Jt plus}. In other words, inserting the identity and using the series identification  turns the odd problem into an even one, with the null-vector constraint as the only additional condition.

\subsection{Fusion with an operator and the reflected spin}
\label{sec: odd fusion}

So far the point $(x_0,z_0)$ was kept arbitrary, and away from the insertion points. Let us now describe what happens when we move it towards one of the operators, say $V^{\w_r}_{j_r}(x_r,y_r,z_r)$, assuming $\tau_r\neq0$. 

We first consider the limiting pencil. The solutions of degree $N_1+1$ of Eq.~\eqref{linear system} with the local coefficient of $V^{\w_r}_{j_r}(x_r,y_r,z_r)$ fixed,
\beq
[p-x_rq]_{\w_r}(z_r) = y_r\,q(z_r) \, ,
\label{local yr}
\eeq
form a pencil, since at degree $N_1$ this system is square, with the determinant $\tau_r\neq0$ of Eq.~\eqref{def tau_r}. This is the pencil of \cite{Toro:letter}, which we call the pencil of the $r$-th operator. Near $z=z_r$, its members share the local coefficient and differ at the next order,
\beq
\Gamma_s(z) = x_r + (z-z_r)^{\w_r}\big[y_r + (z-z_r)\,\tilde A_r(s;z)\big] \, , \qquad \tilde a_r'(s) = \frac{C\,\pi_r}{q_s(z_r)^2} \, ,
\label{Gamma near zr}
\eeq
with $\tilde a_r(s) = \tilde A_r(s;z_r)$ Möbius in $s$, and $\pi_r$ computed with the charges $\Bw+e_r$. Since $e_1 = (z-z_r)\,\varepsilon$ satisfies Eq.~\eqref{local yr}, we can use the basis
\beq
e_1 = (z-z_r)\,\varepsilon \, , \qquad e_2 \ \text{any other member} \, ,
\label{odd basis r}
\eeq
normalized as in Eq.~\eqref{odd W area}. Then $q_s(z_r) = q_2(z_r)$ for all $s$, and expanding $(p_s - x_rq_s)/q_s$ to order $\w_r+1$ at $z_r$, the numerator of $\tilde a_r(s)$ is $[p_s-x_rq_s]_{\w_r+1}(z_r) - y_r\,q_s'(z_r)$, whose term linear in $s$ is $s\,\tau_r$. Together with Eq.~\eqref{Gamma near zr} this gives $q_2(z_r) = C\pi_r/\tau_r$ and
\beq
\tilde a_r(s) = \tilde a_r(0) + \frac{s}{\gamma_r'} \, ,
\label{odd ar slope}
\eeq
with $\gamma_r'$ as in Eq.~\eqref{mark jacobian}. This is the counterpart of Eq.~\eqref{odd a0}, with $\tau_r$ in place of $\hat\tau$. The pole of $\tilde a_r$ is again at the vertical member.

Let us now take
\beq
z_0 = z_r + \epsilon \, , \qquad x_0 = x_r + y_r\,\epsilon^{\w_r} + v\,\epsilon^{\w_r+1} \, ,
\label{P to Pr}
\eeq
with $\epsilon\to0$ at fixed $v$. For a solution $e$ of degree $N_1+1$, the condition $p(z_0) = x_0\,q(z_0)$ reduces at leading order in $\epsilon$ to Eq.~\eqref{local yr}, as in Eq.~\eqref{odd cofactor limit}, so that the pencil of the point $(x_0,z_0)$ tends to the pencil of the $r$-th operator, with the basis \eqref{odd plane basis} tending to \eqref{odd basis r}. For the member $\xi_r$, which satisfies Eq.~\eqref{local yr}, the next order of the same condition gives $\tilde a_r(\xi_r) = v$, while by Eq.~\eqref{mark jacobian} its Jacobian $\gamma_r'/(z_r-z_0)$ diverges. The other operators tend to their members in the pencil of $V_r$, with
\beq
\frac{d\xi_i}{dy_i} = \frac{\gamma_i'}{z_i - z_r} \, , \qquad i\neq r \, .
\label{odd slopes r}
\eeq

Let us see what the conditions on $\hat\Phi$ become in this limit. We expand, at fixed $\xi_i$,
\beq
\hat\Phi = |z_r-z_0|^{2\alpha}\,\Big[\Phi_r(\xi_r,\Bxi,\Bz) + \cO(z_0-z_r)\Big] \, ,
\label{odd fusion expansion}
\eeq
where $\Bxi$ now stands for the $n-1$ points with $i\neq r$. In Eq.~\eqref{null plane} the term $\partial_{\xi_r}\hat\Phi/(z_0-z_r)$ dominates, so that $\partial_{\xi_r}\Phi_r = 0$, and the coefficients of $s^2$ and $s$ in Eq.~\eqref{odd Ward plane} become
\beq
\sum_{i\neq r}\partial_{\xi_i}\Phi_r = 0 \, , \qquad \sum_{i\neq r}\big(\xi_i\,\partial_{\xi_i} + j_i\big)\Phi_r = \of{\frac k2 - j_r}\Phi_r \, ,
\label{global Ward r}
\eeq
i.e.~the global Ward identities of $n-1$ primaries at the $\xi_i$ and of a primary of spin $\frac k2-j_r$ at $s = \infty$. The exponent $\alpha$ follows from Eq.~\eqref{KZ plane z0}, in which the term with $i = r$ dominates. Since $\sum_{\ell\neq r}\Omega_{r\ell}\,\Phi_r = -2j_r\big(\frac k2-j_r\big)\Phi_r$ by Eq.~\eqref{global Ward r}, its leading order reads $(k-2)\,\alpha = (k-2)\,j_r$, i.e.
\beq
\alpha = j_r \, .
\label{odd fusion exponent}
\eeq
Similarly, in Eq.~\eqref{KZ plane} with $i\neq r$ the terms with $\ell = r$ cancel at leading order, giving 
\beq
(k-2)\,\partial_{z_i}\Phi_r = \sum_{\ell\neq i,r}\frac{\Omega_{i\ell}\,\Phi_r}{z_i - z_\ell} - \frac{1}{z_i-z_r}\sum_{\ell\neq r}\Omega_{i\ell}\,\Phi_r \, , \qquad i\neq r \, ,
\label{KZ r}
\eeq
while the equation at $z_r$ follows from translation invariance. Hence $\Phi_r$ satisfies the global Ward identities and the KZ equations of $n-1$ unflowed primaries of spins $j_i$ at the $\xi_i$, and of a primary of spin $\frac k2-j_r$ at $s=\infty$ and $z_r$.

This is precisely the fusion of the identity with $V^{\w_r}_{j_r}(x_r,y_r,z_r)$. Indeed, in the pencil of the point the identity is seen as an unflowed primary of spin $\frac k2$ at the vertical member, and the only channel in the fusion of $V_{\frac k2}$ with $V_j$ is $V_{\frac k2-j}$ \cite{Fateev,Maldacena:2001km,Iguri:2022eat}. The overall power of $(z_0-z_r)$ appearing in the corresponding OPE is $\Delta\big(\frac k2-j_r\big) - \Delta\big(\frac k2\big) - \Delta(j_r) = j_r$, in agreement with Eq.~\eqref{odd fusion exponent}. We call the operator of spin $\frac k2-j_r$ the reflected operator. Note that no fusion rule was used, the reflected spin being a consequence of the above limit. Moreover, the limit is exact, since the correlator does not depend on the point $(x_0,z_0)$. Nevertheless, the result is consistent with the series identifications \eqref{series id}. 

The prefactor also takes the form given in the even case. As in Eq.~\eqref{def cP}, let
\beq
\cP_r = \prod_{i<\ell}z_{i\ell}^{-\frac12\w'_i\w'_\ell}\;\tau_r \, , \qquad \Bw' = \Bw + e_r \, .
\label{def Pr}
\eeq
By Eqs.~\eqref{odd cofactor limit} and \eqref{mark jacobian}, up to a phase,
\beq
\cP_r^{\,2}\,\gamma_r' = C\prod_{i<\ell}z_{i\ell}^{-\w_i\w_\ell} \, ,
\label{odd prefactor r}
\eeq
so that, by Eq.~\eqref{odd prefactor hat}, the prefactor $\hat\cP^{-k}(a_0')^{\frac k2}$ of Eq.~\eqref{odd F plane} is $\cP_r^{-k}(\gamma_r')^{-\frac k2}$. Moreover, the factor $(z_r-z_0)^{j_r}$ of $\hat\Phi$ cancels against the Jacobian $\gamma_r'/(z_r-z_0)$ of $V^{\w_r}_{j_r}(x_r,y_r,z_r)$, raised to the power $j_r$. We thus obtain, 
\beq
\vev{\prod_{i=1}^nV^{\w_i}_{j_i}(x_i,y_i,z_i)} = \cN(0)\,\Bigg|\cP_r^{-k}\prod_{i\neq r}\of{\frac{d\xi_i}{dy_i}}^{j_i}\of{\frac{1}{\gamma_r'}}^{\frac k2-j_r}\Bigg|^2\Phi_r(\Bxi,\Bz) \, .
\label{odd F r}
\eeq
In \cite{Toro:letter} the reflected spin was read off from the deflowed current $\Jt_r$ of the maps \eqref{Gamma near zr}, which sees $V^{\w_r}_{j_r}(x_r,y_r,z_r)$ as a primary of spin $\frac k2-j_r$ at the pole of $\tilde a_r$, namely the member
\beq
q_{\xi_r}(z_r) = 0 \, ,
\label{xi r}
\eeq
the vertical one in the basis \eqref{odd basis r}. In a general basis of the pencil of the $r$-th operator, we label the reflected operator by $\tilde y_r(s) = -1/\tilde a_r(s)$, which vanishes at $\xi_r$. Since $q_s(z_r) = q_1(z_r)(s-\xi_r)$, its Jacobian is
\beq
\frac{d\xi_r}{d\tilde y_r} \equiv \frac{1}{\partial_s\tilde y_r(s)}\bigg|_{s=\xi_r} = \frac{C\,\pi_r}{q_1(z_r)^2} = \frac{1}{\gamma_r'} \, ,
\label{jacobian r}
\eeq
where the last equality holds for the basis \eqref{odd basis r} in the coordinate $t = -1/s$, in which the reflected operator sits at $t = 0$, since $q_2(z_r) = C\pi_r/\tau_r$. Table~\ref{tab: odd pencils} summarizes the three pencils we have encountered.

\begin{table}[t]
\centering
\small
\begin{tabular}{>{\raggedright}p{2.3cm}>{\raggedright}p{3.5cm}>{\raggedright}p{3.6cm}>{\raggedright\arraybackslash}p{3.9cm}}
\toprule
& pencil (even $\Omega$) & pencil of a point (odd $\Omega$) & pencil of $V_r$ (odd $\Omega$) \\
\midrule
members & solutions of degree $N+1$ & solutions of degree $N_1+1$ with $\Gamma(z_0) = x_0$ & solutions of degree $N_1+1$ with Eq.~\eqref{local yr} \\
marks & --- & lines through $P = (z_0,g_0)$ & lines through the mark $P_r$ \\
member at $s = \infty$ & no distinguished member & $\Gamma_\varepsilon$, identity of spin $\frac k2$ at $z_0$ & $\Gamma_\varepsilon$, reflected operator of spin $\frac k2-j_r$ at $z_r$ \\
prefactor & $\cP_{\Bw}^{-k}$ & $\hat\cP^{-k}(a_0')^{\frac k2}$ & $\cP_r^{-k}$ \\
\bottomrule
\end{tabular}
\caption{The pencils of the even case and of the odd case, in the bases \eqref{odd plane basis} and \eqref{odd basis r}.}
\label{tab: odd pencils}
\end{table}

\subsection{Independence of the choice of $V_{j_r}^{\w_r}$ and final expression}
\label{sec: odd choice}

The construction above singles out $V^{\w_r}_{j_r}(x_r,y_r,z_r)$, while the correlator does not. The result, however,  does not depend  on this choice, since the pencil of each operator is a limit of the pencil of an arbitrary point $(x_0,z_0)$, and the correlator does not depend on this point. Let us make this explicit, since it gives a non-trivial flip identity at the level of the functions  $\Phi_r$.

The pencils of the operators $V^{\w_r}_{j_r}$ and $V^{\w_{r'}}_{j_{r'}}$ share one member $c$, namely the solution of degree $N_1+1$ with both local coefficients $y_r$ and $y_{r'}$, which is unique up to normalization. We use the bases $\big((z-z_r)\,\varepsilon,\,c\big)$ and $\big((z-z_{r'})\,\varepsilon,\,c\big)$, with $c$ normalized as in Eq.~\eqref{odd W area}, so that they both share the same constant $C$. By the argument leading to Eq.~\eqref{odd slopes}, with $z_r$ or $z_{r'}$ in place of $z_0$ and $c$ in place of $e_2$, an operator $V_{j_\ell}^{\w_\ell}$  with $\ell \neq r$ and $\ell \neq r'$ selects the members 
\beq
\xi_\ell = -\frac{[p_c-x_\ell q_c]_{\w_\ell}(z_\ell) - y_\ell\,q_c(z_\ell)}{z_{\ell r}\,\tau_\ell} \, , \qquad \xi'_\ell = \frac{z_{\ell r}}{z_{\ell r'}}\,\xi_\ell \, ,
\eeq
in the two pencils, while $c$ sits at $\xi_{r'} = 0$ in the first one and at $\xi_r = 0$ in the second one. On the other hand, by Eqs.~\eqref{odd prefactor r} and \eqref{odd slopes r}, Eq.~\eqref{odd F r} reads, 
\beq
\vev{\prod_{i=1}^nV^{\w_i}_{j_i}(x_i,y_i,z_i)} = \cN(0)\,\Bigg|C^{-\frac k2}\prod_{i<\ell}z_{i\ell}^{\frac k2\w_i\w_\ell}\prod_{i=1}^n\of{\gamma_i'}^{j_i}\,\prod_{i\neq r}z_{ir
}^{-j_i}\Bigg|^2\Phi_r(\Bxi,\Bz) \, ,
\label{odd F r symmetric}
\eeq
which is the limit $z_0\to z_r$ of Eq.~\eqref{odd symmetric solution}. Only the last two factors depend on $r$, and comparing with the same expression for $r'$ we obtain, up to a phase,
\beq
\Phi_r\big(\xi_{r'} = 0,\xi_\ell\big) = \Bigg|z_{rr'}^{\,j_{r'}-j_r}\prod_\ell\of{\frac{z_{\ell r}}{z_{\ell r'}}}^{j_\ell}\Bigg|^2\,\Phi_{r'}\of{\xi_r = 0,\frac{z_{\ell r}}{z_{\ell r'}}\,\xi_\ell} \, ,
\label{odd choice}
\eeq
where $\ell$ runs over the other operators. On the left-hand side $V^{\w_r}_{j_r}$ carries the reflected spin, while on the right-hand side the two operators exchange their members and the spin of $V^{\w_{r'}}_{j_{r'}}$ is the one that is  reflected. Eq.~\eqref{odd F r} thus holds for all the choices of $r$. Once the $\Phi_r$ are identified with unflowed correlators, Eq.~\eqref{odd choice} becomes the flip identity for $n$-point functions, given in  \eqref{flip identity frame} below.

We conclude by writing the odd result in the form given in \cite{Toro:letter}, which is the one that will be used in what follows. By Eq.~\eqref{series id}, $V^{\w_r}_{j_r}(x_r,0,z_r)$ is $\cN(j_r)$ times a limit of an operator of the reflected spin $\frac k2-j_r$ with $\w_r+1$ units of spectral flow. It is thus natural to pull the constant $\cN(j_r)$ out of $\Phi_r$. Eq.~\eqref{odd F r} then reads
\beq
\vev{\prod_{i=1}^nV^{\w_i}_{j_i}(x_i,y_i,z_i)} = \cN(j_r)\,\Bigg|\cP_r^{-k}\prod_{i=1}^n\of{\frac{d\xi_i}{d\tilde y_i}}^{\jt_i}\Bigg|^2\Phi(\Bxi,\Bz) \, ,
\label{odd general solution}
\eeq
with $(\tilde y_i,\jt_i) = (y_i,j_i)$ for $i\neq r$, $\jt_r = \frac k2-j_r$, and $\Phi = \cN(0)\,\Phi_r/\cN(j_r)$ when the reflected operator is placed at $s = \infty$. Every solution of the local Ward identities and the KZ equations with odd $\Omega\geq2\w_{\max}-1$ takes this form in a region where $\tau_r\neq0$, with $\Phi$ satisfying the global Ward identities and the KZ equations of $n$ unflowed primaries of spins $\jt_i$, by Eqs.~\eqref{global Ward r} and \eqref{KZ r}. Conversely, Eq.~\eqref{odd general solution} solves them for any such $\Phi$. This can be shown directly in the pencil of $V_{j_r}^{\w_r}$, following \cite{Toro:letter}, where the condition on the pole of order $\w_r+1$ of $J^+$ at $z_r$ plays the role of the null vector \eqref{null plane}, see Appendix~\ref{app: reflected ward}. We will show that $\Phi$ is the corresponding  unflowed correlator with unit coefficient in the following section. 

\begin{example}
We now reflect the operator at $z_1 = 0$ in the example with $\Bw = (2,1,1,1)$. Its pencil is that of the solutions of degree three with the local coefficient $y_1$, Eq.~\eqref{local yr}. In the basis \eqref{odd basis r} we take $e_1 = z\,\varepsilon$ and, as in Eq.~\eqref{g0 2111}, $e_2 = \hat e + g_1\,\varepsilon$, with $g_1$ now fixed by the condition \eqref{local yr} at $z_1$ instead of the condition at $z_0$. Since $\cB_1(\hat e) = -z_4$, this gives $\cB_1(e_2) = -z_4 + g_1\,\tau_1 = 0$, i.e.~$g_1 = z_4/\tau_1$, so that $q_s(0) = C\,z_4/\tau_1 = C\pi_1/\tau_1$ for all $s$. Expanding the members around $z = 0$ we get
\beq
\Gamma_s(z) = y_1\,z^2 + \tilde a_1(s)\,z^3 + \cO(z^4) \, , \qquad \tilde a_1(s) = \tilde a_1(0) + \frac{s}{\gamma_1'} \, , \qquad \gamma_1' = \frac{z_4^2\,(x_4-z_4)}{\tau_1^2} \, ,
\label{a1 2111}
\eeq
as in Eq.~\eqref{odd ar slope}. The pole of $\tilde a_1$ is the vertical member $z\,\varepsilon$, whose map is $\Gamma_\varepsilon$, and this is where the deflowed current sees the reflected operator, of spin $\jt_1 = \frac k2-j_1$. The other operators select the members
\beq
\xi_2 = \frac{(z_4-1)(1-y_2)}{\tau_2} - \frac{z_4}{\tau_1} \, , \qquad \xi_3 = \frac{y_3-1}{\tau_3} \, , \qquad \xi_4 = \frac{x_4-z_4}{\tau_4} - \frac{1}{\tau_1} \, ,
\label{xi 2111}
\eeq
with the Jacobians $\gamma_2'$, $\gamma_3'$ and $\gamma_4'/z_4$ of Eq.~\eqref{odd slopes r}. These are the limits of Eq.~\eqref{xi point 2111} along Eq.~\eqref{P to Pr}, where $z_0\to0$ and $g_0\to g_1$, while $\xi_1$ tends to the member with $\tilde a_1(\xi_1) = v$, and its Jacobian $\gamma_1'/(-z_0)$ diverges. By Eq.~\eqref{def Pr}, $\cP_1 = z_4^{-3/2}(1-z_4)^{-1/2}\,\tau_1$ up to a phase, so that $\cP_1^2\,\gamma_1' = (x_4-z_4)/\big(z_4(1-z_4)\big)$, Eq.~\eqref{odd prefactor r}, and the prefactor of Eq.~\eqref{odd F r} coincides with that of Eq.~\eqref{odd plane 2111}.
Consequently, Eq.~\eqref{odd general solution} thus gives
\begin{align}
& \vev{V^2_{j_1}(0,y_1,0)\,V^1_{j_2}(1,y_2,1)\,V^1_{j_3}(\infty,y_3,\infty)\,V^1_{j_4}(x_4,y_4,z_4)} \nn\\
& \qquad = \cN(j_1)\,\Bigg|\cP_1^{-k}\,(\gamma_1')^{j_1-\frac k2}\,(\gamma_2')^{j_2}\,(\gamma_3')^{j_3}\of{\frac{\gamma_4'}{z_4}}^{j_4}\Bigg
|^2\Phi(\xi_2,\xi_3,\xi_4;z_4) \, ,
\label{odd 2111}
\end{align}
where $\Phi$ obeys the global Ward identities of spins $j_2$, $j_3$ and $j_4$ at the points \eqref{xi 2111}, and of spin $\frac k2-j_1$ at infinity, Eq.~\eqref{global Ward r}. Hence $\Phi = |\xi_{43}|^{k-2J}f(\xi_{23}/\xi_{43};z_4)$, with $f$ fixed by Eq.~\eqref{KZ r}. Consistently, along Eq.~\eqref{P to Pr} the variables \eqref{eta 2111} tend to $\eta\to\xi_{23}$ and $\eta'\to z_4\,\xi_{43}$.

In terms of the marks \eqref{marks 2111}, $g_1 = \gamma_1$, and the pencil of the first operator is the set of lines through $P_1$, with $\xi_2 = \gamma_2-\gamma_1$, $\xi_3 = \gamma_3$ and $\xi_4 = (\gamma_4-\gamma_1)/z_4$ as their slopes. The three points \eqref{xi 2111} thus coincide precisely when Eq.~\eqref{collinear 2111} holds, i.e.~where a map with the four local coefficients exists.
\end{example}

\section{Normalization: \texorpdfstring{$\Phi$}{Phi} as the unflowed correlator}
\label{sec: normalization}

Sections~\ref{sec: ward} and \ref{sec: odd} determine the flowed correlators up to a function $\Phi$ which obeys the global Ward identities and the KZ equations of unflowed correlation functions. In this section we fix $\Phi$ for both even- and odd-parity correlators, except for the edge cases, to be discussed in Section~\ref{sec: edge}. For even $\Omega$ we start from Eq.~\eqref{general solution}, while for odd $\Omega$ we do so from Eq.~\eqref{odd general solution}.

For $n = 3$ the constants are known \cite{Dei:2021xgh,Bufalini:2022toj}, and for $n = 4$ they were conjectured in \cite{Dei:2021yom}. In \cite{Toro:letter} the normalization was obtained for all $n$ by writing every flowed correlator as an unflowed one with $\Omega$ extra insertions of $V^1_0$ \cite{Maldacena:2001km,Iguri:2022eat}, and following $\Phi$ along three limits. Here we take a different route, which only uses exact identities between pencils, combined with the so-called flip identities. We will show that $\Phi$ is identified with the unflowed correlator for all $n$, with the spins $j_i$ for even $\Omega$ and $\jt_i$ for odd $\Omega$. We write $\vev{\cdots}_{\Bw}$ and $\Phi_{\Bw}$ when the charges matter, and $\Phi_r$ when the choice of the reflected operator does. In the latter case, $\Phi_r$ denotes the function $\Phi$ of Eq.~\eqref{odd general solution}, i.e.~it includes the factor $\cN(0)/\cN(j_r)$ with respect to the $\Phi_r$ of Section~\ref{sec: odd}.

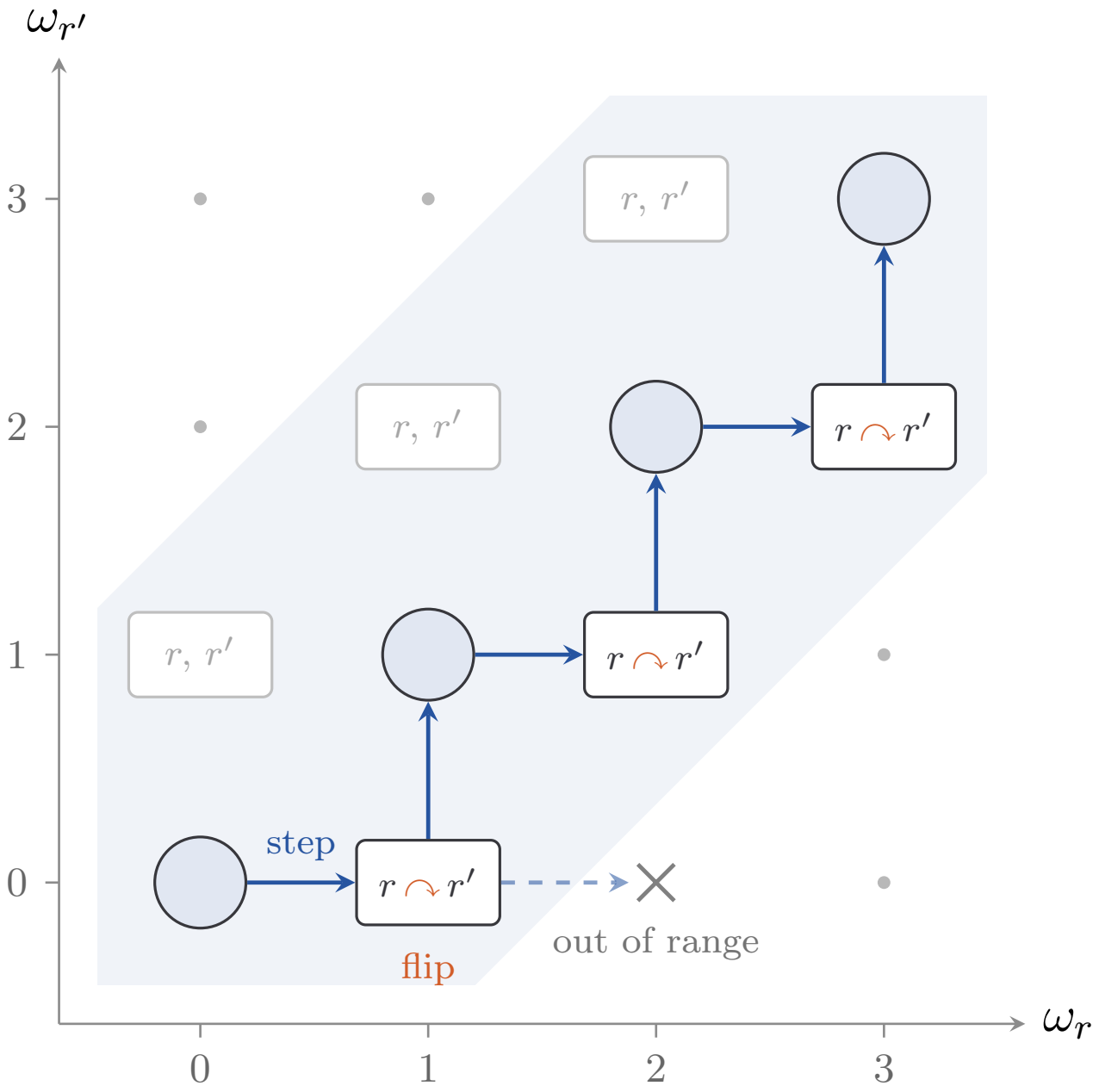
\begin{figure}[t]
\centering
\definecolor{stepcol}{RGB}{38,84,160}
\definecolor{flipcol}{RGB}{210,92,40}
\definecolor{inkcol}{RGB}{55,55,60}
\begin{tikzpicture}[x=1.75cm,y=1.75cm,>=stealth,
    even/.style={circle,draw=inkcol,fill=stepcol!14,line width=0.6pt,minimum size=7mm,inner sep=0pt},
    odd/.style={rectangle,rounded corners=2pt,draw=inkcol,fill=white,line width=0.6pt,
      minimum width=11mm,minimum height=6.5mm,inner sep=0pt,font=\scriptsize,text=inkcol},
    ghost/.style={odd,draw=black!25,text=black!35},
    stepar/.style={->,line width=0.9pt,stepcol},
    tick/.style={font=\footnotesize,text=black!60}]
  \begin{scope}
    \clip (-0.45,-0.45) rectangle (3.45,3.45);
    \draw[line width=4.1cm,stepcol!7,line cap=round] (0,0) -- (3,3);
  \end{scope}
  \draw[->,black!45,line width=0.5pt] (-0.62,-0.62) -- (3.62,-0.62) node[right,text=black] {$\omega_r$};
  \draw[->,black!45,line width=0.5pt] (-0.62,-0.62) -- (-0.62,3.62) node[above,text=black] {$\omega_{r'}$};
  \foreach \i in {0,...,3} {
    \draw[black!45,line width=0.5pt] (\i,-0.62) -- ++(0,-0.06) node[below,tick] {$\i$};
    \draw[black!45,line width=0.5pt] (-0.62,\i) -- ++(-0.06,0) node[left,tick] {$\i$};
  }
  \foreach \p in {(3,0),(3,1),(0,2),(0,3),(1,3)} \fill[black!28] \p circle (1.4pt);
  \foreach \p in {(0,1),(1,2),(2,3)} \node[ghost] at \p {$r,\,r'$};
  \foreach \i in {0,...,3} \node[even] (e\i) at (\i,\i) {};
  \foreach \i in {1,...,3}
    \node[odd] (o\i) at (\i,\i-1) {$r\,{\color{flipcol}\boldsymbol{\curvearrowright}}\,r'$};
  \foreach \i [evaluate=\i as \j using int(\i-1)] in {1,...,3} {
    \draw[stepar] (e\j) -- (o\i);
    \draw[stepar] (o\i) -- (e\i);
  }
  \draw[stepar,dashed,opacity=0.55] (o1) -- (1.88,0);
  \draw[line width=0.9pt,black!50] (1.92,-0.08) -- (2.08,0.08) (1.92,0.08) -- (2.08,-0.08);
  \node[font=\scriptsize,text=black!55,below=2pt] at (2,-0.08) {out of range};
  \node[font=\scriptsize,text=stepcol,above=1pt] at ($(e0.east)!0.5!(o1.west)$) {step};
  \node[font=\scriptsize,text=flipcol,below=2pt] at (o1.south) {flip};
\end{tikzpicture}
\caption{The induction of Section~\ref{sec: main normalization} in the plane of the charges $(\omega_r,\omega_{r'})$ of two operators. Circles are even total charges, boxes odd ones, and the shaded band contains the charge vectors in range for $n = 2$. Arrows are steps along the reflected operator, which leave $\Phi$ unchanged. In each box the reflected operator changes from $V^{\w_r}_{j_r}$ to $V^{\w_{r'}}_{j_{r'}}$, which requires the flip identity. From $e_r$, the steps along $V^{\w_r}_{j_r}$ lead back to $\Omega = 0$ or out of range (dashed). For $n\geq3$ the same picture holds in the plane of the two operators involved.}
\label{fig: staircase}
\end{figure}

The argument is recursive, and goes as follows. First, note that for $\Omega = 0$ there is nothing to show, since $\Gamma_s(z) = s$ and $\xi_i = x_i+y_i$ by Eq.~\eqref{unflowed y}. Setting $y_i = 0$ in a correlator with charges $\Bw$ involving the operator $V_{j_i}^{\w_i}$ gives a limit of the correlator with charges $\Bw+e_i$, in which the corresponding operator has spin $\frac k2-j_i$. One of the two total charges is odd. If $V_{j_i}^{\w_i}$ is the reflected operator of the odd correlator, i.e.~$i=r$, $\Phi$ is the same on both sides, and we call this a step along $V_{j_r}^{\w_r}$. From the unflowed case, a step along $V_{j_r}^{\w_r}$ reaches $\w_r=1$, but from there the steps along $V_{j_r}^{\w_r}$ only go back or leave the range, see Figure~\ref{fig: staircase}. To be able to continue, we first need to change the operator with the flipped spin. This works if and only if a flip identity similar to those used in \cite{Bufalini:2022toj,Dei:2021yom} holds for 
unflowed $n$-point functions. It is the only dynamical input, and we derive it from the parafermionic decomposition \cite{Maldacena:2000hw}. Steps and flips then reach every charge vector in the range allowed by the spectral flow selection rules \eqref{selection rules}. This is a direct extension of the method used to fix the normalization for the three-point case in \cite{Bufalini:2022toj}.

At the end of this section, we establish the relation between our formulas and the results of \cite{Dei:2021xgh,Bufalini:2022toj,Dei:2021yom} by rewriting the final expressions in terms of their functions $X_I$.

\subsection{Steps along the reflected operator}
\label{sec: norm steps}
\label{sec: odd normalization}

Let us compare the correlators with charges $\Bw$ and $\Bw+e_r$, both in range. By Eq.~\eqref{series id} we have 
\beq
\vev{V^{\w_r}_{j_r}(x_r,0,z_r)\prod_{i\neq r}V^{\w_i}_{j_i}} = \cN(j_r)\,\lim_{Y\to\infty}|Y|^{2(k-2j_r)}\,\vev{V^{\w_r+1}_{\frac k2-j_r}(x_r,Y,z_r)\prod_{i\neq r}V^{\w_i}_{j_i}} \, ,
\label{norm step}
\eeq
where the operators with $i\neq r$ are inserted at the same $(x_i,y_i,z_i)$ on both sides. In the correlator with odd total charge we take the $r$-th operator as the reflected one, so that, taking this reflection into account, this operator has the same spin for both functions $\Phi_{\Bw}$ and $\Phi_{\Bw+e_r}$. Even though Eq.~\eqref{norm step} only involves the $y_r = 0$ limit of $\Phi_{\Bw}$ and the $Y \to \infty$ limit of $\Phi_{\Bw+e_r}$, this is enough for our purposes. Indeed, both functions obey the global Ward identities with the same spins $\jt_i$, so that $\Phi(\Bxi) = \prod_i|g'(\xi_i)|^{2\jt_i}\,\Phi\big(g(\xi_1),\dots,g(\xi_n)\big)$ for any Möbius map $g$, see Eq.~\eqref{Phi structure}. Since the $y_\ell$ with $\ell\neq r$ are arbitrary in Eq.~\eqref{norm step}, so are the corresponding $\xi_\ell$, and choosing $g$ with $g(\xi_r)$ appropriately fixed shows that it suffices to compare the two functions at one value of $\xi_r$, which will be the vertical member $\xi_r = \infty$ for odd $\Omega$, and $\xi_r(0)$ for even $\Omega$.

In order to compare the prefactors on the two sides of Eq.~\eqref{norm step}, we first need the determinant $\tau_r$ of the pencil of $V^{\w_r}_{j_r}$, which is linear in $y_r$ by Eq.~\eqref{def tau_r}. Its two terms give $\tau_r$ in the two relevant limits. At $y_r = 0$, Eq.~\eqref{local yr} adds one unit of charge at $z_r$. As $y_r\to\infty$, $\tau_r$ is instead dominated by its coefficient of $y_r$, in which Eq.~\eqref{local yr} is replaced by $q(z_r) = 0$. Since $p-x_rq$ vanishes at $z_r$, so does $p$, and $(p,q) = (z-z_r)\,(\tilde p,\tilde q)$, where $(\tilde p,\tilde q)$ obeys Eq.~\eqref{linear system} for the charges $\Bw-e_r$, one degree lower. Hence, up to signs,
\beq
\tau_r\big|_{y_r=0} = \tau_{\Bw+e_r} \, , \qquad \partial_{y_r}\tau_r = \prod_{\ell\neq r}z_{\ell r}^{\,\w_\ell}\;\tau_{\Bw-e_r} \, .
\label{tau r affine}
\eeq
By Eq.~\eqref{scope}, one of the two charge vectors is in range for every $r$. Thus $\tau_r\not\equiv0$, so that any operator can be reflected and the rows of Eq.~\eqref{linear system} are independent, as anticipated in Section~\ref{sec: odd system}.

Let us go back to Eq.~\eqref{norm step}, starting with odd $\Omega$. On the left-hand side, the odd correlator is given by Eq.~\eqref{odd general solution} in the pencil of $V^{\w_r}_{j_r}$ at $y_r = 0$, with this operator reflected. On the right-hand side, the even correlator is given by Eq.~\eqref{general solution} in the pencil of the charges $\Bw+e_r$. These are the same pencil, since at $y_r = 0$ Eq.~\eqref{local yr} is the condition of the charges $\Bw+e_r$ at $z_r$, and the prefactors agree, $\cP_r = \cP_{\Bw+e_r}$ by Eqs.~\eqref{def Pr} and \eqref{tau r affine}. The other operators thus sit at the same members, with the same Jacobians, on both sides.

It remains to compare the $r$-th operator, in the basis \eqref{odd basis r}. On the left-hand side it is the reflected operator, at the vertical member, with the Jacobian $1/\gamma_r'$ of Eq.~\eqref{jacobian r}. On the right-hand side, $V^{\w_r+1}_{\frac k2-j_r}$ fixes the coefficient of $(z-z_r)^{\w_r+1}$ to be $Y$, which by Eq.~\eqref{Gamma near zr} at $y_r = 0$ is $\tilde a_r(s)$. By Eq.~\eqref{odd ar slope}, this operator thus sits at the member $s = \gamma_r'\,\big(Y-\tilde a_r(0)\big)$, which tends to the vertical member as $Y\to\infty$, with $ds/dY = \gamma_r'$. Since an operator of spin $\frac k2-j_r$ at $s$ behaves as $s^{2j_r-k}$ times the same operator at $s = \infty$, the factor $Y^{k-2j_r}$ and the Jacobian $(ds/dY)^{\frac k2-j_r}$ combine into $(1/\gamma_r')^{\frac k2-j_r}$, i.e.~the Jacobian of the reflected operator on the left-hand side raised to its spin. Both sides thus have the same prefactor, with the same constant $\cN(j_r)$, and we conclude that
\beq
\Phi_{\Bw}(\Bxi,\Bz) = \Phi_{\Bw+e_r}(\Bxi,\Bz) \, ,
\label{Phi step}
\eeq
at the vertical member, and by Eq.~\eqref{Phi structure} for all values of $\xi_r$. This is the argument of \cite{Toro:letter}.

For even $\Omega$, the odd correlator is the one on the right-hand side, with charges $\Bw+e_r$. In order to use its pencil with the notation above, let us rename these charges $\Bw$, which is now odd, and the spin $\frac k2-j_r$ as $j_r$. Eq.~\eqref{norm step} then reads
\beq
\vev{V^{\w_r-1}_{\frac k2-j_r}(x_r,0,z_r)\prod_{i\neq r}V^{\w_i}_{j_i}} = \cN\big(\tfrac k2-j_r\big)\,\lim_{Y\to\infty}|Y|^{4j_r}\,\vev{V^{\w_r}_{j_r}(x_r,Y,z_r)\prod_{i\neq r}V^{\w_i}_{j_i}} \, ,
\label{norm step down}
\eeq
where the odd correlator is written in the pencil of its reflected operator $V^{\w_r}_{j_r}$, at $y_r = Y\to\infty$, and the even one has charges $\Bw-e_r$. As in the derivation of Eq.~\eqref{tau r affine}, Eq.~\eqref{local yr} then forces $q$ and $p$ to vanish at $z_r$, so that $(p_s,q_s) = (z-z_r)\,(\tilde p_s,\tilde q_s) + \cO(Y^{-1})$, where the pairs $(\tilde p_s,\tilde q_s)$ form the pencil of $\Bw-e_r$ used on the left-hand side. As before, the other operators thus sit at the same members, with the same Jacobians, on both sides. For the $r$-th operator, Eq.~\eqref{local yr} gives $q_s(z_r) = \tilde q_s(z_r)\,a_r(s)/Y$ at leading order, with $a_r$ the local coefficient \eqref{def A} of $V^{\w_r-1}_{\frac k2-j_r}$ on the left-hand side. The reflected operator, where $q_s(z_r) = 0$ by Eq.~\eqref{xi r}, thus tends to the member with $a_r(s) = 0$, i.e.~to the position $\xi_r(0)$ of $V^{\w_r-1}_{\frac k2-j_r}$. For its Jacobian we need the next-order coefficient of Eq.~\eqref{Gamma near zr}, which follows from expanding $(p_s-x_rq_s)/q_s$ at $z_r$,
\beq
\tilde a_r(s) = \frac{[p_s-x_rq_s]_{\w_r+1}(z_r) - y_r\,q_s'(z_r)}{q_s(z_r)} \, ,
\label{tilde a}
\eeq
here with $y_r = Y$. The numerator is dominated by $-Y\,q_s'(z_r) = -Y\,\tilde q_s(z_r)$, so that $\tilde y_r(s) = -1/\tilde a_r(s) = a_r(s)/Y^2$ at leading order, and by Eqs.~\eqref{jacobian} and \eqref{jacobian r} the Jacobian of the reflected operator is $Y^2$ times that of $V^{\w_r-1}_{\frac k2-j_r}$. Since $\cP_r = \pm\,Y\,\cP_{\Bw-e_r}$ by Eqs.~\eqref{tau r affine} and \eqref{def Pr}, the powers $Y^{2j_r}$ from Eq.~\eqref{norm step down}, $Y^{-k}$ from $\cP_r^{-k}$ and $Y^{k-2j_r}$ from the Jacobian of the reflected operator, of spin $\frac k2-j_r$, cancel, and so do the constants $\cN(\frac k2-j_r)$ and $\cN(j_r)$. Hence $\Phi_{\Bw-e_r} = \Phi_{\Bw}$, which is Eq.~\eqref{Phi step} in the original labels, first at $\xi_r(0)$ and then for all values of $\xi_r$.

As an example, let us consider the first step, from $\Omega = 0$ to the charges $e_r$, i.e.~Eq.~\eqref{norm step} with $\Bw = 0$, which is an instance of the even case. For $\Omega = 0$ the system \eqref{linear system} has no conditions, and its pencil consists of the pairs of degree zero, i.e.~of the constant maps $\Gamma_s(z) = s$, with $\xi_i = x_i+y_i$ by Eq.~\eqref{unflowed y}. For the charges $e_r$ we have $\varepsilon = (x_r,1)$ by Eq.~\eqref{odd cofactor}, and the pencil of $V^1_{\frac k2-j_r}$ consists of the pairs of degree-one polynomials obeying Eq.~\eqref{local yr}, namely the Möbius maps with $\Gamma(z_r) = x_r$ and $\Gamma'(z_r) = y_r$. For simplicity, we label them by their value at infinity, $u = \Gamma_u(\infty)$, so that 
\beq
\Gamma_u(z) = x_r + \frac{y_r\,(u-x_r)(z-z_r)}{(u-x_r) + y_r\,(z-z_r)} \, .
\label{one unit pencil}
\eeq
Both the denominator $q_u$ and the numerator $p_u = \Gamma_u\,q_u$ are linear in $u$. Eqs.~\eqref{odd W area}, \eqref{def tau_r} and \eqref{def Pr} then give $C = y_r^2$ and $\cP_r = \pm\,y_r$. The reflected operator sits at the member with $q_u(z_r) = 0$, the constant map with $u = x_r$, with Jacobian $y_r^2$ by Eq.~\eqref{jacobian r}, while the unflowed operators, with $y_\ell = 0$, select the members with $\Gamma_u(z_\ell) = x_\ell$, namely
\beq
u_\ell = x_r + \frac{x_{\ell r}}{1-x_{\ell r}/(y_rz_{\ell r})} \, , \qquad \frac{du_\ell}{dx_\ell} = \of{1-\frac{x_{\ell r}}{y_rz_{\ell r}}}^{-2} \, , \qquad \ell\neq r \, .
\label{one unit points}
\eeq
Our choice of $u$ makes the limit $y_r\to\infty$ simple. Indeed, at fixed $u$ we have $(p_u,q_u)/y_r\to(z-z_r)\,(u,1)$, so that the members tend to the constant maps $\Gamma_u(z) = u$ of $\Omega = 0$, with $u$ in the role of $s$. Correspondingly, $u_\ell\to x_\ell$, while the reflected operator stays at $u = x_r$, the member of $V_{j_r}(x_r,z_r)$ for $\Omega = 0$, with the Jacobian $y_r^2$ instead of $1$. In the present example, all the original operators are unflowed, and Eq.~\eqref{general solution} reduces to $\Phi_0(\Bxi,\Bz) = \vev{\prod_i V_{j_i}(\xi_i,z_i)}$. For the charges $e_r$, the reflected operator $V^1_{\frac k2-j_r}$ enters $\Phi_{e_r}$ with the reflected spin $\frac k2-\big(\frac k2-j_r\big) = j_r$, i.e.~with the same spin as in $\Phi_0$. Eq.~\eqref{Phi step} with $\Bw = 0$ thus identifies $\Phi_{e_r}$, in the coordinate $u$, with an unflowed correlator,
\beq
\Phi_{e_r}(\Bxi,\Bz) = \vev{\prod_i V_{j_i}(\xi_i,z_i)} \, ,
\label{one unit Phi}
\eeq
for all values of the $\xi_i$. This fixes the normalization of the correlators with charges $e_r$. Indeed, Eq.~\eqref{odd general solution}, in the coordinate $u$, reads
\begin{align}
& \vev{V^1_{\frac k2-j_r}(x_r,y_r,z_r)\prod_{\ell\neq r}V_{j_\ell}(x_\ell,z_\ell)} \nn\\
& \qquad = \cN\big(\tfrac k2-j_r\big)\,\Bigg|\cP_r^{-k}\of{\frac{d\xi_r}{d\tilde y_r}}^{j_r}\prod_{\ell\neq r}\of{\frac{d\xi_\ell
}{dy_\ell}}^{j_\ell}\Bigg|^2\Phi_{e_r}(\Bxi,\Bz) \label{one unit}\\
& \qquad = \frac{1}{\cN(j_r)}\Bigg|y_r^{\,2j_r-k}\prod_{\ell\neq r}\of{\frac{du_\ell}{dx_\ell}}^{j_\ell}\Bigg|^2\vev{V_{j_r}(x_r,
z_r)\prod_{\ell\neq r}V_{j_\ell}(u_\ell,z_\ell)} \, , \nonumber
\end{align}
where in the second line we used Eq.~\eqref{one unit Phi} at $\xi_r = x_r$ and $\xi_\ell = u_\ell$, $\cN(\frac k2-j_r) = \cN(j_r)^{-1}$, $\cP_r = \pm\,y_r$, the Jacobian $d\xi_r/d\tilde y_r = y_r^2$, and $d\xi_\ell/dy_\ell = du_\ell/dx_\ell$, since $u_\ell$ only depends on $x_\ell+y_\ell$ by Eq.~\eqref{unflowed y}. This holds for all $y_r$. Roughly speaking, Eq.~\eqref{one unit} extends the series identification \eqref{series id} to finite $y_r$: an operator with one unit of spectral flow and spin $\frac k2-j_r$ behaves as an unflowed operator of spin $j_r$ at $x_r$, at the price of moving the other boundary points along the pencil.

\subsection{A flip identity for \texorpdfstring{$n$}{n}-point functions with \texorpdfstring{$\Bw=0$}{w=0}}
\label{sec: flip identity}
\label{sec: flowed from unflowed}
\label{sec: change reflected}
\label{sec: flip degenerate}

From the charges $e_r$, the step to $e_r+e_{r'}$ must be along $V^{\w_{r'}}_{j_{r'}}$, with $r' \neq r$, see Figure~\ref{fig: staircase}. It requires the correlator with charges $e_r$ written with $V^{\w_{r'}}_{j_{r'}}$ reflected. By Eq.~\eqref{odd choice}, the functions $\Phi_r$ and $\Phi_{r'}$ of the two choices are related as in that equation, up to the factor $\cN(j_{r'})/\cN(j_r)$. Suppose that, with $V^{\w_r}_{j_r}$ reflected, $\Phi$ is the unflowed correlator with the spin $\frac k2-j_r$. For $\Phi$ to be the unflowed correlator with the spin $\frac k2-j_{r'}$ when $V^{\w_{r'}}_{j_{r'}}$ is reflected, the two unflowed correlators have to be related by an identity, in which $V_{j_r}$ and $V_{j_{r'}}$ exchange the boundary points $0$ and $\infty$ and reflect their spins, while the other boundary points are rescaled. Spectral flow no longer appears in this condition. Let us derive this identity.

Spectral flow only acts on the U(1) factor of the parafermionic decomposition SL(2,$\RR$) $= \big[$SL(2,$\RR$)/U(1)$\big]\times$U(1) \cite{Maldacena:2000hw,Ribault:2005ms}. The idea is to insert two operators whose charges add up to zero, so that the coset does not notice them, and to compute the effect of the free boson. Let us write $J^3(z) = -\sqrt{k/2}\;\partial\phi(z)$, with $\phi(z)\phi(z')\sim-\log(z-z')$, as required by Eq.~\eqref{JJ OPE}. An operator $\cO$ on which $J^3_0$ acts with eigenvalue $h$ takes the form $e^{h\sqrt{2/k}\,\phi}\,\Psi$, with $\Psi$ in the coset, and spectral flow by $\w$ units in the frame of $J^3_0$ acts as
\beq
\cO = e^{h\sqrt{2/k}\,\phi}\,\Psi \quad\longmapsto\quad U^{\w}\big[\cO\big] = e^{\left(h+\frac{k\w}{2}\right)\sqrt{2/k}\,\phi}\,\Psi \, ,
\label{parafermion}
\eeq
with the same $\Psi$ \cite[Eq.~(2.9)]{Ribault:2005ms}. Since $J^\pm = e^{\pm\sqrt{2/k}\,\phi}\,\Psi^\pm$, the modes $\Jt^a_m$ of Eq.~\eqref{spectral flow modes} act on $U^{\w}[\cO]$ as the $J^a_m$ act on $\cO$. Hence, for $\w>0$, $U^{\w}$ is the spectral flow operation of Section~\ref{sec: flowed operators} around $x = 0$, and for $\w<0$ it is the spectral flow operation by $-\w$ units around $x = \infty$. When the $\w_i$ add up to zero, the coset correlator does not change, which implies 
\beq
\vev{\prod_iU^{\w_i}\big[\cO_i(z_i)\big]} = \Big|\prod_{i<\ell}z_{i\ell}^{-\left(\w_ih_\ell+\w_\ell h_i+\frac k2\w_i\w_\ell\right)}\Big|^2\vev{\prod_i\cO_i(z_i)} \, ,
\label{boson twist}
\eeq
with $h_i$ the eigenvalue of $J^3_0$ on $\cO_i$. We only need Eq.~\eqref{boson twist} for two operators with one unit of spectral flow, at $x = 0$ and $x = \infty$, which have definite $J^3_0$, and unflowed primaries $V_{j_\ell}(x_\ell,z_\ell)$, which do not, since $J^3_0$ acts on them as $x\partial_x+j$.\footnote{Eq.~\eqref{boson twist} does not give flowed correlators in general. An operator flowed around a finite boundary point $x$ is $U^{\w}\big[(e^{xJ^+_{-\w}}V_j)(y,z)\big]$, an infinite combination of descendants, and for generic boundary points the charges add up to $\Omega>0$ in the frame of $J^3_0$, so that the coset correlator changes \cite{Ribault:2005ms}.} Each unflowed $V_{j_\ell}$ is, however, a superposition of components $|x_\ell^{m-j_\ell}|^2\,V_{j_\ell,m}(z_\ell)$ with $J^3_0 = m$, i.e.~of the $m$-basis operators, to which Eq.~\eqref{boson twist} applies. Since $\w_\ell = 0$ and the exponent is linear in the $h_i$, each component is multiplied by $|c_\ell^{\,m}|^2$, with $c_\ell$ independent of $m$. As $c^{\,m}x^{m-j} = c^{\,j}(cx)^{m-j}$, summing over the components gives
\beq
\big|c^{\,x\partial_x+j}\big|^2\,V_j(x,z) = |c|^{2j}\,V_j(cx,z) \, ,
\label{dilatation}
\eeq
i.e.~the factor $|c_\ell^{\,h_\ell}|^2$ acts on $V_{j_\ell}$ by rescaling its boundary point.
In this language the $y$-basis is simple. $V^{\w}_j(0,y,z)$ is obtained by acting with $e^{yJ^+_{\w}}$ on the flowed image of $\ket{j}$, and $V_j(y,z)$ from $\ket{j}$ with $e^{yJ^+_0}$. Since the two-point functions \eqref{two-point unflowed} and \eqref{two-point flowed} have the same coefficient,
\beq
V^{\w}_j(0,y,z) = U^{\w}\big[V_j(y,z)\big] \, , \qquad \w\geq0 \, ,
\label{flowed from unflowed}
\eeq
up to a sign. Setting $\w = 0$ and $x = 0$ in Eq.~\eqref{series id}, and inverting the boundary for the second identity, we get
\beq
V_j(0,z) = \cN(j)\,U^{+1}\big[V_{\frac k2-j}(\infty,z)\big] \, , \qquad V_j(\infty,z) = \cN(j)\,U^{-1}\big[V_{\frac k2-j}(0,z)\big] \, ,
\label{flip operators}
\eeq
where $V_j(\infty,z) = \lim_{x\to\infty}|x|^{4j}\,V_j(x,z)$.
These are the identifications of of \cite{Maldacena:2000hw} between $\hat\cD^+_j$ and $\hat\cD^{-,1}_{\frac k2-j}$, written for their lowest and highest weight states.

Now, let $V_{j_{r'}}$ sit at $x = 0$ and $V_{j_r}$ at $x = \infty$, and insert Eq.~\eqref{flip operators} for both. The spectral flow charges $\w_{r'} = 1$, $\w_r = -1$ and $\w_{\ell} = 0$ add up to zero, while $h_{r'} = j_{r'}-\frac k2$ and $h_r = \frac k2-j_r$. In Eq.~\eqref{boson twist}, the pair $(r,r')$ gives $z_{rr'}^{\,j_r+j_{r'}-\frac k2}$, while the pairs $(r',\ell)$ and $(r,\ell)$ give $|(z_{\ell r}/z_{\ell r'})^{x_\ell\partial_{x_\ell}+j_\ell}|^2$. Using Eq.~\eqref{dilatation}, we finally obtain 
\begin{align}
 \vev{V_{j_r}(\infty,z_r)\,V_{j_{r'}}(0,z_{r'})\prod_\ell V_{j_\ell}(x_\ell,z_\ell)} &= \cN(j_r)\,\cN(j_{r'})\,\Bigg|z_{rr'}^{\,j_r+j_{r'}-\frac k2}\prod_\ell\of{\frac{z_{\ell r}}{z_{\ell r'}}}^{j_\ell}\Bigg|^2 \label{flip identity frame}\\
& \hspace{-.5cm}\times\vev{V_{\frac k2-j_r}(0,z_r)\,V_{\frac k2-j_{r'}}(\infty,z_{r'})\prod_\ell V_{j_\ell}\of{\frac{z_{\ell r}}{z_{\ell r'}}\,x_\ell,z_\ell}} \, .\nn
\end{align}
Replacing $j_r$ by $\frac k2-j_r$ and using $\cN(j)\,\cN(\frac k2-j) = 1$, Eq.~\eqref{flip identity frame} is Eq.~\eqref{odd choice}, including the factor $\cN(j_{r'})/\cN(j_r)$, with $\Phi_r$ and $\Phi_{r'}$ replaced by the unflowed correlators of the corresponding spins. Hence, if $\Phi_r$ is the unflowed correlator, so is $\Phi_{r'}$. In a general frame, the Möbius transformation $x\mapsto(x-x_{r'})/(x_r-x)$ gives the $n$-point-function flip identity, 
\beq
\boxed{\;\begin{aligned}
\vev{\prod_{i=1}^nV_{j_i}(x_i,z_i)} = {}& \cN(j_r)\,\cN(j_{r'})\,\Bigg|z_{rr'}^{\,j_r+j_{r'}-\frac k2}\,x_{rr'}^{\sum_\ell j_\ell-j_r-j_{r'}}\prod_\ell\of{\frac{z_{\ell r}}{z_{\ell r'}\,x_{r\ell}^2}}^{j_\ell}\Bigg|^2 \\
& \times\vev{V_{\frac k2-j_r}(0,z_r)\,V_{\frac k2-j_{r'}}(\infty,z_{r'})\prod_\ell V_{j_\ell}(t_\ell,z_\ell)}
\end{aligned}\;} \, ,
\label{flip identity}
\eeq
where $\ell$ runs over the operators other than $V_{j_r}$ and $V_{j_{r'}}$, and
\beq
t_\ell = \frac{x_{\ell r'}\,z_{\ell r}}{x_{r\ell}\,z_{\ell r'}} \, .
\label{flip points}
\eeq
Roughly speaking, the flip identity moves one unit of spectral flow from one operator to the other, keeping the total charge equal to zero, which explains why it does not follow from the series identification alone. Applying Eq.~\eqref{flip identity} twice gives back the original correlator, since $\cN(j)\,\cN(\frac k2-j) = 1$.

For $n=3$, Eq.~\eqref{flip identity frame} reduces to the known identity 
\beq
C(j_1,j_2,j_3) = \cN(j_1)\,\cN(j_2)\,C\of{\frac k2-j_1,\frac k2-j_2,j_3} \, .
\label{flip three point}
\eeq
For $n = 4$, in the frame $\Bx = (0,1,\infty,x)$, $\Bz = (0,1,\infty,z)$ with $r' = 1$ and $r = 3$, Eq.~\eqref{flip identity} is Eq.~(B.6) of \cite{Dei:2022pkr}, including the prefactors. As far as we know, for $n\geq5$ this is a new result.

\subsection{Induction on the charges}
\label{sec: norm Phi}
\label{sec: main normalization}

We can now put the pieces together, and establish the normalization by induction in $\Omega$. For $\Omega\geq1$, let $V^{\w_i}_{j_i}$ be an operator of maximal charge, so that $\Bw-e_i$ is in range.\footnote{For even $\Omega$ this follows from $\Omega-1\geq2\w_{\max}-1$, and for odd $\Omega\geq2\w_{\max}+1$ from $\Omega-1\geq2\w_{\max}$. At the odd boundary $\Omega = 2\w_{\max}-1$ the other charges add up to $\w_i-1$, so that $\Bw-e_i$ sits at the even boundary.} If $\Omega$ is even, the step along $V^{\w_i}_{j_i}$ from the odd vector $\Bw-e_i$, written with this operator reflected, gives $\Phi_{\Bw}$. If $\Omega$ is odd, the step along $V^{\w_i}_{j_i}$ from the even vector $\Bw-e_i$ gives $\Phi_{\Bw}$ with $V^{\w_i}_{j_i}$ reflected, and the flip identity gives it for every choice of the reflected operator. The flip identity thus enters at every odd charge vector, but always as the same identity between unflowed correlators. We conclude that
\beq
\boxed{\;\vev{\prod_{i=1}^nV^{\w_i}_{j_i}(x_i,y_i,z_i)} = \Bigg|\cP_{\Bw}^{-k}\prod_{i=1}^n\of{\frac{d\xi_i}{dy_i}}^{j_i}\Bigg|^2\vev{\prod_{i=1}^nV_{j_i}(\xi_i,z_i)}\;} \, ,
\label{normalization even}
\eeq
for even $\Omega\geq2\w_{\max}$, and
\beq
\boxed{\;\vev{\prod_{i=1}^nV^{\w_i}_{j_i}(x_i,y_i,z_i)} = \cN(j_r)\,\Bigg|\cP_r^{-k}\prod_{i=1}^n\of{\frac{d\xi_i}{d\tilde y_i}}^{\jt_i}\Bigg|^2\vev{\prod_{i=1}^nV_{\jt_i}(\xi_i,z_i)}\;} \, ,
\label{odd solution}
\eeq
for odd $\Omega\geq2\w_{\max}-1$ and any choice of $r$. Both the spin flip $j_r\to\jt_r$ and the constant $\cN(j_r)$ are those of the series identification. These results hold for generic spins by analytic continuation. As we will see in Section~\ref{sec: edge}, the edge cases also follow from these expressions.

For $n = 2$ this result can also be checked directly. With $\w_1 = \w_2 = \w$ and the operators at $(0,0)$ and $(\infty,\infty)$, the pencil is $\Gamma_s(z) = s\,z^{\w}$, with $\xi_1 = y_1$ and $\xi_2 = 1/y_2$, and Eq.~\eqref{normalization even} applied to Eq.~\eqref{two-point unflowed} gives Eq.~\eqref{two-point flowed}, contact term included. For $n = 3$ and $n = 4$ these are the formulas of \cite{Dei:2021xgh,Bufalini:2022toj,Dei:2021yom}, as we show in Section~\ref{sec: XI}. 


\subsection{Functions \texorpdfstring{$X_I$}{X\_I} and matching with previous results}
\label{sec: XI}

In \cite{Dei:2021xgh,Bufalini:2022toj,Dei:2021yom} the three- and four-point functions were written in terms of the polynomials $X_I$ of Section~\ref{sec: known}. We now argue that they are determinants of linear systems with additional rows, so that Eqs.~\eqref{normalization even} and \eqref{odd solution} reproduce these formulas exactly. 

Let us briefly outline the argument. Adding the border rows \eqref{border row} of two operators to the system gives a determinant that is bilinear in the two rows. On the pencil, each border row is linear in $s$ and vanishes at the member selected by its operator, hence the determinant is proportional to the distance between the two members.
More precisely, let $\cS$ be a set of linear conditions on pairs $(p,q)$, square at degree $D$ with determinant $\tau\neq0$, whose solutions at degree $D+1$ form a pencil spanned by $e_1$ and $e_2$, with $C$ as in Section~\ref{sec: area form}. With two rows $\cB$ and $\cB'$ added at degree $D+1$, the determinant is bilinear and alternating in $(\cB,\cB')$, and vanishes when $\cB$ vanishes on the pencil, since $\cB$ is then a combination of the rows of $\cS$. It is thus proportional to $\cB(e_1)\,\cB'(e_2)-\cB(e_2)\,\cB'(e_1)$, and taking for $\cB$ and $\cB'$ the coefficients of $z^{D+1}$ in $p$ and in $q$ fixes the constant,
\beq
\det\begin{pmatrix}\cS\\ \cB\\ \cB'\end{pmatrix} = \pm\,\frac{\tau}{C}\,\big(\cB(e_1)\,\cB'(e_2) - \cB(e_2)\,\cB'(e_1)\big) \, ,
\label{bordered det}
\eeq
with a sign that does not depend on $\cB$ and $\cB'$. Let $R$ be the set of reflected operators, i.e.~$R=\emptyset$ for even $\Omega$ and $R=\{r\}$ for odd $\Omega$. The system \eqref{linear system} with the border rows of $R$ is square, with determinant $\tau_R = \tau_{\Bw}$ or $\tau_r$, and one degree higher its solutions form the pencil of Section~\ref{sec: pencil}, or the pencil of $V^{\w_r}_{j_r}$ of Section~\ref{sec: odd fusion}, with prefactor $\cP_R = \cP_{\Bw}$ or $\cP_r$. For a set $I$ of operators with $|I|+\Omega$ even, let $\cP_I$ be Eq.~\eqref{def cP} for the charges $\Bw+\sum_{a\in I}e_a$, with the border rows \eqref{border row} of the operators in $I$ added to the system. We then define
\beq
X_{(i\ell)} = \sqrt{z_{i\ell}}\;\cP_{\{i,\ell\}\triangle R} \, , \qquad i\neq\ell \, ,
\label{def X}
\eeq
with $\triangle$ the symmetric difference. For even $\Omega$ these are the functions $X_{i\ell}$ of \cite{Dei:2021xgh,Dei:2021yom}. For odd $\Omega$, the $X_{(ir)}$ and the $X_{(i\ell)}$ with $i,\ell\neq r$ are their $X_i$ and $X_{i\ell r}$ \cite{Toro:letter}, respectively.\footnote
{
The comparison requires the local coefficient at infinity of \cite{Dei:2021yom},
which is $(-1)^{\w+1}$ times the one defined by Eq.~\eqref{operator at infinity}.
With this identification the $X_{(i\ell)}$ agree with those of \cite{Dei:2021yom}
up to phases, which in the cross-ratios amount to $\xi_{i\ell}\to\xi_{\ell i}$.}

Let us compute the $X_{(i\ell)}$ in the pencil of $R$. For $i,\ell\notin R$ we take $\cB = \cB_i$ and $\cB' = \cB_\ell$ in Eq.~\eqref{bordered det}. By Eq.~\eqref{border row on pencil} the right-hand side is $\pm\tau_R\sqrt{\pi_i\pi_\ell/(\xi_i'\xi_\ell')}\,(\xi_\ell-\xi_i)$, and the monomials of Eq.~\eqref{def cP} combine with $\sqrt{\pi_i\pi_\ell}$ into $z_{i\ell}^{-\frac12}$. For $\ell = r$, Eq.~\eqref{def X} gives $X_{(ir)} = \sqrt{z_{ir}}\,\cP_i$. Since Eq.~\eqref{odd prefactor r} holds for every operator, and $\gamma_i' = z_{ir}\,\xi_i'$ by Eq.~\eqref{odd slopes r}, this gives $X_{(ir)}^2 = \cP_r^2\,\gamma_r'/\xi_i'$. This is $\cP_r^2\,(\xi_i-\xi_r)^2/(\xi_i'\,\xi_r')$ in the coordinate $t = -1/s$, where $\xi_r = 0$ and $\xi_r' = 1/\gamma_r'$ by Eq.~\eqref{jacobian r}. Hence, in both cases, 
\beq
\boxed{\;X_{(i\ell)} = \cP_R\,\frac{\xi_i - \xi_\ell}{\sqrt{\xi_i'\,\xi_\ell'}}\;} \, , \qquad \xi_i' \equiv \frac{d\xi_i}{d\tilde y_i} \, .
\label{X}
\eeq
Writing the unflowed correlator as in Eq.~\eqref{Phi structure}, with $\sum_{\ell\neq i}n_{i\ell} = -2\jt_i$, we thus have
\beq 
\prod_{i<\ell}X_{(i\ell)}^{n_{i\ell}} = \cP_R^{-\tilde J}\prod_{i<\ell}\xi_{i\ell}^{n_{i\ell}}\prod_i(\xi_i')^{\jt_i} \, ,
\eeq
with $\tilde J = \sum_i\jt_i$, while, by Eq.~\eqref{X}, the cross-ratios of the $X_{(i\ell)}$ are those of the $\xi_i$,
\beq
\frac{X_{(ab)}\,X_{(cd)}}{X_{(ac)}\,X_{(bd)}} = \frac{\xi_{ab}\,\xi_{cd}}{\xi_{ac}\,\xi_{bd}} \, ,
\label{X cross ratios}
\eeq
for any four distinct operators $a,b,c,d$. Hence Eqs.~\eqref{normalization even} and \eqref{odd solution} become
\beq
\vev{\prod_{i=1}^nV^{\w_i}_{j_i}(x_i,y_i,z_i)} = c_R\,\Big|\cP_R^{\tilde J-k}\prod_{i<\ell}X_{(i\ell)}^{\,n_{i\ell}}\Big|^2 f\big(\text{cross-ratios of } X_{(i\ell)},\Bz\big) \, ,
\label{F in X}
\eeq
with $c_\emptyset = 1$, $c_{\{r\}} = \cN(j_r)$, and $f$ the function of the unflowed correlator.

For $n = 3$, in the frame $\Bx = \Bz = (0,1,\infty)$ of \cite{Dei:2021xgh}, the $X_I$ are the bare determinants since the monomials of Eq.~\eqref{def cP} and the factors $\sqrt{z_{i\ell}}$ are absorbed by Eq.~\eqref{operator at infinity}. Eq.~\eqref{F in X} then takes the form of the three-point functions of \cite{Dei:2021xgh,Bufalini:2022toj}, with the constants $C(j_1,j_2,j_3)$ and $\cN(j_r)\,C(\jt_1,\jt_2,\jt_3)$.
For $n = 4$, in the frame of \cite{Dei:2021yom}, the coefficients of the $X_I$ are the determinants of the linear systems with shifted charges. The Laplace expansion along the rows at the fourth point fixes the monomial factors of $\tau_{\Bw}$ and their coefficient, and by Appendix~\ref{app: tau zeros} the remaining factor vanishes precisely where a covering map exists. This identifies $\tau_{\Bw}$ with the polynomial $P_{\Bw}$ of \cite{Dei:2021yom}, so that Eq.~\eqref{F in X} is the formula conjectured there, including the normalization. In both cases, the identities between the $X_I$ discovered in \cite{Dei:2021xgh,Dei:2021yom} follow from the definitions given above. In the edge cases of Section~\ref{sec: edge} this construction applies with $R = S$, see Eq.~\eqref{edge X}.

\section{Edge cases}
\label{sec: edge}

In this section we consider correlators with spectral flow charges satisfying
\beq
\Omega = 2\w_{\max} - d \, , \qquad 2\leq d\leq n-2 \, ,
\label{edge range}
\eeq
where $\tau_{\Bw}$, or $\tau_r$ for odd $\Omega$, is identically zero while the correlator is not \cite{Maldacena:2001km,Dei:2021yom}. The case $d = 1$ is covered by Section~\ref{sec: odd}, and $d = 0$ is included in the range \eqref{scope}. We label the operators so that $\w_n = \w_{\max} = d + \sum_{i<n}\w_i$, i.e.~in the language of \cite{Maldacena:2001km}, spectral flow conservation is violated by $d$ units. All insertion points are kept finite, with\footnote{\label{fn: edge unflowed}For $\w_i = 0$ the operator fixes $\Gamma_g(z_i) = x_i+y_i$ instead, so that its mark is the value of $g(z_i)$ for which this holds, a Möbius function of $y_i$. Eq.~\eqref{mark slopes} then holds with $x_i$ replaced by $x_i+y_i$, and the results of this section are unchanged.} $\w_i\geq1$ for $i<n$.

Correlators can violate spectral flow conservation by up to $n-2$ units \cite{Maldacena:2001km}. In the $\mu$-basis of \cite{Ribault:2005ms}, they were expressed in terms of certain Liouville correlators with one degenerate field fewer for each unit of violation. For $n = 4$ and $d = 2$ they were obtained in \cite{Dei:2021yom} by a limiting procedure, and later expressed through Liouville theory in \cite{Dei:2022pkr}. Here we obtain them for any $n$ and $d$.

The idea is as follows. The maps of degree $\w_{\max}$ that solve Eq.~\eqref{linear system} are labelled by a polynomial $g$ of degree at most $d$, and each operator fixes the value of $g$ at its insertion point, as the lines of Section~\ref{sec: odd space} do for $d = 1$. Fixing these values at $d$ insertion points gives a pencil in which the $d$ operators select the same member. The Ward identities and the series identification then express the flowed correlator in terms of an unflowed one, involving these $d$ operators evaluated at the same boundary point. We make this statement precise with the $H_3^+$--Liouville correspondence \cite{Ribault:2005wp}. The result has the form of Eq.~\eqref{normalization even}, with the values of $g$ in place of the $\xi_i$ and $d$ fewer degenerate fields in the Liouville representation, Eqs.~\eqref{edge marks} and \eqref{edge Liouville}.

\subsection{Maps of degree \texorpdfstring{$\w_{\max}$}{w max}}
\label{sec: edge maps}

We first determine the solutions of the linear system \eqref{linear system} of degree at most $\w_n = \w_{\max}$, and show that below $\w_n$ their maps are constant. Let
\beq
\hat R(z) = \prod_{i<n}(z-z_i)^{\w_i} \, , \qquad e_c = \big(x_n\hat R\,,\,\hat R\big) \, ,
\label{def ec}
\eeq
where $\hat R$ has degree $\w_n-d$. The pair $e_c$ solves Eq.~\eqref{linear system}, since $p_c - x_iq_c = (x_n-x_i)\,\hat R$, but its map is the constant $x_n$. Below degree $\w_n$ there are no non-constant maps, since $p-x_nq$ has degree smaller than $\w_n$ and a zero of order $\w_n$ at $z_n$, so that $p = x_nq$. The conditions at the $z_i$ with $i<n$ then become $(x_n-x_i)\,q = \cO\big[(z-z_i)^{\w_i}\big]$, so that the solutions of degree $D<\w_n$ are the multiples $h\,e_c$ with $\deg h\leq D-\w_n+d$. For $d\ge2$ they exist at the degree of the square system, $\frac12\Omega-1$ for even $\Omega$ and $\frac12(\Omega-1)$ for odd $\Omega$, where $\deg h\le\frac12 d-1$ and $\deg h\le\frac12(d-1)$, respectively. For odd $\Omega$, Eq.~\eqref{local yr} evaluated on $h\,e_c$ imposes at most $h(z_r)=0$, which still leaves non-trivial solutions. This is why $\tau_{\Bw}$, or $\tau_r$, vanishes identically.

At degree $\w_n$, $p-x_nq$ is a multiple of $(z-z_n)^{\w_n}$. If it vanishes we recover the pairs $h\,e_c$ with $\deg h\le d$, i.e.~the constant map $x_n$. Otherwise we normalize $p-x_nq=(z-z_n)^{\w_n}$, so that $\Gamma(z)=x_n+(z-z_n)^{\w_n}/q(z)$. The conditions at the other points, $x_{ni}\,q+(z-z_n)^{\w_n}=\cO\big[(z-z_i)^{\w_i}\big]$, fix $q$ up to a multiple of $\hat R$. Writing $q=q_0+g\,\hat R$, with $q_0$ the remainder of the division of $q$ by $\hat R$, the non-constant maps of degree at most $\w_n$ take the form
\beq
\Gamma_g(z) = x_n + \frac{(z-z_n)^{\w_n}}{q_0(z) + g(z)\,\hat R(z)} \, , \qquad \deg g\leq d \, .
\label{edge maps}
\eeq
They are labelled by the $d+1$ coefficients of $g$, instead of the single parameter of a pencil, and the constant map is the limit $g\to\infty$.

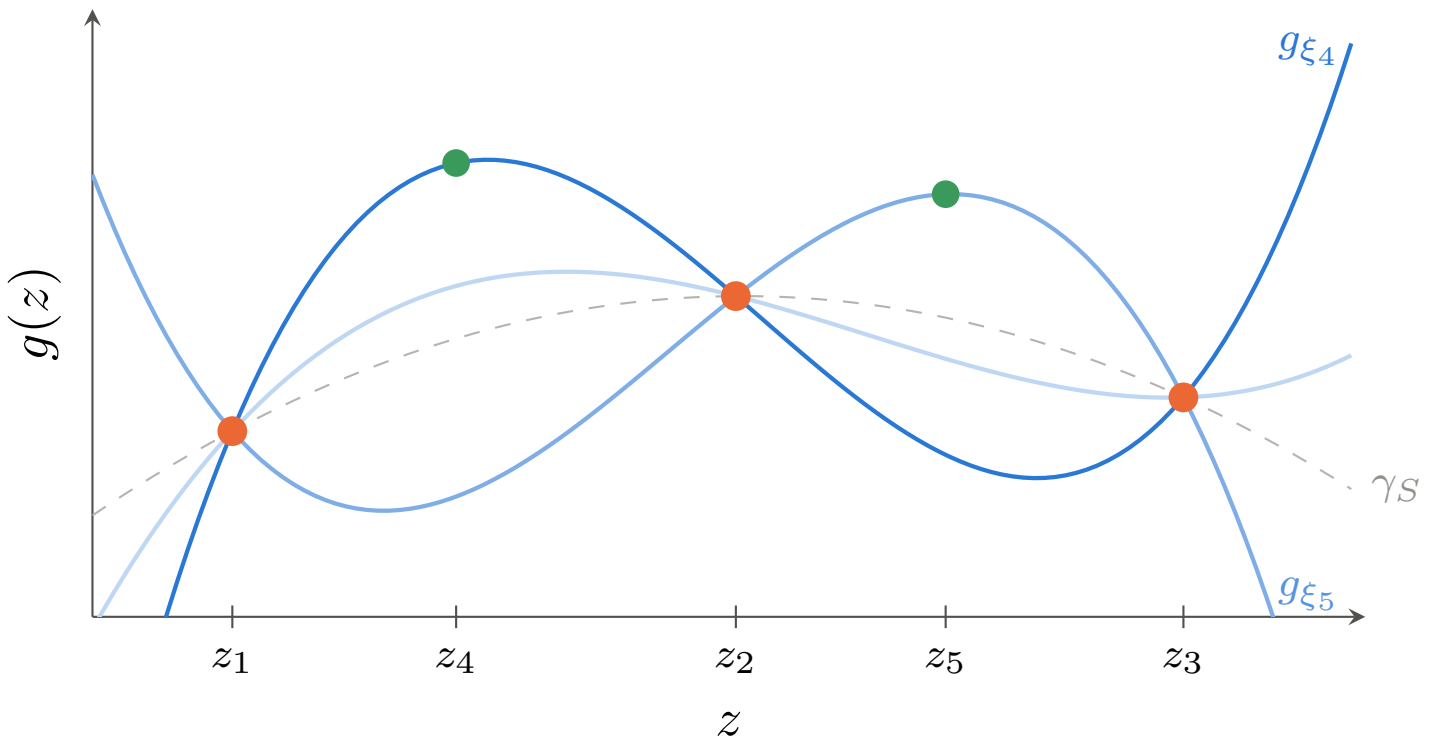
\begin{figure}[t]
\centering
\begin{tikzpicture}
\begin{axis}[width=10cm,height=5.6cm,xmin=-2.5,xmax=2.05,ymin=-0.4,ymax=3.2,axis lines=left,
  xlabel={$z$},ylabel={$g(z)$},tick label style={font=\scriptsize},label style={font=\small},samples=120,
  domain=-2.5:2.0,restrict y to domain=-3:5,axis line style={pencilink},every tick/.style={pencilink},
  xtick={-2,-1.2,-0.2,0.55,1.4},xticklabels={$z_1$,$z_4$,$z_2$,$z_5$,$z_3$},ytick=\empty,clip mode=individual]
\addplot[pencilblue!30,thick] {1.49248 - 0.08578*x - 0.24101*x^2 + 0.15*(x+2)*(x+0.2)*(x-1.4)};
\addplot[pencilblue,thick] {1.49248 - 0.08578*x - 0.24101*x^2 + 0.5*(x+2)*(x+0.2)*(x-1.4)};
\addplot[pencilblue!60,thick] {1.49248 - 0.08578*x - 0.24101*x^2 - 0.45*(x+2)*(x+0.2)*(x-1.4)};
\addplot[pencilgray,dashed] {1.49248 - 0.08578*x - 0.24101*x^2};
\addplot[only marks,mark=*,mark size=2.6pt,pencilorange] coordinates {(-2,0.7) (-0.2,1.5) (1.4,0.9)};
\addplot[only marks,mark=*,mark size=2.4pt,pencilgreen] coordinates {(-1.2,2.2884) (0.55,2.1039)};
\node[pencilblue,font=\scriptsize,anchor=south] at (axis cs:1.85,2.75) {$g_{\xi_4}$};
\node[pencilblue!80,font=\scriptsize,anchor=north] at (axis cs:1.85,-0.05) {$g_{\xi_5}$};
\node[pencilgray!80!black,font=\scriptsize,anchor=west] at (axis cs:2.0,0.36) {$\gamma_S$};
\end{axis}
\end{tikzpicture}
\caption{Schematic picture of an edge case with $n = 5$ and $d = 3$, restricted to real values. Each operator marks a value of the polynomial $g$ of Eq.~\eqref{edge maps} at its insertion point. Fixing the marks at $z_1$, $z_2$ and $z_3$ (orange), i.e.~imposing the conditions \eqref{S conditions} for $S = \{1,2,3\}$, the cubics through them form the pencil \eqref{S pencil}, whose member $s = 0$ is the parabola $\gamma_S$ (dashed) and whose member at infinity is the constant map. The other two operators (green) select the members $g_{\xi_4}$ and $g_{\xi_5}$ of Eq.~\eqref{edge points}.}
\label{fig: edge}
\end{figure}

For $i<n$, $\hat R$ vanishes to order $\w_i$ at $z_i$ with leading coefficient $\prod_{\ell\neq i,n}z_{i\ell}^{\,\w_\ell}$, and $q(z_i) = -z_{in}^{\,\w_n}/x_{ni}$. Hence the local coefficients of $\Gamma_g$ are
\beq
a_i = a_i^{(0)} - \frac{x_{ni}^2\prod_{\ell\neq i,n}z_{i\ell}^{\,\w_\ell}}{z_{in}^{\,\w_n}}\;g(z_i) \quad (i<n) \, , \qquad \frac{1}{a_n} = \frac{1}{a_n^{(0)}} + \hat R(z_n)\,g(z_n) \, ,
\label{edge local coefficients}
\eeq
where the $a_i^{(0)}$ are those of $\Gamma_0$. Each $a_i$ only depends on $g(z_i)$, so that $\Gamma_g$ has the local coefficient $y_i$ at $z_i$ if and only if
\beq
g(z_i) = \gamma_i \, , \qquad \gamma_i = -\frac{z_{in}^{\,\w_n}\,\big(y_i - a_i^{(0)}\big)}{x_{ni}^2\,\prod_{\ell\neq i,n}z_{i\ell}^{\,\w_\ell}} \quad (i<n) \, , \qquad \gamma_n = \frac{1}{\hat R(z_n)}\of{\frac1{y_n} - \frac{1}{a_n^{(0)}}} \, .
\label{edge gamma}
\eeq
The $\gamma_i$ depend on the local coefficients only through $y_i$, so that
\beq
\gamma_i' = \frac{d\gamma_i}{dy_i} = -\frac{z_{in}^{\,\w_n}}{x_{ni}^2\,\prod_{\ell\neq i,n}z_{i\ell}^{\,\w_\ell}} \quad (i<n) \, , \qquad \gamma_n' = -\frac{1}{y_n^2\,\hat R(z_n)} \, .
\label{mark slopes}
\eeq
In other words, each operator marks a value of $g$ at its insertion point. We call $\gamma_i$ the mark of the operator at $z_i$. As in Section~\ref{sec: odd space}, it is linear in $y_i$ for $i<n$, and linear in $1/y_n$ for $i = n$. A map with all the local coefficients $y_i$ thus exists if and only if a polynomial of degree at most $d$ goes through the $n$ marks, a locus of codimension $n-d-1$; see Figure~\ref{fig: edge}.

\subsection{Pencil of \texorpdfstring{$d$}{d} operators}
\label{sec: S pencil}

As in the odd case, we can obtain a pencil by fixing some of the marks. For a set $S$ of $d$ operators not containing the one at $z_n$, we impose
\beq
[p-x_rq]_{\w_r}(z_r) = y_r\,q(z_r) \, , \qquad r\in S \, ,
\label{S conditions}
\eeq
which on the maps \eqref{edge maps} read $g(z_r) = \gamma_r$. The polynomials $g$ of degree at most $d$ satisfying these conditions form the pencil
\beq
g_s = \gamma_S + s\,\Pi_S \, , \qquad \Pi_S(z) = \prod_{r\in S}(z-z_r) \, ,
\label{S pencil}
\eeq
where $\gamma_S$ is the unique polynomial of degree at most $d-1$ with $\gamma_S(z_r) = \gamma_r$ for all $r\in S$. With this parametrization, the member at $s = \infty$ corresponds to the pair
\beq
e_* = \Pi_S\,e_c = \big(x_n\,\Pi_S\hat R\,,\,\Pi_S\hat R\big) \, ,
\label{e star}
\eeq
whose map is the constant $x_n$. By Eq.~\eqref{edge gamma}, each operator not in $S$, including the one at $z_n$, sits at the member
\beq
\xi_\ell = \frac{\gamma_\ell - \gamma_S(z_\ell)}{\Pi_S(z_\ell)} \, , \qquad \frac{d\xi_\ell}{dy_\ell} = \frac{\gamma_\ell'}{\Pi_S(z_\ell)} \, , \qquad \ell\notin S \, ,
\label{edge points}
\eeq
and the Jacobians agree with Eq.~\eqref{jacobian}, since the area form of the pencil is $-(z-z_n)^{\w_n}\,\Pi_S\hat R$, so that the $\pi_\ell$ are computed with the charges $\Bw+\sum_{r\in S}e_r$.

The operators in $S$ behave differently. All the members have the local coefficient $y_r$ at $z_r$, and since $\Pi_S\hat R$ vanishes to order $\w_r+1$ there, the computation that led to Eq.~\eqref{edge local coefficients} gives
\beq
\Gamma_s(z) = x_r + (z-z_r)^{\w_r}y_r + \tilde a_r(s)\,(z-z_r)^{\w_r+1} + \cO\big[(z-z_r)^{\w_r+2}\big] \, ,
\nonumber
\eeq
with
\begin{equation}
    \tilde a_r(s) = \tilde a_r(0) + \frac{\Pi_S'(z_r)}{\gamma_r'}\,s \, ,
\label{edge next order}
\end{equation}
as in Eqs.~\eqref{Gamma near zr} and \eqref{odd ar slope}. As in \cite{Toro:letter}, the deflowed current $\Jt_r$ then sees the operator at $z_r$ as an unflowed primary of spin $\jt_r = \frac k2-j_r$ at the pole of $\tilde a_r$, which selects the constant map \eqref{e star} for \textit{all} $r\in S$. In the coordinate $-1/s$, the Jacobians \eqref{jacobian r} of the reflected operators are $\Pi_S'(z_r)/\gamma_r'$. In other words, the $d$ operators in $S$ are reflected at once, and they all sit at the same boundary point $\xi_*$, with $\xi_* = \infty$ in the coordinate $s$.

The system defined by Eqs.~\eqref{linear system} and \eqref{S conditions} is square at degree $\w_n-1$. With $p-x_nq$ and $q$ as unknowns, the conditions at $z_n$ only involve $p-x_nq$, with unit determinant, and the others state, up to the factors $x_{ni}$, that $q$ vanishes to order $\w'_i$ at each $z_i$ with $i<n$, where $\Bw' = \Bw+\sum_{r\in S}e_r$. Hence $\tau_S$ is what is known as a confluent Vandermonde determinant, and by Eq.~\eqref{def cP} with the charges $\Bw'$,
\beq
\cP_S = \prod_{i<n}x_{ni}^{\,\w'_i}\,z_{in}^{-\frac12\w'_i\w_n}\prod_{i<\ell<n}z_{i\ell}^{\,\frac12\w'_i\w'_\ell} \, ,
\label{P S}
\eeq
up to a sign. Each $r\in S$ contributes the factor $x_{nr}\,z_{rn}^{-\frac12\w_n}\prod_{\ell\neq r,n}z_{r\ell}^{\,\frac12\w_\ell} = (-\gamma_r')^{-\frac12}$, by Eq.~\eqref{mark slopes}, and each pair $r,r'\in S$ contributes $z_{rr'}^{1/2}$, so that
\beq
\cP_S^{\,2} = \pm\,\hat\cP_{\Bw}^{\,2}\;\frac{\prod_{r<r'\in S}z_{rr'}}{\prod_{r\in S}\gamma_r'} \, , \qquad \hat\cP_{\Bw} = \prod_{i<n}x_{ni}^{\,\w_i}\,z_{in}^{-\frac12\w_i\w_n}\prod_{i<\ell<n}z_{i\ell}^{\,\frac12\w_i\w_\ell} \, .
\label{P S hat}
\eeq

\begin{example}
Let us consider $\Bw = (1,1,0,4)$, for which $\Omega = 6 = 2\w_4-2$, i.e.~$d = 2$. We set $x_4 = z_4 = 0$ and, since the unflowed operator only depends on $x_3+y_3$, also $y_3 = 0$. Then $\hat R = (z-z_1)(z-z_2)$, and the maps \eqref{edge maps} read $\Gamma(z) = z^4/q(z)$, with $q = q_0+g\,\hat R$ a polynomial of degree at most four. The conditions $\Gamma(z_r) = x_r$ for $r = 1,2$ fix $q(z_r) = z_r^4/x_r$, and hence $q_0$. The remaining conditions fix
\beq
q'(z_r) = \frac{z_r^3\,(4x_r-y_rz_r)}{x_r^2} \quad (r = 1,2) \, , \qquad q(z_3) = \frac{z_3^4}{x_3} \, , \qquad q(0) = \frac1{y_4} \, ,
\label{q data 1104}
\eeq
i.e.~the values of $g$ at $z_1$, $z_2$, $z_3$ and $0$. For instance, $\gamma_3$ is the divided difference of the values $z_i^4/x_i$ at $z_1$, $z_2$ and $z_3$, while $\gamma_4 = \big(1/y_4-q_0(0)\big)/(z_1z_2)$. Taking derivatives with respect to the $y_i$ we get
\beq
\gamma_1' = -\frac{z_1^4}{x_1^2\,z_{12}} \, , \qquad \gamma_2' = -\frac{z_2^4}{x_2^2\,z_{21}} \, , \qquad \gamma_3' = -\frac{z_3^4}{x_3^2\,z_{31}z_{32}} \, , \qquad \gamma_4' = -\frac{1}{y_4^2\,z_1z_2} \, ,
\label{mark slopes 1104}
\eeq
in agreement with Eq.~\eqref{mark slopes}.

We now take $S = \{1,2\}$, so that $\Pi_S = \hat R$. The pencil \eqref{S pencil} is then
\beq
q_s = q_0 + \gamma_S\,\hat R + s\,\hat R^{\,2} \, .
\eeq
Here $q_0+\gamma_S\hat R$ is the cubic with the prescribed values and derivatives at $z_1$ and $z_2$. Adding $s\,\hat R^2$ does not change them, so that all the members have the local coefficients $y_1$ and $y_2$. As $s\to\infty$, the map $z^4/q_s$ tends to the constant $x_4 = 0$. The other two operators select the members \eqref{edge points}, namely
\beq
\xi_3 = \frac{\gamma_3-\gamma_S(z_3)}{z_{31}z_{32}} \, , \qquad \xi_4 = \frac{\gamma_4-\gamma_S(0)}{z_1z_2} \, .
\label{xi 1104}
\eeq
Hence a map with the four local coefficients exists if and only if $\xi_3 = \xi_4$, a single condition.

Expanding the members around $z_r$ we find
\beq
\tilde a_r(s) = \tilde a_r(0) - \frac{x_r^2\,z_{12}^2}{z_r^4}\,s \, , \qquad r = 1,2 \, ,
\label{a tilde 1104}
\eeq
as in Eq.~\eqref{edge next order}. Both reflected operators thus sit at $s = \infty$. Finally, Eq.~\eqref{P S hat} gives $\hat\cP_{\Bw} = x_1x_2\,z_{12}^{1/2}/(z_1z_2)^2$, up to a sign.
\end{example}

\subsection{Ward identities at the edge}
\label{sec: edge Ward}

As stated in Section~\ref{sec: odd choice}, for odd $\Omega$ Eq.~\eqref{odd general solution} follows from the pencil of the reflected operator \cite{Toro:letter}, see Appendix~\ref{app: reflected ward}. Writing the correlator as $|\cP_r^{-k}\prod_i(\xi_i')^{\jt_i}|^2\,\Phi$, with $\xi_i' = d\xi_i/d\tilde y_i$, the residue at $z_r$ is the prefactor times $(s-\xi_r)^2u - 2\jt_r(s-\xi_r)\Phi$, with an unknown $u$, and the vanishing of the sum of residues gives the global Ward identities with $\partial_{\xi_r}\Phi$ replaced by $u$. This unknown is then fixed to $u = \partial_{\xi_r}\Phi$ by the condition $\Res_{z=z_r}(z-z_r)^{\w_r}G^+ = \partial_{y_r}\vev{\cdots}$ of Eq.~\eqref{flowed OPE plus}, which plays the role of the null-vector constraint \eqref{null plane}.

In the edge cases two things change. First, the $d$ reflected operators sit at the same point $\xi_*$, so that $\Phi$ is a function of the $n-d$ points $\xi_\ell$, $\ell\notin S$, and of $\xi_*$, and the Ward identities give
\beq
\sum_{\ell\notin S}\cD_{\xi_\ell}(s)\Phi + (s-\xi_*)\sum_{r\in S}\off{(s-\xi_*)\,u_r - 2\jt_r\,\Phi} = 0 \, ,
\label{edge Ward u}
\eeq
with one unknown $u_r$ for each $r\in S$. Second, since the member \eqref{e star} does not depend on the $y_r$, the conditions that fixed $u$ for odd $\Omega$ no longer fix the different $u_r$, and only state that $\Phi$ does not depend on the $y_r$ at fixed points, while Eq.~\eqref{edge Ward u} only fixes their sum, $\sum_ru_r = \partial_{\xi_*}\Phi$. We thus obtain
\beq
\vev{\prod_{i=1}^nV^{\w_i}_{j_i}(x_i,y_i,z_i)} = \Bigg|\cP_S^{-k}\prod_{i=1}^n\of{\frac{d\xi_i}{d\tilde y_i}}^{\jt_i}\Bigg|^2\Phi(\xi_{\ell},\xi_*;\Bz) \, ,
\label{edge solution}
\eeq
where $\Phi$ satisfies the global Ward identities of $n-d$ primaries of spins $j_\ell$ at the $\xi_\ell$ and of a primary of spin $\jt_S = \sum_{r\in S}\jt_r$ at $\xi_*$.
Physically, the $d$ reflected operators sit at the same boundary point, and the global Ward identities only see their total spin $\jt_S$. The function $\Phi$ thus depends on $n-d-2$ cross-ratios, $d-1$ fewer than in the generic case, which is the additional constraint observed in \cite{Dei:2021yom} for $n = 4$. The KZ equations, on the other hand, no longer fix $\Phi$, since the insertion of two deflowed currents involves the $u_r$ separately. This is the counterpart of the statement of \cite{Ribault:2005ms} that, for two or more units of violation, only some combinations of the KZ equations hold.

\subsection{Fixing the normalization}
\label{sec: edge series}

We fix $\Phi$ instead using the series identification \eqref{series id}. The argument is similar to that of the odd case in Section~\ref{sec: norm steps}.
Let us fix $y_r = 0$ for all $r\in S$ for now, so that Eqs.~\eqref{linear system} and \eqref{S conditions} define the linear system with charges
\beq
\Bw' = \Bw + \sum_{r\in S}e_r \, ,
\label{w prime}
\eeq
which has $\w'_{\max} = \w_{\max}$ and $\Omega' = \Omega+d = 2\w'_{\max}$, so that it sits at the boundary of the range \eqref{scope}. The pencil \eqref{S pencil} is then the even pencil with charges $\Bw'$, for which $V^{\w_r+1}_{\jt_r}(x_r,y'_r,z_r)$ sits at the member with $\tilde a_r = y'_r$. By Eq.~\eqref{edge next order}, the latter moves towards the constant map as $y'_r\to\infty$. Combining Eqs.~\eqref{series id} and \eqref{normalization even} then shows that the edge correlator under consideration can be written formally as
\begin{align}
\vev{\prod_{i=1}^nV^{\w_i}_{j_i}(x_i,y_i,z_i)} = {}& \prod_{r\in S}\cN(j_r)\,\Bigg|\cP_S^{-k}\prod_{\ell\notin S}\of{\frac{\gamma_\ell'}{\Pi_S(z_\ell)}}^{j_\ell}\prod_{r\in S}\of{\frac{\Pi_S'(z_r)}{\gamma_r'}}^{\jt_r}\Bigg|^2 \nn\\
& \times\vev{\prod_{\ell\notin S}V_{j_\ell}(\xi_\ell,z_\ell)\prod_{r\in S}V_{\jt_r}(\infty,z_r)} \, .
\label{edge F}
\end{align}
This holds for all $y_r$, since by Eq.~\eqref{edge solution} $\Phi$ does not depend on the $y_r$ at fixed points.

Our goal is to give a more explicit definition of the (limit of the) unflowed correlator appearing in the second line of Eq.~\eqref{edge F}. Before taking the limit, we invert the boundary, $x\to-1/x$. Including its antiholomorphic dependence, this correlator is then $\prod_{r\in S}|\xi_r|^{-4\jt_r}$ times a correlator in which the operators of $S$ sit at the points $\eta_r = -1/\xi_r$, while the other operators stay at finite points. As the $\xi_r$ go to infinity at the same rate, these operators collide at $\eta_r = 0$, and their operator products generate a term analytic in the $\eta_r$, as well as terms with additional powers set by the spins of the intermediate states. By Eq.~\eqref{edge next order}, $\xi_r$ is proportional to $y'_r$ at large $y'_r$, and since Eq.~\eqref{series id} keeps the term of order zero in each $1/y'_r$, only the analytic term enters, giving
\beq
\vev{\prod_{\ell\notin S}V_{j_\ell}(\xi_\ell,z_\ell)\prod_{r\in S}V_{\jt_r}(\infty,z_r)} \equiv \bigg[\prod_{r\in S}|\xi_r|^{4\jt_r}\vev{\prod_{\ell\notin S}V_{j_\ell}(\xi_\ell,z_\ell)\prod_{r\in S}V_{\jt_r}(\xi_r,z_r)}\bigg]_{\rm an}\bigg|_{1/\xi_r = 0} \, ,
\label{edge infinity}
\eeq
where $[\cdots]_{\rm an}$ denotes precisely this analytic piece. We will argue in Section~\ref{sec: edge Liouville} that for ${\rm Re}\,J>\frac{kd}{2}$, with $J = \sum_ij_i$, the other terms vanish, so that Eq.~\eqref{edge infinity} is an ordinary limit. For other values of the spins it is defined by analytic continuation.

Moreover, the prefactors of Eq.~\eqref{edge F} depend on $S$ only through simple factors. By Eq.~\eqref{P S hat}, the powers of each $\gamma_r'$ combine into $\frac k2-\jt_r = j_r$, and since $\prod_{r\in S}\Pi_S'(z_r) = \pm\prod_{r<r'\in S}z_{rr'}^{\,2}$, Eq.~\eqref{edge F} becomes, up to a phase,
\beq
\boxed{\;\vev{\prod_{i=1}^nV^{\w_i}_{j_i}(x_i,y_i,z_i)} = \Bigg|\hat\cP_{\Bw}^{-k}\,\prod_{i=1}^n\of{\frac{d\gamma_i}{dy_i}}^{j_i}\Bigg|^2\Phi_d(\gamma_1,\dots,\gamma_n;\Bz)\;} \, ,
\label{edge marks}
\eeq
with
\beq
\Phi_d = \prod_{r\in S}\cN(j_r)\,\Bigg|\prod_{r<r'\in S}z_{rr'}^{\,\frac k2}\,\prod_{r\in S}\frac{1}{\Pi_S'(z_r)^{j_r}}\,\prod_{\ell\notin S}\frac{1}{\Pi_S(z_\ell)^{j_\ell}}\Bigg|^2\vev{\prod_{\ell\notin S}V_{j_\ell}(\xi_\ell,z_\ell)\prod_{r\in S}V_{\jt_r}(\infty,z_r)} \, .
\label{Phi d}
\eeq
Eq.~\eqref{edge marks} has the form of Eq.~\eqref{normalization even}, with the marks in place of the points of the pencil and $\Phi_d$ in place of the unflowed correlator.

Since the correlator does not depend on $S$, neither does $\Phi_d$, although this is not manifest in Eq.~\eqref{Phi d}. Moreover, by Eq.~\eqref{edge points}, the shift $\gamma_i\to\gamma_i+P(z_i)$, with $\deg P\leq d$, translates all the $\xi_\ell$ by the coefficient of $z^d$ in $P$, while a rescaling of the marks rescales the $\xi_\ell$. Hence
\beq
\Phi_d(\gamma_i+P(z_i);\Bz) = \Phi_d(\gamma_i;\Bz) \, , \qquad \Phi_d(\lambda\gamma_i;\Bz) =  |\lambda|^{kd-2J}\,\Phi_d(\gamma_i;\Bz) \, ,
\label{Phi d invariance}
\eeq
which generalize the translations and dilatations of the boundary, and $\Phi_d$ is a function of $n-d-2$ invariants of the marks. For $n = d+2$ there are none, and since the divided difference of the marks is invariant under the shifts,
\beq
\Phi_d = f(\Bz)\,\Bigg|\sum_{i=1}^n\frac{\gamma_i}{\prod_{\ell\neq i}z_{i\ell}}\Bigg|^{kd-2J} \, ,
\label{edge maximal}
\eeq
so that the dependence on the $x_i$ and the $y_i$ is completely fixed.

\begin{example}
In the example with $\Bw = (1,1,0,4)$, we can follow the operators of $S = \{1,2\}$ as their local coefficients go to infinity. Setting $y_1 = y_2 = 0$ gives $\Bw' = (2,2,0,4)$, with $\Omega' = 8 = 2\w_4$. By Eq.~\eqref{a tilde 1104}, the operators $V^2_{\jt_r}(x_r,y'_r,z_r)$ sit at
\beq
\xi_r = -\frac{z_r^4\,\big(y'_r-\tilde a_r(0)\big)}{x_r^2\,z_{12}^2} \, , \qquad r = 1,2 \, ,
\eeq
which grow linearly with $y'_r$. In the inverted coordinates $\eta_r = -1/\xi_r$ both operators approach zero, and $\eta_1/\eta_2$ stays fixed if $y'_1/y'_2$ does. For each of them, Eq.~\eqref{series id} gives a factor $(y'_r)^{2\jt_r}$ and the inversion a factor $\xi_r^{-2\jt_r}$. Together with the Jacobian $\big(\gamma_r'/\Pi_S'(z_r)\big)^{\jt_r}$, where $\Pi_S'(z_1) = z_{12}$ and $\Pi_S'(z_2) = z_{21}$, we are left with $\big(\Pi_S'(z_r)/\gamma_r'\big)^{\jt_r}$, which is the factor of Eq.~\eqref{edge F}.

Since $n = d+2$, Eq.~\eqref{edge maximal} fixes the correlator up to $f(\Bz)$, and we only need the divided difference of the marks. It does not change if we subtract the parabola $g_{\xi_3}$ from the marks, which only leaves $\gamma_4 - g_{\xi_3}(0) = z_1z_2\,\xi_{43}$. Hence the divided difference is $\xi_{34}/z_3$, and, up to a phase,
\begin{align}
& \vev{V^1_{j_1}(x_1,y_1,z_1)\,V^1_{j_2}(x_2,y_2,z_2)\,V_{j_3}(x_3,z_3)\,V^4_{j_4}(0,y_4,0)} \nn\\
& \qquad = f(\Bz)\,\Bigg|\hat\cP_{\Bw}^{-k}\prod_{i=1}^4(\gamma_i')^{j_i}\of{\frac{\xi_{34}}{z_3}}^{k-J}\Bigg|^2 \, ,
\label{edge 1104}
\end{align}
with the derivatives of the marks given in Eq.~\eqref{mark slopes 1104}, and $f(\Bz)$ given below in Eq.~\eqref{f 4pt}. The local coefficients $y_1$ and $y_2$ only enter through $\gamma_S$, i.e.~through the points \eqref{xi 1104}. As in the odd example, the base of the last factor vanishes where a map with the four local coefficients exists.
\end{example}

\subsection{\texorpdfstring{$H_3^+$}{H3+}--Liouville correspondence}
\label{sec: RT review}

It remains to compute the correlator in Eq.~\eqref{Phi d}. The unflowed correlators are those of the $H_3^+$ model, analytically continued in the spins \cite{Teschner:1997ft,Teschner:1999ug,Maldacena:2001km}, which can be written in terms of Liouville correlators \cite{Ribault:2005wp}. This is simplest in the $\mu$-basis,
\beq
V_j(x,z) = \frac1\pi\int d^2\mu\,|\mu|^{2j-2}\,e^{\mu x-\bar\mu\bar x}\,V_j(\mu,z) \, .
\label{mu basis}
\eeq
With the Liouville parameters
\beq
b^2 = \frac{1}{k-2} \, , \qquad Q = b+\frac1b \, , \qquad \Delta(\alpha) = \alpha(Q-\alpha) \, , \qquad \alpha_i = b\Big(\frac k2-j_i\Big) \, ,
\eeq
the correspondence of \cite{Ribault:2005wp}, written for any value of $\nu$, reads
\begin{align}
\vev{\prod_{i=1}^nV_{j_i}(\mu_i,z_i)} &= \frac{\pi\,b}{2\,(-\pi)^{n}}\Big(\frac{\nu_*}{\nu}\Big)^{n-2}\delta^{(2)}\Big(\sum_i\mu_i\Big)\,|\Theta_n|^2 \vev{\prod_{i=1}^nV_{\alpha_i}(z_i)\prod_{a=1}^{n-2}V_{-\frac1{2b}}(w_a)}_{\!L} \, ,
\label{RT mu}
\end{align}
where $\langle\cdots\rangle_L$ is a Liouville correlator with $n-2$ degenerate fields at the points $w_a$ defined by
\beq
\sum_{i=1}^n\frac{\mu_i}{t-z_i} = u\,\frac{\cY(t)}{\Pi(t)} \, , \qquad \cY(t) = \prod_{a=1}^{n-2}(t-w_a) \, , \qquad \Pi(t) = \prod_{i=1}^n(t-z_i) \, ,
\label{RT map}
\eeq
with $u = \sum_i\mu_iz_i$, and
\beq
\Theta_n = u\prod_{i<\ell}z_{i\ell}^{\,\frac{k-2}{2}}\prod_{a<b}w_{ab}^{\,\frac{k-2}{2}}\prod_{i,a}(z_i-w_a)^{-\frac{k-2}{2}} \, .
\label{Theta n}
\eeq
The fields of \cite{Ribault:2005wp} have spin $j_{\rm RT} = -j$ and momentum $\alpha = b(j_{\rm RT}+1)+\frac1{2b}$, which is our $\alpha_i$. Eq.~\eqref{RT mu} is their correspondence for
\beq
\nu_* = -\pi b^2\,\gamma(-b^2) \, ,
\label{nu Teschner}
\eeq
the value of $\nu$ in their two-point function, with the Liouville correlators of \cite{Zamolodchikov:1995aa} at $\mu_L = b^2/\pi^2$ \cite{Teschner:1999ug,Maldacena:2001km}. The unflowed correlators are proportional to $\nu^{1-J}$, like Eq.~\eqref{two-point unflowed} and the structure constants of \cite{Maldacena:2001km}, and the Liouville correlator to $\mu_L^{J+1-n}$. Hence Eq.~\eqref{RT mu} holds for any $\nu$, as in Eq.~\eqref{B j}, with $\pi\mu_L\gamma(b^2) = 1/\nu$, which we take in the rest of this section. The reflection $j\to1-j$ is then the Liouville reflection $\alpha\to Q-\alpha$.

In the $x$-basis, the residues of Eq.~\eqref{RT map} give $\mu_i = u\,\cY(z_i)/\Pi'(z_i)$, so that the $\mu_i$ are traded for $u$ and the $w_a$, with a Cauchy determinant as Jacobian,
\beq
\prod_id^2\mu_i\;\delta^{(2)}\Big(\sum_i\mu_i\Big) = \frac{|u|^{2(n-2)}\prod_{a<b}|w_{ab}|^2}{(n-2)!\,\prod_{i<\ell}|z_{i\ell}|^2}\;d^2u\prod_ad^2w_a \, ,
\label{RT measure}
\eeq
where $1/(n-2)!$ accounts for the permutations of the $w_a$. Moreover, $\sum_i\mu_ix_i = u\,X(\Bx)$, with
\beq
X(\Bx) = \sum_{i=1}^nx_i\,\frac{\cY(z_i)}{\Pi'(z_i)} \, ,
\label{def X RT}
\eeq
and the integral over $u$ is
\beq
\int d^2u\,|u|^{2a-2}\,e^{uX-\bar u\bar X} = \pi\gamma(a)\,|X|^{-2a} \, ,
\label{Fourier power}
\eeq
understood, here and below, by analytic continuation in $a$. Collecting the powers, one finds
\begin{multline}
\vev{\prod_{i=1}^nV_{j_i}(x_i,z_i)} = \frac{(-1)^n\,b\,\gamma(J)}{2\,\pi^{2n-2}\,(n-2)!}\Big(\frac{\nu_*}{\nu}\Big)^{n-2}\prod_{i<\ell}|z_{i\ell}|^{k-2j_i-2j_\ell} \\
\times\int\prod_{a=1}^{n-2}d^2w_a\,|X(\Bx)|^{-2J}\prod_{a<b}|w_{ab}|^k\prod_{i,a}|z_i-w_a|^{2j_i-k}\vev{\prod_{i=1}^nV_{\alpha_i}(z_i)\prod_{a=1}^{n-2}V_{-\frac1{2b}}(w_a)}_{\!L} \, .
\label{RT x}
\end{multline}
The boundary points only appear through $X$, which is invariant under their translations. For $n = 2$, $X = x_{12}/z_{12}$, and Eq.~\eqref{RT x} reduces to Eq.~\eqref{two-point unflowed full}, including its contact term \cite{Maldacena:2001km}, which checks the constant for any $\nu$.

\subsection{Liouville representation for the edge correlators}
\label{sec: edge Liouville}

We now apply Eq.~\eqref{RT mu} to the unflowed correlator in Eq.~\eqref{Phi d}, with the spins $j_\ell$ for $\ell\notin S$ and $\jt_r$ for $r\in S$, so that the momentum at $z_r$ is $b\,(\frac k2-\jt_r) = b\,j_r$. We write the operators at infinity in the $\mu$-basis, take the relevant limit for each of them, and change variables to the marks. Along the way, each operator that is sent to infinity removes one degenerate field.

By Eqs.~\eqref{mu basis} and \eqref{Fourier power}, the behaviour as $\xi_r\to\infty$ is governed by small $\mu_r$. A term $A\,|\mu_r|^{2\jt_r}$ contributes $\gamma(2\jt_r)\,A$ to Eq.~\eqref{edge infinity}, while a term proportional to $|\mu_r|^{2-2\jt_r}$ only gives a contact term at $\xi_r = 0$. We thus need the coefficient of $\prod_{r\in S}|\mu_r|^{2\jt_r}$ in Eq.~\eqref{RT mu} in this regime. As $\mu_r\to0$, one of the zeros of Eq.~\eqref{RT map}, which we call $w_r$, approaches $z_r$,
\beq
w_r - z_r = -\frac{\mu_r}{\varphi_r(z_r)}\,\big(1+\cO(\mu_r)\big) \, , \qquad \varphi_r(t) = \sum_{i\neq r}\frac{\mu_i}{t-z_i} \, ,
\label{mu r small}
\eeq
while the other zeros tend to those of $\varphi_r$. Eq.~\eqref{Theta n} then gives $|\Theta_n|^2 = |w_r-z_r|^{2-k}\,|\Theta_{n-1}|^2\,\big(1+\cO(\mu_r)\big)$. Now, the operator product expansion of the degenerate field with $V_{bj_r}$ has two channels \cite{Zamolodchikov:1995aa},
\beq
V_{-\frac1{2b}}(w_r)\,V_{bj_r}(z_r) = \tilde C_-(bj_r)\,|w_r-z_r|^{2(k-1-j_r)}\,V_{bj_r+\frac1{2b}}(z_r) + |w_r-z_r|^{2j_r}\,V_{bj_r-\frac1{2b}}(z_r) + \dots \, ,
\eeq
which scale as $|\mu_r|^{2\jt_r}$ and $|\mu_r|^{2-2\jt_r}$, respectively, i.e.~the two behaviours of an operator of spin $\jt_r$. The first of these channels corresponds to the operator at infinity. Since $Q-bj_r-\frac1{2b} = \alpha_r$, the Liouville reflection $V_{bj_r+\frac1{2b}} = R_L\big(bj_r+\frac1{2b}\big)\,V_{\alpha_r}$ turns its momentum into that of the original spin $j_r$. In other words, an operator at infinity removes one degenerate field, its vertex operator stays in the Liouville correlator with the momentum $\alpha_r$, and it contributes a factor $|\varphi_r(z_r)|^{2j_r-k}$.

Since $w_r$ approaches $z_r$ while the other zeros stay at a finite distance from it, the limits for each of the $d$ reflected operators can be taken one at a time. Using $\cN(j) = \nu^{\frac k2-2j}/\gamma(b^2(2j-1))$ and the expressions of \cite{Zamolodchikov:1995aa} for $\tilde C_-$ and $R_L$ at $\pi\mu_L\gamma(b^2) = 1/\nu$ we find
\beq
\cN(j_r)\,\gamma(2\jt_r)\,\tilde C_-(bj_r)\,R_L\Big(bj_r+\frac1{2b}\Big) = (k-2)\,\nu^{1-\frac k2} \, ,
\label{constant per r}
\eeq
independent of $j_r$. Transforming the remaining operators to the points $\xi_\ell$ with Eq.~\eqref{mu basis}, we obtain
\begin{multline}
\prod_{r\in S}\cN(j_r)\,\vev{\prod_{\ell\notin S}V_{j_\ell}(\xi_\ell,z_\ell)\prod_{r\in S}V_{\jt_r}(\infty,z_r)} = \frac{(-1)^n\,b}{2\,\pi^{2n-d-1}}\Big(\frac{\nu_*}{\nu}\Big)^{n-2} \\
\times\int\prod_{\ell\notin S}d^2\mu_\ell\,|\mu_\ell|^{2j_\ell-2}\,e^{\mu_\ell\xi_\ell-\bar\mu_\ell\bar\xi_\ell}\;\delta^{(2)}\Big(\sum_{\ell\notin S}\mu_\ell\Big)\prod_{r\in S}|\varphi(z_r)|^{2j_r-k} \\
\times\big((k-2)\,\nu^{1-\frac k2}\big)^d\,|\Theta_{n-d}|^2\,\vev{\prod_{i=1}^nV_{\alpha_i}(z_i)\prod_{a=1}^{n-d-2}V_{-\frac1{2b}}(w_a)}_{\!L} \, ,
\label{edge mu}
\end{multline}
where $\Theta_{n-d}$ is Eq.~\eqref{Theta n} for the $n-d$ operators not in $S$, and the $w_a$ are the zeros of
\beq
\varphi(t) = \sum_{\ell\notin S}\frac{\mu_\ell}{t-z_\ell} = u\,\frac{\Pi_S(t)\,\cY(t)}{\Pi(t)} \, , \qquad \cY(t) = \prod_{a=1}^{n-d-2}(t-w_a) \, .
\label{phi S}
\eeq
This is Eq.~\eqref{RT mu} for the operators not in $S$, except that the Liouville correlator contains all the $n$ vertex operators, with the momenta of the original spins, and that each reflected operator contributes the value of $\varphi$ at its insertion point.

Finally, we change variables to $u$ and the $w_a$, as in Eq.~\eqref{RT measure} for $n-d$ operators with finite insertion points. By Eq.~\eqref{phi S}, $\mu_\ell = u\,\Pi_S(z_\ell)\,\cY(z_\ell)/\Pi'(z_\ell)$ for $\ell\notin S$ and $\varphi(z_r) = u\,\Pi_S'(z_r)\,\cY(z_r)/\Pi'(z_r)$ for $r\in S$. With Eq.~\eqref{edge points} the exponent becomes
\beq
\sum_{\ell\notin S}\mu_\ell\,\xi_\ell = u\sum_{\ell\notin S}\big(\gamma_\ell-\gamma_S(z_\ell)\big)\frac{\cY(z_\ell)}{\Pi'(z_\ell)} = u\sum_{i=1}^n\gamma_i\,\frac{\cY(z_i)}{\Pi'(z_i)} = u\,X(\boldsymbol\gamma) \, ,
\label{exponent marks}
\eeq
since $\gamma_r = \gamma_S(z_r)$ for $r\in S$ and the residues of $\gamma_S\cY/\Pi$ add up to zero. This is the function $X$ of Eq.~\eqref{def X RT} on the marks, and $S$ has disappeared from it. The integral over $u$ is Eq.~\eqref{Fourier power} with $a = J-\frac{kd}{2}$, and a direct computation shows that the powers of $|w_{ab}|$, $|z_i-w_a|$ and $|z_{i\ell}|$ are those of Eq.~\eqref{RT x}, whether or not the operators belong to $S$. This allows us to derive our final expression for the edge function $\Phi_d$, which reads
\beq
\boxed{\;\begin{aligned}
\Phi_d(\boldsymbol\gamma;\Bz) ={}& \frac{(-1)^n\,b\;\gamma\big(J-\frac{kd}{2}\big)}{2\,\pi^{2n-d-2}\,(n-2-d)!}\Big(\frac{\nu_*}{\nu}\Big)^{n-2}\big((k-2)\,\nu^{1-\frac k2}\big)^d\,\prod_{i<\ell}|z_{i\ell}|^{k-2j_i-2j_\ell} \\
&\times\int\prod_{a=1}^{n-2-d}d^2w_a\,|X(\boldsymbol\gamma)|^{kd-2J}\prod_{a<b}|w_{ab}|^k\prod_{i,a}|z_i-w_a|^{2j_i-k} \\
&\times\vev{\prod_{i=1}^nV_{\alpha_i}(z_i)\prod_{a=1}^{n-2-d}V_{-\frac1{2b}}(w_a)}_{\!L}
\end{aligned}\;} \, ,
\label{edge Liouville}
\eeq
with $X(\boldsymbol\gamma) = \sum_i\gamma_i\prod_a(z_i-w_a)/\prod_{m\neq i}z_{im}$. Together with Eq.~\eqref{edge marks}, this fixes the exact form of the edge-case correlators in terms of Liouville correlators.

Let us discuss what this result means. Eq.~\eqref{edge Liouville} is Eq.~\eqref{RT x} for the unflowed correlator of the same spins, with the marks in place of the boundary points, $d$ fewer degenerate fields, $J$ replaced by $J-\frac{kd}{2}$, and a factor $\pi(k-2)\,\nu^{1-\frac k2}$ for each unit of $d$. No constant is left undetermined, and neither $S$ nor the reflected spins appear, which for $n>d+2$ is a non-trivial check, since the derivation uses $S$ at every step. Since $\cY$ has degree $n-d-2$, $X$ is invariant under $\gamma_i\to\gamma_i+P(z_i)$ with $\deg P\leq d$, which is Eq.~\eqref{Phi d invariance}. For $n = d+2$ we recover Eq.~\eqref{edge maximal}, with $f(\Bz)$ a Liouville correlator without degenerate fields. In particular, the correlator of three unflowed primaries and one operator with two units of spectral flow, with $\Bw = (0,0,0,2)$, is given by a Liouville four-point function, see Eq.~\eqref{edge 0002}. For $n>d+2$, $X$ vanishes for all $w_a$ if and only if a polynomial of degree at most $d$ goes through the marks, i.e.~where a map with all the local coefficients $y_i$ exists, and for ${\rm Re}\,J>\frac{kd}{2}$ the correlator is singular there. Table~\ref{tab: edge d} summarizes how the picture depends on $d$.

\begin{table}[t]
\centering
\small
\begin{tabular}{>{\raggedright}p{2.9cm}>{\raggedright}p{3.1cm}>{\raggedright}p{3.2cm}>{\raggedright\arraybackslash}p{3.7cm}}
\toprule
& $d = 0$ & $d = 1$ & $2\leq d\leq n-2$ \\
\midrule
maps of degree $\w_{\max}$ & pencil, $g = s$ & lines $g = a+bz$ & polynomials $g$ of degree $d$ \\
a map with all the $y_i$ exists if & all the $\xi_i$ coincide & the marks are collinear & the marks lie on a polynomial of degree at most $d$ \\
$\Phi$ & unflowed correlator, Eq.~\eqref{normalization even} & reflected spins, Eq.~\eqref{odd solution} & Eq.~\eqref{edge Liouville} \\
degenerate fields & $n-2$ & $n-3$ & $n-2-d$ \\
\bottomrule
\end{tabular}
\caption{The edge range \eqref{edge range} together with its two neighbours, $d = 0$ at the boundary of the even range and $d = 1$ at the boundary of the odd range. In all cases the condition in the second row has codimension $n-d-1$, and the last row counts the degenerate fields in the Liouville representation of $\Phi$.}
\label{tab: edge d}
\end{table}

Besides Eq.~\eqref{RT mu}, the degenerate operator product and the Liouville reflection, the derivation only assumes that the expansion at small $\mu_r$ commutes with the remaining integrals. Other regions of the integrals give other powers of the $\xi_r$. When all the $\mu_i$ are of order $1/\Lambda$ as the $\xi_r$ grow as $\Lambda$, the correlator times $\prod_r|\xi_r|^{4\jt_r}$ behaves as $|\Lambda|^{2(\frac{kd}{2}-J)}$, which decays for ${\rm Re}\,J>\frac{kd}{2}$, so that Eq.~\eqref{edge infinity} is then an ordinary limit. The derivation applies equally to $d = 1$, and for $n = 3$ it reproduces the three-point function of the $H_3^+$ model with the structure constant of \cite{Teschner:1999ug,Ribault:2005wp}.\footnote{The structure constant in Eq.~(2.14) of \cite{Maldacena:2001km} has the opposite sign. The sign of \cite{Teschner:1999ug,Ribault:2005wp} is the one for which the three-point function reduces to the two-point function \eqref{two-point unflowed} when one of the operators is the identity.}

\subsection{Four-point functions}
\label{sec: edge 4pt}

Let us now apply these results to four-point functions. For $n = 4$ the range \eqref{edge range} only contains $d = 2$, i.e.~$\w_4 = \w_1+\w_2+\w_3+2$, and since $n = d+2$, Eqs.~\eqref{edge marks}, \eqref{edge maximal} and \eqref{edge Liouville} give the correlator in closed form. Up to a phase,
\beq
\vev{\prod_{i=1}^4V^{\w_i}_{j_i}(x_i,y_i,z_i)} = f(\Bz)\;\Bigg|\hat\cP_{\Bw}^{-k}\prod_{i=1}^4\of{\frac{d\gamma_i}{dy_i}}^{j_i}\Bigg(\sum_{i=1}^4\frac{\gamma_i}{\prod_{\ell\neq
i}z_{i\ell}}\Bigg)^{k-J}\Bigg|^2 \, ,
\label{edge 4pt}
\eeq
with
\beq
f(\Bz) = \frac{\gamma(-b^2)^2\,\gamma(J-k)}{2\pi^2\sqrt{k-2}\;\nu^k}\prod_{i<\ell}|z_{i\ell}|^{k-2j_i-2j_\ell}\vev{\prod_{i=1}^4V_{\alpha_i}(z_i)}_{\!L} \, ,
\label{f 4pt}
\eeq
where we used Eq.~\eqref{nu Teschner}. The function $f(\Bz)$ only depends on the spins and the $z_i$, and it is the same for all the charges with $d = 2$, which only enter Eq.~\eqref{edge 4pt} through the marks and $\hat\cP_{\Bw}$. In other words, all these correlators are given by the same Liouville four-point function without degenerate fields. When $\w_\ell\leq1$ for $\ell\leq3$, the local Ward identities \eqref{local Ward} at $z_4$ contain no unknown modes, since the term of $V^{\w_4}_{j_4}$ drops out of Eq.~\eqref{G def} at $x = x_4$, and the other operators only contribute $\partial_{x_\ell}$ and $\partial_{y_\ell}$.

The simplest instance is $\Bw = (0,0,0,2)$, i.e.~three unflowed primaries and one operator with two units of spectral flow. Then $\hat R = 1$ and $q_0 = 0$, so that $e_c = (x_4,1)$ and the maps \eqref{edge maps} are
\beq
\Gamma_g(z) = x_4 + \frac{(z-z_4)^2}{g(z)} \, , \qquad \deg g\leq 2 \, .
\eeq
Since $\w_i = 0$ for $i\leq3$, the unflowed operators impose no condition in Eq.~\eqref{linear system}. By Eq.~\eqref{unflowed y} they only depend on $x_i+y_i$, so that we can set $y_i = 0$. Each of them then marks the value of $g(z_i)$ for which $\Gamma_g(z_i) = x_i$, see footnote~\ref{fn: edge unflowed}, while the operator at $z_4$ fixes the local coefficient $1/g(z_4) = y_4$. The marks and their slopes are thus
\beq
\gamma_i = \frac{z_{i4}^{\,2}}{x_{i4}} \, , \qquad \gamma_i' = -\frac{z_{i4}^{\,2}}{x_{i4}^{\,2}} \quad (i\leq3) \, , \qquad \gamma_4 = \frac1{y_4} \, , \qquad \gamma_4' = -\frac1{y_4^2} \, ,
\label{marks 0002}
\eeq
in agreement with Eq.~\eqref{mark slopes}, and with Eq.~\eqref{edge gamma} for $i = 4$, while $\hat\cP_{\Bw} = 1$. For $S = \{1,2\}$, the pencil \eqref{S pencil} is $g_s = \gamma_S + s\,(z-z_1)(z-z_2)$, with $\gamma_S$ the line through the marks at $z_1$ and $z_2$, and its member at $s = \infty$ is $e_* = (z-z_1)(z-z_2)\,(x_4,1)$. The other two operators sit at the points $\xi_3$ and $\xi_4$ of Eq.~\eqref{edge points}. Since the divided difference of four values vanishes on polynomials of degree at most two, we can subtract $g_{\xi_3}$ from the marks. This only leaves $\gamma_4-g_{\xi_3}(z_4) = (z_4-z_1)(z_4-z_2)\,\xi_{43}$, so that
\beq
\sum_{i=1}^4\frac{\gamma_i}{\prod_{\ell\neq i}z_{i\ell}} = \frac{\xi_{43}}{z_{43}} \, .
\label{DD 0002}
\eeq
On the other hand, the unflowed correlator in Eq.~\eqref{edge F} has the spins $j_3$ and $j_4$ at $\xi_3$ and $\xi_4$, and the total spin $\jt_1+\jt_2 = k-j_1-j_2$ at infinity, so that by the global Ward identities it is proportional to $|\xi_{34}|^{2(k-J)}$. By Eq.~\eqref{DD 0002}, this is how the last factor of Eq.~\eqref{edge 4pt} arises. Altogether, we obtain, up to a phase,
\begin{multline}
\vev{V_{j_1}(x_1,z_1)\,V_{j_2}(x_2,z_2)\,V_{j_3}(x_3,z_3)\,V^2_{j_4}(x_4,y_4,z_4)} = f(\Bz)\,\Bigg|\prod_{i=1}^3\of{\frac{z_{i4}}{x_{i4}}}^{2j_i}y_4^{-2j_4}\Bigg|^2 \\
\times\Bigg|\sum_{i=1}^3\frac{z_{i4}}{x_{i4}\prod_{\ell\neq i,4}z_{i\ell}} + \frac{1}{y_4\,z_{41}z_{42}z_{43}}\Bigg|^{2(k-J)} \, .
\label{edge 0002}
\end{multline}
In this case, with the operator $\cD_{x_\ell}(x_4)$ of Eq.~\eqref{covariance}, the two local Ward identities at $z_4$ simply read
\beq
\sum_{\ell=1}^3\frac{\cD_{x_\ell}(x_4)\vev{\cdots}}{z_{4\ell}} = 0 \, , \qquad \sum_{\ell=1}^3\frac{\cD_{x_\ell}(x_4)\vev{\cdots}}{z_{4\ell}^{\,2}} = -\big(y_4^2\partial_{y_4} + 2j_4y_4\big)\vev{\cdots} \, ,
\label{local Ward 0002}
\eeq
and they are satisfied by Eq.~\eqref{edge 0002} for any $f(\Bz)$.

The correlators with $n = 4$ and $d = 2$ were first obtained in \cite{Dei:2021yom}, in a different form, later expressed through Liouville theory in \cite{Dei:2022pkr}, and the comparison was outlined in the End Matter of \cite{Toro:letter}. There, the dependence on the $x_i$ and the $y_i$ is carried by the polynomials $X_I$ of \cite[Eq.~(3.21)]{Dei:2021yom}, and the dependence on $z$ by the coincidence limit
\beq
f(z) = \lim_{x\to z}|x-z|^{2(J-k)}\vev{V_{j_1}(0,0)\,V_{j_2}(1,1)\,V_{j_3}(\infty,\infty)\,V_{j_4}(x,z)}
\label{DE f}
\eeq
of the unflowed four-point function with the same spins \cite[Eq.~(3.25)]{Dei:2021yom}. Let us show how both ingredients arise from the pencil of $S = \{r,r'\}$, with $a$ and $b$ the other two operators.

The function $f(z)$ is the coefficient of $|x-z|^{2(k-J)}$ in the unflowed four-point function. The flip identity \eqref{flip identity}, applied to the operators at $z_r$ and $z_{r'}$, writes the latter as an unflowed correlator with the reflected spins $\jt_r$ and $\jt_{r'}$, at the points $\xi_i$ of the pencil of Möbius maps with $\Gamma(z_r) = x_r$ and $\Gamma(z_{r'}) = x_{r'}$. In the frame of Eq.~\eqref{DE f}, $\xi_a = \xi_b$ when a single Möbius map goes through the four points $(z_i,x_i)$, i.e.~at $x = z$. By global covariance, this correlator depends on the $\xi_i$ through the cross-ratio $\xi_{ab}\xi_{rr'}/(\xi_{ar}\xi_{br'})$, so that the limits $\xi_a\to\xi_b$ and $\xi_r\to\xi_{r'}$ are the same. Hence the term that behaves as $|\xi_{ab}|^{2(k-J)}$, which gives $f(z)$, is the one that is analytic at $\xi_r = \xi_{r'}$, i.e.~it is given by the same unflowed correlator with $V_{\jt_r}$ and $V_{\jt_{r'}}$ at the same point that enters Eq.~\eqref{edge F}. Evaluating it with Eq.~\eqref{edge mu}, where no degenerate field is left, we find
\begin{multline}
f(z) = \frac{\gamma(-b^2)^2\,\gamma(J-k)}{2\pi^2\sqrt{k-2}\;\nu^k}\;|z|^{2(j_2+j_3-\frac k2)}\,|1-z|^{2(j_1+j_3-\frac k2)} \\
\times\vev{V_{\alpha_1}(0)\,V_{\alpha_2}(1)\,V_{\alpha_3}(\infty)\,V_{\alpha_4}(z)}_{\!L} \, ,
\label{f Liouville}
\end{multline}
for any choice of $r$ and $r'$. Up to the factors of $z_3$ absorbed in the operator at infinity, this is $|z(1-z)|^{2(J-k)}$ times Eq.~\eqref{f 4pt} in the same frame, i.e.~the same Liouville four-point function, the power of $z(1-z)$ being accounted for by the different prefactors. Our results are thus consistent with Eq.~(3.14) of \cite{Dei:2022pkr}, except for the power of $\nu$.\footnote{We believe there is a typo in Eq.~(3.14) of \cite{Dei:2022pkr}. In their conventions, where $\pi\mu_L\gamma(b^2) = \nu$, Eq.~\eqref{f Liouville} has $\nu^{k+2-2J}$ instead of $\nu^{k-J}$, so that $f$ is proportional to $\nu^{1-J}$, like the unflowed correlators, and not to $\nu^{-1}$. This power also follows from Eqs.~(A.11), (A.19) and (A.24) of \cite{Dei:2022pkr}.}

The prefactors are matched in the same way. The factors $\cN(j_r)\,\cN(j_{r'})$ of the flip identity cancel those of Eq.~\eqref{edge F}, so that no free constant is left, and the remaining prefactors, powers of $\cP_S$, of the Jacobians and of the $\xi_i-\xi_\ell$, become the $X_I$ of \cite[Eq.~(3.21)]{Dei:2021yom}, while the powers of $z$ cancel, through
\beq
X_{(i\ell)} = \cP_S\,\frac{\xi_i - \xi_\ell}{\sqrt{\xi_i'\,\xi_\ell'}} \, ,
\label{edge X}
\eeq
which holds up to a phase for all $i\neq\ell$. Here $X_{(i\ell)} = \sqrt{z_{i\ell}}\,\cP_{\{i,\ell\}\triangle S}$ is Eq.~\eqref{def X} with $R = S$, and Eq.~\eqref{edge X} is the analogue of Eq.~\eqref{X}.

For completeness, let us derive Eq.~\eqref{edge X}. For $i,\ell\notin S$, the system of $\cP_{S\cup\{i,\ell\}}$ is that of the pencil of $S$ with $\cB_i$ and $\cB_\ell$ added, and Eq.~\eqref{edge X} follows from Eq.~\eqref{bordered det} with $\tau = \tau_S$, as in Section~\ref{sec: XI}. For $i\in S$ and $\ell\notin S$, the system without the condition \eqref{S conditions} at $z_i$ has, at degree $\w_{\max}-1$, the solutions $\varepsilon\propto\Pi_{S\setminus\{i\}}\,e_c$, normalized as in Eq.~\eqref{odd cofactor}, and adding $\cB_i$ or $\cB_\ell$ gives $\tau_S = \pm\,\cB_i(\varepsilon)$ and $\tau_{(S\setminus\{i\})\cup\{\ell\}} = \pm\,\cB_\ell(\varepsilon)$. Since $(z-z_i)\,\varepsilon = \lambda\,(\xi_*e_1+e_2)$ is a multiple of the member \eqref{e star}, Eq.~\eqref{border row on pencil} gives $z_{\ell i}\,\cB_\ell(\varepsilon) = \lambda\,\eta_\ell\,(\xi_*-\xi_\ell)$, while $\cB_i(\varepsilon) = -\lambda\,C\pi_i/q_1(z_i)$ is $\lambda$ times the numerator of Eq.~\eqref{tilde a} at $\xi_*$. With $\eta_\ell^2 = C\pi_\ell/\xi_\ell'$ and $q_1(z_i)^2 = C\pi_i/\xi_i'$, by Eqs.~\eqref{border row on pencil} and \eqref{jacobian r}, the monomials combine as in Section~\ref{sec: XI}. For $i,\ell\in S$ both sides vanish, since $\xi_i = \xi_\ell$ on the right, while on the left the system of $\cP_{S\setminus\{i,\ell\}}$ has the solution $\Pi_{S\setminus\{i,\ell\}}\,e_c$.

\section{Descendants}
\label{sec: descendants}

In this section we show that the techniques of the previous sections also compute correlators of flowed descendants, exactly at genus zero and for any $n$. We mainly focus on even-parity correlators with $\Omega\geq2\w_{\max}$, and briefly discuss the odd-parity cases at the end, while the edge cases are left for future work.

We first express the physical current $J(x;z)$ in terms of the deflowed current of Section~\ref{sec: deflowed}. Then, we obtain its modes around each insertion point by using the Taylor expansions of the members of the relevant pencil. This allows us to write any correlator of flowed descendants in terms of differential operators acting on the unflowed correlator.

Descendants have appeared in two important instances in this context: in the unknown contributions $F_i^{(m)}$ of the local Ward identities \eqref{local Ward}, and in the computation of superstring correlators in AdS$_3\times S^3\times T^4$, in particular for chiral primaries \cite{Giribet:2007wp,Iguri:2022pbp,Iguri:2023khc,Barone:2025vww}. The results of this section apply to both.

\subsection{Currents in the pencil}
\label{sec: flowed modules}
\label{sec: unflowed step}
\label{sec: several currents}
\label{sec: geometric step}

Consider the modes $\Jt^a_{i,m}$ of the single-operator deflowed current $\Jt_i$ of Eq.~\eqref{single deflowed components} around $z_i$, given by Eq.~\eqref{spectral flow modes} with $\w = \w_i$ and with the currents translated to $x_i$. By Eq.~\eqref{single deflowed OPE}, $V^{\w_i}_{j_i}(x_i,y_i,z_i)$ is a primary of spin $j_i$ at $y_i$ with respect to them. Its descendants are the states $\Jt^{a_1}_{i,-m_1}\cdots\Jt^{a_p}_{i,-m_p}V^{\w_i}_{j_i}(x_i,y_i,z_i)$ with $m_1,\dots,m_p\geq1$, of level $m_1+\dots+m_p$. For instance, $J^-_{-\w_i-1}V^{\w_i}_{j_i} = \Jt^-_{i,-1}V^{\w_i}_{j_i}$ has level one, while the unknown modes $J^+_mV^{\w_i}_{j_i} = \Jt^+_{i,m-\w_i}V^{\w_i}_{j_i}$, $1\leq m\leq\w_i-1$, have level $\w_i-m$. Correlators involving these descendants are obtained from correlators with $p$ current insertions, by integrating each of them around $z_i$ along appropriately nested contours.

The deflowed current \eqref{deflowed current} satisfies the same algebra as $J$, and by Eqs.~\eqref{deflowed insertion solved} and \eqref{normalization even} the flowed operators behave with respect to it as unflowed primaries at the points $s=\xi_\ell$. Since correlators with currents are fixed by the current algebra and the OPEs with the primaries, inserting deflowed currents should amount to inserting unflowed currents in the unflowed correlator. Indeed, we find that
\beq
\boxed{\;\begin{aligned}
&\vev{\prod_a\Jt(s_a;w_a)\prod_{\ell=1}^nV^{\w_\ell}_{j_\ell}(x_\ell,y_\ell,z_\ell)} \\
&\qquad =\Bigg|\cP_{\Bw}^{-k}\prod_{\ell=1}^n\of{\frac{d\xi_\ell}{dy_\ell}}^{j_\ell}\Bigg|^2\vev{\prod_aJ(s_a;w_a)\prod_{\ell=1}^nV_{j_\ell}(\xi_\ell,z_\ell)}
\end{aligned}\;} \, ,
\label{several currents}
\eeq
where $J(s;w) = J^-(w)-2s\,J^3(w)+s^2J^+(w)$ is the unflowed current at the boundary point $s$. The coordinate $s$ of the pencil thus plays the role of the boundary coordinate of the unflowed theory, for the currents as well as for the vertex operators. For a single current this is Eq.~\eqref{deflowed insertion solved} together with Eq.~\eqref{normalization even}. Note that the former holds for any function $\Phi(\Bxi;\Bx,\Bz)$, before imposing the Ward identities \eqref{global Ward xi} or $\partial_{x_i}\Phi = 0$.

For more currents we proceed by induction. Let us assume that Eq.~\eqref{several currents} holds with $p-1$ currents, and consider both sides with $p$ currents as functions of the position $w_1$ of the first one. Both are rational in $w_1$ and decay as $w_1^{-2}$, so that it suffices to show that they have the same poles. These are of two types. At $w_1 = w_a$, Eq.~\eqref{deflowed OPE JJ} gives
\begin{multline}
\vevdots{\prod_b\Jt(s_b;w_b)} \sim \frac{k\,(s_1-s_a)^2}{(w_1-w_a)^2}\vevdots{\prod_{b\neq1,a}\Jt(s_b;w_b)} \\
+ \frac{2\,(s_1-s_a)}{w_1-w_a}\vevdots{\Jt(s_1,s_a;w_a)\prod_{b\neq1,a}\Jt(s_b;w_b)} \, ,
\end{multline}
where $\Jt(s_1,s_a;w_a)$ is a combination of deflowed currents. Both terms involve fewer currents, so that by the induction hypothesis they reproduce the poles of the unflowed OPE \eqref{J(x) OPE} on the right. At $w_1 = z_\ell$, Eq.~\eqref{deflowed OPE} gives a simple pole, with residue
\begin{multline}
    \frac{\cD_{y_\ell}\big(a_\ell(s_1)\big)}{a_\ell'(s_1)}\vevdots{\prod_{b\neq1}\Jt(s_b;w_b)} = \\
    \Bigg|\cP_{\Bw}^{-k}\prod_{i=1}^n\of{\frac{d\xi_i}{dy_i}}^{j_i}\Bigg|^2\cD_{\xi_\ell}(s_1)\vev{\prod_{b\neq1}J(s_b;w_b)\prod_{i=1}^nV_{j_i}(\xi_i,z_i)} \, .
\end{multline}
Here we used the induction hypothesis and the covariance \eqref{covariance}, noting that $\cD_{y_\ell}$ does not act on the other deflowed currents, since for even $\Omega$ the pencil does not depend on the $y_\ell$. By Eq.~\eqref{unflowed OPE}, this is precisely the residue of $J(s_1;w_1)$ at $z_\ell$ on the right. This ends the proof by induction. 

Now, Eq.~\eqref{several currents} holds mode by mode at fixed $s$. On the right-hand side these modes give unflowed descendants of the $V_{j_\ell}(\xi_\ell,z_\ell)$, which follow from Eqs.~\eqref{unflowed current insertion} and \eqref{JJ OPE}. With $p$ modes they give a differential operator of order at most $p$ in the $\xi_\ell$ acting on the unflowed correlator. On the left-hand side, however, we have the modes of the pencil current $\Jt(s;z)$, while the flowed descendants defined above are built with the modes of $\Jt_i$. By Eq.~\eqref{composition}, the two currents are related by the change of coordinates $y = A_i(s;z)$, which depends on $z$, so that a mode at fixed $s$ mixes modes of $\Jt_i$ of different orders. We now relate these two sets of modes.

As discussed in Section~\ref{sec: pencil}, at a generic point $z$, $s\mapsto\Gamma_s(z)$ is a Möbius transformation, so that exactly one member goes through each point $(x,z)$. There $J(x;z) = \partial_s\Gamma_s(z)\,\Jt(s;z) - k\,\partial_z\Gamma_s(z)$ by Eq.~\eqref{G from deflowed}. Eq.~\eqref{several currents} with one current then implies that 
\begin{multline}
\vev{J(x;z)\prod_{\ell=1}^nV^{\w_\ell}_{j_\ell}(x_\ell,y_\ell,z_\ell)} = \Bigg|\cP_{\Bw}^{-k}\prod_{\ell=1}^n\of{\frac{d\xi_\ell}{dy_\ell}}^{j_\ell}\Bigg|^2 \\
\times\bigg[\partial_s\Gamma_s(z)\sum_{\ell=1}^n\frac{\cD_{\xi_\ell}(s)}{z-z_\ell} - k\,\partial_z\Gamma_s(z)\bigg]\vev{\prod_{\ell=1}^nV_{j_\ell}(\xi_\ell,z_\ell)}\,\bigg|_{\Gamma_s(z) = x} \, .
\label{J insertion}
\end{multline}
The sum in the bracket is the unflowed insertion \eqref{unflowed current insertion} at the points $\xi_\ell$. Besides these points, the pencil only enters through the Jacobian $\partial_s\Gamma_s(z)$ and the velocity $\partial_z\Gamma_s(z)$ of the member through $(x,z)$, which depend neither on the $y_\ell$ nor on the spins.

The left-hand side of Eq.~\eqref{J insertion} is quadratic in $x$, while on the right the $x$-dependence is hidden in $s$. To make it explicit, we expand the bracket around members of the pencil. In the sum, $\partial_s\Gamma_s(z)$ multiplies $\cD_{\xi_\ell}(s)$, and we expand around $t = \xi_\ell$. Eq.~\eqref{difference members}, i.e.~$\big(\Gamma_s-\Gamma_t\big)^2 = \partial_s\Gamma_s\,\partial_t\Gamma_t\,(s-t)^2$, and its derivative with respect to $t$ give
\beq
\partial_s\Gamma_s\,(s-t)^2 = \chi(t;z)\,\big(x-\Gamma_t\big)^2 \, , \qquad \partial_s\Gamma_s\,(s-t) = \big(x-\Gamma_t\big) - \frac12\,\partial_t\chi(t;z)\,\big(x-\Gamma_t\big)^2 \, ,
\eeq
with $x = \Gamma_s(z)$ and $\chi = 1/\partial_s\Gamma_s$ as in Eq.~\eqref{chi K def}. The inhomogeneous term, on the other hand, is quadratic in $x$ by Eq.~\eqref{inhomogeneous sigma}, so that its expansion around an arbitrary member $t$ stops at second order. Using $\partial_x = \chi\,\partial_s$ at fixed $z$, its first derivative is $-\partial_z\log\chi(s;z)$, and one half of the second one is $-\frac12\,\chi\,\partial_s\partial_z\log\chi = W(z)$, which was defined in Eq.~\eqref{W def} and does not depend on $s$. We thus arrive at
\beq
\boxed{\;\begin{aligned}
&\vev{J(x;z)\prod_{\ell=1}^nV^{\w_\ell}_{j_\ell}(x_\ell,y_\ell,z_\ell)} = \Bigg|\cP_{\Bw}^{-k}\prod_{\ell=1}^n\of{\frac{d\xi_\ell}{dy_\ell}}^{j_\ell}\Bigg|^2 \\
&\qquad\times\Bigg[\sum_{\ell=1}^n\frac{\big(x-\Gamma_{\xi_\ell}\big)^2\big(\chi_\ell\,\partial_{\xi_\ell} + j_\ell\,\partial_{\xi_\ell}\chi_\ell\big) - 2j_\ell\,\big(x-\Gamma_{\xi_\ell}\big)}{z-z_\ell} \\
&\qquad\qquad - k\,\Big(\partial_z\Gamma_t - \big(x-\Gamma_t\big)\,\partial_z\log\chi(t;z) + \big(x-\Gamma_t\big)^2\,W\Big)\Bigg]\vev{\prod_{\ell=1}^nV_{j_\ell}(\xi_\ell,z_\ell)}
\end{aligned}\;} \, ,
\label{J insertion explicit}
\eeq
where all the members and $W$ are evaluated at $z$, and $\chi_\ell$ and $\partial_{\xi_\ell}\chi_\ell$ are given in Eq.~\eqref{chi l}. Each term of the sum is the Ward operator \eqref{unflowed OPE} of a primary of spin $j_\ell$ at $\Gamma_{\xi_\ell}(z)$, with $\partial_x$ replaced by the infinitesimal Möbius transformation $\chi_\ell\,\partial_{\xi_\ell} + j_\ell\,\partial_{\xi_\ell}\chi_\ell$. In other words, the current at the worldsheet point $z$ sees the $\ell$-th operator at the image of $z$ under its own member, namely the map $\Gamma_{\xi_\ell}(z) = x_\ell + y_\ell\,(z-z_\ell)^{\w_\ell} + \cdots$. As a check, we see that the coefficient of $x^2$ in Eq.~\eqref{J insertion explicit} is consistent with Eq.~\eqref{G plus}.

\subsection{Descendants at the insertion points}
\label{sec: modes at zi}

We can now extract the modes at $z_i$. We write $J(x;z) = J^-(x_i,z) - 2\,(x-x_i)\,J^3(x_i,z) + (x-x_i)^2\,J^+(z)$, whose components give the modes $\Jt^a_{i,m}$ around $z_i$ by Eq.~\eqref{single deflowed components}. We further take as reference in Eq.~\eqref{J insertion explicit} the member through $(x_i,z)$ by fixing $t = t_i(z)$ with $\Gamma_{t_i(z)}(z) = x_i$, with $\partial_z$ still taken at fixed $t$. For $z\neq z_i$, Eq.~\eqref{def A} turns this condition into $A_i\big(t_i(z);z\big) = 0$. Since $\partial_tA_i(t;z_i) = a_i'(t)\neq0$, Eq.~\eqref{derivative local coefficient}, its solution extends analytically to $z = z_i$, where $a_i\big(t_i(z_i)\big) = 0$. The three components are then the coefficients of $1$, $-2(x-x_i)$ and $(x-x_i)^2$ in Eq.~\eqref{J insertion explicit}. In particular, the correlator with $J^-(x_i,z)$ is the right-hand side of Eq.~\eqref{J insertion} at $s = t_i(z)$.

The same steps apply to any flowed descendant. We write each of its modes as a contour integral around $z_i$ of a component of $J(x;w_a)$, and each current in terms of the deflowed one at $\Gamma_s(w_a) = x$. Eq.~\eqref{several currents} then gives the unflowed descendants, and the components at $x_i$ follow by expanding in $x-x_i$. We conclude that the correlator of a flowed descendant of level $L$, built with $p$ modes, is a differential operator of order at most $p$ in the $\xi_\ell$ acting on the unflowed correlator. Besides the insertion points and the $\xi_\ell$, its coefficients only involve the Taylor coefficients at $z_i$ of $\Gamma_s(z)$ up to order $\w_i+L$ and of $(z-z_i)^{\w_i}W$ up to order $L$. These are rational functions of $s$, which follow from any basis of the pencil by linear algebra.

Let us illustrate how this works for $J^-_{-\w_i-1}$ acting on $V^{\w_i}_{j_i}(x_i,0,z_i)$. We take $y_i = 0$ since then the member with $a_i = 0$, which is the reference member $t_i(z)$ at $z = z_i$, is $\xi_i$ itself, which simplifies the computation, but the method works for any value of $y_i$. Besides $a_i(s)$, we need the next-order coefficient $b_i(s)$ of the members at $z_i$, defined by $\Gamma_s(z) = x_i + (z-z_i)^{\w_i}\big(a_i(s) + b_i(s)\,(z-z_i) + \cdots\big)$. At $y_i = 0$ we have $a_i(\xi_i) = 0$, so that $t_i(z_i) = \xi_i$. Expanding the condition $A_i\big(t_i(z);z\big) = 0$ to first order in $z-z_i$,
\beq
a_i'(\xi_i)\,\big(t_i(z)-\xi_i\big) + b_i(\xi_i)\,(z-z_i) + \cdots = 0
\quad\Rightarrow\quad
t_i(z) = \xi_i - \frac{b_i(\xi_i)}{a_i'(\xi_i)}\,(z-z_i) + \cdots \, .
\label{ti expansion}
\eeq
The correlator we want is the coefficient of $(z-z_i)^{\w_i}$ in Eq.~\eqref{J insertion} at $s = t_i(z)$. There are three different contributions. Since $\partial_s\Gamma_s(z) = (z-z_i)^{\w_i}\,\partial_sA_i(s;z)$, each term with $\ell\neq i$ gives $a_i'(\xi_i)\,\cD_{\xi_\ell}(\xi_i)/(z_i-z_\ell)$. In the term with $\ell = i$, $\cD_{\xi_i}(s)$ vanishes at $s = \xi_i$ with slope $-2j_i$, and by Eq.~\eqref{ti expansion} it gives $2j_i\,b_i(\xi_i)$. Finally, by Eq.~\eqref{def A}, $\partial_z\Gamma_s(z) = \w_i\,(z-z_i)^{\w_i-1}A_i(s;z) + (z-z_i)^{\w_i}\,\partial_zA_i(s;z)$. At $s = t_i(z)$ the first term vanishes, and the second one is $(z-z_i)^{\w_i}\,b_i(\xi_i) + \cdots$, so that the inhomogeneous term gives $-k\,b_i(\xi_i)$. Altogether, we obtain 
\begin{multline}
\vev{\big(J^-_{-\w_i-1}V^{\w_i}_{j_i}(x_i,0,z_i)\big)\prod_{\ell\neq i}V^{\w_\ell}_{j_\ell}(x_\ell,y_\ell,z_\ell)} = \Bigg|\cP_{\Bw}^{-k}\prod_{\ell'=1}^n\of{\frac{d\xi_{\ell'}}{dy_{\ell'}}}^{j_{\ell'}}\Bigg|^2 \\
\times\bigg[a_i'(\xi_i)\sum_{\ell\neq i}\frac{\cD_{\xi_\ell}(\xi_i)}{z_i-z_\ell} - (k-2j_i)\,b_i(\xi_i)\bigg]\vev{\prod_{\ell'=1}^nV_{j_{\ell'}}(\xi_{\ell'},z_{\ell'})} \, .
\label{J minus example}
\end{multline}
The appearance of the factor $k-2j_i$, twice the reflected spin, is consistent with the series identification of Eq.~\eqref{series id}, since in this case the member $\xi_i$ has ramification $\w_i+1$ at $z_i$. For $n = 3$ this member is the covering map with charges $\Bw+e_i$.

The coefficient $b_i(\xi_i)$ can be derived from the function $K$ of Eq.~\eqref{K explicit}, whose residue at $z_\ell$ is $\w_\ell\,a_\ell(s)/a_\ell'(s)$. For $\ell = i$ this vanishes at $s = \xi_i$, so that $K(\xi_i;z)$ is regular at $z_i$, and by Eq.~\eqref{chi K near zi} its value there is $(\w_i+1)\,b_i(\xi_i)/a_i'(\xi_i)$. Evaluating Eq.~\eqref{K explicit} at $s = \xi_i$ and $z = z_i$ then gives
\beq
(\w_i+1)\,b_i(\xi_i) = a_i'(\xi_i)\sum_{\ell\neq i}\frac{\w_\ell\,a_\ell(\xi_i)}{a_\ell'(\xi_i)\,z_{i\ell}} \, .
\label{b from K}
\eeq

For $n = 3$ the bracket of Eq.~\eqref{J minus example} is easily written in closed form. Let us take $i = 3$ and $y_1 = y_2 = y_3 = 0$, so that $a_\ell(\xi_\ell) = 0$ for all $\ell$, and use the unflowed correlator \eqref{three-point unflowed} at the boundary points $\xi_\ell$. Eq.~\eqref{global Ward xi} at $s = \xi_3$ gives $\cD_{\xi_1}(\xi_3) = -\cD_{\xi_2}(\xi_3)$ when acting on this correlator, which turns the first term of the bracket into $-(j_1+j_2-j_3)\,a_3'(\xi_3)\,\xi_{13}\xi_{23}z_{12}/(\xi_{12}z_{13}z_{23})$. For the second term, recall that each $a_\ell/a_\ell'$ is a quadratic polynomial in $s$, which vanishes at $\xi_\ell$ with unit slope, so that we can write
\beq
\frac{a_\ell(s)}{a_\ell'(s)} = (s-\xi_\ell) + c_\ell\,(s-\xi_\ell)^2 \, ,
\eeq
with constants $c_\ell$. The sum rule $\sum_\ell\w_\ell\,a_\ell/a_\ell' = 0$ of Eq.~\eqref{K explicit} thus gives three linear equations for $c_1$, $c_2$ and $c_3$, and solving them yields $\w_1\,a_1(\xi_3)/a_1'(\xi_3) = -\w_2\,a_2(\xi_3)/a_2'(\xi_3) = \frac12(\w_1+\w_2-\w_3)\,\xi_{13}\xi_{23}/\xi_{12}$. Eq.~\eqref{b from K} thus becomes
\beq
\frac{a_3'(\xi_3)\,\xi_{13}\,\xi_{23}\,z_{12}}{\xi_{12}\,z_{13}\,z_{23}} = \frac{2(\w_3+1)}{\w_1+\w_2-\w_3}\,b_3(\xi_3) \, ,
\label{three-point identity}
\eeq
where we assume $\w_3<\w_1+\w_2$ (for $\w_3 = \w_1+\w_2$, $\xi_3$ is the constant map $x_3$). Collecting the two terms, we obtain
\beq
\frac{\vev{V^{\w_1}_{j_1}V^{\w_2}_{j_2}\big(J^-_{-\w_3-1}V^{\w_3}_{j_3}\big)}}{\vev{V^{\w_1}_{j_1}V^{\w_2}_{j_2}V^{\w_3}_{j_3}}} = -\,b_3(\xi_3)\bigg[k-2j_3+\frac{2(\w_3+1)(j_1+j_2-j_3)}{\w_1+\w_2-\w_3}\bigg] \, ,
\label{J minus three-point}
\eeq
with all the operators at $y_\ell = 0$. Sending $x_3,z_3\to\infty$ with $(x_1,z_1) = (0,0)$ and $(x_2,z_2) = (1,1)$, and rescaling by the weights of the descendant, $b_3(\xi_3)$ becomes the leading coefficient of $-1/\Gamma_{\xi_3}(-1/z)$ at $z = 0$. This is the coefficient $a_3$ of the covering map with charges $\Bw+e_3$. This shows that Eq.~\eqref{J minus three-point} reproduces the ratio obtained in \cite{Iguri:2023khc} from the series identification.\footnote{Eq.~(4.9) of \cite{Iguri:2023khc} has the opposite overall sign, which we believe is a typo.}

\subsection{Unknown modes and the local Ward identities}
\label{sec: unknown modes}
\label{sec: current insertion}
\label{sec: modes solve Ward}
\label{sec: local Ward modes}

The simplest descendants are the unknown modes. By Eq.~\eqref{G plus poles}, they are the residues of $(z-z_i)^m\,G^+(z)$, and Eq.~\eqref{G plus}, i.e.~the coefficient of $x^2$ in Eq.~\eqref{J insertion explicit}, gives all the coefficients \eqref{def Fim} at once. For $0\leq m\leq\w_i$,
\beq
\boxed{\;\begin{aligned}
F_i^{(m)} = {}& \Bigg|\cP_{\Bw}^{-k}\prod_{\ell'=1}^n\of{\frac{d\xi_{\ell'}}{dy_{\ell'}}}^{j_{\ell'}}\Bigg|^2 \\
& \times\Res_{z=z_i}\,(z-z_i)^m\bigg[\sum_{\ell=1}^n\frac{\chi_\ell\,\partial_{\xi_\ell} + j_\ell\,\partial_{\xi_\ell}\chi_\ell}{z-z_\ell} - k\,W\bigg]\vev{\prod_{\ell=1}^nV_{j_\ell}(\xi_\ell,z_\ell)}
\end{aligned}\;} \, .
\label{unknown modes}
\eeq
Near $z_i$, $\chi$ and $W = -\frac12\,\chi\,\partial_s\partial_z\log\chi$ have poles of order at most $\w_i$ by Eq.~\eqref{chi K near zi}, so that the residue only requires a finite number of their Laurent coefficients. Each $F_i^{(m)}$ is thus given by a first-order differential operator in the $\xi_\ell$ acting on the unflowed correlator. 

As a check, note that for $m = \w_i$ only the leading poles at $z_i$ contribute. By Eq.~\eqref{chi K near zi}, $\chi(s;z)$ has a pole of order $\w_i$ at $z_i$ with leading coefficient $1/a_i'(s)$, while $(z-z_i)^{\w_i}W$ and the terms with $\ell\neq i$ are regular there. Hence
\beq
F_i^{(\w_i)} = \Bigg|\cP_{\Bw}^{-k}\prod_{\ell'=1}^n\of{\frac{d\xi_{\ell'}}{dy_{\ell'}}}^{j_{\ell'}}\Bigg|^2\bigg(\frac{1}{a_i'}\,\partial_{\xi_i} - j_i\,\frac{a_i''}{a_i'^2}\bigg)\vev{\prod_{\ell=1}^nV_{j_\ell}(\xi_\ell,z_\ell)} = \partial_{y_i}\vev{\cdots} \, ,
\eeq
with $a_i$ and its derivatives evaluated at $\xi_i$, since $\partial_{y_i} = \partial_{\xi_i}/a_i'(\xi_i)$ acts both on the unflowed correlator and on the Jacobian $(d\xi_i/dy_i)^{j_i} = a_i'(\xi_i)^{-j_i}$. For $m = 0$, Eq.~\eqref{unknown modes} is the residue \eqref{Res G plus}, which was shown in Section~\ref{sec: x dependence} to equal $\partial_{x_i}\vev{\cdots}$ since the unflowed correlator does not depend on $\Bx$ at fixed $\Bxi$. Both are consistent with Eq.~\eqref{known Fim}.

The local Ward identities \eqref{local Ward} are equivalent to the statement in Eq.~\eqref{local Ward z} for the function $G(x;z)$ of Eq.~\eqref{G def}. Let $\cG(x;z)$ be the right-hand side of Eq.~\eqref{J insertion explicit}. Like $G$, it is quadratic in the boundary point $x$ of the current and decays at large $z$. Its coefficient of $x^2$ has, by construction, the poles \eqref{G plus poles} with the modes \eqref{unknown modes}. Taking as reference the member through $(x_\ell,z)$, i.e.~$t = t_\ell(z)$, a short computation using Eq.~\eqref{chi K near zi} shows that the component along $J^3(x_\ell,z)$ has a simple pole at $z_\ell$ with residue $\mathfrak{h}_\ell\vev{\cdots}$, see Eq.~\eqref{def hi}, the factor $\frac{k\w_\ell}{2}$ coming from the inhomogeneous term. Finally, the component along $J^-(x_\ell,z)$ is $\cG(x_\ell;z)$, i.e.~the right-hand side of Eq.~\eqref{J insertion} at $s = t_\ell(z)$. By Eq.~\eqref{def A}, $\partial_s\Gamma_s(z) = (z-z_\ell)^{\w_\ell}\,\partial_sA_\ell(s;z)$, while $\partial_z\Gamma_s(z) = \w_\ell\,(z-z_\ell)^{\w_\ell-1}A_\ell(s;z) + (z-z_\ell)^{\w_\ell}\,\partial_zA_\ell(s;z)$, with $\partial_z$ taken at fixed $s$, whose first term vanishes at $s = t_\ell(z)$. Both are thus of order $(z-z_\ell)^{\w_\ell}$ at this member, and only the term with $\ell'=\ell$ of the sum contributes at order $(z-z_\ell)^{\w_\ell-1}$. Since $a_\ell$ vanishes at $t_\ell(z_\ell)$, the covariance \eqref{covariance} implies 
\beq
\cG(x_\ell;z) = (z-z_\ell)^{\w_\ell-1}\,\cD_{y_\ell}(0)\vev{\cdots} + \cdots
= (z-z_\ell)^{\w_\ell-1}\big(y_\ell^2\,\partial_{y_\ell} + 2j_\ell\,y_\ell\big)\vev{\cdots} + \cdots \, .
\label{local Ward solved}
\eeq
This shows that $\cG$ and $G$ have the same poles, and hence coincide. Eq.~\eqref{local Ward solved} is then precisely Eq.~\eqref{local Ward z}, and we conclude that the modes \eqref{unknown modes} solve the local Ward identities.

Together with Section~\ref{sec: ward}, this shows that eliminating the unknown modes from Eq.~\eqref{local Ward}, as in \cite{Eberhardt:2019ywk,Dei:2021xgh,Bufalini:2022toj,Dei:2021yom}, leaves Eqs.~\eqref{global Ward xi} and $\partial_{x_i}\Phi = 0$, i.e.~$n+3$ first-order relations, which in the basis of spacetime weights are the recursion relations of \cite{Eberhardt:2019ywk}.

\subsection{Odd parity}
\label{sec: descendants odd}

For odd $\Omega$ we work in the pencil of the $r$-th operator of Section~\ref{sec: odd fusion}, in the basis \eqref{odd basis r}. Its deflowed current sees $V^{\w_r}_{j_r}(x_r,y_r,z_r)$ as an unflowed primary of spin $\jt_r = \frac k2-j_r$ at $s = \infty$, while the other operators behave as in the even case, since the pencil satisfies the same conditions at their insertion points. Alternatively, by Eq.~\eqref{odd identity insertion} the odd correlator is a limit of an even one with $V^1_{\frac k2}$ added, to which the previous subsections apply directly.

The only new ingredient is thus the module of $V^{\w_r}_{j_r}(x_r,y_r,z_r)$. It is generated by the current $\Jt'_r$ of \cite{Toro:letter}, namely Eq.~\eqref{single deflowed} with the maps $x_r + y_r(z-z_r)^{\w_r} + s\,(z-z_r)^{\w_r+1}$ in place of $\Gamma_y$, i.e.~Eq.~\eqref{Gamma near zr} with $\tilde A_r = s$. These maps carry one more unit of spectral flow than those of Eq.~\eqref{single map}, which exchanges the roles of some modes. With respect to $\Jt'_r$, $V^{\w_r}_{j_r}$ is a primary of spin $\jt_r$ at infinity, Eq.~\eqref{primary at infinity}, except for the zero mode $\Jt'^-_{r,0}$. The latter plays the role of the derivative with respect to the position in the coordinate $t = -1/s$, but it gives
\beq
\Jt'^-_{r,0}V^{\w_r}_{j_r} = \big(J^-_{-\w_r-1} - 2y_r\,J^3_{-1} + y_r^2\,J^+_{\w_r-1}\big)V^{\w_r}_{j_r}(x_r,y_r,z_r) \, ,
\label{Ur def}
\eeq
which is a descendant of level one with respect to $\Jt_r$, and not a derivative of the correlator. At $y_r = 0$ it is the descendant of Section~\ref{sec: modes at zi}. Conversely, $\partial_{y_r}V^{\w_r}_{j_r} = J^+_{\w_r}V^{\w_r}_{j_r}$, a zero mode of $\Jt_r$, is the level-one descendant $\Jt'^+_{r,-1}V^{\w_r}_{j_r}$.

This is the only difference with the even case, and it is resolved as in Section~\ref{sec: odd current}. Since the insertions of deflowed currents decay as $w^{-2}$, the sum of their residues vanishes, which fixes the residue at $z_r$ in terms of the others, Eq.~\eqref{odd uP}. Hence the correlators of the descendant \eqref{Ur def} are fixed as well, and Eq.~\eqref{several currents} holds in the pencil of the $r$-th operator, with the prefactor of Eq.~\eqref{odd F r} and with $V_{\jt_r}(\infty,z_r)$ in the unflowed correlator. In the proof by induction, the pencil depends on $y_r$ but not on the other $y_\ell$, so that the steps at the $z_\ell$ with $\ell\neq r$ are unchanged. At $z_r$, the argument above applies at each step: both sides decay as $w_1^{-2}$, so that the residues at $z_r$ agree since all the others do, and on the right this residue is the derivative of the primary at infinity, $-\sum_{i\neq r}\big(\xi_i^2\,\partial_{\xi_i} + 2j_i\,\xi_i\big)$. For the physical currents near $z_r$ we expand around $x_r + y_r(z-z_r)^{\w_r}$ instead of $x_r$, which gives the modes of $\Jt'_r$, with $\tilde A_r$, $\tilde a_r$ and $(z-z_r)^{\w_r+1}$ in place of $A_i$, $a_i$ and $(z-z_i)^{\w_i}$. 

For $n = 3$ we take $r = 1$ and $y_\ell = 0$, so that the pencil of the first operator is that of the charges $\Bw+e_1$, and we use a basis in which the reflected operator sits at a finite member $\xi_1$, the pole of $\tilde a_1$. The steps leading to Eq.~\eqref{three-point identity} go through with $\jt_1$ in place of $j_1$, and with the residue $(\w_1+1)\,\tilde a_1/\tilde a_1'$ of $K$ at $z_1$, Eq.~\eqref{K explicit}, in place of $\w_1\,a_1/a_1'$. The only difference is that $\tilde a_1/\tilde a_1'$ vanishes at $\xi_1$ with slope $-1$ instead of $1$, since $\tilde a_1$ has a pole there rather than a zero. This gives $(\w_1+1)\,\tilde a_1(\xi_3)/\tilde a_1'(\xi_3) = -\frac12(\w_1-\w_2+\w_3+1)\,\xi_{13}\xi_{23}/\xi_{12}$, and Eq.~\eqref{three-point identity} is replaced by
\beq
\frac{a_3'(\xi_3)\,\xi_{13}\,\xi_{23}\,z_{12}}{\xi_{12}\,z_{13}\,z_{23}} = -\frac{2(\w_3+1)}{\w_1-\w_2+\w_3+1}\,b_3(\xi_3) \, ,
\label{three-point identity odd}
\eeq
where $\xi_3$ is now the covering map with charges $\Bw+e_1+e_3$. Hence
\beq
\frac{\vev{V^{\w_1}_{j_1}V^{\w_2}_{j_2}\big(J^-_{-\w_3-1}V^{\w_3}_{j_3}\big)}}{\vev{V^{\w_1}_{j_1}V^{\w_2}_{j_2}V^{\w_3}_{j_3}}} = -\,2\,b_3(\xi_3)\,\frac{(\w_1-\w_2)\big(\frac k2-j_3\big)+(\w_3+1)(j_1-j_2)}{\w_1-\w_2+\w_3+1} \, ,
\label{J minus three-point odd}
\eeq
at $y_\ell = 0$. At $(0,1,\infty)$, $b_3(\xi_3)$ becomes the coefficient $a_3$ of \cite{Dei:2021xgh} for the charges $\Bw+e_1+e_3$, and Eq.~\eqref{J minus three-point odd} reproduces the odd ratio of \cite{Iguri:2023khc}.\footnote{In the odd case, Eq.~(4.9) of \cite{Iguri:2023khc} has, besides the overall sign, the factors $j_1-j_2$ and $\frac k2-j_3$ exchanged. We believe this is  a typo.}

\section{Future directions}
\label{sec: outlook}
\label{sec: discussion}

The results of this paper were summarized in Section~\ref{sec: intro results}. Let us close with some open questions that can be addressed with the formalism developed here.

\paragraph{Localization and residues.} In a follow-up paper \cite{Iguri:2026partII} we will analyze our results from the $x$-basis perspective.  For special values of the spins $j_i$ the exact correlators have poles, whose residues localize on covering maps \cite{Eberhardt:2019ywk,Eberhardt:2021vsx}. The collapse of the pencil on the covering map locus should give a direct derivation of this fact and of the corresponding residues for any $n$ and any spectral flow charges. So far only the poles tied to the twist-two marginal operator have been analyzed \cite{Hikida:2023jyc,Knighton:2024qxd,Iguri:2026lxp}. The poles in the spins form a two-parameter lattice, but only a one-parameter family of residues was obtained in these papers\footnote{The techniques employed recently in \cite{Iguri:2026lxp} can be adapted to study the full set of poles. This is work in progress.}. Our formulas express the flowed correlators through unflowed ones, which are in turn given by Liouville correlators \cite{Ribault:2005wp}, where the two directions of the lattice are exchanged by the $b\to1/b$ duality, so that the whole lattice should become
accessible. They should allow one to derive the full analytic structure of strings in AdS$_3$,  at least at genus zero.

Moreover, since the members of the pencil are the maps that appear at order $n-2$ in the conformal perturbation theory of \cite{Eberhardt:2021vsx}, see Section~\ref{sec: one degree higher}, this should also clarify how the integrals over the positions of the deforming operators arise from a formula that involves none.

\paragraph{Factorization and the spacetime OPE.} Factorization is a natural next step, which should lead to the spacetime OPE of flowed operators \cite{Iguri:2024yhb,Sriprachyakul:2025ubx}, including the multi-cycle channels that could not be reached in \cite{Maldacena:2001km,Iguri:2026lxp}. In the tensionless case, the worldsheet OPE reproduces the longest-cycle term of the symmetric orbifold OPE. For more general values of $k$, this was studied at the level of  localized residues in \cite{Iguri:2026lxp}, where the factorization structure was shown to follow from that of covering maps. This is similar to what happens for symmetric orbifold correlators, see for instance \cite{Dei:2019iym}. For our  correlators, which hold at generic $k$ and are not restricted to the covering map locus, factorization should follow from the properties of pencils, combined with the results of \cite{Teschner:1999ug,Maldacena:2001km} for the unflowed sector of the theory.  

\paragraph{Higher genus.} We have worked at genus zero throughout. At higher genus, covering maps are replaced by meromorphic functions on the worldsheet, as in the tensionless case \cite{Eberhardt:2020bgq,Knighton:2020kuh}, but the conditions at the insertion points are still linear, so that a similar construction of pencils should be possible. Extending our results to this case is an interesting direction for future work.

\paragraph{Non-perturbative definition of the holographic CFT.} With the genus-zero worldsheet correlators at hand, the main question we leave open is the definition of the boundary theory at generic $k$ beyond conformal perturbation theory. So far the dual is only known around the symmetric orbifold \cite{Seiberg:1999xz,Eberhardt:2019qcl,Eberhardt:2021vsx,Balthazar:2021xeh}, and above the tensionless point it is not clear whether the deformed symmetric orbifold describes more than the long strings \cite{Balthazar:2021xeh,Knighton:2026wva}. In Liouville theory, the structure constants were first obtained from their residues, which are computed in perturbation theory, and then tested against crossing symmetry \cite{Dorn:1994xn,Zamolodchikov:1995aa}.  In our case, exact correlators and many of their residues are both available on the worldsheet, and one would like to identify the boundary theory that reproduces them.

\paragraph{Related backgrounds.} Our results apply wherever flowed operators of the SL(2,$\R$) WZW model plays an important role. This includes the supersymmetric AdS$_3\times S^3\times T^4$ background, where the bosonic model enters at level $k+2$ \cite{Iguri:2022pbp,Barone:2025vww,Knighton:2026wva}, the cigar and its winding condensate \cite{Witten:1991yr,Hikida:2008pe,Chen:2021dsw}, the black-hole backgrounds recently discussed in \cite{Massai:2025nci} and the black-hole microstates of \cite{Martinec:2017ztd,Martinec:2018nco,Bufalini:2021ndn,Bufalini:2022wyp,Bufalini:2022wzu,Martinec:2025xoy}, and single-trace $T\bar T$ deformations \cite{Giveon:2017nie,Chakraborty:2019mdf,Dei:2024sct}. In the supersymmetric case, the picture-changing operators involve the bosonic currents, whose insertions in flowed correlators are given by Eqs.~\eqref{J insertion explicit} and \eqref{several currents}. Together with the free fermions, this should provide the SL(2,$\RR$) part of the genus-zero correlators in the NS sector, which are not known in general \cite{Knighton:2026wva}.

\begin{acknowledgments}
The work of the authors is supported by CONICET-Argentina and UBACyT project 20020250400031BA.
\end{acknowledgments}

\section*{AI Use Disclosure}

Claude Sonnet 5.5, Claude Fable 5.2 and Claude Opus 5.5 (Anthropic) were used for numerical cross-checks of the results, for consistency checks of the derivations, and for small edits in the draft. All derivations and analytic computations were carried out by the authors. The authors directed these tasks, verified all AI-assisted output, and take full responsibility for the content of this work.

\appendix
\section{The determinant}
\label{app: tau}

The determinant $\tau_{\Bw}$ of Eq.~\eqref{linear system} at degree $N$ controls the whole construction of Section~\ref{sec: pencil}. Where it does not vanish the pencil exists, and $\cP_{\Bw}^{-k}$ is the prefactor of the flowed correlators. In this appendix we derive the properties of $\tau_{\Bw}$ used in the main text, for even $\Omega$. We first show that $\tau_{\Bw}$ is non-trivial if and only if Eq.~\eqref{scope} holds, that it never vanishes for $n = 3$, and that for $n = 4$ it vanishes precisely where a covering map exists. We then show that the rules for an operator at infinity stated in Section~\ref{sec: linear system} follow from its definition \eqref{operator at infinity}. Throughout, $n$ counts the operators with $\w_i\geq1$, since those with $\w_i = 0$ impose no conditions.

\subsection{Zeros of the determinant}
\label{app: tau zeros}

Let us start below the bound \eqref{scope}. If $\w_n = \w_{\max}\geq N+2$, the polynomial $q = \prod_{i<n}(z-z_i)^{\w_i}$ has degree $\Omega-\w_n\leq N$, and $(p,q) = (x_n\,q,q)$ is a solution of degree $N$. In other words, the constant map $\Gamma = x_n$ satisfies the conditions at $z_n$ to all orders, while its denominator takes care of the conditions at the other points. Hence $\tau_{\Bw}\equiv0$.

We now assume Eq.~\eqref{scope}, and ask what a non-trivial solution $(p,q)$ of degree $N$ looks like, for pairwise different $x_i$ and $z_i$. It does not define a constant map. Indeed, if $p = c\,q$, then $(c-x_i)\,q$ vanishes to order $\w_i$ at each $z_i$. Since $c$ equals at most one of the $x_i$, say $x_\ell$, the polynomial $q$ has at least $\Omega-\w_\ell\geq N+1$ zeros, more than its degree, so that $q = p = 0$. The case $q = 0$ is excluded in the same way, since then $p$ has $\Omega$ zeros. The polynomials $p$ and $q$ may still share a factor $g$. The reduced map $p/q$ then has degree at most $N-\deg g$, and since $p - x_iq$ vanishes to order $\w_i$, its ramification at $z_i$ is at least $\w_i-g_i$, where $g_i$ is the order of $g$ at $z_i$. A map of degree $D'\geq1$ has $2D'-2$ critical points, and those at the $z_i$ account for at least $\Omega - n - \sum_ig_i$ of them. With $\sum_ig_i\leq\deg g$ and $2N-2 = \Omega-4$, this gives
\beq
\deg g\leq n-4 \, .
\label{gcd bound}
\eeq
For $n\leq3$ this bound cannot be satisfied, so that $\tau_{\Bw}$ never vanishes, in agreement with the fact that three-point covering maps require odd $\Omega$. For $n = 4$, $g$ is a constant and all the inequalities are saturated. The map then has degree $N = d_\Gamma$, ramification exactly $\w_i$ at each $z_i$, and no other critical points, i.e.~it is a covering map. Conversely, a covering map of degree $N$ is a solution of degree $N$, so that for $n = 4$ the zeros of $\tau_{\Bw}$ are precisely the configurations where a covering map exists.

\begin{example}
\phantomsection
\label{app: tau examples}
Let us consider $\Bw = (1,1,2,2)$, with $\Bx = (0,1,\infty,x_4)$ and $\Bz = (0,1,\infty,z_4)$. Then $N = 2$, $p$ is quadratic and, because of the operator at infinity, $q$ is a constant. The conditions at $z = 0$, $z = 1$ and $p(z_4) = x_4\,q$ fix the map to be
\beq
\Gamma_c(z) = z + c\,z\,(z-1) \, , \qquad c = \frac{x_4-z_4}{\pi_4} \, , \qquad \pi_4 = z_4\,(z_4-1) \, ,
\label{ex4 Gamma c}
\eeq
and the determinant is the remaining condition $p'(z_4) = 0$, evaluated on it,
\beq
\tau_{(1,1,2,2)} = \pi_4\,\Gamma_c'(z_4) = 2x_4z_4 - x_4 - z_4^2 \, .
\label{ex4 tau}
\eeq
On the curve $x_4 = z_4^2/(2z_4-1)$ the solution is the covering map
\beq
\Gamma_\eta(z) = \frac{z\,(2z_4-z)}{2z_4-1} \, .
\label{ex4 eta}
\eeq
Away from this curve, the pencil is spanned by
\beq
e_1 = (z-z_4)\,\big(\Gamma_c(z),1\big) \, , \qquad e_2 = \Big(\Gamma_c(z) - \frac{\tau}{\pi_4^2}\,z\,(z-1)\,(z-z_4),\;1\Big) \, ,
\label{ex4 basis}
\eeq
with $\tau\equiv\tau_{(1,1,2,2)}$, and the area form is $R = \tau\,z\,(z-1)\,(z-z_4)^2/\pi_4^2$.
\end{example}

It remains to show that $\tau_{\Bw}\not\equiv0$ under Eq.~\eqref{scope}. Since $\tau_{\Bw}$ is a polynomial, it is enough to find a single configuration where it does not vanish, possibly with coinciding boundary points. Let us place two operators of charges $a$ and $b$ at $(x_0,z_0)$ and $(x_0,z_0+\epsilon)$, with their rows next to each other. The conditions at $z_0+\epsilon$ can be expanded in the Taylor coefficients of $p-x_0q$ at $z_0$, whose first $a$ vanish by the conditions at $z_0$. At leading order in $\epsilon$, the remaining $b$ rows then read off the next $b$ coefficients, with the matrix $\binom{a+i}{m}\epsilon^{a+i-m}$, $0\leq i,m<b$. Since $\det\big[\binom{a+i}{m}\big] = 1$, one finds
\beq
\tau_\epsilon = \epsilon^{ab}\,\big(\tau_0 + \cO(\epsilon)\big) \, ,
\label{merging}
\eeq
where $\tau_0$ is the determinant with a single operator of charge $a+b$ at $(x_0,z_0)$. For $n\geq4$, merging the two smallest charges $a\leq b$ preserves Eq.~\eqref{scope}, since the other charges add up to at least $2b\geq a+b$. By induction we arrive at $n = 3$, where $\tau_{\Bw}$ never vanishes. We conclude that $\tau_{\Bw}\not\equiv0$ if and only if Eq.~\eqref{scope} holds.

\subsection{Operators at infinity}
\label{app: infinity}

In Section~\ref{sec: linear system} we stated that an operator at infinity lowers the degree of $q$ by its charge and contributes no rows to the system. Let us now show that this follows from the definition \eqref{operator at infinity}, so that Eq.~\eqref{general solution} with an operator at infinity is a limit of the one with all the operators at finite points. We consider even $\Omega$, the odd and edge cases being analogous. Let the $n$-th operator, of charge $\w = \w_n\geq1$ and spin $j = j_n$, sit at $(X,Y,Z)$, with $Y = (-1)^{\w+1}X^2Z^{-2\w}\,y$. We need to show that, as $X,Z\to\infty$, the right-hand side of Eq.~\eqref{general solution} times $\big|X^{2j+k\w}\,Z^{2\Delta(j)-2\w j-\frac k2\w^2}\big|^2$ tends, up to a constant phase, to Eq.~\eqref{general solution} with the $n$-th operator at infinity. The factor $Z^{2\Delta(j)}$ is absorbed by $\Phi$, which becomes the unflowed correlator with an operator at infinity. The other factors are absorbed by the pencil, by the Jacobian and by $\cP_{\Bw}$, as we now show.

We start with the pencil. At degree $N+1$, the conditions at $Z$ state that $p - Xq = (z-Z)^{\w}h$, with $\deg h\leq N+1-\w$. Writing $h = X(-Z)^{-\w}\tilde h$, we get
\beq
q = \frac pX - \of{1-\frac zZ}^{\w}\tilde h \, .
\label{q at infinity}
\eeq
In terms of $p$ and $\tilde h$, the conditions at the other points thus tend to those with the $n$-th operator at infinity and $q = -\tilde h$, whose degree is lowered by $\w$. The local coefficient of a member at $Z$ is $h(Z)/q(Z)$, with $q(Z) = p(Z)/X$. For large $Z$ we have $\tilde h(Z)\simeq-q^{\rm top}Z^{N+1-\w}$ and $p(Z)\simeq p^{\rm top}Z^{N+1}$, where $p^{\rm top}$ and $q^{\rm top}$ are the coefficients of $z^{N+1}$ in $p$ and of $z^{N+1-\w}$ in $q$ for the limiting member. Their ratio $q^{\rm top}/p^{\rm top}$ is the local coefficient $a_n(s)$ of this member at infinity, defined below Eq.~\eqref{border row on pencil}. Hence
\beq
a(s) = \frac{X^2(-Z)^{-\w}\,\tilde h_s(Z)}{p_s(Z)} \simeq (-1)^{\w+1}X^2Z^{-2\w}\,a_n(s) \, ,
\eeq
so that the operator sits at the member whose local coefficient at infinity is $y$. Moreover, $(d\xi/dY)^j$ times $X^{2j}Z^{-2\w j}$ tends to $(d\xi/dy)^j$, up to a constant phase.

Let us now turn to the determinant. The system of degree $N$ has $\w$ more unknowns and $\w$ more rows than the one with the operator at infinity. We first trade the coefficients of $q$ for those of $p-Xq$, with Jacobian $(-X)^{N+1}$, and then write $p - Xq = \sum_{m<\w}c_m\,(z-Z)^m + (z-Z)^{\w}h$, with unit Jacobian. The rows at $Z$ read off the $c_m$. The determinant of the other rows at $c_m = 0$, written in terms of $p$ and $\tilde h$, tends to $\pm\tau_{\Bw}|_\infty$, the determinant with the operator at infinity, and the rescaling from $h$ to $\tilde h$ contributes $\big(X(-Z)^{-\w}\big)^{-(N+1-\w)}$. Altogether, we find
\beq
\tau_{\Bw} = \pm\,X^{\w}\,Z^{\w(N+1-\w)}\;\tau_{\Bw}\big|_\infty\,\big(1+\cO(1)\big) \, .
\label{tau at infinity}
\eeq
The monomial of Eq.~\eqref{def cP} contributes $Z^{-\frac12\w(2N+2-\w)}$. Hence $\cP_{\Bw}$ is $\pm\,X^{\w}\,Z^{-\frac12\w^2}$ times its value with the operator at infinity, and $\cP_{\Bw}^{-k}$ produces $X^{-k\w}Z^{\frac k2\w^2}$. This cancels the remaining factors of Eq.~\eqref{operator at infinity}.

\section{Motion and determinant identities}
\label{app: motion}

The motion of the pencil \eqref{motion} and the determinant identities \eqref{tau identities} are the two inputs that turn the local Ward identities and the KZ equations of flowed correlators into those of unflowed ones in Section~\ref{sec: ward}. In this appendix we first show that $W$ and $\det K$ do not depend on the choice of basis of the pencil, and recall how Eqs.~\eqref{tau identities}, derived in the End Matter of \cite{Toro:letter}, follow from Jacobi's formula. We then extend Eqs.~\eqref{motion} and \eqref{tau identities} to the pencils of the odd and edge cases, where some local coefficients are fixed, and use them to derive the conditions satisfied at the reflected operators, which are needed in Sections~\ref{sec: odd} and \ref{sec: edge}. Throughout, the basis of the pencil depends smoothly on the insertion points. Derivatives of the members are taken at fixed $s$, while those of the points $\xi_\ell$ are taken at fixed $y_\ell$, as in the main text.

\subsection{Independence of the basis}
\label{app: basis}

A change of basis $e_a\to\sum_bg_{ab}\,e_b$, with constant $g_{ab}$, acts on the label $s$ by a M\"obius transformation. The numerator of $W$ is the Wronskian of $q_1$ and $q_2$, and $R$ is the area form of the pencil. Both are antisymmetric and bilinear in $(e_1,e_2)$, hence both are multiplied by $\det g$, and $W$ is invariant.

For $\det K$, recall that moving $z$ at fixed $x$ shifts the label by $\delta s = -K\,\delta z$. Hence $K(s;z)\,\partial_s$ is a vector field on the line of labels, which does not depend on how the members are labelled. The quadratic vector fields $\big(K^- - 2s\,K^3 + s^2K^+\big)\,\partial_s$ form $\mathfrak{sl}(2)$, on which M\"obius transformations of $s$ act by the adjoint action. In this language, $\det K = K^+K^- - (K^3)^2$ is minus one quarter of the discriminant of $K(s;z)$ as a polynomial in $s$, i.e.~the invariant quadratic form of $\mathfrak{sl}(2)$. For instance, under $s\to\lambda s$ the coefficients of $\partial_s$, $s\,\partial_s$ and $s^2\partial_s$ are multiplied by $\lambda$, $1$ and $\lambda^{-1}$, respectively. Hence $\det K$ does not depend on the basis either.

\subsection{Jacobi's formula and the dual pairs}
\label{app: jacobi}
\label{app: shift}

Let $i$ be the operator whose insertion point moves, and write $f = p-x_iq$ for a pair $(p,q)$. At degree $N$ the system acts on pairs $\varepsilon = (p_\varepsilon,q_\varepsilon)$ through the functionals $L_{\ell m}(\varepsilon) = [p_\varepsilon - x_\ell q_\varepsilon]_m(z_\ell)$, which are the rows of the matrix $M$ with $\tau_{\Bw} = \det M$. The columns of $M^{-1}$ are the dual pairs $\varepsilon_{\ell m}$, with $L_{\ell'm'}(\varepsilon_{\ell m}) = \delta_{\ell\ell'}\delta_{mm'}$, and Jacobi's formula reads
\beq
\partial\log\tau_{\Bw} = \sum_{\ell,m}(\partial L_{\ell m})(\varepsilon_{\ell m}) \, ,
\label{Jacobi}
\eeq
where $\partial$ acts on the functionals at fixed coefficients. Only the $\w_i$ rows at $z_i$ depend on $(x_i,z_i)$. Their dual pairs $\varepsilon_m\equiv\varepsilon_{im}$ satisfy the conditions at the other points, and $f_{\varepsilon_m} = (z-z_i)^m + \cO[(z-z_i)^{\w_i}]$. The pencil enters because multiplying by $z-z_i$ maps each dual pair to the next one, up to a member,
\beq
(z-z_i)\,\varepsilon_m - \varepsilon_{m+1}\in{\rm span}(e_1,e_2) \, , \qquad m = 0,\dots,\w_i-1 \, , \qquad \varepsilon_{\w_i}\equiv0 \, .
\label{shift}
\eeq
Indeed, the left-hand side has degree $N+1$, satisfies the conditions at the other points, and $f$ vanishes on it to order $\w_i$ at $z_i$. In particular, the last one, $(z-z_i)\,\varepsilon_{\w_i-1}$, is the special member $\xi_i(\infty)$ of Eq.~\eqref{q zero member}.

We now need a closed expression for the dual pairs. Let us combine the members \eqref{shift} with weights $(z_0-z_i)^{-m-1}$, where $z_0$ is an auxiliary point. The sum telescopes, and gives the member
\beq
\frac{z-z_i}{z_0-z_i}\,\varepsilon_0 + (z-z_0)\sum_{m=1}^{\w_i-1}\frac{\varepsilon_m}{(z_0-z_i)^{m+1}} \, ,
\eeq
which agrees with $\varepsilon_0$ at $z = z_0$. Writing it as $\alpha\,e_1+\beta\,e_2$, the two conditions at $z_0$ fix $\alpha$ and $\beta$ by Cramer's rule, with $R(z_0)$ in the denominator. Comparing the derivatives of the $q$ components at $z_0$ and renaming $z_0\to z$, one then finds \cite{Toro:letter}
\beq
\sum_{m=0}^{\w_i-1}\frac{q_{\varepsilon_m}(z)}{(z-z_i)^{m+1}} = -f_{\varepsilon_0}\,W + \frac{q_{\varepsilon_0}\,(f_1q_2'-f_2q_1')}{R} - q_{\varepsilon_0}' \, ,
\label{dual sum}
\eeq
with $f_a = p_a - x_iq_a$ for the basis $(e_1,e_2)$. Since $f_{\varepsilon_0} = 1 + \cO[(z-z_i)^{\w_i}]$, while $f_1$, $f_2$ and $R$ vanish to order $\w_i$ at $z_i$, only the first term contributes to the residue at $z_i$, and it gives $-\Res_{z=z_i}W$. On the other hand, $\partial_{x_i}L_{im}(\varepsilon) = -[q_\varepsilon]_m(z_i)$, so that Eq.~\eqref{Jacobi} gives $\partial_{x_i}\log\tau_{\Bw}$ as minus the residue of the left-hand side of Eq.~\eqref{dual sum}. This is Eq.~\eqref{tau x}, since the monomial of Eq.~\eqref{def cP} does not depend on $\Bx$.

The derivative with respect to $z_i$, instead, acts on the rows at $z_i$ as a derivative in $z$, namely $\partial_{z_i}L_{im}(\varepsilon) = (m+1)[f_\varepsilon]_{m+1}(z_i)$. On $\varepsilon_m$ this vanishes unless $m = \w_i-1$, and Eq.~\eqref{Jacobi} gives $\partial_{z_i}\log\tau_{\Bw} = \w_i\,\rho_i$, with $\rho_i\equiv[f_{\varepsilon_{\w_i-1}}]_{\w_i}(z_i)$. In order to relate it to $\det K$, we use
\beq
\det K = \frac{f_1'q_2'-f_2'q_1'}{R} - \frac14\of{\frac{R'}{R}}^2 \, ,
\label{detK f}
\eeq
which follows from Eq.~\eqref{chi K def} by a direct computation, using $R = p_1q_2-p_2q_1$ and $p_1'q_2'-p_2'q_1' = f_1'q_2'-f_2'q_1'$. Since $\det K$ does not depend on the basis, we may take $e_1 = (z-z_i)\,\varepsilon_{\w_i-1}$, for which $q_1(z_i) = 0$ and $f_1 = (z-z_i)^{\w_i}\big(1+\rho_i\,(z-z_i)+\dots\big)$, and $e_2$ with $f_2 = \cO[(z-z_i)^{\w_i+1}]$, i.e.~the member $\xi_i(0)$. Expanding the area form $R = f_1q_2-f_2q_1$ around $z_i$ then gives $q_2(z_i) = C\pi_i$ and $q_2'(z_i) = C\pi_i\,(\Sigma_i-\rho_i)$, with $\Sigma_i = \sum_{\ell\neq i}\w_\ell/z_{i\ell}$. Hence the first term of Eq.~\eqref{detK f} has residue $\w_i(\Sigma_i-\rho_i)$, while the second one contributes $-\frac12\w_i\Sigma_i$. We conclude that
\beq
\partial_{z_i}\log\tau_{\Bw} = \w_i\,\rho_i \, , \qquad \Res_{z=z_i}\det K = \frac12\,\w_i\Sigma_i - \w_i\rho_i \, .
\label{rho}
\eeq
The term $\frac12\w_i\Sigma_i$ has no counterpart in $\tau_{\Bw}$. It arises from the expansion of $R$ around $z_i$, and it is precisely compensated by the monomial of Eq.~\eqref{def cP}, whose logarithmic derivative is $-\frac12\w_i\Sigma_i$. This gives Eq.~\eqref{tau z}.

\begin{example}
\phantomsection
\label{app: motion examples}
For $\Bw = (1,1,2,2)$, in the frame and the basis \eqref{ex4 basis} of Appendix~\ref{app: tau zeros}, the dual pairs at $z_4$ are
\beq
\varepsilon_0 = \frac1\tau\,\big(z\,(z-2z_4),\,1-2z_4\big) \, , \qquad \varepsilon_1 = \frac{\pi_4}\tau\,\big(\Gamma_c(z),\,1\big) \, ,
\label{ex4 duals}
\eeq
whose maps are given by Eqs.~\eqref{ex4 eta} and \eqref{ex4 Gamma c}, respectively. Eq.~\eqref{shift} reads $(z-z_4)\,\varepsilon_1 = \pi_4\,e_1/\tau$ and $(z-z_4)\,\varepsilon_0 - \varepsilon_1 = \big((1-2z_4)\,e_1 - \pi_4\,e_2\big)/\tau$. Since $q_{\varepsilon_1}$ is constant, Eq.~\eqref{Jacobi} gives $\partial_{x_4}\log\tau = -q_{\varepsilon_0}(z_4) = (2z_4-1)/\tau$. This is the derivative of Eq.~\eqref{ex4 tau}, and also $\Res_{z=z_4}W$. Similarly, $\rho_4 = (x_4-z_4)/\tau$ gives $\partial_{z_4}\log\tau = 2(x_4-z_4)/\tau$. With $\Sigma_4 = (2z_4-1)/\pi_4$, Eq.~\eqref{rho} gives $\Res_{z=z_4}\det K = \Sigma_4 - 2\rho_4 = -\partial_{z_4}\log\cP_{(1,1,2,2)}$, where $\cP_{(1,1,2,2)}\propto\tau/\big(z_4(z_4-1)\big)$.
\end{example}

\subsection{Pencils with fixed local coefficients}
\label{app: reflected}

For odd $\Omega$ and in the edge cases, the pencil is defined by Eq.~\eqref{linear system} together with the conditions \eqref{S conditions} for a set $S$ of operators, with $S = \{r\}$ and Eq.~\eqref{local yr} in the odd case. Each reflected operator sits at the member with $q_s(z_r) = 0$, and in the edge cases all these members coincide with the member $e_*$ of Eq.~\eqref{e star}. The square system is Eq.~\eqref{linear system} with the conditions \eqref{S conditions}, one degree below the pencil. We call its determinant $\tau_S$, and define $\cP_S$ by Eq.~\eqref{def cP} with $\tau_S$ and the charges $\Bw'$ of Eq.~\eqref{w prime}. For odd $\Omega$ this is $\cP_r$ of Eq.~\eqref{def Pr}, while at the edge it is given by Eq.~\eqref{P S}. Here we show that Eqs.~\eqref{motion} and \eqref{tau identities} hold for these pencils, with $\cP_S$ in place of $\cP_{\Bw}$, and derive the additional identities
\begin{subequations}
\label{y identities}
\begin{align}
\partial_{y_r}\xi_\ell &= \Res_{z=z_r}\frac{(z-z_r)^{\w_r}\chi(\xi_\ell;z)}{z-z_\ell} + \tilde\varphi_r(\xi_\ell) \, , \label{motion yr}\\
\Res_{z=z_r}(z-z_r)^{\w_r}\,W(z) &= \partial_{y_r}\log\cP_S \, , \label{tau yr}
\end{align}
\end{subequations}
for $r\in S$ and all $\ell$, with $\tilde\varphi_r$ quadratic in $s$. For the reflected operators, the derivatives of the points are taken at fixed $\tilde y_r = -1/\tilde a_r$, as in Eq.~\eqref{jacobian r}.

Let us first note that the $\w_r+1$ conditions at $z_r$ can be written as
\beq
[p - \hat x_rq]_m(z_r) = 0 \, , \qquad m = 0,\dots,\w_r \, , \qquad \hat x_r(z) = x_r + y_r\,(z-z_r)^{\w_r} \, .
\label{local polynomial}
\eeq
Indeed, $[\hat x_rq]_m(z_r)$ differs from $x_r[q]_m(z_r)$ only for $m = \w_r$, by $y_r\,q(z_r)$. In other words, $z_r$ behaves as an insertion point with charge $\w_r+1$, whose boundary point $\hat x_r(z)$ depends on $z$. Setting $\hat x_\ell = x_\ell$ for $\ell\notin S$, all the conditions state that $p-\hat x_\ell q$ vanishes to order $\w'_\ell$ at $z_\ell$, and they are preserved when $(p,q)$ is multiplied by a polynomial. The derivations of Eqs.~\eqref{motion} and \eqref{tau identities} thus go through with $\Bw'$ in place of $\Bw$. In particular, $R = C\prod_i(z-z_i)^{\w'_i}$, the $\pi_i$ and $\Sigma_i$ are computed with $\Bw'$, and $\chi$, $K$, $W$ and $\det K$ have the same behaviour at infinity as before. The only new ingredient is the $z$-dependence of $\hat x_r$.

Near $z_r$ the members take the form $\Gamma_s = \hat x_r + (z-z_r)^{\w_r+1}\tilde A_r(s;z)$, as in Eq.~\eqref{Gamma near zr}, and $\tilde a_r(s) = \tilde A_r(s;z_r)$ is a M\"obius transformation of $s$, as in Eq.~\eqref{difference local coefficient}. Hence $\chi$ has a pole of order $\w_r+1$ at $z_r$, with leading coefficient $1/\tilde a_r'(s)$. In $K$, the derivative with respect to $z$ also acts on $\hat x_r$, and
\beq
K(s;z) = \hat x_r'(z)\,\chi(s;z) + \frac{(\w_r+1)\,\tilde A_r + (z-z_r)\,\partial_z\tilde A_r}{(z-z_r)\,\partial_s\tilde A_r} \, ,
\label{K near zr}
\eeq
so that, for $\w_r\geq1$, $K$ also has a double pole at $z_r$, with coefficient $\w_ry_r/\tilde a_r'(s)$. At $z_r$, $K^{\rm sing}_r$ thus stands for the full principal part of $K$, double pole included.

Let us now move the insertion points. The velocity \eqref{pencil velocity} is still quadratic in $s$ and bounded at infinity, and it can only have poles at the $z_\ell$. At $z_\ell\neq z_r$, the variables $x_r$, $y_r$ and $z_r$ only enter through $A_\ell$, or $\tilde A_\ell$ if $\ell\in S$, so that the velocity is regular there. At $z_r$, since $\partial_{z_r}\hat x_r = -\hat x_r'$, we have
\beq
\partial_{x_r}\Gamma_s = 1 + (z-z_r)^{\w_r+1}\partial_{x_r}\tilde A_r \, , \qquad \partial_{z_r}\Gamma_s + \partial_z\Gamma_s = (z-z_r)^{\w_r+1}\big(\partial_{z_r}\tilde A_r + \partial_z\tilde A_r\big) \, .
\label{velocities zr}
\eeq
These are the relations that led to Eq.~\eqref{velocity sing}, with $\w_r+1$ in place of $\w_i$, so that Eq.~\eqref{velocity sing} also holds at $z_r$. Moreover, since $\tilde y_r = -1/\tilde a_r$, we have $\partial_v\tilde y_r/\partial_s\tilde y_r = \partial_v\tilde a_r/\partial_s\tilde a_r$. The derivative at fixed $\tilde y_r$ of a reflected point is thus $-\partial_v\tilde a_r/\tilde a_r'$, as for the other points. The evaluation that led to Eq.~\eqref{motion} then carries over, and Eq.~\eqref{motion} holds for all $i$ and $\ell$. For $y_r$ we have instead
\beq
\partial_{y_r}\Gamma_s = (z-z_r)^{\w_r} + (z-z_r)^{\w_r+1}\partial_{y_r}\tilde A_r \, ,
\eeq
so that $K_{y_r} - (z-z_r)^{\w_r}\chi$ is regular at $z_r$, with value $\partial_{y_r}\tilde a_r/\tilde a_r'$, while $(z-z_r)^{\w_r}\chi$ only has a simple pole there. As before, the velocity is then fixed up to a quadratic polynomial in $s$,
\beq
K_{y_r}(s;z) = \frac{1}{z-z_r}\,\Res_{z'=z_r}(z'-z_r)^{\w_r}\chi(s;z') - \tilde\varphi_r(s) \, ,
\eeq
and evaluating it at the $z_\ell$ as for Eq.~\eqref{motion} gives Eq.~\eqref{motion yr}.

We now turn to the determinants. The rows of the square system are $L_{\ell m}(\varepsilon) = [p_\varepsilon - \hat x_\ell q_\varepsilon]_m(z_\ell)$, with $m<\w'_\ell$. For $i\notin S$ nothing changes, and Eqs.~\eqref{tau identities} hold at $z_i$. For $r\in S$ we use the $\w_r+1$ dual pairs $\varepsilon_m$ of the rows at $z_r$, now with $f_\varepsilon = p_\varepsilon - \hat x_rq_\varepsilon$, so that $f_{\varepsilon_m} = (z-z_r)^m + \cO[(z-z_r)^{\w_r+1}]$. Eq.~\eqref{shift} holds with $\varepsilon_{\w_r+1}\equiv0$. At the auxiliary point $z_0$ the change of variables $(p,q)\to(p-\hat x_r(z_0)\,q,\,q)$ has unit determinant, so that Eq.~\eqref{dual sum} also holds, with $f_a = p_a - \hat x_rq_a$. Multiplying it by $(z-z_r)^k$, with $0\leq k\leq\w_r$, only the first term contributes to the residue at $z_r$, and we obtain
\beq
\sum_{m=k}^{\w_r}[q_{\varepsilon_m}]_{m-k}(z_r) = -\Res_{z=z_r}(z-z_r)^k\,W(z) \, .
\label{dual residues}
\eeq
On the other hand, the derivatives of the rows at $z_r$ read
\beq
\partial_{x_r}L_{rm}(\varepsilon) = -[q_\varepsilon]_m(z_r) \, , \quad \partial_{y_r}L_{rm}(\varepsilon) = -\delta_{m\w_r}\,q_\varepsilon(z_r) \, , \quad \partial_{z_r}L_{rm}(\varepsilon) = [f_\varepsilon' + \hat x_r'\,q_\varepsilon]_m(z_r) \, ,
\eeq
where the last term comes from $\partial_{z_r}\hat x_r = -\hat x_r'$. Inserting the first two in Eq.~\eqref{Jacobi}, $\partial_{x_r}\log\tau_S$ and $\partial_{y_r}\log\tau_S$ are given by Eq.~\eqref{dual residues} with $k = 0$ and $k = \w_r$, respectively. Since the monomial of $\cP_S$ depends neither on $x_r$ nor on $y_r$, this proves Eq.~\eqref{tau x} at $z_r$, as well as Eq.~\eqref{tau yr}. For $z_r$, the term $[f_{\varepsilon_m}']_m(z_r) = (m+1)[f_{\varepsilon_m}]_{m+1}(z_r)$ vanishes unless $m = \w_r$, while $\hat x_r' = \w_ry_r\,(z-z_r)^{\w_r-1}$ only contributes for $m = \w_r-1$ and $m = \w_r$. Using Eq.~\eqref{dual residues} with $k = \w_r-1$, we get
\beq
\partial_{z_r}\log\tau_S = (\w_r+1)\,\rho_r - \Res_{z=z_r}\hat x_r'(z)\,W(z) \, , \qquad \rho_r\equiv[f_{\varepsilon_{\w_r}}]_{\w_r+1}(z_r) \, .
\eeq
The last term is compensated in $\det K$. Indeed, since $f_a' = p_a' - \hat x_rq_a' - \hat x_r'q_a$, Eq.~\eqref{detK f} becomes
\beq
\det K = \frac{f_1'q_2'-f_2'q_1'}{R} + \hat x_r'\,W - \frac14\of{\frac{R'}{R}}^2 \, ,
\eeq
and the first and last terms are computed as for Eq.~\eqref{rho}, with $\w_r+1$ in place of $\w_i$. Their residue at $z_r$ is $\frac12(\w_r+1)\Sigma_r - (\w_r+1)\rho_r$, so that $\Res_{z=z_r}\det K = \frac12\w'_r\Sigma_r - \partial_{z_r}\log\tau_S$. The monomial of $\cP_S$ then gives Eq.~\eqref{tau z} at $z_r$.

For odd $\Omega$, Eqs.~\eqref{tau x} and \eqref{tau z} at $z_r$ also follow from those at the other points, since the residues of $W$ and of $\det K$ add up to zero, while $\cP_r$ is invariant under common translations. In the edge cases this is no longer enough, since $d\geq2$ operators are reflected. Note also that at the edge $\cP_S$ does not depend on the $y_r$, see Eq.~\eqref{P S}, so that the residues in Eq.~\eqref{tau yr} vanish.

\subsection{Ward identities at the reflected operators}
\label{app: reflected ward}

We now derive the conditions on the unknowns $u_r$ of Eq.~\eqref{edge Ward u}, which for $S = \{r\}$ also cover odd $\Omega$. Let us write the correlator as
\beq
\vev{\prod_{i=1}^nV^{\w_i}_{j_i}(x_i,y_i,z_i)} = \Bigg|\cP_S^{-k}\prod_{i=1}^n\of{\frac{d\xi_i}{d\tilde y_i}}^{\jt_i}\Bigg|^2\hat\Phi \, ,
\label{F hat}
\eeq
with $(\tilde y_\ell,\jt_\ell) = (y_\ell,j_\ell)$ for $\ell\notin S$, and $\jt_r = \frac k2-j_r$ and $\xi_r = \xi_*$ for $r\in S$. At fixed $\Bx$, $\Bz$ and $y_r$, the points $\xi_\ell$ with $\ell\notin S$ are independent coordinates, so that $\hat\Phi$ is a function of them and, a priori, of $\Bx$, $\Bz$ and the $y_r$. The residues of the deflowed current lead to Eq.~\eqref{edge Ward u}, with $\hat\Phi$ in place of $\Phi$.

The remaining conditions come from $J^+$. By Eq.~\eqref{flowed OPE plus}, $\Res_{z=z_i}G^+ = \partial_{x_i}\vev{\cdots}$ for all $i$, and $\Res_{z=z_r}(z-z_r)^{\w_r}G^+ = \partial_{y_r}\vev{\cdots}$ for $r\in S$. Let us treat them together, writing $\Res_v$ for $\Res_{z=z_i}$ when $v = x_i$ and for $\Res_{z=z_r}(z-z_r)^{\w_r}$ when $v = y_r$, and $\varphi_v$ for $\varphi_i$ or $\tilde\varphi_r$. Eqs.~\eqref{motion x} and \eqref{motion yr} then read $\partial_v\xi_\ell = \Res_v\chi(\xi_\ell;z)/(z-z_\ell) + \varphi_v(\xi_\ell)$, and Eqs.~\eqref{tau x} and \eqref{tau yr} read $\Res_vW = \partial_v\log\cP_S$. Inserting the residues of the deflowed current in Eq.~\eqref{J plus chi}, $G^+$ takes the form \eqref{G plus}, with the prefactor of Eq.~\eqref{F hat}, except that each reflected operator contributes
\beq
\frac{\chi(\xi_*;z)\,u_r + \jt_r\,\partial_s\chi(\xi_*;z)\,\hat\Phi}{z-z_r}
\eeq
to the sum, i.e.~its derivative is replaced by $u_r$. As in the even case, the motion of the $\xi_\ell$ with $\ell\notin S$ and of all the Jacobians, together with the derivative of $\cP_S^{-k}$, account for all the terms of $\Res_vG^+$ without $u_r$, up to terms with $\varphi_v$. In the terms with $u_r$ we use the motion of $\xi_*$, namely $\Res_v\chi(\xi_*;z)/(z-z_r) = \partial_v\xi_* - \varphi_v(\xi_*)$. The condition on $\Res_vG^+$ is thus equivalent to
\beq
\partial_v\hat\Phi = \sum_{r\in S}u_r\big(\partial_v\xi_* - \varphi_v(\xi_*)\big) - \sum_{\ell\notin S}\big(\varphi_v(\xi_\ell)\,\partial_{\xi_\ell} + j_\ell\,\varphi_v'(\xi_\ell)\big)\hat\Phi - \sum_{r\in S}\jt_r\,\varphi_v'(\xi_*)\,\hat\Phi \, ,
\eeq
with $\partial_v\hat\Phi$ taken at fixed $\xi_\ell$, $\ell\notin S$. Since $\varphi_v$ is quadratic, the terms with $\varphi_v$ cancel by Eq.~\eqref{edge Ward u}, as the terms with $\varphi_i$ and $\psi_i$ did in the even case, and we are left with
\beq
\partial_v\hat\Phi = \Big(\sum_{r\in S}u_r\Big)\,\partial_v\xi_* \, .
\label{dPhi hat}
\eeq

In a basis in which $\xi_*$ does not depend on the insertion points, such as that of Eq.~\eqref{S pencil}, where $\xi_* = \infty$, Eq.~\eqref{dPhi hat} states that $\hat\Phi$ depends neither on $\Bx$ nor on the $y_r$ at fixed $\xi_\ell$. In a basis in which $\xi_*$ moves, it states instead that $\hat\Phi$ only depends on these variables through $\xi_*$, i.e.~$\hat\Phi = \Phi(\xi_\ell,\xi_*;\Bz)$, and that $\sum_ru_r = \partial_{\xi_*}\Phi$. Eq.~\eqref{edge Ward u} then gives the global Ward identities of $n-d$ primaries of spins $j_\ell$ at the $\xi_\ell$ and of a primary of spin $\jt_S$ at $\xi_*$, which leads to Eq.~\eqref{edge solution}.

For odd $\Omega$ the sum has a single term, and Eq.~\eqref{dPhi hat} fixes $u_r = \partial_{\xi_r}\Phi$. The residues of the deflowed current at $z_r$ are then those of an unflowed primary of spin $\jt_r$ at $\xi_r$. The KZ equations at $z_i$ with $i\neq r$ follow as in the even case, now with Eqs.~\eqref{motion z} and \eqref{tau z} for the pencil of $V^{\w_r}_{j_r}$, while the equation at $z_r$ follows from translation invariance. This gives Eq.~\eqref{odd general solution} directly in the pencil of the reflected operator. In the edge cases, instead, only the sum of the $u_r$ is fixed. This is why the KZ equations no longer fix $\Phi$.

\section{Multipoint Pad\'e approximants and the pencil}
\label{app: pade}

In this appendix we relate Eq.~\eqref{normalization even} to the form of flowed correlators proposed in \cite{McStay:2026hlr}. The linear system \eqref{linear system} is a multipoint Pad\'e problem, i.e.~a rational interpolation problem with the data $x_i$ prescribed to order $\w_i$ at the points $z_i$. The approximants of \cite{McStay:2026hlr}, instead, are taken at a single auxiliary point $u$ of the worldsheet. As we now show, they are members of our pencil.

In \cite{McStay:2026hlr} the $n$-point function in the $y$-basis is traded for an $(n+1)$-point function, with $n$ unflowed operators at the boundary points $\gamma_u(z_i)$ and a spectrally flowed identity at $u$. Let $S$ be the polynomial such that $S/\prod_\ell(z-z_\ell)^{\w_\ell}$ is the sum over $i$ of the principal parts of $x_i\,(z-u)^\Omega/\prod_\ell(z-z_\ell)^{\w_\ell}$ at $z_i$. Since the polynomial part of $(z-u)^\Omega/\prod_\ell(z-z_\ell)^{\w_\ell}$ is $1$, near each $z_i$ we have $S = x_i\,(z-u)^\Omega + \cO\big[(z-z_i)^{\w_i}\big]$. The construction only involves two properties of the function $\gamma_u$, namely $\gamma_u = -S/\prod_\ell(z-z_\ell)^{\w_\ell} + \cO\big[(z-u)^\Omega\big]$ and
\beq
\gamma_u(z_i) = \frac{x_i\,(z-u)^\Omega - S(z)}{\prod_\ell(z-z_\ell)^{\w_\ell}}\bigg|_{z=z_i} + \frac{(z_i-u)^\Omega}{\prod_{\ell\neq i}z_{i\ell}^{\w_\ell}}\,y_i \, ,
\eeq
where the first term is regular at $z_i$.
For even $\Omega$, the authors introduce the Pad\'e approximants of $\gamma_u$ at $u$, namely $A\gamma_u - B = \cO\big[(z-u)^\Omega\big]$ and $C\gamma_u - D = \cO\big[(z-u)^\Omega\big]$, with $A$ and $D$ monic of degree $N+1$ and $B$ and $C$ of degree at most $N$. Assuming that these exist, they define the points
\beq
\cX_i = \frac{C(z_i)\,\gamma_u(z_i) - D(z_i)}{A(z_i)\,\gamma_u(z_i) - B(z_i)} \, ,
\eeq
and show that, up to an explicit factor, the $(n+1)$-point function satisfies the global Ward identities of $n$ unflowed primaries at the $\cX_i$. They conjecture that the flowed correlator equals $\big|\cA\big|^2\vev{\prod_iV_{j_i}(\cX_i,z_i)}$, with a prefactor $\cA$ that is left undetermined for $n\geq3$.

Let us now see how these objects arise from the pencil. The map
\beq
(p,q)\mapsto(q,\tilde p) \, , \qquad \tilde p = \frac{p\,(z-u)^\Omega - q\,S}{\prod_\ell(z-z_\ell)^{\w_\ell}} \, ,
\eeq
sends the solutions of Eq.~\eqref{linear system} of degree $N+1$ to pairs that satisfy the Pad\'e conditions. Indeed, $\tilde p$ is a polynomial, since $p-x_iq$ and $S-x_i\,(z-u)^\Omega$ both vanish to order $\w_i$ at $z_i$, and $q\gamma_u - \tilde p = \cO\big[(z-u)^\Omega\big]$. Conversely, for a pair $(q,\tilde p)$ of degree at most $N+1$ that satisfies the Pad\'e conditions, $\tilde p\prod_\ell(z-z_\ell)^{\w_\ell} + q\,S$ is divisible by $(z-u)^\Omega$, and the quotient $p$ solves Eq.~\eqref{linear system}. Moreover, $\tilde p$ and $p$ have the same coefficient of $z^{N+1}$. Hence $(A,B)$ and $(C,D)$ come from the members with $\Gamma_s(\infty) = 0$ and $\Gamma_s(\infty) = \infty$, respectively, and the identity $AD-BC = (z-u)^\Omega$ is the area form \eqref{area form} of these two members. In particular, the approximants exist if and only if $\tau_{\Bw}\neq0$. For $\tau_{\Bw}\neq0$ the area form has degree $\Omega$, so that $\Gamma_s(\infty)$ is a Möbius function of $s$ and both members exist, while for $\tau_{\Bw} = 0$ all the solutions of degree $N+1$ define the same map, and $AD-BC$ would vanish. When a covering map of degree $N$ exists, this reduces to the argument of \cite{McStay:2026hlr}, which uses the same map.

In order to compute the $\cX_i$, note that for any solution $(p,q)$ of degree $N+1$ the two properties of $\gamma_u$ give
\beq
q(z_i)\,\gamma_u(z_i) - \tilde p(z_i) = \frac{(z_i-u)^\Omega}{\prod_{\ell\neq i}z_{i\ell}^{\w_\ell}}\Big(y_i\,q(z_i) - [p-x_iq]_{\w_i}(z_i)\Big) \, .
\eeq
This is linear in $(p,q)$ and, by Eq.~\eqref{def xi}, it vanishes on the member $\xi_i$. Let us write this member as a combination of the two members that give $(A,B)$ and $(C,D)$. The ratio between the coefficient of the latter and that of the former is $\Gamma_{\xi_i}(\infty)$, and we obtain
\beq
\cX_i = -\frac{1}{\Gamma_{\xi_i}(\infty)} \, .
\eeq
In other words, $\cX_i$ is the point $\xi_i$ written in the coordinate $-1/\Gamma_s(\infty)$ on the pencil. In particular, the $\cX_i$ do not depend on $u$. Since this change of coordinate is the same Möbius transformation for all the operators, the covariance of the unflowed correlator turns Eq.~\eqref{normalization even} into the form conjectured in \cite{McStay:2026hlr}, with
\beq
\cA = \cP_{\Bw}^{-k}\prod_{i=1}^n\of{\frac{d\cX_i}{dy_i}}^{j_i} \, .
\eeq
The global Ward identities of \cite{McStay:2026hlr} only involve derivatives with respect to the $\cX_i$ at fixed $x_i$ and $z_i$, so that they do not fix the factor $\cP_{\Bw}^{-k}$. Here it is fixed by the local Ward identities and the KZ equations, while the overall constant follows from Section~\ref{sec: normalization}. Finally, the approximants require $\Omega$ even and $\tau_{\Bw}\neq0$, which excludes the odd and edge cases. For these, the pencil gives Eqs.~\eqref{odd solution} and \eqref{edge solution}, and Section~\ref{sec: descendants} extends these results to correlators with descendants.

\bibliographystyle{JHEP}
\bibliography{refs}

\end{document}